\def\OverleafFast{}%
\documentclass{article}
\usepackage{mathptmx}
\usepackage{microtype}
\usepackage{graphicx}
\usepackage{booktabs}
\usepackage{multirow}
\usepackage{array}
\usepackage{amsmath,amssymb,amsfonts}
\usepackage{xcolor}
\usepackage{siunitx}
\usepackage{pgfplots}
\pgfplotsset{compat=1.18}
\usepackage{tikz}
\usetikzlibrary{patterns,calc}
\usepgfplotslibrary{groupplots}
\ifdefined\OverleafFast
  \usetikzlibrary{external}
  \ifdefined\TikzExtBuild
    \AtBeginDocument{\ClearShipoutPicture}
  \else
  \fi
\fi
\usepackage{tcolorbox}
\ifdefined\OverleafFast\tcbset{shield externalize}\fi
\usepackage{colortbl}
\definecolor{accent}{HTML}{0072B2}
\definecolor{accentdark}{HTML}{0B4F8A}
\definecolor{accentbg}{HTML}{E8F1F8}
\definecolor{hopgrey}{HTML}{6B6B6B}
\newcommand{\keyval}[1]{\textcolor{accentdark}{\textbf{#1}}}
\newcommand{\thead}[1]{\textcolor{accentdark}{\textbf{#1}}}
\newcommand{\contrib}[1]{\textcolor{accentdark}{\textbf{(#1)}}}
\AtBeginDocument{\arrayrulecolor{accentdark}}
\newtcolorbox{finding}[1][]{colback=accentbg,colframe=accent,boxrule=0pt,leftrule=2pt,
  arc=0pt,outer arc=0pt,left=6pt,right=6pt,top=3pt,bottom=4pt,
  coltitle=accentdark,colbacktitle=accentbg,titlerule=0pt,toptitle=2pt,bottomtitle=0pt,
  fonttitle=\bfseries\small,title={Finding},#1}
\PassOptionsToPackage{hyphens}{url}
\usepackage{hyperref}
\usepackage[capitalize]{cleveref}
\AtBeginDocument{\hypersetup{linkcolor=accentdark,citecolor=accentdark,urlcolor=accentdark}}
\definecolor{cFP8}{HTML}{0072B2}
\definecolor{cNVFP4}{HTML}{D55E00}
\definecolor{cInk}{HTML}{4A4A4A}
\newcommand{\gpuname}[1]{\textup{\textsc{#1}}}
\makeatletter
\newcommand{\codefont}{\fontsize{\dimexpr0.92\dimexpr\f@size pt\relax\relax}{\f@baselineskip}\selectfont\ttfamily}
\makeatother
\newcommand{\code}[1]{\textnormal{\codefont#1}}
\ExplSyntaxOn
\cs_new_protected:Npn \__codeb_tok:n #1
  {
    \str_if_in:nnTF { ./_:<>,=+- } {#1} { #1 \allowbreak }
      {
        \str_if_in:nnTF { ABCDEFGHIJKLMNOPQRSTUVWXYZ } {#1} { \penalty 150 \relax #1 }
          { \str_if_eq:nnTF {#1} { \_ } { #1 \allowbreak } { #1 } }
      }
  }
\NewDocumentCommand \codeb { m } { \group_begin: \normalfont \codefont \tl_map_function:nN {#1} \__codeb_tok:n \group_end: }
\ExplSyntaxOff
\newcommand{\tcgen}{\code{tcgen05}}
\newcommand{\tmem}{TMEM}

\usepackage[accepted]{mlsys2025}
\makeatletter\renewcommand{\Notice@String}{}\makeatother
\tcbuselibrary{breakable}

\mlsystitlerunning{Dissecting NVIDIA Blackwell: Tensor Memory and Isolated Benchmarks}

\hypersetup{hypertexnames=false}

\begin{document}
\twocolumn[
\mlsystitle{Dissecting NVIDIA Blackwell: Tensor Memory\\ and the Limits of Isolated Kernel Benchmarks}
\begin{mlsysauthorlist}
\mlsysauthor{Yunwei Li}{uw}
\mlsysauthor{Zhongzhu Zhou}{usyd}
\mlsysauthor{Zhaofu Li}{together}
\end{mlsysauthorlist}
\mlsysaffiliation{uw}{University of Washington}
\mlsysaffiliation{usyd}{University of Sydney}
\mlsysaffiliation{together}{Together AI}
\mlsyscorrespondingauthor{Yunwei Li}{\mbox{yunweili@uw.edu}}
\mlsyscorrespondingauthor{Zhongzhu Zhou}{\mbox{zhongzhu.zhou@sydney.edu.au}}
\mlsyscorrespondingauthor{Zhaofu Li}{\mbox{johnson@together.ai}}
\mlsyskeywords{NVIDIA Blackwell, Tensor Memory, tcgen05, GPU microbenchmarking, GEMM epilogue}
\vskip 0.3in
\begin{abstract}
Blackwell GPUs keep tensor-core accumulators in a new Tensor Memory (TMEM), and every result passes through registers
before it can be written to global memory. We ask both when this path limits a complete ML kernel and when a kernel
measured in isolation predicts its speed during inference. We studied the B200, GB200, B300 and GB300 with instruction-level
probes, in addition to controlling kernel experiments and replays with the GEMM kernels of the serving engine. On all four parts the
measurements fit one TMEM transfer rate of 256\,B/cycle per SM sub-partition. In B200 FP8 GEMMs with a long reduction dimension $K$, a 1-SM tile and direct stores, a widening of the loads from epilogue width $N{=}32$ to $128$ changes run time by less than
$0.2\%$. With short $K$, a wider load helps on two tested nodes, but a TMEM-based selector that is fixed before testing does not consistently beat three baselines. Staging the output through shared memory cuts
prefill time by $8$--$12\%$ on a controlled 1-SM tile and by $0.3$--$2.4\%$ on the 2-SM tile that matches the
library's speed. The execution context also changes how much low precision helps. For example, on the B200, replaying the projection GEMMs
of a Llama-3.1-8B decode step lowers the NVFP4-over-BF16 speedup from $3.19\times$ to $2.30\times$, and GEMMs timed
inside the profiled serving engine give $2.21\times$. Subtracting flush-only time from call-plus-flush time does not reproduce GEMM timings with weights cycled through a deployment-sized working set. However, lowering the locked SM clock also reduces B200's L2 bandwidth proportionally. Low-precision benchmarks should therefore reproduce the working set and the clock that a kernel will see in deployment.

\end{abstract}
]
\printAffiliationsAndNotice{}

\section{Introduction}
\label{sec:intro}

This paper examines how instruction-level behavior on Blackwell translates into kernel performance and, ultimately, inference workloads. Faster TMEM loads do not always make a GEMM faster. Similarly, the speedups seen in isolated low-precision GEMMs can become much smaller during inference, where weights are often streamed from HBM rather than repeatedly accessed from L2.

\begin{figure}[t]
\centering
\includegraphics[width=\columnwidth]{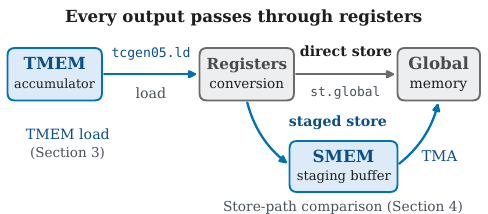}
\caption{\textbf{The two Blackwell epilogue store paths.} A \code{tcgen05.mma} result is held in
\tmem{}. Because there is no direct \tmem{}-to-global store, \code{tcgen05.ld} first loads the
accumulator into registers for conversion. The epilogue then writes it directly to global memory or stages it
through shared memory (SMEM) for a Tensor Memory Accelerator (TMA) store.
\Cref{sec:tmem} measures the common load path; \Cref{sec:x2} compares the two store paths.}
\label{fig:overview}
\end{figure}

On Hopper, warpgroup MMA instructions accumulate results in registers~\cite{luo2024hopper}. Blackwell's \tcgen{} instructions instead use Tensor Memory (\tmem{}), which also stores MX~\cite{rouhani2023microscaling} and NVFP4~\cite{nvidia_ptx} block scales. Since results cannot be written directly from \tmem{} to global memory, the output stage, known as the \emph{epilogue}, must first load them into registers using \code{tcgen05.ld}, then convert and store them (\Cref{fig:overview}). The PTX ISA~\cite{nvidia_ptx} and CUTLASS~\cite{nvidia_cutlass} describe how these operations work, but neither establishes how much they cost within a complete kernel.

We focus on two questions. First, \emph{which \tmem{} costs actually matter for complete-kernel performance?} To answer this, we use controlled GEMMs that vary load width and the output-store path. Second, \emph{how much of the speedup measured in an isolated GEMM carries over to inference?} Previous FP4 work found a substantial difference between layer-wise and end-to-end performance on \gpuname{B200}, reporting speedups of up to $3.6\times$ and $2.2\times$ over FP16, respectively~\citep{egiazarian2025fp4}. We investigate the GEMM portion of this difference by running identical engine kernels both in isolation and as part of a decode sequence.

Our measurements cover four Blackwell systems: \gpuname{B200} (x86) and \gpuname{GB200} (Grace), both using sm\_100, and \gpuname{B300} and \gpuname{GB300}, which use Blackwell Ultra sm\_103. We find similar TMEM transfer limits across all four GPUs. On B200, changing the load width from $N{=}32$ to $N{=}128$ changes long-$K$ FP8 1-SM direct-store GEMM time by less than $0.2\%$. Staging provides a larger benefit at prefill, reducing time by $8$--$12\%$ for the 1-SM tile. For the 2-SM tile used by the library, however, the improvement is only $0.3$--$2.4\%$. We also observe a benefit from the store path in an attention kernel.

Weight reuse makes a noticeable difference. Repeatedly running a single GEMM can keep its weights in L2, whereas running several projections in sequence causes weights to stream from HBM. On B200, replaying Llama-3.1-8B decode GEMMs reduces the NVFP4-over-BF16 speedup from $3.19\times$ to $2.30\times$. This is close to the $2.21\times$ speedup observed in profiled vLLM. All three comparisons measure \emph{GEMM-only} time. We also find that reducing the SM clock lowers B200's L2 bandwidth almost proportionally, while the effect is smaller on the other GPUs. L2 hit latency remains constant in SM cycles, meaning that the same access takes longer in nanoseconds at lower clock frequencies.

\paragraph{Contributions.}
\contrib{C1} We characterize TMEM transfers on four Blackwell GPUs and develop a model that distinguishes dependent-load latency, single-warp throughput, and aggregate SM bandwidth. We also measure tensor-core throughput, including Blackwell Ultra's $K{=}96$ FP4 shape (\Cref{sec:tmem}).

\contrib{C2} We evaluate how load width and output-store design affect GEMM and attention performance, while tracking register use and pipeline stages. Short-$K$ experiments on two nodes show when wider loads help. We also test a TMEM-based selector, fixed before evaluation, and find that it does not consistently outperform three baselines on previously unseen $K$ values (\Cref{sec:x2}).

\contrib{C3} Using fixed kernels, we examine how L2 eviction affects low-precision GEMM speedup. Eviction begins at roughly $0.5$--$1\times$ nominal L2 capacity on both chips (\Cref{sec:workingset}). We also measure how B200's L2 bandwidth changes with SM clock frequency (\Cref{sec:datamovement}).

\contrib{C4} We provide a reusable collection of Blackwell benchmarks covering instructions, memory, kernels, libraries, and platform behavior, along with selected inference workloads (Appendices~A--K). We plan to release the source code, test cases, raw measurements, and analysis scripts, with documentation of which GPUs were used for each test.

\paragraph{Related work.}
\citet{chenpatel2026blackwell} examine Blackwell PTX/SASS instructions, 1-SM and 2-SM tensor-core shapes, and shared-memory operand limits. Our work builds on these findings by measuring \tmem{} transfers at the warp and sub-partition levels, testing epilogue choices in complete kernels, and examining how weight reuse affects fixed-kernel performance.

GPU microbenchmarking has a long history, from early studies of NVIDIA architectures~\cite{wong2010demystifying} and memory hierarchies~\cite{mei2017dissecting} to work on Volta through Hopper~\cite{jia2018volta,jia2019turing,abdelkhalik2022ampere,luo2024hopper,luo2025hopper} and tensor cores~\cite{markidis2018tensor,raihan2019modeling,sun2023tensorcores}. We extend the Hopper benchmark suite from \citet{luo2025hopper} to obtain comparable measurements of CUDA-core and memory behavior.

For Blackwell, \citet{jarmusch2025dissect}

\section{Platforms and Method}
\label{sec:method}
\begin{table}[t]\centering\scriptsize\setlength{\tabcolsep}{2.5pt}
\caption{The four measured Blackwell parts and the Hopper baselines, grouped by chip. Within a chip the Grace part is the fuller bin. GPUs reserved for the measurement (rounds disturbed by a co-tenant discarded); microbenchmarks at platform-default clocks, sampled per run, with the nominal clock listed (peak tensor-core probes run at the highest lockable clock, \Cref{sec:tmem}); the
L2 ladders (\Cref{sec:datamovement}) and the epilogue experiment (\Cref{sec:x2}) lock the clock. H100 values are our own measurements and H800 values come from \citet{luo2025hopper}.}
\label{tab:platforms}
\begin{tabular}{@{}l rr rr rr@{}}
\toprule
 & \multicolumn{2}{c}{\textcolor{hopgrey}{Hopper}} & \multicolumn{2}{c}{\thead{sm\_100}} & \multicolumn{2}{c}{\thead{sm\_103 (Ultra)}} \\
\cmidrule(lr){2-3}\cmidrule(lr){4-5}\cmidrule(lr){6-7}
 & H800 & H100 & B200 & GB200 & B300 & GB300 \\
\midrule
Compute capability       & 9.0 & 9.0 & 10.0 & 10.0 & 10.3 & 10.3 \\
SMs                      & 114 & 132 & 148 & 152 & 148 & 152 \\
SM clock, nominal (MHz) & 1755 & 1980 & 1965 & 2062 & 2032 & 2070 \\
L2 (MiB)                 & 50 & 50 & \keyval{126.5} & \keyval{129.25} & \keyval{126.5} & \keyval{129.25} \\
HBM                      & 2e & 3 & 3e & 3e & 3e & 3e \\
Capacity (GiB)           & 80 & 80 & 178 & 184 & 268 & 277 \\
Bus (bit)                & 5120 & 5120 & 7680 & 7936 & 7680 & 7936 \\
Host                     & x86 & x86 & x86 & Grace & x86 & Grace \\
\midrule
Driver                   & -- & 575.57 & 590.48 & 580.126 & 580.126 & 580.126 \\
CUDA                     & -- & 12.9 & 13.1 & 13.0 & 13.1 & 13.0 \\
\bottomrule
\end{tabular}
\end{table}

\paragraph{Four parts, two chips, two hosts.}
We evaluate four Blackwell GPUs: \gpuname{B200} (x86) and \gpuname{GB200} (Grace), which use sm\_100, and \gpuname{B300} and \gpuname{GB300}, which use Blackwell Ultra sm\_103 (\Cref{tab:platforms}). Each package contains two \emph{dies} connected by NV-HBI. We use \emph{chip} to refer to the underlying sm\_100 or sm\_103 design. The Grace versions have more active SMs (152 versus 148), higher clock speeds, and wider memory buses. As a result, even after normalizing for SM count and clock speed, performance differences cannot be attributed solely to the chip or host. ISA support, however, can be compared directly. For Hopper comparisons, we use our H100 probes and an extended version of the benchmark suite from \citet{luo2025hopper}.

Blackwell makes several architectural changes from Hopper. It replaces the register-accumulating \code{wgmma} instructions with \tcgen{} (\code{tcgen05.alloc/ld/st/mma}), introduces two-SM (\code{cta\_group::2}) MMA, and divides L2 across the two dies.

\paragraph{How we measure.}
We measure instruction latency using \code{\%clock} and a dependent instruction chain running on one warp of a single SM. For \tmem{}, this chain executes \code{tcgen05.ld}, followed by \code{tcgen05.wait::ld}, and then computes an address from the loaded result. The measured latency therefore includes the address computation.

For throughput, we time long instruction sequences with CUDA events and normalize the results per SM per cycle using nominal or sampled clock frequencies. We report the highest throughput found in each parameter sweep and the mean latency from at least ten repetitions. We also report measurement variation following the recommendations of \citet{hoefler2015benchmarking} (Appendix~A).

GPUs are reserved during measurements, and we discard runs affected by other tenants (Appendices~D and~E). We record clock speeds and power consumption for each run. Clocks are locked for the L2 frequency sweeps (\Cref{sec:datamovement}) and epilogue experiments (\Cref{sec:x2}). We check tensor-core descriptors against CUTLASS~\cite{nvidia_cutlass}, validate them using known inputs, including $K{=}96$ (\Cref{app:added}), and inspect the generated SASS instructions (Appendix~A).

\paragraph{Repeatability.}
Tensor-core peak measurements on \gpuname{GB200}, \gpuname{B300}, and \gpuname{GB300} have 95\% confidence intervals within $\pm0.01\%$ of the mean throughput ($N{=}30$). On B200, throughput varies by at most $\pm0.02\%$ across repeated measurements, while HBM bandwidth varies by at most $\pm0.5\%$ (Appendix~A). Figures report point estimates.

We also check variation across devices. Tensor-core peaks differ by approximately $0.5\%$ across eight \gpuname{B200} GPUs and $0.3\%$ across two \gpuname{GB300} nodes. We limit each claim to the GPUs on which it was measured.

\paragraph{Coverage.}
Our probes cover dense 16-bit and 8-bit MMA operations, the common block-scaled $K{=}64$ FP4 format, and PTX~8.8's sm\_103a $K{=}96$ FP4 operations. We test both 1-SM and 2-SM forms on \gpuname{GB300} and \gpuname{B300} (Appendices~J and~K). Sparse MMA is outside the scope of these measurements.
```

\section{The Path Out of the Tensor Core}
\label{sec:tmem}

Before tensor-core results can be converted or stored, the epilogue must load them from \tmem{} into registers (\Cref{fig:overview}). We examine this process at three levels: the latency of a dependent load, the throughput of one warp issuing independent transfers, and the bandwidth available when multiple warps share an SM. All three measurements use the same family of probes, with one CTA per SM and \codeb{tcgen05.ld/st.sync.aligned.32x32b.xN} for $N\in\{1,4,16,32\}$. We vary the number of independent operations per \code{wait} from 1 to 8 and the number of warps from 1 to 16. The latency and warp-count experiments are repeated on all four GPUs. Appendix~B describes the probes and provides results for every configuration.

\paragraph{One dependent load.}
For dependent \code{tcgen05.ld} chains, we measure \keyval{$33.18+\lceil\mathrm{bytes}/256\rceil$ cycles} per load, where bytes refers to the amount transferred by each warp instruction. This gives 34.18, 35.18, 41.18, and 49.18 cycles for .x1, .x4, .x16, and .x32, respectively, covering transfers from 128\,B to 4\,KB. The model fits within 0.005 cycle, and the means across all four GPUs differ by less than 0.001 cycle. A separate .x1 probe measures 34.10 cycles (\Cref{tab:memory}).

For .x64 and .x128, binaries compiled with nvcc 13.4 on \gpuname{GB300} also follow the model, taking 65.17 and 97.17 cycles. On the other GPUs, binaries compiled with nvcc 13.0 or 13.1 take an additional 10.8 cycles because of an extra register move (\Cref{app:added}). The transfer portion corresponds to 256\,B/cycle, or 8\,B per lane. The fixed term also includes the \code{LOP3}, \code{VIADD}, and \code{R2UR} instructions needed to create the address dependency. This explains why it is larger than the roughly 11-cycle overhead estimated from the throughput measurements below.

\begin{figure*}[t]
\centering
\includegraphics[width=\textwidth]{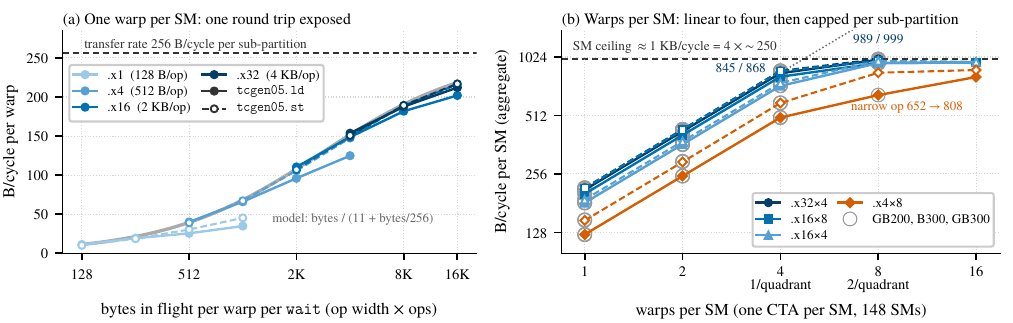}
\caption{\textbf{The \tmem{} execution hierarchy} (\gpuname{B200}; \code{tcgen05.ld} solid, \code{tcgen05.st} dashed; one
CTA per SM on all 148 SMs; medians of three (1--4 warps) or five (8--16 warps) process restarts; bytes per cycle at the nominal clock; a timer audit on two \gpuname{B200} nodes finds the runs within $0.12\%$ of it, Appendix~K). \textbf{(a)}~One warp follows $\mathrm{bytes}/(11 + \mathrm{bytes}/256)$ (grey):
an effective fixed overhead of ${\sim}11$ cycles per \code{wait} stays exposed below the 256\,B/cycle transfer rate (dashed); op widths
.x1--.x32 move 128\,B--4\,KB per warp-op.
\textbf{(b)}~One warp per lane quadrant (one per SM sub-partition) scales linearly along the dotted ideal; a second
warp per sub-partition meets its ${\sim}250$\,B/cycle ceiling, four of which cap the SM near 1\,KB/cycle, and the
narrow .x4$\times$8 op stays issue-bound below it. Grey rings: \gpuname{GB200}, \gpuname{B300} and \gpuname{GB300},
every cell within $0.8\%$ of \gpuname{B200} at 1--8 warps. Sixteen-warp points are shown for \gpuname{B200};
replication across all four parts is reported in Appendix~K. Probe specification and every configuration: Appendix~B;
placement controls: Appendix~J.}
\label{fig:tmemsweep}
\end{figure*}

\paragraph{One warp.}
For a single warp, the measured throughput closely follows $\mathrm{bytes}/(11+\mathrm{bytes}/256)$, where bytes is the total amount transferred before each \code{wait} (\Cref{fig:tmemsweep}(a)). The model is within $2.4\%$ for single-operation loads and $3\%$ for stores of .x4 or larger.

Issuing multiple loads before waiting adds about 0.9 issue cycles per instruction, increasing to roughly 2 cycles for .x1. With the 16\,KB register limit, one warp reaches 212--217\,B/cycle. A 4\,KB operation therefore takes about 19 cycles, including 16 cycles of data transfer. Smaller transfers remain limited by instruction-issue overhead. For example, eight .x1 operations reach only 35\,B/cycle, well below the 256\,B/cycle transfer rate.

\paragraph{Many warps.}
Adding more warps helps hide the time spent waiting for transfers, but throughput eventually reaches a shared hardware limit. Warp $w$ can address only the 32-lane \tmem{} quadrant given by $w\bmod4$. The CTA's warps are also assigned to the SM's four sub-partitions in this order.

With one warp per quadrant, aggregate throughput scales to within $0.5\%$ of ideal. On one \gpuname{B200}, we measure \keyval{845 / 868 B/cycle/SM} for loads and stores, respectively (\Cref{fig:tmemsweep}(b)). The median across two GPUs is 849 / 868\,B/cycle/SM (Appendix~B).

For .x16 and .x32, adding a second warp per quadrant improves throughput by another $1.14$--$1.31\times$, bringing the total to \keyval{${\sim}950$--$1000$ B/cycle/SM}. At .x32$\times$4, we measure 989 / 999\,B/cycle/SM, while the 16-warp configuration reaches 960 / 967\,B/cycle/SM.

\paragraph{Placement controls.}
Our placement experiments show that the bandwidth limit belongs to each SM sub-partition, rather than to a particular group of addressed TMEM lanes. Two .x32 warps accessing quadrant~0 reach 247 / 250\,B/cycle while the other quadrants remain idle. Four .x16 warps reach 240 / 244\,B/cycle.

We also record \code{\%warpid} on all four GPUs. Two single-warp CTAs accessing the same lanes 0--31, but executing on different sub-partitions, achieve the throughput of two warps (${\approx}425$ / 435\,B/cycle). Two four-warp CTAs similarly reproduce the eight-warp plateau (Appendices~J and~K).

Together, these results place the limit of each sub-partition at 240--251\,B/cycle, or 94--98\% of the fitted 256\,B/cycle transfer rate. The results are consistent with a second warp hiding the fixed overhead incurred by the first warp at each wait. The four sub-partitions together determine the SM bandwidth ceiling. Experiments using disjoint column tiles and a store-then-load aliasing check support the same conclusion (Appendix~B).

The results are also consistent across GPUs. For all 90 configurations using 1--4 warps, throughput differs by less than $0.8\%$ across the four parts. The 8- and 16-warp configurations agree within $0.3\%$, with identical register counts (Appendices~B and~K). At four warps, aggregate bandwidth is approximately 246--267\,TB/s, with the differences following SM count and clock speed.

\paragraph{With the tensor core busy.}
In a complete GEMM, the epilogue may run while the tensor core computes the next tile. To measure the effect of this overlap, we repeat the transfer probes with one additional warp per SM issuing FP8 \code{tcgen05.mma} instructions. The MMA uses a $128{\times}256{\times}32$ shape with shared-memory operands and writes to separate \tmem{} columns (Appendix~B). These experiments use two GPUs, five rounds, and a locked 1200\,MHz clock. All compared memory ranges are disjoint.

With MMA running concurrently, load bandwidth drops by $1.5$--$2.4\%$ for one probe warp and $5.5$--$7.2\%$ for four. At eight warps, the reduction reaches $8\%$ for .x16 and $15\%$ for .x32, with the latter falling from 975 to 832\,B/cycle/SM. The .x32 configuration is also the only register-capped binary and spills 44 bytes. Dependent-load latency increases by 0.67 cycles.

Store bandwidth is less affected, falling by only $1$--$3\%$. However, the effect on MMA throughput is much larger. MMA alone reaches 2180\,TOPS, but this falls to 180\,TOPS alongside eight .x32 store warps. With load warps instead, MMA retains 1917--1988\,TOPS.

These results show that concurrent MMA reduces load throughput, while stores can substantially reduce MMA throughput. The cause may be arbitration or instruction-issue contention, particularly since three of the nine warps share a sub-partition.

\paragraph{Native tensor-core rates.}
We next measure the tensor-core operations that produce the accumulator. On \gpuname{B200}, dense FP16$\to$FP32 reaches 2234\,TFLOPS, while FP8 reaches 4466\,TOPS. Both are within approximately $1\%$ of the vendor's advertised dense peak. MXFP8 reaches 4459\,TOPS, and MXFP4/NVFP4 reaches about 8930\,TOPS. In these instruction-level probes, block scaling therefore has no measurable effect on throughput.

The two-SM (\code{cta\_group::2}) form provides no additional throughput, reaching 2231\,TFLOPS compared with 2234\,TFLOPS for the single-SM form. Legacy \code{mma.sync} reaches 596\,TFLOPS.

An in-kernel timer confirms that every peak-throughput probe runs at the highest lockable clock of its GPU, even though NVML reports the nominal frequency (\Cref{app:added}). At the measured clock, all four GPUs come within $0.8\%$ of 8192, 16384, and 32768 operations per SM per cycle for FP16, FP8, and FP4, respectively. The higher peaks on \gpuname{GB300}, at 2428 / 4855 / 9709, result from its greater SM count and higher clock frequency.

\paragraph{The Ultra chip's wider FP4 shape.}
Blackwell Ultra increases FP4 throughput by performing more work with each instruction. On sm\_103a, bit~31 of the block-scaled descriptor selects $K{=}96$ (PTX~8.8), which CUTLASS sets at run time.

For $M{=}128$ and $N{=}256$, the $K{=}96$ instruction takes 73.7\,ns, compared with 65.5\,ns for $K{=}64$. It performs $1.5\times$ as much work in only $1.125\times$ the time. On \gpuname{GB300}, dense NVFP4 throughput reaches \keyval{12{,}971 TOPS}, compared with 9732\,TOPS for $K{=}64$.

This represents a $1.33\times$ improvement per SM per clock. Relative to the $K{=}64$ peaks of \gpuname{GB200} and \gpuname{B200}, the gains are $1.34\times$ and $1.45\times$, respectively, both below the advertised $1.5\times$~\cite{nvidia_gb300}. The improvement also depends on tile width: it is $1.40\times$ at $N{=}64$ but only $1.08\times$ at $N{=}128$. Known-input tests produce bit-exact results on both \gpuname{B300} and \gpuname{GB300}, and the two-SM form achieves the full $1.50\times$ gain (\Cref{app:added}).

The measured instruction times can be explained by the shared-memory read limit of 128\,B/cycle per SM (\Cref{tab:memory}). \citet{chenpatel2026blackwell} identify this limit for narrow MMAs with both operands in shared memory.

At $N{=}256$ and $K{=}96$, the instruction reads 18{,}432\,B, requiring 144 cycles at this bandwidth. At 1957.5\,MHz, this corresponds to 73.7\,ns, matching our measurement. The $K{=}64$ form reads 12{,}288\,B and is instead limited by MMA execution at 128 cycles. The same bandwidth limit predicts the results for $N{=}128$ and $N{=}64$ to within about one cycle. In the two-SM form, operand $B$ is split between the two SMs, avoiding this bottleneck.

Complete FP4 GEMMs do not reach either instruction-level peak. On \gpuname{GB300}, cuBLASLt, QuACK~\cite{quack}, and the CUTLASS sm\_103 example achieve 8.4--8.7\,PFLOP/s (Appendices~B and~J).

\paragraph{Other ISA differences.}
Comparisons made on the same host reveal four additional changes in sm\_103 (Appendix~F). First, CUDA-core FP64 throughput falls by approximately $32\times$, from 127.0 to 4.00 flop/cycle/SM. Second, \code{ex2}, which is used in attention softmax, doubles from 16 to 32 operations per cycle per SM, consistent with the vendor's description~\cite{nvidia_ultra_blog}. Third, the assembler rejects \code{tcgen05.mma.kind::i8}, confirming the prediction from \citet{chen2026int8}. Finally, sm\_103 adds max-reducing \code{tcgen05.ld.red} instructions.

Other measured \tcgen{} operations show similar throughput per SM per clock on both chips, including the \tmem{} transfer limits reported above.

\begin{finding}[title={What the model implies for a GEMM epilogue}]
Loading a $128{\times}256$ FP32 accumulator (128\,KiB) with four warps takes approximately 155 cycles at 850\,B/cycle/SM. If each .x32 load waits separately, the transfer takes 213 cycles at 615\,B/cycle/SM. By comparison, the FP8 $K{=}4096$ mainloop takes about 17{,}500 cycles. Accumulator loads therefore account for roughly 1\% of execution time before overlap. Increasing load width saves only about 60 cycles, or $0.3\%$ of the mainloop time. The model suggests that wider loads should provide little benefit during prefill. We test this prediction in the next section, along with different output-store paths.
\end{finding}
```

\section{Draining the Accumulator in a Complete GEMM}
\label{sec:x2}

For the long-$K$ GEMMs we tested, the way results are stored has a greater effect on overall kernel time than the width of the TMEM loads. Isolated B200 benchmarks do not fully explain this difference. Store-only tests and GEMMs with operands already in shared memory produce different results for staging, and neither accounts for fetching operands from global memory (Appendix~B). We therefore test different epilogues in a complete \tcgen{} GEMM, including TMA operand fetch and output stores, while leaving the mainloop unchanged (Appendix~E).

\paragraph{Design.}
We use a CUTLASS~4.8.0-dev sm\_100a kernel with FP8 e4m3 inputs~\cite{micikevicius2022fp8}, FP32 accumulation, and BF16 output. The kernel uses a $128{\times}256{\times}128$ MMA tile, one CTA per SM, a $1{\times}1{\times}1$ cluster, and a warp-specialized TMA mainloop. We compile two versions of its epilogue. The \emph{direct} version loads the accumulator from \tmem{} into registers and writes the results using \code{st.global}. The \emph{staged} version first writes the registers to shared memory, then uses TMA to store the output. In our configuration, CUTLASS's automatic epilogue selection chooses the staged version at $N{=}32$. Our experiments therefore compare these two designs directly rather than measuring improvements over the library default.

We also vary the epilogue tile width, using $N\in\{32,64,128,256\}$ columns. This determines which \code{tcgen05.ld.32x32b.x\{32,64,128\}} instruction the compiler generates. At $N{=}256$, the compiler emits two \code{.x128} loads. We verify the generated instructions in SASS for every binary.

Our workloads are the Llama-3.1-8B gate--up projection, with a $28672{\times}4096$ weight matrix, and o\_proj, with a $4096{\times}4096$ matrix. We test decode at $M{=}32$ and prefill at $M{=}8192$. For each workload, the destination is either reused or made fresh by cycling through buffers larger than twice the L2 capacity. We do not cycle the input operands, so decode weights may remain in L2. All binaries are checked against an FP32 reference.

\paragraph{Measurement control.}
Every combination of configuration, epilogue variant, width, and round runs in a fresh process. We alternate the order of the two variants, shuffle the width order, and sample the clock for each launch group.

At 1400\,MHz, prefill workloads reach the 1000\,W power limit. The faster variant then loses more clock speed, which distorts the comparison. We therefore use 1200\,MHz for the main experiments. This is the highest locked frequency maintained by all but one prefill configuration (\Cref{tab:x2}); we repeat that case at lower clocks. The chosen frequency provides a controlled comparison, although it may differ from the clock speed used in deployment.

We collect six rounds, discard runs that fail to maintain the clock lock, and report the median of the round medians. We describe a performance difference as \emph{observed} only when the round ranges of the two variants do not overlap.

\paragraph{Resource changes with tile width.}
Changing the epilogue width also changes register usage, which ranges from 78 to 228 registers per thread without spilling. For the 1-SM FP8 tile, the staged epilogue needs an additional shared-memory buffer. At $N{\geq}128$, this reduces the number of mainloop stages from four to three. The direct version retains four stages and uses the same amount of shared memory at every width.

The 2-SM and NVFP4 tiles already lose one stage with staging at $N{=}32$, dropping from seven to six and six to five stages, respectively. At decode, the 128-row tile is 75\% padding. The grid contains only 16 CTAs for o\_proj or 112 for gate--up, compared with 148 SMs. As a result, no SM processes a second tile whose mainloop could overlap the epilogue. Appendix~E lists the resource usage of every binary.

\begin{table*}[t]\centering\footnotesize\setlength{\tabcolsep}{4.6pt}
\caption{FP8$\to$BF16 GEMM time (\gpuname{B200}, 1200\,MHz; median of six fresh-process rounds). $D$: fresh or reused destination; $^{\ast}$: non-overlapping round ranges; $^{\dagger}$: only one staged round survives the clock filter (38/132 runs excluded), so the text uses 1100\,MHz repeats. CUTLASS default uses \code{EpilogueTileAuto} for each schedule and may select different widths. Width span: max/min over $N{=}32$--$128$, with $N{=}256$ separate. cuBLASLt: its chosen FP8 kernel relative to automatic CUTLASS (staged $N{=}32$), for reference.}
\label{tab:x2}
\begin{tabular}{@{}llrrrlrrr@{}}
\toprule
 & & \multicolumn{3}{c}{\thead{matched width $N{=}32$}} & \multicolumn{2}{c}{\thead{CUTLASS default (\si{\micro\second})}} & \multicolumn{2}{c}{\thead{references}} \\
\cmidrule(lr){3-5}\cmidrule(lr){6-7}\cmidrule(lr){8-9}
site & $M$ / $D$ & direct (\si{\micro\second}) & staged (\si{\micro\second}) & staged/direct & direct $N{=}64$ & staged $N{=}32$ & direct width span & cuBLASLt \\
 & & & & & & & $N{=}32$--$128$ / $256$ & vs auto \\
\midrule
gate--up & 32 / fresh & 30.8 & 31.0 & 1.006$^{\ast}$ & 30.8 & 31.0 & 1.000 / 1.001 & 0.782 \\
gate--up & 32 / reused & 30.8 & 30.9 & 1.002$^{\ast}$ & 30.8 & 30.9 & 1.000 / 1.000 & 0.760 \\
gate--up & 8192 / fresh & 882.8 & 806.9$^{\dagger}$ & 0.914$^{\dagger}$ & 882.8 & 806.9$^{\dagger}$ & 1.001 / 1.034 & 0.924 \\
gate--up & 8192 / reused & 876.6 & 779.3 & \keyval{0.889}$^{\ast}$ & 876.1 & 779.3 & 1.001 / 1.042 & 0.919 \\
\cmidrule(lr){1-9}
o\_proj & 32 / fresh & 22.6 & 22.7 & 1.002$^{\ast}$ & 22.6 & 22.7 & 1.001 / 1.001 & 0.296 \\
o\_proj & 32 / reused & 22.7 & 22.7 & 1.001$^{\ast}$ & 22.7 & 22.7 & 1.001 / 1.000 & 0.315 \\
o\_proj & 8192 / fresh & 135.3 & 124.0 & \keyval{0.917}$^{\ast}$ & 135.4 & 124.0 & 1.002 / 1.012 & 0.837 \\
o\_proj & 8192 / reused & 135.4 & 124.2 & \keyval{0.918}$^{\ast}$ & 135.4 & 124.2 & 1.002 / 1.011 & 0.845 \\
\bottomrule
\end{tabular}

\end{table*}

\paragraph{Results.}
\Cref{tab:x2} reports results for eight configurations at 1200\,MHz. Appendix~E includes additional gate--up prefill measurements at 1100 and 1000\,MHz, as well as at the nominal power-capped clock. The same trends hold whenever the clock remains locked.

Staging improves prefill performance but slightly slows decode. At $N{=}32$, the staged epilogue takes $0.880$--$0.887\times$ as long as the direct version for gate--up prefill, measured across four GPUs at 1100\,MHz with both destination modes. At 1000\,MHz, the ratio is $0.878$--$0.885\times$. For o\_proj prefill, staging takes $0.917$--$0.918\times$ as long. These results correspond to an $8$--$12\%$ reduction in whole-kernel time. The improvement is much smaller, at $0.3$--$2.4\%$, for the 2-SM tile matching the library. In all cases, the round ranges are disjoint.

At decode, staging is $0.1$--$0.6\%$ slower across all four configurations, again with non-overlapping ranges. However, these decode grids contain only a single wave of CTAs, so the results do not necessarily apply to decode epilogues more broadly.

Changing the load width has almost no effect on the direct epilogue. Between $N{=}32$ and $N{=}128$, kernel time varies by at most $0.2\%$ in every configuration. Adjacent widths either have overlapping round ranges or differ by less than $0.1\%$. This remains true even though the compiler changes from eight \code{.x32} loads to two \code{.x128} loads per tile, while register usage increases from 78 to 174.

At $N{=}256$, performance begins to decline. Gate--up prefill takes $3$--$4\%$ longer, and o\_proj prefill takes about $1\%$ longer. This configuration uses 228 registers and two \code{.x128} loads per tile.

For the staged epilogue, much of the slowdown at larger widths comes from losing a mainloop stage. At $N{=}128$ and $256$, the extra shared-memory buffer reduces the stage count, making these configurations $14$--$20\%$ slower than $N{=}32$ during prefill. At $N{=}64$, the slowdown is only $0.8$--$1.4\%$.

When we hold the number of stages at three, successive increases in width add only $0.1$--$1.4\%$ to execution time. The advantage of $N{=}32$ also falls to $1$--$3.5\%$ (\Cref{app:added}). Both destination modes retain the prefill benefit in the lower-clock experiments. At the nominal clock, staging remains faster at $0.93\times$ the direct time, although 98 of 110 runs hit the power cap.

\paragraph{Input precision and the library-parity tile.}
The benefit of staging extends beyond FP8. With BF16 inputs, staging reduces prefill time by $4$--$6\%$. With NVFP4, it saves $6$--$9\%$ using a $128{\times}128{\times}256$ tile with scales loaded from \tmem{} (Appendix~E).

The $256{\times}256{\times}128$ 2-SM tile performs similarly to cuBLASLt's FP8 implementation, reaching $0.95$--$1.02\times$ its speed. On this tile, however, staging improves performance by only $0.3$--$2.4\%$, with non-overlapping round ranges, and requires one fewer mainloop stage.

During decode, staging is $1$--$6\%$ slower for BF16 and remains within $4\%$ of the direct version for NVFP4. Across all tested variants, changing the direct epilogue's width up to $N{=}128$ affects performance by no more than $0.5\%$.

\paragraph{Relation to the \tmem{} model.}
The main result is that staging improves long-$K$ GEMM performance, while wider \tmem{} loads provide little benefit. This matches the accumulator-load estimate from \Cref{sec:tmem}. Our original protocol expected wider loads to help, but also listed the alternative we observe here as outcome~(ii) (Appendix~E).

At $N{=}32$, the two 1-SM FP8 variants use the same number of mainloop stages and the same accumulator loads: eight \code{LDTM.x32} instructions per tile. Their register counts are also nearly identical, at 78 for direct and 77 for staged.

The main difference is how they store results. The staged version adds a 17\,KB shared-memory buffer and replaces 34 static \code{STG} instructions with TMA bulk stores. This points to the output-store path as the source of the improvement.

To check this, we predicate off the global stores while leaving the rest of each kernel unchanged. The two variants then perform within $0.6\%$ of each other on two \gpuname{B200} nodes and one \gpuname{GB300}. Prefetching the \tmem{} load also has no measurable effect (\Cref{app:added}).

The direct version spends $15$--$20\%$ of its execution time on stores, with each instruction writing 16\,B into each of 32 rows. For the staged version, stores account for only $7$--$10\%$ because TMA writes complete lines.

We see a similar pattern in CUTLASS's FMHA kernel, where direct output stores are $4$--$7\%$ slower than staging. Wider loads, however, make performance worse. In the kernel's register-capped warps, a 32-column correction load is $3$--$5\%$ slower than a 16-column load (\Cref{app:added}). For the long-$K$ GEMMs studied here, wider \tmem{} loads do not produce a measurable speedup.

\paragraph{Short $K$.}
We also test whether load width matters more when the mainloop is shorter. A synthetic FP8 1-SM benchmark on two B200 nodes fixes the mainloop at three stages and varies $K$.

At $K{=}384$, staged/128 completes about $14\%$ faster than staged/32, which is the matched CUTLASS default. As $K$ increases, the fastest width becomes smaller.

We evaluate a TMEM-based selector whose choices were fixed before testing. It selects the fastest configuration at $K{=}384$, but fails to win at the required two of three test sizes. At $K{=}1536$, its choice is $3.4$--$3.7\%$ slower than the fastest configuration.

Because changing width also affects register usage and shared memory, these results compare complete kernel configurations rather than isolating the cost of TMEM transfers (Appendix~E). We next examine how memory reuse and SM clock frequency affect performance.
```

\section{The Memory System and the Clock}
\label{sec:datamovement}
\begin{table*}[t]
\centering\footnotesize
\caption{Memory hierarchy: latency in SM cycles (normalize by clock before comparing: GB300 2070, GB200 2062, B300 2032,
B200 1965, H200 and H100 1980\,MHz) and bandwidth. Blue: the level Blackwell adds (\tmem{}) and the shared levels it
widens. \gpuname{H200} is the memory-generation control (Hopper chip, HBM3e). L2 bandwidth is the like-for-like 32-bit
probe, in TB/s only because under a locked clock the parts bind differently (\Cref{tab:l2ladder}); at nominal clocks the
devices overlap within a ${\pm}4\%$ GPU-to-GPU band. DRAM latency is the sequential-walk (open-page) convention on every
part; a randomized 128\,B chase reads ${\sim}2\times$ higher. ---: not measured.}
\label{tab:memory}
\setlength{\tabcolsep}{5pt}
\begin{tabular}{@{}l l rr rr rr@{}}
\toprule
 & & \multicolumn{2}{c}{\textcolor{hopgrey}{Hopper}} & \multicolumn{2}{c}{\thead{Blackwell sm\_100}} & \multicolumn{2}{c}{\thead{Blackwell Ultra sm\_103}} \\
\cmidrule(lr){3-4}\cmidrule(lr){5-6}\cmidrule(lr){7-8}
Level & Metric & H100 & H200 & B200 & GB200 & B300 & GB300 \\
\midrule
L1      & latency (cycles)        & 41.1  & 41.3 & 46.2 & 46.9 & 46.5 & 46.9 \\
Shared  & latency (cycles)        & 29.0  & 29.0 & 28.6 & 28.6 & 28.6 & 28.6 \\
L2      & latency (cycles)        & 272   & 279.4 & 291.7 & 300.5 & 293.1 & 304.3 \\
DRAM    & latency (cycles)        & ${\sim}481$ & 472.0 $\pm$ 0.0 & 416.5 $\pm$ 0.5 & 441.3 & 433.6 & 445.6 $\pm$ 0.5 \\
\tmem{} & load-use incl.\ address (cycles)       & ---   & --- & \keyval{34.1} & \keyval{34.1} & \keyval{34.1} & \keyval{34.1} \\
\midrule
L1      & BW (B/cycle/SM)         & 126.0 & 126.3 & 127.3 & 127.3 & ---   & 126.2 \\
Shared  & BW (B/cycle/SM)         & 127.9 & 127.6 & 128.1 & 128.0 & 128.0 & 128.0 \\
L2      & BW (TB/s, 32-bit probe) & ${\sim}9.4$ & 9.4 & \keyval{23.0} & \keyval{21.5} & \keyval{23.0} & \keyval{24.1} \\
HBM     & BW (TB/s)               & 3.0   & 4.22 & \keyval{6.72} & \keyval{6.93} & \keyval{6.66} & \keyval{7.02} \\
\bottomrule
\end{tabular}
\end{table*}

Blackwell's larger L2 cache allows more GEMMs to reuse cached data, but the relationship between memory performance and clock speed differs across the four GPUs. We begin by comparing Blackwell's memory hierarchy with Hopper's, then examine how L2 bandwidth and latency change as the SM clock is reduced. These results provide context for the GEMM experiments in \Cref{sec:workingset}.

\paragraph{Changes from Hopper.}
Blackwell's largest memory bandwidth improvements come from L2 and HBM (\Cref{tab:memory}). Shared-memory latency, L1 and shared-memory bandwidth per SM (${\sim}127$--$128$ B/cycle/SM), and the 32-bank conflict penalty ($1/k$ for a $k$-way conflict) remain close to Hopper levels on all four GPUs. L1 latency, however, increases by $12$--$14\%$.

L2 bandwidth reaches approximately 23 TB/s in the 32-bit probe, a $2.3$--$2.6\times$ improvement over H100. HBM3e streaming reaches $6.7$--$7.0$ TB/s for both reads and stores, about $2.2\times$ Hopper's bandwidth. For comparison, our \gpuname{H200} control, which uses a Hopper chip with HBM3e, reaches 4.2 TB/s with a DRAM latency of 472 cycles. The \gpuname{B200} reaches 6.7 TB/s with a latency of 416 cycles.

This comparison does not isolate the effects of the memory controller, interface width, or other architectural differences. Both latency measurements use the sequential pointer walk from the Hopper benchmark suite, which keeps DRAM pages open. A randomized pointer chase takes roughly twice as long (Appendix~C).

Blackwell also has $2.5\times$ as much L2 capacity. As a result, a global-memory latency test or GEMM sized for Hopper's 50\,MiB L2 may run entirely from L2 on Blackwell. We examine this effect in \Cref{sec:workingset}.

\paragraph{The L2 and the SM clock.}
\begin{table}[t]
\centering
\caption{L2 bandwidth under a locked SM clock: only \gpuname{B200} tracks the clock ($k{\approx}1$, blue). $k$ is the
log-log slope of bytes per nominal cycle against the measured SM clock (32-bit probe, two blocks per SM); $k{=}1$ is
bandwidth proportional to the clock, $k{=}0$ clock-invariant. Rungs run in ${\sim}200$\,MHz steps from the top locked
rung (\gpuname{B200} 1845, \gpuname{GB200} 1950, \gpuname{B300} 1905, \gpuname{GB300} 1957\,MHz) to 1005\,MHz; TB/s at the top and bottom rung. $k\,{\geq}1600$: the same slope over the rungs whose measured clock is at least 1600\,MHz.}
\label{tab:l2ladder}
\scriptsize
\setlength{\tabcolsep}{3pt}
\begin{tabular}{@{}l c r r r@{}}
\toprule
part (host, chip, SMs) & node/GPU & TB/s top$\to$bottom & $k$ full & $k$ ${\geq}1600$ \\
\midrule
\gpuname{B200} (x86, sm\_100, 148)    & 08/0 & $21.7\to11.8$ & \keyval{1.00} & \keyval{1.05} \\
                                      & 08/4 & $19.9\to10.8$ & \keyval{1.01} & \keyval{0.94} \\
\gpuname{GB200} (Grace, sm\_100, 152) & 04/0 & $22.8\to15.8$ & $0.52$ & $0.13$ \\
                                      & 03/0 & $21.8\to15.9$ & $0.44$ & $0.22$ \\
                                      & 03/1 & $22.5\to16.0$ & $0.49$ & $-0.03$ \\
\gpuname{B300} (x86, sm\_103, 148)    & 04/0 & $21.1\to15.5$ & $0.44$ & $0.58$ \\
                                      & 04/5 & $22.9\to15.4$ & $0.58$ & $0.63$ \\
\gpuname{GB300} (Grace, sm\_103, 152) & 11/0 & $23.2\to15.9$ & $0.53$ & $0.41$ \\
                                      & 11/1 & $22.5\to15.9$ & $0.47$ & $0.50$ \\
\bottomrule
\end{tabular}
\end{table}

On \gpuname{B200}, L2 bandwidth decreases almost proportionally with SM clock speed. The other three GPUs behave differently, retaining more bandwidth as the clock falls.

We measure this by locking each GPU's clock and running the same L2 bandwidth probe from its highest sustained frequency down to 1005\,MHz (\Cref{tab:l2ladder}). Every clock setting is verified, and no throttling is reported during the measurements. For each sweep, we calculate the log-log slope $k$ between measured SM frequency and delivered L2 bandwidth. A value of $k{=}1$ indicates proportional scaling.

This distinction matters because production kernels often operate below their nominal clock frequency when power-limited. On two \gpuname{B200} GPUs, we measure slopes of $k = 1.00$ and $1.01$. At 1005\,MHz, L2 bandwidth is $49\%$ lower than at the nominal clock, while throughput per actual cycle remains nearly constant at 73--79 B/cycle/SM.

The other three GPUs have slopes between $k = 0.44$ and $0.58$. Halving their clock speed reduces bandwidth by only $1.4$--$1.5\times$, meaning that the number of bytes transferred per actual cycle increases as frequency falls.

The difference cannot be explained by chip or host type alone. \gpuname{GB300} behaves similarly to \gpuname{B300}, which shares its chip but uses a different host, and to \gpuname{GB200}, which shares its host type but uses a different chip. The B200 result also remains consistent across three driver versions, with $k = 0.99$--$1.01$ (Appendix~K).

We also measure dependent L2-hit latency using both SM cycles (\code{\%clock64}) and nanoseconds (\code{\%globaltimer}). On \gpuname{B200}, the latency remains constant in SM cycles across clock settings, varying by no more than one cycle on each of three GPUs. Consequently, the same access takes longer in nanoseconds as the SM clock decreases.

On \gpuname{GB300} and \gpuname{GB200}, latency follows a different pattern. The measurements fit 178 cycles $+$ 56\,ns and 160 cycles $+$ 66\,ns, respectively (\Cref{app:added}). At the highest clock frequencies, the fixed-nanosecond component accounts for roughly one-third to one-half of total latency.

At nominal clocks, L2 bandwidth is similar across all four GPUs, ranging from 21.5 to 24.1 TB/s. For this reason, \Cref{tab:memory} reports bandwidth in TB/s. Overall, the measurements show that B200's L2 bandwidth scales almost directly with SM frequency, while the other GPUs are less sensitive. Applying B200's scaling behavior to those GPUs would therefore overestimate the performance loss from lowering the clock.

\paragraph{Two L2 partitions.}
Blackwell has one L2 partition per die, although Hopper's single-die L2 is also divided into partitions. \citet{fan2026diescaling} identify the physical relationship between SMs and L2 partitions on \gpuname{B200}. They find that remote L2 hits take nearly twice as long as local hits, approximately 725 versus 364 cycles.

Their coherence experiments also show that copies of remote cache lines reduce effective L2 capacity to 64.7\% of physical capacity on B200 and 65.8\% on H200. Since H200 uses a single-die package, this effect is not unique to multi-die GPUs.

Our logical-address pointer chase does not identify the physical mapping between SMs and L2 partitions. We therefore do not use it to make claims about local or remote L2 latency (Appendix~C).

Instead, our pure-read experiments examine the effect on cache capacity. We find that data loses L2 residency sooner when the same cache lines are read by SMs in both \code{\%smid} halves (\Cref{sec:workingset}). This behavior is consistent with copies of cache lines being maintained across partitions.
```

\section{GEMMs in a Serving Workload}
\label{sec:workingset}

We examine how GEMM performance changes between isolated benchmarks, a replayed decode sequence, and a profiled inference engine. Blackwell's 126.5\,MiB L2 is nominally large enough to hold individual Llama-3.1-8B~\cite{grattafiori2024llama3} projection weights in NVFP4 or FP8, as well as several in BF16. Repeatedly running the same projection can therefore keep its weights in L2. During a decode sequence, however, the model accesses many different weights, which must largely be streamed from HBM. We use the same kernels as vLLM~0.28.0: cuBLASLt for BF16, CUTLASS for FP8, and FlashInfer's block-scaled CUTLASS~\cite{ye2025flashinfer} for NVFP4. We verify the kernel identities in the experiments below.

\paragraph{The isolated speedup.}
At decode $M{=}32$, we benchmark each Llama-3.1-8B projection by repeatedly calling the GEMM APIs used by vLLM~\cite{kwon2023vllm} with the same weight tensor. We refer to this as the \emph{hot} baseline, since repeated calls can reuse weights from L2 when they fit.

On \gpuname{B200}, this setup gives speedups over BF16 of $1.86\times$ for FP8 and $3.19\times$ for NVFP4. The NVFP4 gate--up weight occupies 56\,MiB, or 63\,MiB including block scales. In the hot benchmark, its measured payload bandwidth reaches 8.3\,TB/s, increasing to 9.3\,TB/s when scales are included. Both values exceed peak HBM bandwidth, indicating that the data is being served from L2.

\paragraph{When weights stop fitting in L2.}
\begin{figure*}[t]
\centering
\includegraphics[width=\textwidth]{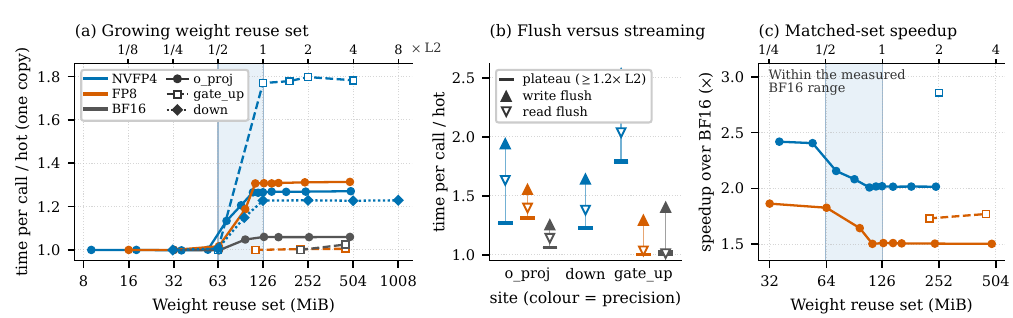}
\caption{\textbf{Where the hot-cache bias of an isolated GEMM lives} (\gpuname{B200}, vLLM's GEMM kernels, $M{=}32$;
shaded: $0.5$--$1\times$ the 126.5\,MiB L2; medians of five measurements, min--max range ${\leq}0.6\%$, a second GPU
within $5.3\%$). \textbf{(a)}~CUDA-graph time per call, normalized to one weight copy (hot), as more distinct copies are
cycled; the FP8 and BF16 gate--up copies start at $0.89\times$ and $1.8\times$ L2. \textbf{(b)}~Differential cold-cache estimates (call plus flush minus flush only, Appendix~D; one copy, 512\,MiB write or read-only flush) against the 19 plateau conditions at ${\geq}1.2\times$ L2: both lie
above every plateau except the read flush of the over-L2 BF16 gate--up. \textbf{(c)}~Speedup over BF16 at matched site
and weight-reuse working set. BF16 time is interpolated only within its measured footprint range;
ratios outside that range are omitted. Methods and controls: Appendix~D.}
\label{fig:e8reuse}
\end{figure*}

The transition from cached weights to HBM streaming occurs over roughly $0.5$--$1\times$ nominal L2 capacity. To measure this boundary, we cycle through $n$ independent copies of a projection's weights within a single CUDA graph. We time the graph without a profiler and keep the rest of the workload unchanged (\Cref{fig:e8reuse}). The experiment includes seven series spanning three projections and three precisions.

Five series cover both sides of the transition, and all five show a similar pattern. At working-set sizes of 54--64\,MiB, execution time remains within $2\%$ of the hot baseline. By 72--128\,MiB, it is more than $5\%$ slower. At 96--126\,MiB, it comes within $3\%$ of the steady HBM-streaming time. Beyond this point, time remains nearly constant up to the largest working sets tested, between $3.5$ and $8\times$ L2. The increase is monotonic, and the L2 performance counters show the same transition.

With a single weight copy, the L2 hit rate is 1.000 and no DRAM reads occur. Starting at approximately $0.9\times$ L2 capacity, the hit rate falls to $0.12$--$0.16$, and each call reads one copy of the weights from DRAM.

Two additional experiments show that reuse distance, the amount of data accessed between consecutive uses of a weight, is the relevant factor. This quantity also appears in tile-level cache models~\cite{mo2026tilesight}. When each weight copy is used twice consecutively, execution time agrees with the average of the hot and cycling times within $4\%$. We also test a single weight copy with unrelated read traffic equivalent to $(n{-}1)$ additional copies between calls. This takes $0.97$--$1.07\times$ as long as cycling through $n$ copies.

We repeat the experiment on \gpuname{GB300}, which uses sm\_103 and has a 129.25\,MiB L2. Results from two GPUs agree within $0.3\%$. The transition occurs at nearly the same fractions of L2 capacity and produces similar slowdowns. For o\_proj NVFP4, the hot regime ends at $0.56\times$ L2 and the streaming plateau begins at $0.84\times$, compared with $0.57$ and $0.85\times$ on \gpuname{B200}.

\paragraph{Why caching can fail below nominal L2 capacity.}
The weight-cycling experiment establishes where cache residency is lost, but it does not identify the mechanism. In particular, it cannot distinguish between copies of cache lines being maintained in both L2 partitions and the GEMM access pattern simply having less usable cache capacity.

We investigate the first possibility with a pure-read experiment (Appendices~D and~J). One persistent CTA runs on each SM and reads a slice of the working set. In the \emph{fixed} mapping, CTA $b$ always reads slice $b$. In the \emph{rotating} mapping, it reads slice $(b+i) \bmod n_{\rm SM}$ at step $i$. Both mappings transfer the same amount of data. We use 20 steps per launch at 1200\,MHz and test two GPUs per part.

Both mappings begin losing residency at $0.8$--$1.0\times$ L2. However, when every SM eventually reads every line, the rotating mapping loses bandwidth earlier. At working-set sizes of $0.6$--$0.8\times$ L2, it achieves only $0.67$--$0.77\times$ the fixed mapping's bandwidth on \gpuname{GB200} and \gpuname{GB300}, and $0.80$--$0.91\times$ on \gpuname{B200}. The fixed mapping still fits in cache over this range, while the rotating mapping does not.

This behavior is consistent with cross-partition copies reducing effective L2 capacity, as reported by \citet{fan2026diescaling}. We also test exactly two readers per cache line. Between approximately $0.5$ and $0.9\times$ L2, placing those readers in different \code{\%smid} halves gives $0.82$--$0.97\times$ the bandwidth obtained when both are in the same half. Outside this range, their performance is nearly identical (\Cref{app:added}).

In a decode GEMM, each weight line is read by one CTA per call, but that CTA may run on a different SM during the next call. We have not established whether this pattern reduces usable capacity in the same way as the two-reader experiment. The exact cause of the cache-residency transition in the engine kernels therefore remains unresolved.

\paragraph{Cold-cache baselines.}
Cycling through different weights instead of repeatedly using one copy increases GEMM time, especially for low-precision formats. NVFP4 slows by $1.23$--$1.78\times$. FP8 slows by $1.31\times$ for o\_proj but shows no slowdown for the 112\,MiB gate--up weight. BF16 slows by only $1.01$--$1.06\times$.

For o\_proj, the NVFP4-over-BF16 speedup falls from $2.41\times$ with one weight per precision to $2.01\times$ on the streaming plateau. The FP8-over-BF16 speedup similarly drops from $1.86\times$ to $1.50\times$. These isolated comparisons use different weight sizes. \Cref{fig:e8reuse}(c) therefore reports footprint-matched ratios only where the measured working-set ranges overlap.

Library benchmarks commonly use rotating buffers or cache flushing. The rotating-buffer method~\cite{hipblaslt_bench} corresponds to our $n$-copy experiment. Our differential flush baseline (Appendix~D) differs from Triton's \code{do\_bench}~\cite{triton_dobench}, which times the call immediately after flushing.

With a 512\,MiB write flush between calls, the differential estimate exceeds the measured streaming plateau by $18$--$53\%$ in all 19 conditions at working-set sizes of at least $1.2\times$ L2. The read-flush estimate ranges from $1.5\%$ below to $29\%$ above the plateau.

At o\_proj, both estimators also give the wrong ordering of precision-dependent slowdowns. The write-flush estimate suggests that NVFP4 slows more than FP8, by $1.94\times$ versus $1.55\times$. Our weight-cycling measurements instead show slowdowns of $1.27\times$ and $1.31\times$, respectively.

There are at least two possible explanations, neither of which we have verified. Flushing may evict activations, scales, and outputs that would otherwise remain cached during an actual decode step. Also, the time required to flush and execute a GEMM together may differ from the sum of their separately measured times.

We could not validate the direct post-flush control because its reused- and cycled-weight timings did not meet the required agreement of $\pm5\%$ with CUDA-graph measurements (Appendix~D). The discrepancies reported here therefore apply specifically to our differential flush estimator.

\paragraph{From isolated GEMMs to a GEMM-sequence replay.}
\begin{figure*}[t]
\centering
\includegraphics[width=\textwidth]{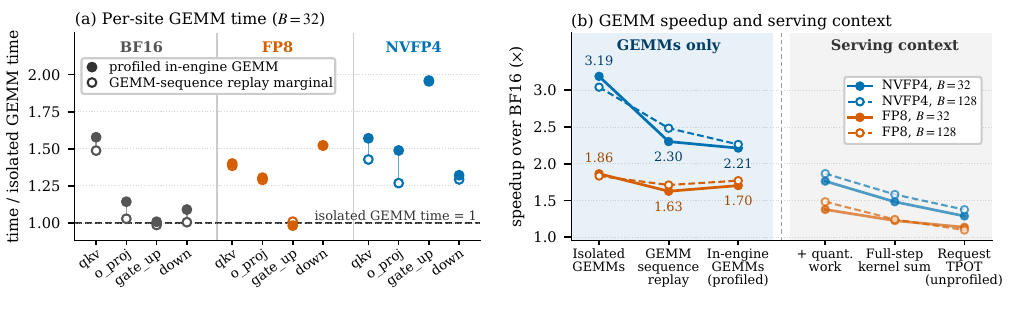}
\caption{\textbf{GEMM-only speedup and serving context} (\gpuname{B200},
Llama-3.1-8B, fixed concurrency; absolute times and estimator definitions in Appendix~D). \textbf{(a)}~$B{=}32$: each
projection's time relative to its isolated GEMM time with one weight reused (${=}1$); filled markers show profiled
in-engine GEMMs, and hollow markers show leave-one-site-out marginals of the GEMM-sequence replay.
The two estimators differ by a median of $3.9\%$ over 24 comparisons. \textbf{(b)}~Speedup over BF16.
The first three stages compare isolated GEMMs, a replay of the 128-GEMM sequence, and profiled in-engine GEMMs;
$2.21\times$ is a GEMM-only ratio. The three context stages show GEMM plus incremental producer/quantization work,
the profiled step's summed kernel time, and unprofiled request-level time per output token (TPOT).
These later stages use different timing scopes; their gaps are not attributed here.}
\label{fig:e6gap}
\end{figure*}

To better represent inference, we replay all 128 projection GEMMs from a decode step in their original execution order. The complete sequence runs as one CUDA graph and is timed without a profiler. Its weights total approximately 14.0\,GB for BF16, 7.0\,GB for FP8, and 3.9\,GB for NVFP4.

At concurrency $B{=}32$, the NVFP4-over-BF16 speedup falls from $3.19\times$ in isolation to $2.30\times$ in the replay. At $B{=}128$, it falls from $3.04\times$ to $2.48\times$. FP8 speedup decreases from $1.86\times$ to $1.63\times$ at $B{=}32$.

Three fresh-process rounds reproduce the hot-to-replay speedup ratios within 0.02. We also run an independent paired experiment to confirm that the same kernels are being compared. CUDA graph nodes show that the hot and replay kernels match in name and every launch attribute. The engine's traced kernels likewise match in name, grid dimensions, block dimensions, register usage, and shared memory (Appendices~D and~K). This paired experiment reproduces the speedup ratios as well.

\paragraph{Comparison with profiled engine GEMMs.}
The profiled inference engine shows similar results to the replay. NVFP4 speedups are $2.21\times$ at $B{=}32$ and $2.26\times$ at $B{=}128$, while FP8 reaches $1.70\times$ at $B{=}32$.

Profiling itself reduces request throughput by $28$--$54\%$, however, and matching kernel identities does not guarantee that their measured durations are unbiased. For this reason, our main comparison uses profiler-free hot and replay timings. We use unprofiled servers for request-level measurements.

At $B{=}32$, NVFP4 improves request-level time per output token (TPOT) by $1.29\times$ (Appendix~D). The later stages in \Cref{fig:e6gap}(b) include operations outside GEMM and use different timing scopes. We therefore do not attribute the remaining differences to any single cause.

The profiled GEMMs show the greatest slowdowns for weights that fit comfortably within L2 during isolated execution. Every NVFP4 projection slows by $1.3$--$2.0\times$, and the 48\,MiB BF16 qkv projection slows by $1.58\times$. In contrast, the 224\,MiB BF16 gate--up weight, which never fits in L2, slows by only $1.01\times$.

Six profiled configurations on \gpuname{GB200} reproduce the per-projection NVFP4 engine-to-isolated ratios within $\pm0.05$. Projections that lose L2 residency do not become faster at GB200's higher clock, consistent with execution being limited by HBM bandwidth (Appendix~D).

The GEMM shapes remain unchanged, but NVFP4 loses the weight reuse available in isolated benchmarks. This explains why those projections experience the largest slowdowns. Each NVFP4 layer accesses approximately 117\,MiB of weights, and the full decode sequence accesses 3.9\,GB, well beyond the measured L2 transition. An isolated projection, by contrast, may fit entirely within L2 or sit near the transition boundary.

\paragraph{A larger model.}
We perform an additional check using a Llama-3.1-70B TP4 shard, comparing isolated GEMM timings with profiled per-projection times from a GEMM-sequence replay (Appendix~D).

The slowdown again depends strongly on whether a projection's weights fit in L2 during isolated execution. Projections whose weights fit comfortably within L2 slow by $1.3$--$2.0\times$ in the replay. Those with weights occupying approximately $0.89\times$ L2 show ratios of $0.97$--$1.10$. The BF16 gate--up projection, whose weights never fit, slows by $1.06\times$, slightly outside our predicted range of $1.0\pm3\%$.

Summing the profiled projection times, the per-layer NVFP4 speedup falls from $3.28\times$ in isolation to $2.44\times$ in the replay. FP8 changes only slightly, from $1.68\times$ to $1.71\times$, because BF16 also loses cache residency for the smaller projections.

\begin{finding}[breakable,title={Recommendation: match weight reuse and SM clock}]
For the tested 8B workloads, repeatedly benchmarking a single cached weight overstates the speedup from low-precision GEMMs. Our differential flush estimators also fail to reproduce the streaming plateau and, for o\_proj, incorrectly rank the precision-dependent slowdowns. A more representative measurement cycles weights through a working set larger than L2 or replays the full decode step, using the clock frequency expected during execution. Our experiments cover GEMMs only. Whether kernels for low-bit weights~\cite{frantar2024marlin,xia2024fp6llm,lin2024qserve} and 4- or 2-bit KV caches~\cite{jia2026sawint4,xia2025kitty,zhou2026oscar} show similar benchmarking bias remains untested.
\end{finding}
```

\section{Limitations and Conclusion}
\label{sec:conclusion}

\paragraph{Limitations.}
Our reported intervals come from repeated measurements on individual GPUs, while comparisons across devices require separate replication (\Cref{sec:method}, Appendices~J and~K). The Grace variants also differ in SM count, clock speed, and memory bus width, making it difficult to isolate the effects of the chip and host. We examine how TMEM behavior affects complete kernels using one GEMM family and one attention kernel, so the results may not extend to every kernel design. The observed L2 transition at $0.5$--$1\times$ nominal capacity applies to the workloads we tested. We have not established whether the same behavior holds for larger model shards or different execution schedules, nor have we identified its exact cause in engine GEMMs. Profiling may also affect the measured in-engine GEMM times (\Cref{sec:workingset}).

\paragraph{Conclusion.}
Although the four GPUs show similar TMEM bandwidth, this does not mean they deliver the same kernel performance. The choice of output-store path, the amount of weight reuse, and the SM clock all affect the speedups observed in practice (\Cref{tab:decision-guide}). Our benchmark collection and appendix measurements provide a starting point for further work on Blackwell performance.

\begin{table}[!ht]
\centering\footnotesize\setlength{\tabcolsep}{3pt}
\caption{Practical findings from this study and their limitations.}
\label{tab:decision-guide}
\begin{tabular}{@{}p{0.19\columnwidth}p{0.78\columnwidth}@{}}
\toprule
Decision & Evidence and limit \\
\midrule
Store path & Staging FP8 output reduces prefill time by $8$--$12\%$ on the 1-SM tile, but only $0.3$--$2.4\%$ on the 2-SM tile. \\
Load width & Changing width affects long-$K$ direct-store GEMM time by less than $0.2\%$. At synthetic $K{=}384$, staged/128 is about $14\%$ faster than staged/32, although the \tmem{}-based selector does not consistently outperform three baselines. \\
Precision gain & With fixed kernels, the 8B NVFP4/BF16 GEMM speedup falls from $3.19\times$ with cached weights to $2.30\times$ in a replayed decode step. \\
Clock & Reducing the SM clock lowers \gpuname{B200}'s L2 bandwidth almost proportionally, while the other GPUs retain more bandwidth. \\
\bottomrule
\end{tabular}
\end{table}
```

\clearpage
\bibliography{refs}
\bibliographystyle{mlsys2025}

\section*{AI Usage Disclosure}
Claude, GPT and Gemini (via Claude Code, Codex and Cursor) assisted with writing, figures/tables, reference checks, some benchmark/analysis code and author-directed control experiments (Appendices~J--K). The authors take full responsibility for the paper.

\clearpage
\renewcommand{\topfraction}{0.9}\renewcommand{\dbltopfraction}{0.9}\renewcommand{\bottomfraction}{0.6}
\renewcommand{\textfraction}{0.07}\renewcommand{\floatpagefraction}{0.8}\renewcommand{\dblfloatpagefraction}{0.8}
\setcounter{topnumber}{3}\setcounter{dbltopnumber}{4}\setcounter{bottomnumber}{2}\setcounter{totalnumber}{6}
\widowpenalty=10000 \clubpenalty=10000 \displaywidowpenalty=10000
\setlength{\emergencystretch}{1.5em}
\raggedbottom
\renewtcolorbox{finding}[1][]{breakable,colback=accentbg,colframe=accent,boxrule=0pt,leftrule=2pt,
  arc=0pt,outer arc=0pt,left=6pt,right=6pt,top=3pt,bottom=4pt,
  coltitle=accentdark,colbacktitle=accentbg,titlerule=0pt,toptitle=2pt,bottomtitle=0pt,
  fonttitle=\bfseries\small,title={Finding},#1}
\appendix
\section*{Appendix: Scope and Organization}
The main text presents the core results; this appendix supplies the protocols, controls, and detailed measurements
needed to audit them. The following guide points to the final evidence for each contribution.

\paragraph{TMEM model and instruction rates (\Cref{sec:tmem}).}
\Cref{app:probes} gives the coverage, repeatability, measurement discipline, and provenance.
\Cref{app:tmem} specifies the TMEM probes and reports the bandwidth sweep, accumulator-drain measurements,
tensor-core rates, library baselines, and concurrent-MMA experiment. Placement controls are in
\Cref{app:revision}; their four-part replication and the wider-load checks are in \Cref{app:added}
(\Cref{tab:r7parts,tab:r8placement4,tab:r8warps16}). The latter also contains the known-input $K{=}96$ check
and the in-kernel clock verification.

\paragraph{Complete GEMM and attention kernels (\Cref{sec:x2}).}
\Cref{app:x2} records the GEMM harness, correctness checks, resources, and complete results.
The store-removal and prefetch controls, fixed-stage comparisons, smaller decode tile, and streaming-weight checks
are in \Cref{app:added} (\Cref{tab:r5csites,tab:r6stages,tab:r6controls}). That section also gives the attention
extension (\Cref{tab:r10sites}). These controls distinguish an output-store benefit from effects caused by register
pressure or mainloop depth.

\paragraph{Memory, clock, and working set (\Cref{sec:datamovement,sec:workingset}).}
\Cref{app:memory} provides the memory-system detail. \Cref{app:e6e8} defines the GEMM-replay and engine estimators,
reports the reuse-distance and cache-flush experiments, and includes the 70B-shard check. \Cref{app:revision}
adds the full-rotation read control. \Cref{app:added} gives the dual-timer clock measurements, two-reader controls,
and the paired hot/replay experiment with full kernel signatures (\Cref{tab:r9paired,tab:r9sites}). The latter is an
independent verification of the main comparison; the historical records and their limitations remain documented in
\Cref{app:e6e8}.

\paragraph{Additional architectural coverage.}
\Cref{app:ultra,app:hopperera,app:platform,app:outlook} retain the Ultra ISA probes, Hopper-era units,
platform integration (Grace-C2C, NVLink, and GPUDirect), and an imported training case study. These provide broader
context for the measurement campaign.

Tables and figures continue the main text's numbering. For correspondence with the artifact, X2 denotes the epilogue
experiment, X3 the 70B shard, X4 the pure-read control, and X5 the TMEM-under-MMA experiment; E6 and E8 denote the
GEMM-replay comparison and reuse-boundary sweep. In imported architectural descriptions, sm\_100 and sm\_103 refer to
chip designs; a physical \emph{die} is one half of the two-die package.

\section{Probes, Repeatability and Coverage}
\label{app:probes}
\label{app:coveragematrix}
\Cref{tab:coveragematrix} records which measurement tiers ran on which parts of the family. It is
the auditable basis for the scope of every family-wide claim in the paper.
\begin{table}[tbp]
\centering
\caption{Measurement coverage by tier and part ($\checkmark$~covered, $\circ$~partial, --- not run;
n/a where the part lacks the unit). The reporting convention of \Cref{sec:method} rests on this
matrix: family-wide claims draw only on tiers that a part covers, and partial cells are scoped
where they are used.}
\label{tab:coveragematrix}
\scriptsize
\setlength{\tabcolsep}{3pt}
\begin{tabular}{@{}l c c c c@{}}
\toprule
Tier & \textbf{B200} & \textbf{GB200} & \textbf{B300} & \textbf{GB300} \\
\midrule
Microbench (memory/compute/\tmem{})        & $\checkmark$ & $\checkmark$ & $\checkmark$ & $\checkmark$ \\
\tcgen{} precision ladder $+$ two-SM       & $\checkmark$ & $\checkmark$ & $\checkmark$ & $\checkmark$ \\
Legacy \code{mma.sync} contrast            & $\checkmark$ & $\checkmark$ & ---    & $\checkmark$ \\
TMA descriptor variants $+$ decompression  & $\checkmark$ & $\checkmark$ & ---$^a$ & $\checkmark$ \\
GEMM baselines (cuBLASLt/QuACK)            & $\checkmark$ & $\checkmark$ & $\checkmark$ & $\checkmark$ \\
TE library GEMM                            & $\checkmark$ & $\checkmark$ & $\checkmark$ & $\checkmark$ \\
Attention sweep (cuDNN / FA4)              & $\checkmark$ & $\checkmark$ & $\checkmark$ & $\circ$$^b$ \\
vLLM serving (8B $+$ 70B)                  & $\checkmark$ & $\checkmark$ & $\checkmark$ & $\checkmark$ \\
TRT-LLM serving (8B $+$ 70B)               & $\checkmark$ & $\checkmark$ & $\checkmark$ & $\circ$$^c$ \\
Accuracy tasks                             & $\checkmark$ & $\circ$$^d$ & $\circ$$^d$ & $\checkmark$ \\
Quantization ablation                      & $\checkmark$ & $\checkmark$ & $\checkmark$ & $\checkmark$ \\
Power / energy                             & $\checkmark$ & $\checkmark$ & $\circ$$^e$ & $\checkmark$ \\
Library$\to$app erosion ladder             & $\checkmark$ & $\checkmark$ & $\circ$$^f$ & $\checkmark$ \\
Grace-C2C platform tier                    & n/a    & $\checkmark$ & n/a    & $\checkmark$ \\
\bottomrule
\end{tabular}

\smallskip
\raggedright\footnotesize
$^a$driver-API quirk on the x86 host under both CUDA 13.0 and 13.1 (\Cref{tab:coverage});
$^b$cuDNN only (FA4 not installed there);
$^c$8B FP8 checkpoint not staged (BF16/NVFP4 ran);
$^d$MMLU/ARC-C reproduction subset;
$^e$serving J/token only (kernel perf/W not run);
$^f$ran outside the matched NGC container; anomalous and not tabulated (see the companion serving study).
\end{table}

The serving, accuracy and quantization tiers of the coverage matrix are reported in the companion serving study. We list them here only so that the coverage of the shared campaign can be audited in one place.
\label{app:repeatability}
The headline figures are point estimates. \Cref{tab:repeatability} collects their repeatability in one
place, so the main-text figures can omit error bars; the intervals are far narrower than any plot
mark. Tensor-core peaks come from $N{=}30$ repetition bundles on \gpuname{GB300}, \gpuname{B300} and
\gpuname{GB200} (\codeb{raw/peak\_ci/}), where the $95\%$ confidence interval is ${\le}{\pm}0.01\%$ of the
mean for every precision. The \gpuname{B200} peaks, HBM bandwidth and offline serving throughput carry
the run-to-run stability quoted in \Cref{sec:method}, and the kernel-power figures are a 3-run repeat
(range ${\le}0.5\%$).

We also repeat the measurements on multiple physical GPUs to check variation between devices.
On the 8-GPU \gpuname{B200} node, the native tensor peaks ($N{=}3$ per GPU) span a max--min of
${\approx}0.5\%$ across all eight devices at every precision (FP16 $2221.9$--$2232.8$ TFLOPS; NVFP4
$8881$--$8928$ TOPS; one device consistently lowest). The aggregate \tmem{}-load bandwidth spans the
same ${\approx}0.5\%$. On \gpuname{GB300}, two physically distinct 4-GPU nodes replicate the peaks with a
spread of $0.15$--$0.16\%$ within a node and ${\approx}0.3\%$ across both nodes and all eight devices
(FP16 $2427.2$--$2433.8$ TFLOPS; NVFP4 $9703.8$--$9734.0$ TOPS; \tmem{} load ${\approx}57$--$60$
TB/s). The single-device headline figures therefore represent their device populations to within a
few tenths of a percent (raw: \codeb{raw/device\_replication/} in the \gpuname{B200} node-06 and
\gpuname{GB300} node-07/node-08 bundles).
\begin{table}[tbp]
\centering
\caption{Measurement repeatability of the headline quantities. Because the intervals are far smaller
than any plot mark, we report point estimates in the figures and tables and collect the repeatability here.
Tensor-core peaks use $N{=}30$ repetition bundles on GB200, B300 and GB300 (\codeb{raw/peak\_ci/}) and
$N{\ge}20$ on \gpuname{B200}; the other rows use the run-to-run stability reported in \Cref{sec:method}.}
\label{tab:repeatability}
\scriptsize
\begin{tabular}{@{}l c c@{}}
\toprule
Quantity (part) & $N$ & 95\% CI / range \\
\midrule
\tcgen{} peaks, all precisions (GB300) & 30 & ${\le}{\pm}0.01\%$ \\
\tcgen{} peaks, all precisions (B300)  & 30 & ${\le}{\pm}0.01\%$ \\
\tcgen{} peaks, all precisions (GB200) & 30 & ${\le}{\pm}0.01\%$ \\
\tcgen{} peaks, all precisions (B200)  & ${\ge}20$ & ${\le}{\pm}0.02\%$ \\
NVFP4 peak, 3 campaigns/2 devices (B200) & 3 & $0.5\%$ range \\
HBM streaming bandwidth (B200)         & ${\ge}20$ & ${\pm}0.5\%$ \\
DRAM latency, plateau (B200)           & 10/size   & ${\pm}0.5$ cyc \\
Offline serving throughput, 8B (B200)  & 10        & ${\pm}0.2\%$ \\
Kernel board power, per prec.\ (B200)  & 3         & ${\le}0.5\%$ \\
\bottomrule
\end{tabular}
\end{table}

\Cref{tab:discipline} lists the measurement controls and recorded settings. For each headline result, \Cref{tab:provenance} lists its data source, the controls used for cross-chip comparison and the confounding factors that remain.
\begin{table}[tbp]
\centering
\caption{Measurement discipline: what we control and report.}
\label{tab:discipline}
\small
\begin{tabular}{@{}l >{\raggedright\arraybackslash}p{0.60\columnwidth}@{}}
\toprule
Category & What we control / report \\
\midrule
Hardware          & GPU SKU, SM count, HBM, clocks, host (\Cref{tab:platforms}) \\
Software          & driver, CUDA, compiler, CUTLASS, TE, vLLM, FlashInfer (\Cref{tab:platforms}) \\
Clock / power     & platform-default clocks; SM clock and power sampled per run; no thermal/abnormal throttling (power-limit clock-down of large GEMMs reported, the companion serving study) \\
Repetition        & throughput: peak over the config sweep; latency: mean, $N{\ge}10$ (std where swept) \\
Kernel validation & \code{nvdisasm}/SASS inspection; \tcgen{} descriptors vs CUTLASS; MX/NVFP4 vs a CPU reference \\
Artifact          & Git commit; per-node reproduction bundles (env, raw logs); build/run scripts \\
\bottomrule
\end{tabular}
\end{table}

\begin{table*}[tbp]
\centering
\caption{Provenance and confound ledger. Each headline quantity is classed by source: measured in this
work, vendor specification (labeled as such), imported baseline, or derived. The other columns give the
control that keeps the cross-chip comparison valid and the confound that remains. Point estimates
carry the repeatability of \Cref{tab:repeatability}.}
\label{tab:provenance}
\scriptsize
\begin{tabular}{@{}>{\raggedright\arraybackslash}p{0.235\textwidth} >{\raggedright\arraybackslash}p{0.155\textwidth} >{\raggedright\arraybackslash}p{0.30\textwidth} >{\raggedright\arraybackslash}p{0.235\textwidth}@{}}
\toprule
Quantity / claim & Source & Cross-chip comparability control & Residual confound \\
\midrule
\tcgen{} tensor-core peaks (full precision ladder) & measured (hand-written PTX) & single-source build; arch via \code{configs/} & bin/clock and toolchain skew (per-SM-per-clock normalization does not remove them; \Cref{sec:method}) \\
Dense peak; advertised $1.5\times$ NVFP4, $2\times$ attention & vendor spec (labeled) & --- & claim scoped to the parts we measure \\
Memory latency/bandwidth, \tmem{}, TMA/DSM/DPX & measured (per-SM; \tmem{} ${\sim}54$\,TB/s is the single-warp probe's aggregate $=$ per-SM rate $\times$ SMs $\times$ clock; the 4-/8-warp sweep of \Cref{app:tmem} reaches $246$--$252$ / ${\sim}290$\,TB/s) & same binaries across parts & --- \\
Blackwell-Ultra die traits (FP64 cut, INT8 \tcgen{} drop) & measured & $2{\times}2$ die$\times$host: B300/GB300 (sm\_103) vs B200/GB200 (sm\_100), each with/without Grace & attributed to the sm\_103 die (host-independent) \\
H800 column & imported~\cite{luo2025hopper} & clock-normalized cycles & different node/driver (published figures) \\
\gpuname{B200} 64-node IB scaling (Ring/NVLS/SHARP to 512 GPUs) & imported (operational sweeps, same cluster's earlier deployment) & our two-node runs reproduce the 2-node points within ${\sim}1$--$2\%$ & summary tables only (raw sweep logs not retained); NCCL 2.28 vs our 2.30 \\
Training at scale, \Cref{tab:trainingscale} (8${\to}$592 GPUs) & imported (operational acceptance runs; single-node 8B block has retained raw logs) & \%peak uses our measured \tcgen{} peaks; steady-state medians, one NeMo/Megatron stack family & production clusters (co-tenancy, node churn per source reports); FP8 recipes differ across blocks; not our one-job-per-GPU methodology \\
\gpuname{GB200} NVL72 six-rack parity (NVLS $+$ training) & imported (acceptance suite, 2--3 runs/rack) & same NVLS sweep protocol as our measured rack (72 vs our 68 ranks; busbw factor differs $0.08\%$) & two racks differ in OS/kernel (a uniform ${\sim}5.5\%$ on one MoE workload) \\
H100 baseline & measured (validated bundle) & same suite & prior generation; reference only \\
Library GEMM (Transformer Engine) & measured (TE 2.16.1 / 2.16.0) & TE~2.16.1 built from source on GB300; $|\Delta|$ within noise & --- \\
vLLM / TensorRT-LLM serving throughput & measured & Llama campaigns, profiles, quality: \codeb{vllm==0.24.0} pinned; native-2026 models, fusion A/B, held-out and GEMM-gap cells: \codeb{vllm==0.28.0} (one pinned Llama-8B cell re-measured across engines: $-1.2\%$); matched workload + checkpoints; 8B NVFP4 KV asymmetry bounded at ${\sim}2\%$ by a \gpuname{B200} offline KV-matched control (the companion serving study) & driver/CUDA differ by platform (\Cref{tab:platforms}) \\
70B BF16 serving baseline & measured & GB300 (277\,GiB) gives a capacity-clean saturation baseline (offline stays KV-pool-bound) & B200 (178\,GiB) capacity-inflates its 70B ratios \\
Low-precision accuracy / quant.\ ablation & measured (\gpuname{Llama-3.1-8B} and \gpuname{-70B} serving checkpoints; PTQ ablation 8B only) & same lm-eval protocol at both sizes & scoped to evaluated checkpoints/tasks \\
Energy (J/token, kernel perf/W) & measured (board power) & kernel perf/W: 3-run mean; serving J/token: single run & GPU-board-only, idle not subtracted; directional \\
Grace--C2C beyond-HBM serving & measured (GB300, GB200) & same-model TP${=}2$ HBM-resident deployment control (batch~1) & a TP${=}1$ HBM-resident control is impossible for a model that exceeds one GPU \\
Dual-die L2 non-uniformity & measured (exploratory) & both parts & null at this access class/granularity \\
\bottomrule
\end{tabular}
\end{table*}

\section{Tensor Memory Sweep and Tensor-Core Tables}
\label{app:tmem}
\subsection{TMEM probe specification}
The latency probe is a single-warp kernel with one CTA per SM, and the bandwidth sweep runs one CTA per SM with 1--16
warps. Both are compiled for \code{sm\_100a} and \code{sm\_103a} (units \codeb{tmem\_latency}, \codeb{tmem\_bandwidth}
and \codeb{tmem\_ld\_red} under \codeb{tensor\_cores/tcgen05/}).
\emph{Latency:} each iteration issues \codeb{tcgen05.ld.sync.aligned.32x32b.x1.b32} (one b32 per lane, 128\,B per
warp-op), immediately followed by \codeb{tcgen05.wait::ld.sync.aligned}. The next address is \code{base + (r \& mask)}
with a runtime \code{mask=0}, so load $N{+}1$ carries a true register$\to$address dependency on load $N$ while the
address stays warp-uniform. One warp in one CTA, with 32 allocated columns, runs $4096$ iterations timed with
\code{\%clock}. Cycles are $(\mathrm{stop}-\mathrm{start})/4096$ and include the loop's \code{and}/\code{add}/branch
overhead ($N{=}30$ repeats: $34.10$ cyc on every part; compiled iteration in \Cref{app:placement}).
\emph{Bandwidth (sweep, \codeb{tensor\_cores/tcgen05/tmem\_sweep}):} the kernel issues
\codeb{tcgen05.ld/st.sync.aligned.32x32b.xN.b32} with $N\in\{1,4,16,32\}$ (128/512/2048/4096\,B per warp-op). Each
\code{wait} covers $1/2/4/8$ independent ops to disjoint column tiles. Configurations with more than 128 data registers
are excluded, so nothing spills. A CTA has $1/2/4$ warps, and warp $w$ addresses \tmem{} lane quadrant $w \bmod 4$
(32 lanes each; op $o$ at column tile $[oW,(o{+}1)W)$ of 256 allocated columns). One CTA runs per SM on all SMs.
Iterations are scaled so each timed run lasts ${\sim}0.5$\,s, and each configuration gets three process restarts.
\emph{8- and 16-warp points:} the same binaries are launched with $32\cdot\mathrm{warps}$ threads. Warp $w$ stays on
quadrant $w \bmod 4$, so warps $w$ and $w{+}4$ share a quadrant. In the default mapping they also address the same
column tiles (read--read overlap for \code{ld}, write--write for \code{st}). A \emph{disjoint-column} variant offsets
group $\lfloor w/4\rfloor$ by $\mathrm{ops}\cdot W$ columns (256 columns for 8 warps, 512 for 16), so no two warps
touch one \tmem{} cell. Register counts are unchanged (59--200 per thread). We run 16 warps only where
$32\cdot16\cdot\mathrm{regs}$ fits the register file, i.e.\ not for .x32$\times$4 or st .x16$\times$8. Each
configuration gets five process restarts, and each 8-/16-warp run is paired with its 4-warp counterpart from the same
binary set. Bytes are $32\cdot W\cdot4\cdot\mathrm{ops}\cdot\mathrm{warps}\cdot\mathrm{iters}\cdot\mathrm{SMs}$, and
time comes from \code{cudaEvent}. B/cyc/SM uses the nominal SM clock, and a 50-ms clock trace confirms that the runs
held it. The data registers are initialized to pairwise-distinct values through a one-time volatile move. With
overlapping values, \code{ptxas} shared registers across the \code{tcgen05.st} operand groups and re-copied them every
iteration. This made a first version of the store sweep issue-bound on register moves (107 instead of 189 B/cycle at
.x16$\times$4). The released kernels reproduce the original one-warp probe to within $0.5\%$. The plain-load figure
quoted in the family comparison below ($49.1$ cyc) is the same chain at \code{.32x32b.x32} (4096\,B per warp-op). A
minimal plain-\code{.x32} program compiles for sm\_100a and measures $49.10$ cyc on \gpuname{B200} and $49.10$ on
\gpuname{GB300} (\codeb{tensor\_cores/tcgen05/tmem\_x32\_min}). The 15-cycle difference is therefore transfer width on
both dies; only the \code{.red} variant is sm\_103-only. \Cref{tab:tmemcells} lists every cell of the bandwidth sweep
on the four parts, and \Cref{tab:tmemlat} gives the dependent-chain interval per width.
\begin{table*}[tbp]\centering\scriptsize\setlength{\tabcolsep}{3.4pt}
\caption{Every cell of the \tmem{} bandwidth sweep, in B/cycle/SM at the nominal clock (held throughout, per the bundles'
50-ms clock traces). Each value is the median of three restarts on each of two GPUs per part, with one CTA per SM. The
\gpuname{B200}
columns give 1, 2 and 4 warps, and the other parts are shown at 4 warps. The last column is the largest deviation of
\gpuname{GB200}, \gpuname{B300} or \gpuname{GB300} from \gpuname{B200} over the three warp counts of the row
(0.74\% at most over all 90 configurations). Configurations with more than 128 data registers per thread are
not built (.x32$\times$8). The 8- and 16-warp points of \Cref{fig:tmemsweep}(b) come from the separate probes
described above (16 warps on \gpuname{B200} only in this sweep; \Cref{app:added} adds the other three parts).}
\label{tab:tmemcells}
\begin{tabular}{@{}l l r r r r r r r r r@{}}
\toprule
 & & & B in flight & \multicolumn{3}{c}{\gpuname{B200}} & \gpuname{GB200} & \gpuname{B300} & \gpuname{GB300} & max dev. \\
\cmidrule(lr){5-7}\cmidrule(lr){8-10}
op & width & ops/\code{wait} & per warp & 1 warp & 2 warps & 4 warps & 4 warps & 4 warps & 4 warps & (\%) \\
\midrule
ld & .x1 & 1 & 128 & 11.1 & 22.2 & 44.5 & 44.5 & 44.7 & 44.6 & 0.68 \\
ld & .x1 & 2 & 256 & 19.1 & 38.2 & 76.7 & 76.5 & 76.8 & 76.7 & 0.65 \\
ld & .x1 & 4 & 512 & 25.5 & 51.0 & 102.0 & 101.5 & 102.3 & 102.0 & 0.49 \\
ld & .x1 & 8 & 1,024 & 34.8 & 69.2 & 138.9 & 138.2 & 139.1 & 138.8 & 0.72 \\
ld & .x4 & 1 & 512 & 39.8 & 79.6 & 159.6 & 158.8 & 160.1 & 159.8 & 0.57 \\
ld & .x4 & 2 & 1,024 & 66.3 & 132.6 & 265.6 & 263.9 & 265.8 & 265.4 & 0.68 \\
ld & .x4 & 4 & 2,048 & 95.9 & 192.0 & 383.5 & 381.3 & 384.4 & 383.5 & 0.68 \\
ld & .x4 & 8 & 4,096 & 124.8 & 249.1 & 498.9 & 497.6 & 500.2 & 499.1 & 0.40 \\
ld & .x16 & 1 & 2,048 & 110.2 & 221.1 & 441.7 & 439.8 & 442.7 & 441.7 & 0.70 \\
ld & .x16 & 2 & 4,096 & 148.6 & 297.1 & 593.2 & 592.5 & 595.8 & 594.3 & 0.61 \\
ld & .x16 & 4 & 8,192 & 181.5 & 364.0 & 727.0 & 724.8 & 729.0 & 727.1 & 0.74 \\
ld & .x16 & 8 & 16,384 & 202.0 & 405.8 & 809.4 & 808.2 & 812.5 & 810.8 & 0.71 \\
ld & .x32 & 1 & 4,096 & 153.6 & 307.4 & 614.8 & 613.2 & 617.5 & 616.2 & 0.52 \\
ld & .x32 & 2 & 8,192 & 187.7 & 375.5 & 750.8 & 747.6 & 752.5 & 750.8 & 0.61 \\
ld & .x32 & 4 & 16,384 & 212.1 & 424.2 & 849.3 & 845.1 & 850.6 & 848.5 & 0.59 \\
\midrule
st & .x1 & 1 & 128 & 10.0 & 20.0 & 40.1 & 40.0 & 40.2 & 40.0 & 0.50 \\
st & .x1 & 2 & 256 & 18.6 & 37.1 & 74.3 & 74.2 & 74.5 & 74.3 & 0.40 \\
st & .x1 & 4 & 512 & 30.3 & 60.8 & 121.8 & 121.4 & 122.0 & 121.8 & 0.66 \\
st & .x1 & 8 & 1,024 & 45.2 & 90.0 & 180.0 & 179.6 & 181.1 & 180.6 & 0.58 \\
st & .x4 & 1 & 512 & 39.0 & 77.6 & 155.1 & 154.9 & 156.0 & 155.7 & 0.64 \\
st & .x4 & 2 & 1,024 & 67.1 & 134.2 & 268.1 & 267.3 & 269.5 & 269.0 & 0.54 \\
st & .x4 & 4 & 2,048 & 105.6 & 212.2 & 423.6 & 422.4 & 424.9 & 423.8 & 0.66 \\
st & .x4 & 8 & 4,096 & 148.3 & 296.5 & 594.1 & 591.6 & 594.7 & 593.4 & 0.56 \\
st & .x16 & 1 & 2,048 & 107.1 & 213.8 & 428.4 & 425.4 & 428.8 & 427.8 & 0.70 \\
st & .x16 & 2 & 4,096 & 150.5 & 301.0 & 601.9 & 598.5 & 604.0 & 602.7 & 0.60 \\
st & .x16 & 4 & 8,192 & 188.6 & 376.9 & 755.0 & 751.5 & 757.3 & 755.5 & 0.48 \\
st & .x16 & 8 & 16,384 & 216.0 & 431.5 & 862.9 & 860.6 & 866.2 & 864.4 & 0.53 \\
st & .x32 & 1 & 4,096 & 151.1 & 301.5 & 603.0 & 600.8 & 604.6 & 603.3 & 0.73 \\
st & .x32 & 2 & 8,192 & 189.3 & 379.0 & 756.8 & 754.9 & 758.8 & 757.1 & 0.71 \\
st & .x32 & 4 & 16,384 & 216.9 & 433.9 & 867.7 & 864.8 & 870.2 & 867.8 & 0.55 \\
\bottomrule
\end{tabular}
\end{table*}

\begin{table}[tbp]\centering\footnotesize\setlength{\tabcolsep}{3pt}
\caption{Dependent-chain \tmem{} load-use interval per width (cycles per load, one warp, median of five restarts).
The interval is identical on the four parts to within $0.001$ cycle and equals $33.18 + \lceil \mathrm{bytes}/256 \rceil$
(last column) to within $0.005$ cycle.}
\label{tab:tmemlat}
\begin{tabular}{@{}l r r r r r r@{}}
\toprule
width & B/op & \gpuname{B200} & \gpuname{GB200} & \gpuname{B300} & \gpuname{GB300} & law \\
\midrule
.x1 & 128 & 34.179 & 34.179 & 34.179 & 34.178 & 34.18 \\
.x4 & 512 & 35.178 & 35.178 & 35.178 & 35.178 & 35.18 \\
.x16 & 2,048 & 41.177 & 41.177 & 41.177 & 41.177 & 41.18 \\
.x32 & 4,096 & 49.175 & 49.175 & 49.175 & 49.175 & 49.18 \\
\bottomrule
\end{tabular}
\end{table}

\subsection{Draining the accumulator (epilogue)}
Blackwell exposes no direct \tmem{}$\to$global instruction. An MMA result leaves \tmem{} only through
\code{tcgen05.ld} into registers, where it is cast and written out. This composite drain is the epilogue of every GEMM
and FlashAttention output, and its cost is asymmetric with the read side (Table~\ref{tab:tmemepilogue}). Draining
registers directly with \code{st.global} sustains ${\sim}3.4$ TB/s for both f32 and bf16 output; bf16 halves the bytes
and approximately doubles the tile rate. This is about half the raw \code{st.global} streaming rate and well below the
single-warp \code{tcgen05.ld} rate (${\sim}54$ TB/s-equivalent per warp per SM; \Cref{fig:tmemsweep}). For FP32
output, the staged configuration we measured reaches ${\sim}7.9$ TB/s, $2.3\times$ the effective global-store
throughput of the direct FP32 drain. The staged kernel reuses destination addresses in a 4\,GiB window, so this is not
a demonstrated HBM write bandwidth. The direct and staged configurations also differ in pipeline and launch geometry.
Production cuBLASLt and CUTLASS paths likewise use staged epilogues, but this isolated rate ratio does not predict a
whole-kernel gain.

A separate, bitwise-verified A/B runs inside a complete-tile \tcgen{} FP8 GEMM at the Llama-3.1 projection shapes on
\gpuname{B200} (\codeb{tensor\_cores/tcgen05/llama\_epilogue\_ab}). Both paths use FP32 accumulation and BF16 output,
with operands preloaded in shared memory (global operand fetch elided). The direct epilogue adds $4.5$--$33.1\%$ over
the compute-only time, $(t_d-t_c)/t_c$. Equivalently, it accounts for $4.3$--$24.9\%$ of direct whole-kernel time,
$(t_d-t_c)/t_d$, and is worst for the wide gate--up projection at prefill $M$. Whole-kernel time with the staged
epilogue differs from the direct one by only $-1.2$\ldots$+1.6\%$ across the five shapes. At the two gate--up prefill
shapes, dividing BF16 output bytes by the direct-minus-compute time gives ${\sim}3.1$ TB/s. This estimate comes from a
difference of kernel times; no epilogue stage was timed directly. Both implementations execute
\code{tcgen05.ld}$+$\code{cvt}, but the A/B does not establish that this shared work is limiting. Output dtype,
tile/launch geometry and address reuse differ from the isolated FP32 experiment. Without a matched-output comparison,
the contrast between the two experiments does not isolate an effect of GEMM context. The measurement shows that this
BF16-output probe gains little from changing the store implementation. Rubin's documented tensor-memory additions
concern the load leg (sparse-selecting and LUT-decompressing \code{tcgen05.ld} forms~\cite{nvidia_ptx94};
\Cref{app:outlook}). Whether that leg is a bottleneck remains unproven here. In the isolated direct drain, FP4 writes
are $8\times$ smaller, so the drain becomes \tmem{}-read-bound (${\sim}35$ TB/s read) and the on-the-fly \code{cvt} is
cheap per element. This is the microarchitectural basis of the serving-time NVFP4 conversion tax (the companion
serving study). The FlashAttention inner loop pays a related cost. Rescaling the O accumulator each KV block
(\code{tcgen05.ld}\,$\to$\,FMA\,$\to$\,\code{tcgen05.st}, a RAW chain through \tmem{}) takes ${\sim}56$ cycles per
round trip, versus ${\sim}34$ for a bare load.

\begin{finding}[title={Finding (Family-wide)}]
Blackwell has no direct \tmem{}$\to$global path; on \gpuname{B200}, staging raises the isolated FP32 drain's effective
store throughput $2.3\times$. In the BF16-output GEMM probe, staging changes whole-kernel time by only
$-1.2$\ldots$+1.6\%$, a contrast confounded by differences in output type and implementation.
\end{finding}

\begin{table}[tbp]
\centering
\caption{Draining an MMA accumulator from \tmem{} to global on \gpuname{B200} (f32 output). Blackwell
has no direct \tmem{}$\to$global path, so the drain is a composite pipeline. The direct
register$\to$global drain sustains ${\sim}3.4$ TB/s, about half the raw \code{st.global}
streaming rate. The tested shared-memory/TMA staged configuration reaches an
effective global-store throughput of ${\sim}7.9$ TB/s ($2.3\times$ the direct rate;
requested bytes over elapsed time). The staged kernel
writes into a 4\,GiB window with modulo addressing, so destinations repeat across CTAs. The figure is therefore not a
demonstrated HBM write bandwidth. Launch/pipeline geometry also differs between the configurations.
This FP32 comparison is separate from the BF16-output model-shape probe. The reference rates were measured separately.}
\label{tab:tmemepilogue}
\small
\begin{tabular}{@{}l r@{}}
\toprule
Drain path & Global-write \\
\midrule
Direct \quad \code{tcgen05.ld}\,$\to$\,\code{st.global}            & 3.4 TB/s \\
Staged \quad \code{ld}\,$\to$\,shared\,$\to$\,TMA bulk store       & \textbf{7.9 TB/s} \\
\midrule
\emph{ref:} raw \code{st.global} streaming                        & 6.7 TB/s \\
\emph{ref:} TMA bulk store (shared$\to$global)                    & 8.0 TB/s \\
\emph{ref:} \code{tcgen05.ld} (\tmem{} read, 1 warp/SM)             & 54 TB/s \\
\bottomrule
\end{tabular}
\end{table}

\subsection{Tensor core: precision ladder, two-SM, legacy path, family scaling, baselines}

\begin{table*}[tbp]
\centering
\caption{Blackwell \tcgen{} tensor-core peak throughput, one dependent MMA chain per SM. The audited
values are within ${\sim}1\%$ of the vendor dense peak (\gpuname{B200} FP16/FP8/FP4, \Cref{tab:tcpeak}). The $K{=}96$ rows
are the original 1-SM measurements of Ultra's added FP4 shape (descriptor bit~31; n/a: undefined on sm\_100a;
---: not measured in that campaign; \Cref{app:k96}); the starred \gpuname{B300} value and the later 1-SM and 2-SM
verification are in \Cref{app:added} (\Cref{tab:r3k96}). For the
shared shapes on the tested \tcgen{} paths and configurations, the per-SM-per-clock rate is approximately invariant across
the four parts (FP16 $7.68$/$7.71$/$7.67$/$7.72$ TFLOPS/SM/GHz at the NVML-reported clock, a $0.6\%$ spread above the
within-run CI; $8.15$--$8.18$ at the in-kernel clocks of \Cref{app:added}). The columns
therefore follow SMs$\times$clock scaling ($148$@$1965$ / $152$@$2062$ / $148$@$2032$ / $152$@$2070$\,MHz; CIs
${\le}{\pm}0.02\%$, per-part $N$ in \Cref{tab:repeatability}). The ladder steps $2\times$ per precision halving, FP6
runs at FP8's rate (shared \code{f8f6f4} datapath), and the listed two-SM rows (FP4 at $K{=}64$) match their one-SM counterparts. Die-specific:
\code{kind::i8} (INT8) is rejected by \code{ptxas} on both sm\_103a parts and valid on both sm\_100a parts, the
mirror of sm\_103a's added \codeb{tcgen05.ld.red} (\Cref{app:tmem}). Legacy warp
\code{mma.sync} is shown for contrast.}
\label{tab:tensorcore}
\scriptsize
\setlength{\tabcolsep}{3pt}
\begin{tabular}{@{}l l r r r r r@{}}
\toprule
Precision & Instruction & \textbf{B200} & \textbf{GB200} & \textbf{B300} & \textbf{GB300} & vs FP16 \\
\midrule
FP16$\rightarrow$FP32 & \code{kind::f16}                    & 2234 TFLOPS & 2415 TFLOPS & 2306 TFLOPS & 2428 TFLOPS & $1\times$ \\
FP8 (e4m3)            & \codeb{kind::f8f6f4}                 & 4466 TOPS   & 4829 TOPS   & 4611 TOPS   & 4855 TOPS   & $2\times$ \\
MXFP8                 & \codeb{mxf8f6f4.block\_scale}        & 4459 TOPS   & 4828 TOPS   & 4611 TOPS   & 4855 TOPS   & $2\times$ \\
MXFP4                 & \codeb{mxf4.block\_scale.block32}    & 8931 TOPS   & 9656 TOPS   & 9223 TOPS   & 9710 TOPS   & $4\times$ \\
NVFP4                 & \codeb{mxf4nvf4.block\_scale.block16}& 8930 TOPS   & 9658 TOPS   & 9223 TOPS   & 9709 TOPS   & $4\times$ \\
MXFP4 ($K{=}96$)      & \codeb{mxf4}, \code{k\_size}${=}1$       & n/a         & n/a         & ---         & 12972 TOPS  & $5.3\times$ \\
NVFP4 ($K{=}96$)      & \codeb{mxf4nvf4}, \code{k\_size}${=}1$   & n/a         & n/a         & 12290 TOPS$^{\ast}$ & 12971 TOPS  & $5.3\times$ \\
MXFP6 (e2m3/e3m2)     & \codeb{mxf8f6f4.block\_scale}        & 4457 TOPS   & 4829 TOPS   & 4611 TOPS   & 4855 TOPS   & $2\times$ \\
TF32$\rightarrow$FP32 & \code{kind::tf32}                   & 1115 TFLOPS & 1208 TFLOPS & 1153 TFLOPS & 1214 TFLOPS & $0.5\times$ \\
INT8$\rightarrow$INT32& \code{kind::i8}                     & 4576 TOPS   & 5012 TOPS   & \emph{unsup.} & \emph{unsup.} & $2\times$ \\
FP16 (2-SM)           & \codeb{cta\_group::2.kind::f16}      & 2231 TFLOPS & 2414 TFLOPS & 2306 TFLOPS & 2428 TFLOPS & $1\times$ \\
FP8 (2-SM)            & \codeb{cta\_group::2.kind::f8f6f4}   & 4457 TOPS   & 4827 TOPS   & 4611 TOPS   & 4855 TOPS   & $2\times$ \\
NVFP4 (2-SM)          & \codeb{cta\_group::2.kind::mxf4nvf4} & 8910 TOPS   & 9654 TOPS   & 9221 TOPS   & 9710 TOPS   & $4\times$ \\
\midrule
FP16 (legacy)         & \code{mma.sync m16n8k16}            & 596 TFLOPS  & 604 TFLOPS  & ---         & 640 TFLOPS  & --- \\
\bottomrule
\end{tabular}
\end{table*}

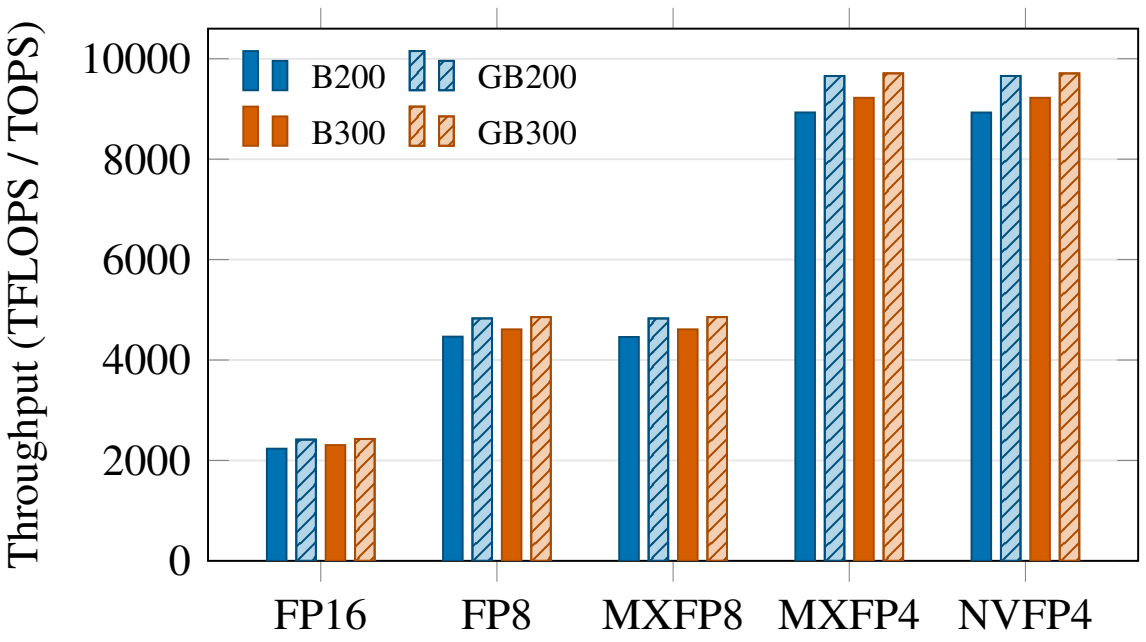
\begin{figure}[tbp]
\centering
\resizebox{0.92\columnwidth}{!}{%
\begin{tikzpicture}
\begin{axis}[
    width=\columnwidth, height=5.4cm,
    ybar, bar width=4pt,
    ylabel={Throughput (TFLOPS / TOPS)},
    ymin=0, ymax=10600,
    scaled y ticks=false, ytick={0,2000,4000,6000,8000,10000},
    yticklabel style={/pgf/number format/1000 sep={}},
    symbolic x coords={FP16,FP8,MXFP8,MXFP4,NVFP4},
    xtick=data,
    enlarge x limits=0.16,
    tick label style={font=\small},
    label style={font=\small},
    legend style={at={(0.02,0.98)}, anchor=north west, font=\scriptsize, draw=none, fill=none,
      legend columns=2, column sep=0.6ex},
    legend cell align=left,
    ymajorgrids, grid style={gray!20},
]
\addplot[fill=cFP8, draw=cFP8!70!black] coordinates
  {(FP16,2234) (FP8,4466) (MXFP8,4459) (MXFP4,8931) (NVFP4,8930)};
\addlegendentry{B200}
\addplot[fill=cFP8!30, draw=cFP8!70!black, postaction={pattern=north east lines, pattern color=cFP8!70!black}] coordinates
  {(FP16,2415) (FP8,4829) (MXFP8,4828) (MXFP4,9656) (NVFP4,9658)};
\addlegendentry{GB200}
\addplot[fill=cNVFP4, draw=cNVFP4!80!black] coordinates
  {(FP16,2306) (FP8,4611) (MXFP8,4611) (MXFP4,9223) (NVFP4,9223)};
\addlegendentry{B300}
\addplot[fill=cNVFP4!30, draw=cNVFP4!80!black, postaction={pattern=north east lines, pattern color=cNVFP4!80!black}] coordinates
  {(FP16,2428) (FP8,4855) (MXFP8,4855) (MXFP4,9710) (NVFP4,9709)};
\addlegendentry{GB300}
\end{axis}
\end{tikzpicture}%
}
\caption{Native \tcgen{} tensor-core peak across the family (M=128, N=256), grouped by die: sm\_100 parts
(\gpuname{B200}/\gpuname{GB200}, blue) and sm\_103 parts (\gpuname{B300}/\gpuname{GB300}, orange).
Throughput doubles per precision halving (FP16 $\to$ FP8 $\to$ FP4). In our throughput probe, block-scaled MXFP8 matches
dense FP8 and MXFP4/NVFP4 match dense FP4. The audited \gpuname{B200} FP16/FP8/FP4 bars are within ${\sim}1\%$ of the
published dense peak (\Cref{tab:tcpeak}). The four bars in each group differ only by SM count $\times$ clock
(\gpuname{GB300} leads \gpuname{B200} by ${\sim}8.7\%$). The per-SM-per-clock rate is unchanged on the tested paths and
configurations, so the $152$-SM parts (\gpuname{GB200}/\gpuname{GB300}) rank above the $148$-SM parts
(\gpuname{B200}/\gpuname{B300}) at every precision. Exact values are in \Cref{tab:tensorcore}.}
\label{fig:ladder}
\end{figure}

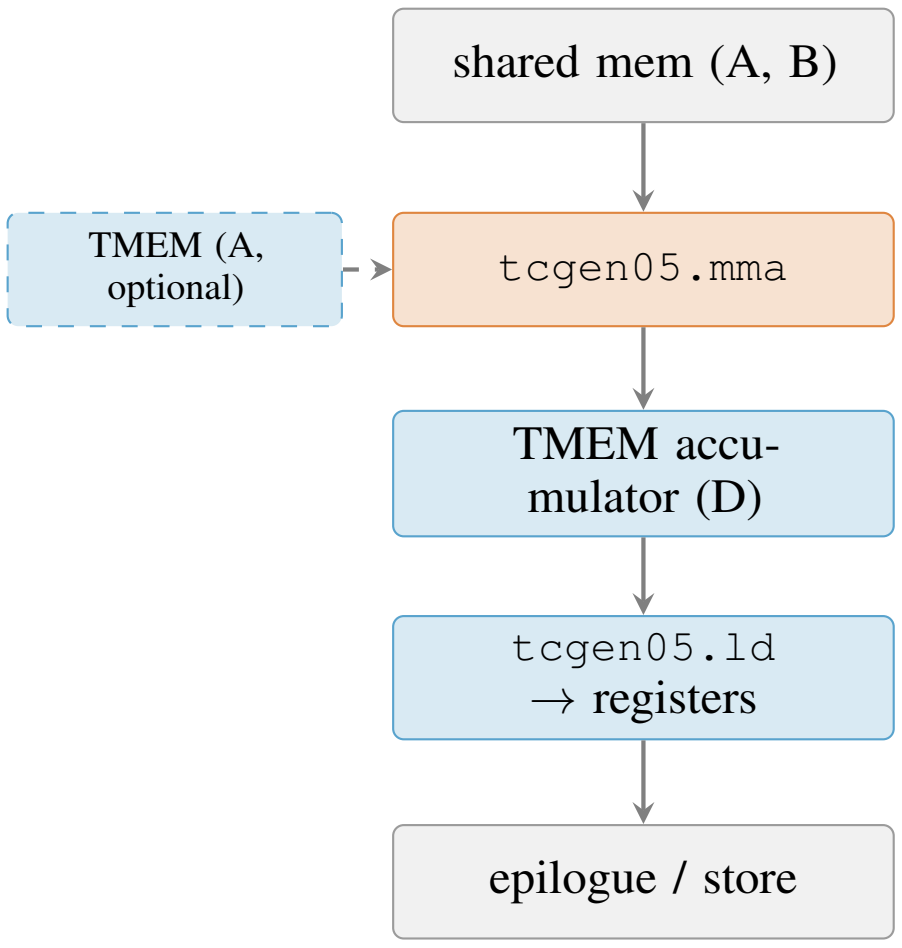
\begin{figure}[tbp]
\centering
\begingroup
\ifdefined\OverleafFast
  \tikzset{external/mode=no graphics}
\fi

\begin{tikzpicture}[
    flowbox/.style={
        draw=cInk!55,
        rounded corners=2pt,
        fill=cInk!8,
        text width=3.1cm,
        align=center,
        minimum height=0.75cm,
        inner sep=3pt,
        font=\footnotesize
    },
    tmembox/.style={flowbox,draw=cFP8!65,fill=cFP8!15},
    mmabox/.style={flowbox,draw=cNVFP4!75,fill=cNVFP4!18},
    optionbox/.style={
        tmembox,
        dashed,
        text width=2.0cm,
        font=\scriptsize
    },
    flowarrow/.style={->,>=stealth,draw=cInk!70,thick}
]
\node[flowbox]   (shared) at (0, 0.00) {shared mem (A, B)};
\node[mmabox]    (mma)    at (0,-1.35) {\code{tcgen05.mma}};
\node[tmembox]   (accum)  at (0,-2.70) {\tmem{} accumulator (D)};
\node[tmembox]   (load)   at (0,-4.05) {\code{tcgen05.ld} $\to$ registers};
\node[flowbox]   (store)  at (0,-5.40) {epilogue / store};
\node[optionbox] (alt)    at (-3.1,-1.35) {\tmem{} (A, optional)};

\draw[flowarrow] (shared) -- (mma);
\draw[flowarrow] (mma) -- (accum);
\draw[flowarrow] (accum) -- (load);
\draw[flowarrow] (load) -- (store);
\draw[flowarrow,dashed] (alt.east) -- (mma.west);
\end{tikzpicture}
\endgroup

\caption{The native Blackwell tensor-core path: operands stage in shared memory (A may alternatively
be sourced from \tmem{}; B is always shared-memory resident) and are consumed by \code{tcgen05.mma}
into a \tmem{}-resident accumulator, which the epilogue reads back to registers with \code{tcgen05.ld}
before storing. This differs from Hopper's \code{wgmma}, which accumulates in the register file---so kernels
must budget for \tmem{} allocation and \code{tcgen05.ld}/\code{st} movement.}
\label{fig:tcgen}
\end{figure}

The tensor core is the largest change in Blackwell and the focus of this section. We implement the native \tcgen{} path
from scratch in inline PTX and validate the operand and instruction descriptor encodings against CUTLASS. We measure
peak throughput for the full precision ladder, the two-SM mode and, for contrast, the legacy warp-level
\code{mma.sync} path. \Cref{tab:tensorcore} collects the results for all four parts. The ladder and its rates are
family-wide, and the section closes with what the sm\_103 die changes in the \tcgen{} ISA (matched same-host
contrasts). \Cref{fig:tcgen} sketches the programmer model (shared memory $\to$ \code{tcgen05.mma} $\to$ \tmem{}
accumulator $\to$ \code{tcgen05.ld} $\to$ store).

\subsubsection{Methodology}
Each kernel stages A and B tiles in shared memory and allocates a \tmem{} accumulator with \codeb{tcgen05.alloc}. One
warp per SM then issues a long dependent chain of \code{tcgen05.mma} into that accumulator, which completes through
\codeb{tcgen05.commit} and an \code{mbarrier} wait. We report $2 M N K \cdot \text{iters} \cdot \text{SMs} / t$. The
dependent chain saturates the tensor core. We take the peak over tile shapes (M$\in\{128,256\}$, N$\in\{128,256\}$).

\subsubsection{Precision ladder}
\begin{table}[tbp]
\centering
\caption{Native \tcgen{} throughput vs the published \gpuname{B200} dense tensor peak
(\cite{nvidia_blackwell}; the quoted sparsity figures are $2\times$ these). The \gpuname{B200} values
are within ${\sim}1\%$ of its dense peak at every precision shown. The \gpuname{B200} column is the original campaign's
record (bundle \texttt{B200/node-01/RESULTS.md}: 2233.7 / 4465.6 / 8930.0). The bundled raw probe log is a later
same-device re-run that prints 2233.1 / 4465.6 / 8919.0, within $0.13\%$ (\Cref{sec:method}). The B300/GB300 columns
are the same probe on Blackwell Ultra (sm\_103; 95\% CI over $N{=}30$; $\pm0.01\%$), shown for scaling and not
audited against a vendor peak here. Ultra's $K{=}96$ FP4 shape (12{,}971 TOPS on GB300) is in \Cref{app:k96}. On the
shared shapes, both scale with SMs$\times$clock at an approximately invariant per-SM-per-clock rate ($0.6\%$ spread) on
the tested \tcgen{} issue paths.}
\label{tab:tcpeak}
\small
\setlength{\tabcolsep}{1.6pt}
\begin{tabular}{@{}l r r r r r@{}}
\toprule
Precision & Dense peak & B200 & \% of peak & B300 & GB300 \\
\midrule
FP16$\rightarrow$FP32 & 2250 TFLOPS & 2234 & 99.3\% & 2306 & 2428 \\
FP8 (e4m3)            & 4500 TOPS   & 4466 & 99.2\% & 4611 & 4855 \\
MXFP4/NVFP4           & 9000 TOPS   & 8930 & 99.2\% & 9223 & 9710 \\
\bottomrule
\end{tabular}
\end{table}

The dense path reaches 2234 TFLOPS at FP16$\rightarrow$FP32 and 4466 TOPS at FP8 (e4m3), each within ${\sim}1\%$ of
the published dense vendor peak (\Cref{tab:tcpeak}). The block-scaled formats add a per-block scale factor read from
\tmem{}. In our throughput probe they sustain the same issue rate as the corresponding dense width: MXFP8 matches dense
FP8 (4459 TOPS), and MXFP4 and NVFP4 both reach ${\sim}8930$ TOPS. The ladder steps $2\times$ per precision halving
(FP16 $\to$ FP8 $\to$ FP4 $=$ $2234 \to 4466 \to 8930$).

\subsubsection{Legacy \code{mma.sync} is no longer the peak}
The warp-level \code{mma.sync} path provided peak tensor-core throughput through Ampere and was already superseded by \code{wgmma} on
Hopper. On \gpuname{B200} it reaches only 596 TFLOPS FP16, below H100, because Blackwell delivers its throughput
through the \tcgen{}/\tmem{} path. The native path is ${\sim}3.75\times$ faster than \code{mma.sync}, and its FP16
result is $2.29\times$ H100's \code{wgmma}.

\subsubsection{Two-SM (CTA-pair) mode}
The CTA-pair form (\code{tcgen05.mma.\allowbreak cta\_group::2}) pairs two SMs on one MMA. Its aggregate FP16
throughput (2231 TFLOPS over 74 pairs) matches the single-SM aggregate (2234). The tensor cores are already saturated in this probe, so pairing SMs does not increase measured throughput. Its value lies in operand reuse (a single B feeds both SMs), larger
effective tiles and fewer instruction issues.

\subsubsection{\texorpdfstring{Across the family: scaling is SMs$\times$clock, plus Ultra's $K{=}96$ FP4 shape}{Across
the family: scaling is SMs x clock, plus Ultra's K=96 FP4 shape}}
GB300's native \tcgen{} peaks exceed B200's (FP16 2428 TFLOPS, FP8 4855 TOPS, NVFP4 9709 TOPS;
\Cref{tab:tensorcore}), but the per-SM-per-clock rate is approximately invariant. For FP16, GB300 gives
$2428/(152\cdot2.070)=7.72$ and B200 $2234/(148\cdot1.965)=7.68$ TFLOPS/SM/GHz. Across the four parts the rate is
$7.68$/$7.71$/$7.67$/$7.72$. These divide by the clock NVML reports; at the clocks the in-kernel counter measures
(1845\,MHz on B200, 1957.5\,MHz on GB300; \Cref{app:added}) the four parts give $8.15$--$8.18$, within $0.6\%$ of 8192
FLOP per SM per cycle. The ${\sim}8.7\%$ uplift comes entirely from more SMs (152 vs 148) at a higher clock (2070 vs
1965 MHz).
The per-instruction rate is unchanged at every shape common to both dies; Ultra's $K{=}96$ FP4 shape is treated below.
TMEM load-use latency (34.1 cyc), the single-warp TMEM ld/st rate (57.8/59.7 TB/s, ${\sim}184$ B/cyc/SM as on B200),
the $2\times$ precision ladder and the compute-bound two-SM result all match B200. The multi-warp sweep above
replicates on \gpuname{GB200}, \gpuname{GB300} and \gpuname{B300} within $0.8\%$ per configuration in B/cycle/SM, with
latencies equal to within $0.01$ cyc at every width.

NVIDIA advertises a $1.5\times$ dense-NVFP4 step for Blackwell Ultra over \gpuname{GB200} ($1{,}080$ dense NVFP4
PFLOP/s per NVL72 rack, i.e.\ $15$ PFLOP/s per GPU~\cite{nvidia_gb300}) and describes it as a tensor-core
enhancement~\cite{nvidia_ultra_blog}. This step comes from a new instruction shape and not from a faster $K{=}64$
instruction. CUTLASS's Ultra atom (\codeb{SM103\_MXF4\_ULTRA\_SS\_VS}) carries the same static instruction descriptor
as the sm\_100 atom. Our first probe and its field-by-field comparison against
\code{InstrDescriptor\allowbreak BlockScaled} used this descriptor (9709 TOPS on GB300, two-SM form 9710). The atom's
\code{mma\_unpack}, however, sets descriptor bit~31 (\code{k\_size}) at run time, and PTX~8.8 defines that bit for
sm\_103a as the dense $K{=}96$ FP4 shape (CUTLASS 4.6, \code{mma\_traits\_sm100.hpp}, \code{mma\_sm100\_desc.hpp}).
Issued with that bit and counted at
$K{=}96$, the same probe sustains $12{,}971$ TOPS on GB300. This is $1.33\times$ the $K{=}64$ rate per SM per clock and
$1.34\times$ / $1.45\times$ the $K{=}64$ peaks of \gpuname{GB200} / \gpuname{B200}, against the advertised $1.5\times$
(\Cref{app:k96}, \Cref{tab:k96}). The $K{=}96$ instruction takes $1.125\times$ the $K{=}64$ time at $N{=}256$ for
$1.5\times$ the work, and gains only $1.08\times$ at $N{=}128$. Full pipelined GEMMs have not caught up. A 2-SM NVFP4
dense GEMM tops out at ${\sim}8.7$ PFLOP/s on this part (QuACK CuTe-DSL and cuBLASLt agree), and CUTLASS's own sm\_103
example at $8.37$ (\Cref{tab:cutlassk96}). These reach $65$--$67\%$ of the $K{=}96$ rate at this part's
platform-default power envelope, where large-shape FP4 GEMMs are already power/clock-limited (the companion serving
study). Conversely, one tcgen05 precision is absent on Ultra. \code{ptxas} rejects \codeb{tcgen05.mma.kind::i8} (INT8)
for sm\_103a, while the instruction compiles and runs on B200's sm\_100a. This is a second Blackwell-Ultra feature
cut, alongside the FP64 reduction (\Cref{tab:tensorcore}).

The \tcgen{} ISA divergence runs in both directions. The same sm\_103a target that rejects \code{kind::i8} also adds an
op the sm\_100 parts lack, \codeb{tcgen05.ld.red}. This Tensor-Memory load computes a per-lane max/min reduction across
the loaded 32$\times$32b tile in its datapath and returns the result in one extra register. \code{ptxas} accepts it for
the sm\_103a target (both Ultra parts) and rejects it for sm\_100a (``\emph{not supported on .target sm\_100a}'').
Measured on both sm\_103 parts, it is identical to ${<}0.01$ cyc and ${<}0.1$ B/cyc/SM, so it is a die trait that does
not depend on the host. Its natural use is the online-softmax row-max, where it folds the reduction into the score load
in place of a separate warp shuffle. It is the tensor-memory sibling of the doubled \code{ex2} (\Cref{app:ultra}), a
second Ultra addition aimed at attention. On the latency-critical path the op is nearly free, adding ${+}2.0$ cyc
(${\sim}4\%$) of load-use latency over the same-width plain \code{tcgen05.ld} (51.1 vs 49.1 cyc). The comparison uses
the same dependent chain as the 34.1-cycle probe above, at the \code{.x32} width. The plain \code{.x32} form measures
the same 49.1 cyc on \gpuname{B200}, so only the \code{.red} step is Ultra-specific. Streaming bandwidth is ${\sim}9\%$
lower because of the extra reduced-value register traffic (\Cref{tab:coverage}). Each Blackwell die thus drops one
\tcgen{} op the other keeps and adds one the other lacks.

\begin{finding}[title={Finding (Family-wide; Ultra adds a $K{=}96$ FP4 shape)}]
At every dense shape common to both dies, Blackwell Ultra (GB300) matches B200's per-SM-per-clock tensor-core
throughput, so the generational uplift there is approximately SM count $\times$ clock. The 1-SM $K{=}96$ probe reaches
$12.97$ PFLOP/s on GB300 ($1.34\times$ GB200); the later 2-SM probe reaches the full $1.50\times$ step over $K{=}64$
(\Cref{app:added}). Full GEMMs reach $8.4$--$8.7$ PFLOP/s.
\end{finding}

\subsubsection{Vendor and DSL kernel baselines}

\begin{table*}[tbp]
\centering
\caption{GEMM baselines vs our hand-written \tcgen{} atom-peak on \gpuname{B200}. Each library column gives the best
full-GEMM throughput over square shapes $M{=}N{=}K\in\{2048,4096,8192,16384\}$ (dense FP16 autotuned;
block-scaled MXFP8/MXFP4/NVFP4) and its own \%peak. The libraries are cuBLASLt, QuACK (CuTe-DSL~\cite{quack}) and
the CUTLASS 4.6 profiler~\cite{nvidia_cutlass}. The CUTLASS profiler uses a deliberately narrowed instantiation set; it
serves as a conservative cross-check and does not rank the libraries. Its MXFP8 record here (3135) predates the
shape-table capture of the same sweep (3140), and the raw log of the former is not in the bundle. The
\gpuname{GB200}/\gpuname{B300}/\gpuname{GB300} columns are best-of-QuACK/cuBLASLt against that part's own atom-peak
($67$--$81\%$ / $71$--$87\%$ / $75$--$90\%$). Every part reaches $67$--$90\%$ of its own atom-peak on the tested paths,
and the fraction rises with format narrowness. \gpuname{GB200}'s FP16 rolls off to ${\sim}61\%$ at $16384^3$, an
efficiency effect and not a power cap. Per-shape numbers: \Cref{tab:gemmshapes}.}
\label{tab:gemmbaselines}
\small
\begin{tabular}{@{}l r r r r r r r r r r@{}}
\toprule
 & \tcgen{} peak & \multicolumn{2}{c}{cuBLASLt} & \multicolumn{2}{c}{QuACK} & \multicolumn{2}{c}{CUTLASS 4.6} & \multicolumn{3}{c}{best \%peak} \\
\cmidrule(lr){3-4}\cmidrule(lr){5-6}\cmidrule(lr){7-8}\cmidrule(lr){9-11}
Precision & (\Cref{tab:tensorcore}) & tput & \%peak & tput & \%peak & tput & \%peak & GB200 & B300 & GB300 \\
\midrule
FP16  (TFLOPS) & 2234 & 1510 & 68\% & 1535 & 69\% & 1425 & 64\% & 67\% & 71\% & 75\% \\
MXFP8 (TOPS)   & 4459 & 3233 & 73\% & 3183 & 71\% & 3135 & 70\% & 68\% & 75\% & 76\% \\
MXFP4 (TOPS)   & 8931 & 5104 & 57\% & \textbf{6715} & 75\% & 6619 & 74\% & 71\% & 80\% & 87\% \\
NVFP4 (TOPS)   & 8930 & 7181 & 80\% & 7168 & 80\% & 6407 & 72\% & 81\% & 87\% & 90\% \\
\bottomrule
\end{tabular}
\end{table*}

Our headline peaks come from hand-written \tcgen{} PTX. We therefore ask whether independently written full GEMMs can
reach them, or whether they are an idiosyncrasy of our microbenchmark. We cross-check against three independent
full-GEMM implementations at realistic square shapes: NVIDIA's vendor library cuBLASLt, QuACK~\cite{quack} (an open
CuTe-DSL Python kernel library), and the CUTLASS~\cite{nvidia_cutlass} 4.6 profiler (NVIDIA's open-source C++ template
library). These run complete GEMMs, with memory movement, tiling and epilogue overheads that our atom-level probe
excludes, so we expect them to sit below the atom-peak. The questions are by how much, and whether unrelated
implementations agree. \Cref{tab:gemmbaselines} shows that for every precision at least one implementation reaches
68--80\% of our measured peak (FP16 QuACK $1535/2234 = 68.7\%$). cuBLASLt and QuACK track each other closely on FP16,
MXFP8 and NVFP4 (within a few percent). We ran the CUTLASS 4.6 profiler over a deliberately narrowed
kernel-instantiation set to bound on-node compile time. It reproduces the same ordering at a lower absolute level
($64$--$74\%$) and serves as a conservative open-source cross-check. Two unrelated implementations reach $68$--$80\%$
and a third reproduces the ordering. These independent kernels sustain a substantial fraction of the measured instruction-level peak on the tested configurations. The cross-check bounds what shipped software achieves. It does not show that no faster hardware path
exists, and on Ultra the $K{=}96$ FP4 shape above is one. MXFP4 is the exception to the close agreement. QuACK and
CUTLASS reach ${\sim}74$--$75\%$, while cuBLASLt reaches only ${\sim}57\%$ ($6715$/$6619$ vs $5104$ TOPS at $8192^3$).
The newest block-scaled format still depends strongly on the implementation, and kernel selection matters more for it
than for the other formats. Taking the best implementation per precision, the realized fraction of peak rises as the
format narrows, from ${\sim}70\%$ for FP16 to ${\sim}80\%$ for NVFP4. A well-written GEMM can thus convert more of the
larger arithmetic advantage of a narrower format. This is consistent with these GEMMs becoming more tensor-core-bound
and less memory-bound at these shapes.

\begin{finding}[title={Finding (Family-wide)}]
At every precision, at least one independent full-GEMM implementation reaches $68$--$80\%$ of our hand-written
\tcgen{} atom-peak, showing that independent kernels sustain a substantial fraction of the measured instruction throughput. MXFP4
is the most implementation-sensitive format, and the best implementation's share of peak rises with format narrowness.
\end{finding}

\subsection{Full shape-by-shape GEMM throughput}
\label{app:gemmshapes}
\Cref{tab:gemmbaselines} reports, per precision, the best full-GEMM throughput each library reaches over the square
shapes $M{=}N{=}K\in\{2048,4096,8192,16384\}$. \Cref{tab:gemmshapes} gives the underlying per-shape numbers, which show
where each library peaks and how the narrowed CUTLASS kernel set degrades at the largest shape.
\begin{table}[tbp]
\centering
\caption{Shape-by-shape GEMM throughput (TFLOPS for FP16, TOPS for block-scaled) on \gpuname{B200}
for the three independent libraries summarized in \Cref{tab:gemmbaselines}: cuBLASLt, QuACK
(CuTe-DSL, fixed-tile) and CUTLASS 4.6 (narrowed kernel-instantiation set). QuACK's FP16 autotuner best, 1535 at
$8192^3$, feeds \Cref{tab:gemmbaselines}. FP16 rows are from the 2026-07-22 provenance rerun (captured environment;
the earlier FP16 per-shape file had mislabeled rows). Each precision's atom-peak (\Cref{tab:tensorcore}) is given for
reference, and the \%peak in \Cref{tab:gemmbaselines} takes the best row per column. The best shape depends on the library.
cuBLASLt/QuACK mostly peak at $8192^3$--$16384^3$ (cuBLASLt FP16 at $4096^3$), while the narrowed CUTLASS set peaks at
$4096^3$--$8192^3$ and falls off at $16384^3$. The summary is therefore a best-over-shape envelope, not a single
operating point.}
\label{tab:gemmshapes}
\small
\setlength{\tabcolsep}{3.6pt}
\begin{tabular}{@{}l r r r r@{}}
\toprule
Precision (peak) & $M{=}N{=}K$ & cuBLASLt & QuACK & CUTLASS \\
\midrule
\multirow{4}{*}{FP16 (2234)}  & 2048  & 846  & 817  & 838  \\
                              & 4096  & 1510 & 1444 & 1425 \\
                              & 8192  & 1477 & 1319 & 1261 \\
                              & 16384 & 1403 & 1139 & 1219 \\
\midrule
\multirow{4}{*}{MXFP8 (4459)} & 2048  & 1156 & 1086 & 1392 \\
                              & 4096  & 2669 & 2658 & 2779 \\
                              & 8192  & 3233 & 3183 & 3140 \\
                              & 16384 & 3073 & 3112 & 2073 \\
\midrule
\multirow{4}{*}{MXFP4 (8931)} & 2048  & 1291 & 1352 & 1785 \\
                              & 4096  & 3598 & 4328 & 4785 \\
                              & 8192  & 5104 & 6715 & 6619 \\
                              & 16384 & 4140 & 6573 & 4059 \\
\midrule
\multirow{4}{*}{NVFP4 (8930)} & 2048  & 1415 & 1356 & 1679 \\
                              & 4096  & 4196 & 4128 & 4502 \\
                              & 8192  & 6768 & 6838 & 6407 \\
                              & 16384 & 7181 & 7168 & 3953 \\
\bottomrule
\end{tabular}
\end{table}

\subsection{X5: TMEM ld/st under a concurrent \code{tcgen05.mma} stream}
\label{app:x5}
The harness is the \tmem{} sweep probe plus one extra warp per CTA. This warp issues
\codeb{tcgen05.mma.cta\_group::1.kind::f8f6f4} $128{\times}256{\times}32$ from smem-resident operands into \tmem{} columns
$[256,512)$, while the probe uses $[0,256)$. It commits every eight MMAs to an mbarrier, waits on it, and continues until
the probe warps finish. MMA count and elapsed time give the sustained rate (unit
\codeb{tensor\_cores/tcgen05/tmem\_under\_mma/}, protocol \codeb{planning/X5-PROTOCOL.md}). We run one CTA per SM on all
148 SMs with the SM clock locked at 1200\,MHz. Each binary runs five fresh-process rounds on two GPUs, with three kernel
repetitions per process. Rates are in B/cycle/SM at the locked clock. Nine warps per CTA (eight probe warps and the
MMA warp) place three warps on one SM sub-partition, whose register file holds 16K registers. The \code{.x32}$\times$4
loader with eight probe warps is therefore built with \codeb{-maxrregcount=168} and carries 44 bytes of spill. It is the
only capped cell; all other cells fit without a cap.
\begin{table*}[tbp]\centering\footnotesize
\caption{X5: \tmem{} ld/st rate (B/cycle/SM at 1200\,MHz) and load-use latency with the tensor core idle (MMA off) and with a
concurrent \code{tcgen05.mma} stream on the same SM (MMA on). Values are the median of the two GPUs' round medians. The last
column gives the number of GPUs measured and, in parentheses, the number on which the five-round ranges are disjoint.
MMA-only rate with idle probe warps: 2.18\,PFLOPS.}
\label{tab:x5}
\begin{tabular}{@{}llrrrrrr@{}}
\toprule
op & width & probe warps & MMA off & MMA on & on/off & MMA TFLOPS alongside & GPUs (disjoint) \\
\midrule
ld & .x16$\times$4 & 1 & 179 & 175 & 0.976 & 1959 & 2 (2) \\
ld & .x16$\times$4 & 4 & 716 & 665 & 0.928 & 1922 & 2 (2) \\
ld & .x16$\times$4 & 8 & 945 & 868 & 0.919 & 1917 & 2 (2) \\
ld & .x32$\times$4 & 1 & 209 & 205 & 0.985 & 1960 & 2 (2) \\
ld & .x32$\times$4 & 4 & 834 & 789 & 0.945 & 1982 & 2 (2) \\
ld & .x32$\times$4 & 8 & 975 & 832 & 0.854 & 1988 & 2 (2) \\
st & .x16$\times$4 & 1 & 171 & 169 & 0.987 & 1960 & 2 (2) \\
st & .x16$\times$4 & 4 & 685 & 665 & 0.971 & 1854 & 2 (2) \\
st & .x16$\times$4 & 8 & 869 & 845 & 0.973 & 1034 & 2 (2) \\
st & .x32$\times$4 & 1 & 214 & 213 & 0.992 & 1960 & 2 (2) \\
st & .x32$\times$4 & 4 & 858 & 840 & 0.979 & 1573 & 2 (2) \\
st & .x32$\times$4 & 8 & 980 & 970 & 0.989 & 180 & 2 (2) \\
latency & .x16 & 1 & 41.19 cyc & 41.86 cyc & 1.016 & -- & 2 (2) \\
latency & .x32 & 1 & 49.19 cyc & 49.87 cyc & 1.014 & -- & 2 (2) \\
\bottomrule
\end{tabular}

\end{table*}
\paragraph{GB300 (sm\_103) repeat.}
We rebuilt the 29 binaries for sm\_103a, with the same register cap on the \code{.x32}$\times$4 eight-warp loader, and ran
them on two \gpuname{GB300} GPUs (bundle \codeb{reproduction/GB300/node-13/}). Each ran on all 152 SMs for five
fresh-process rounds with three repetitions. The SM clock was locked at 1400\,MHz instead of the 1200\,MHz used on
\gpuname{B200}, because the X2 lock was inherited from the same session; this deviated from the run order. Rates are
converted to B/cycle/SM at that clock (\Cref{tab:x5gb300}). Per cycle, the pattern is the same as on \gpuname{B200}. Every
idle-tensor-core rate is within $1\%$, and every on/off ratio is within $0.7$ points. Loads lose $1.7$--$2.6\%$ with one
probe warp, $5.4$--$7.4\%$ with four, and $8.0\%$ (.x16) / $14.3\%$ (.x32) with eight. The dependent-chain latency rises by
$0.67$/$0.68$ cycles from the same $41.19$/$49.19$ cycles. TMEM store bandwidth falls $1$--$3\%$, while MMA throughput falls to
$1.24$ (.x16) and $0.23$\,PFLOPS (.x32) with eight store warps. The MMA warp alone sustains 2.61\,PFLOPS at 1400\,MHz,
which is \gpuname{B200}'s 2.18\,PFLOPS scaled by clock and SM count ($\times\,1400/1200 \times 152/148 = 2.61$). The
part's per-SM, per-cycle MMA rate is therefore the same. The sm\_103-only \code{tcgen05.ld.red} variant is not part of
this harness and was not measured.
\begin{table*}[tbp]\centering\footnotesize
\caption{X5 on \gpuname{GB300} (sm\_103a, node-13, 152 SMs, 1400\,MHz): columns as in \Cref{tab:x5}; B/cycle/SM at 1400\,MHz.
MMA-only rate with idle probe warps: 2.61\,PFLOPS.}
\label{tab:x5gb300}
\begin{tabular}{@{}llrrrrrr@{}}
\toprule
op & width & probe warps & MMA off & MMA on & on/off & MMA TFLOPS alongside & GPUs (disjoint) \\
\midrule
ld & .x16$\times$4 & 1 & 180 & 175 & 0.974 & 2353 & 2 (2) \\
ld & .x16$\times$4 & 4 & 719 & 666 & 0.926 & 2321 & 2 (2) \\
ld & .x16$\times$4 & 8 & 948 & 872 & 0.920 & 2302 & 2 (2) \\
ld & .x32$\times$4 & 1 & 210 & 206 & 0.983 & 2355 & 2 (2) \\
ld & .x32$\times$4 & 4 & 838 & 793 & 0.946 & 2378 & 2 (2) \\
ld & .x32$\times$4 & 8 & 979 & 839 & 0.857 & 2400 & 2 (2) \\
st & .x16$\times$4 & 1 & 172 & 169 & 0.983 & 2630 & 2 (2) \\
st & .x16$\times$4 & 4 & 687 & 672 & 0.978 & 2266 & 2 (2) \\
st & .x16$\times$4 & 8 & 872 & 848 & 0.972 & 1244 & 2 (2) \\
st & .x32$\times$4 & 1 & 216 & 213 & 0.988 & 2632 & 2 (2) \\
st & .x32$\times$4 & 4 & 862 & 843 & 0.979 & 1895 & 2 (2) \\
st & .x32$\times$4 & 8 & 985 & 973 & 0.988 & 233 & 2 (2) \\
latency & .x16 & 1 & 41.19 cyc & 41.86 cyc & 1.016 & -- & 2 (2) \\
latency & .x32 & 1 & 49.19 cyc & 49.87 cyc & 1.014 & -- & 2 (2) \\
\bottomrule
\end{tabular}

\end{table*}

\section{Memory System Detail}
\label{app:memory}

We characterize the Blackwell memory hierarchy with pointer-chase latency probes (L1-bypassing
\codeb{ld.global.cg} where appropriate) and vectorized-load and streaming bandwidth kernels, retuned for
the larger L2. \Cref{tab:memory} reports all four parts against the Hopper baselines; L1 bandwidth was not probed
separately on \gpuname{B300}. The behaviors below hold across the family unless a chip or host difference is noted.
The L2 row uses the 32-bit probe on every part. The 64-bit-accumulate variant reads ${\sim}7\%$ higher on sm\_100 but
is FP64-latency-bound on both sm\_103 parts (\Cref{tab:cudacore}), so it is not comparable across chips. DRAM
latencies follow the sequential-walk (open-page) convention on every part. A randomized 128\,B-line chase reads
${\sim}2\times$ higher (812 vs.\ 413 cycles on \gpuname{B200}).

\subsection{Latency}
Shared-memory latency is essentially unchanged from Hopper (28.6 vs 29.0 cycles). L1 latency rises from 41.1 to 46.2 cycles on B200, about 12\%. L2 latency rises modestly to 291.7 cycles. Because Blackwell's L2 grew to
\SI{126.5}{\mebi\byte}, $2.5\times$ Hopper's, we verified that this is a true L2 hit (hundreds of cycles) and not an
L1 artifact. The larger L2 also means that the stock global-latency array now fits entirely in L2, so measuring the
true DRAM latency requires an array larger than L2. An array-size sweep shows the latency plateauing at
416.5 $\pm$ 0.5 cycles across \SIrange{256}{2048}{\mebi\byte} (mean$\pm$SD over the plateau,
$N=10$ per size); we report this plateau as the asymptotic DRAM latency. A single \SI{1}{\gibi\byte} probe
gives a noisier 436.8 cycles. In absolute time on \gpuname{B200} (1965 MHz) these are ${\sim}14.6$ ns
(shared), ${\sim}23.5$ ns (L1), ${\sim}148$ ns (L2), and ${\sim}212$ ns (DRAM). Cross-chip latency
comparisons must normalize cycles by clock (\Cref{tab:platforms}).
An \gpuname{H200} comparison provides a Hopper baseline with HBM3e
(\Cref{tab:memory}). Relative to H100, DRAM bandwidth rises
$3.0\to4.22$\,TB/s while DRAM latency remains at the Hopper level ($472.0\pm0.0$ cyc, flat
across the same \SIrange{256}{2048}{\mebi\byte} sweep, vs ${\sim}481$; both at 1980\,MHz).
\gpuname{B200}'s lower DRAM latency ($416.5$ cyc) and its $6.72$\,TB/s differ from this Hopper control. This comparison does not isolate controller, interface-width, and other architectural effects.

\subsection{Bandwidth}
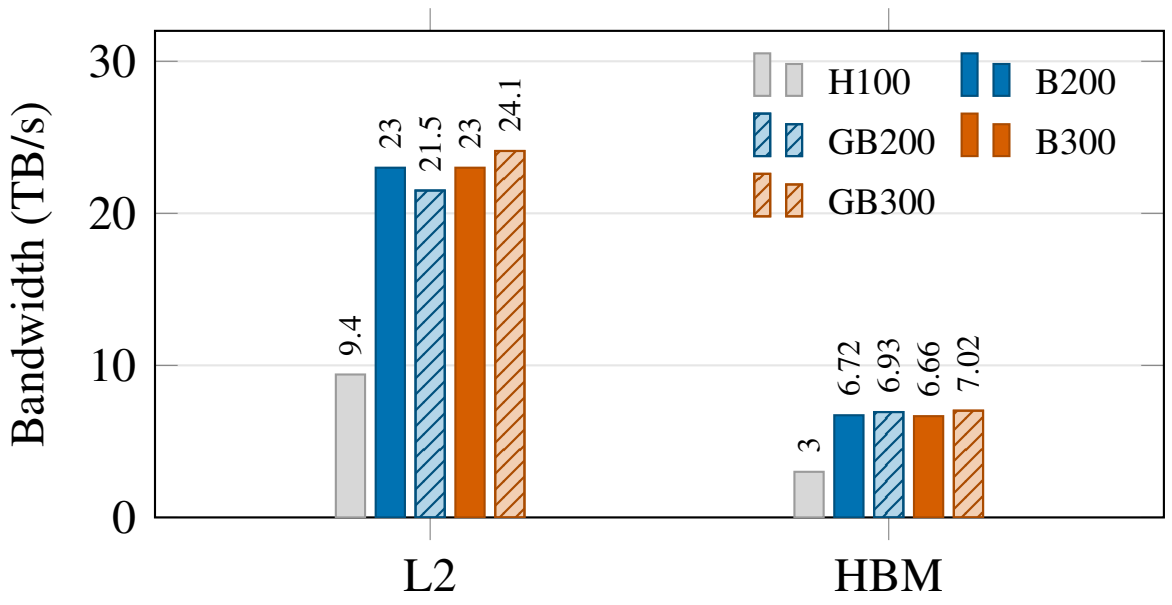
\begin{figure}[tbp]
\centering
\begin{tikzpicture}
\begin{axis}[
    width=\columnwidth, height=4.8cm,
    ybar, bar width=5.5pt,
    ylabel={Bandwidth (TB/s)},
    ymin=0, ymax=32,
    symbolic x coords={L2,HBM},
    xtick=data,
    nodes near coords, nodes near coords style={font=\tiny},
    every node near coord/.append style={anchor=west, rotate=90},
    enlarge x limits=0.6,
    tick label style={font=\small},
    label style={font=\small},
    legend style={at={(0.98,0.98)}, anchor=north east, font=\scriptsize, draw=none, fill=none,
      legend columns=2, column sep=0.6ex},
    legend cell align=left,
    ymajorgrids, grid style={gray!20},
]
\addplot[fill=cInk!22, draw=cInk!55] coordinates {(L2,9.4) (HBM,3.0)};
\addlegendentry{H100}
\addplot[fill=cFP8, draw=cFP8!70!black] coordinates {(L2,23.0) (HBM,6.72)};
\addlegendentry{B200}
\addplot[fill=cFP8!30, draw=cFP8!70!black, postaction={pattern=north east lines, pattern color=cFP8!70!black}] coordinates {(L2,21.5) (HBM,6.93)};
\addlegendentry{GB200}
\addplot[fill=cNVFP4, draw=cNVFP4!80!black] coordinates {(L2,23.0) (HBM,6.66)};
\addlegendentry{B300}
\addplot[fill=cNVFP4!30, draw=cNVFP4!80!black, postaction={pattern=north east lines, pattern color=cNVFP4!80!black}] coordinates {(L2,24.1) (HBM,7.02)};
\addlegendentry{GB300}
\end{axis}
\end{tikzpicture}
\caption{Aggregate L2 and HBM bandwidth across the family (H100 baseline), grouped by chip: sm\_100
(\gpuname{B200}/\gpuname{GB200}, blue) and sm\_103 (\gpuname{B300}/\gpuname{GB300}, orange). Blackwell
widens the memory levels that all SMs share: L2 bandwidth rises ${\sim}2.3$--$2.6\times$ over H100 and HBM3e
${\sim}2.2$--$2.3\times$, while per-SM L1/shared bandwidth (different units, not shown) is flat across
generations. HBM bandwidth follows each part's memory configuration (\Cref{tab:platforms}). L2 bandwidth is stated in
TB/s only. On the matched 32-bit probe, locked-clock ladders show \gpuname{B200}'s L2 delivery scaling with the SM
clock and the other three parts scaling sub-proportionally (exponents $0.44$--$0.58$), so bytes per nominal SM clock
are not comparable between them. At nominal clocks the device bands overlap (\gpuname{GB200} $22.5$--$22.9$,
\gpuname{B200} $21.3$--$23.1$\,TB/s across devices), and we attribute no chip or host effect (\Cref{tab:l2ladder},
\Cref{tab:memory}).}
\label{fig:membw}
\end{figure}

L1 and shared-memory per-SM bandwidth match Hopper (${\sim}127$--$128$ B/clk/SM). The
generational gains are in the levels that all SMs share (\Cref{fig:membw}). L2 bandwidth reaches
${\sim}\SI{23.0}{\tera\byte\per\second}$ on the 32-bit probe ($\SI{25.6}{\tera\byte\per\second}$ with 64-bit accumulate; $2.3$--$2.7\times$ H100). HBM3e streaming bandwidth
reaches ${\sim}\SI{6.72}{\tera\byte\per\second}$ ($\sim2.2\times$ H100, ${\sim}84\%$ of the
${\sim}\SI{8}{\tera\byte\per\second}$ peak). That peak assumes coalesced access. Sweeping the
intra-warp stride (L1-bypassing loads, useful volume held fixed) gives the familiar sector-limited
decoalescing curve. \emph{Effective} bandwidth, counted as useful requested bytes per second (the
wasted sector bytes are not credited), falls to ${\sim}64\%$, $35\%$, $18\%$, and $9\%$ of the
coalesced rate at strides of 4, 8, 16, and 32 floats. The drop is consistent with sector overfetch, and
Blackwell's \SI{32}{\byte} sector granularity, like Hopper's, still rewards vectorized contiguous access.

Writes reach the same ceiling. A pure register$\to$global store (working set
$\gg$ L2) sustains ${\sim}\SI{6.7}{\tera\byte\per\second}$ on \gpuname{B200} and
${\sim}\SI{7.3}{\tera\byte\per\second}$ on \gpuname{GB300}. These rates are at (\gpuname{B200}) or above
(\gpuname{GB300}) each part's streaming-read peak, so HBM writes are not a bottleneck
relative to reads. The element-wise read-modify-write shape
that dominates activation, normalization, residual-add and cast kernels is HBM-bound at the same rate:
copy and STREAM-triad sustain ${\sim}6.5$--$\SI{7.0}{\tera\byte\per\second}$ of useful read${+}$write traffic
across the family. The on-the-fly f32$\to$bf16 \emph{quantize-store} behind the NVFP4 conversion tax
(the companion serving study) is the element-wise floor at ${\sim}6.4$--$\SI{6.6}{\tera\byte\per\second}$. This
measured store rate is a reference for the epilogue results above: the
${\sim}\SI{3.4}{\tera\byte\per\second}$ direct drain is about half of it, whereas the staged
FP32 drain reports a higher effective rate under a different destination-reuse pattern.

We also measure the register file. An ILP-swept FP32 FFMA microbenchmark keeps every operand in registers: each
fused multiply-add reads three 32-bit operands and writes one, and independent recurrences are seeded so that the
compiler can neither fold nor common-subexpression them. It sustains ${\sim}124$ FMA/clk/SM ($96.8\%$ of the 128
FMA/SM/clk architectural peak) once enough independent chains (ILP${\approx}16$) hide the FFMA latency. Below that
the loop is FFMA-latency-bound (${\sim}94$ FMA/clk/SM at ILP${=}1$), and above it register pressure lowers
occupancy. At the peak this is ${\sim}1980$ B/clk/SM of operand traffic, or ${\sim}\SI{576}{\tera\byte\per\second}$
aggregate over 148 SMs. That is roughly $15\times$ the ${\sim}128$ B/clk/SM L1/shared per-SM rate,
${\sim}11\times$ the single-warp \tmem{} probe (${\sim}2\times$ the aggregate \tmem{} ceiling), and ${\sim}86\times$
HBM3e. The register file therefore tops the datapath's bandwidth hierarchy on Blackwell, as on prior generations.
The probe measures sustained operand-delivery bandwidth to the FP32 pipes. It does not isolate register bank
conflicts, which would require SASS-level control of physical register numbers.

\paragraph{L2 delivery under a locked SM clock}
Locked-clock ladders on all four parts explain why \Cref{tab:memory} states L2 bandwidth in TB/s only
(\Cref{tab:l2ladder}). Every rung was verified locked, no throttle reason appeared in any measurement window, and
clocks were restored afterwards. One estimator is applied to every part's raw ladder: the log-log slope $k$ of bytes
per nominal cycle against the \emph{measured} SM clock over the locked rungs, at two blocks per SM. Because the probe
counts nominal cycles, bytes per nominal cycle is proportional to TB/s. On \gpuname{B200} delivered bandwidth falls in
proportion to the clock ($k = 1.00$/$1.01$ on two GPUs; $-49\%$ at 1005\,MHz, a constant $79$/$73$ B per actual cycle
per SM). The other three parts cluster well below that: \gpuname{GB200} $0.44$--$0.52$ (three GPUs, two trays),
\gpuname{B300} $0.44$/$0.58$, \gpuname{GB300} $0.53$/$0.47$. On these parts a $1.9$--$2\times$ clock range costs
$1.4$--$1.5\times$ of bandwidth, and bytes per actual cycle rise as the clock falls (\gpuname{GB300}: $11.9$k at
1957\,MHz to $15.8$k at 1005). Proportional coupling is therefore \gpuname{B200}-specific. Neither the chip nor the
host explains the \gpuname{B200}-versus-\gpuname{GB200} contrast: \gpuname{GB300} agrees with \gpuname{B300} (same
chip, other host) and with \gpuname{GB200} (other chip, same host). \gpuname{GB200} is not clock-invariant; it
stands out only within a clock window. Above ${\sim}1600$\,MHz it is the flattest part
($k = 0.13$/$0.22$/$-0.03$; $-2.3\%$ for a $-22\%$ clock). In the same window \gpuname{GB300}, on the same host,
reads $0.41$/$0.50$ and \gpuname{B300} $0.58$/$0.63$, so the flatness is not a Grace-host property either. At nominal
clocks the devices overlap. Three \gpuname{GB200} GPUs read $22.5$--$22.9$\,TB/s and two \gpuname{B200} GPUs of one
chassis $21.3$ and $23.1$, a ${\pm}4\%$ GPU-to-GPU band that the tabulated node-01 pair spans; \gpuname{B300} reads
$21.1$--$22.9$ and \gpuname{GB300} $22.5$--$23.5$. We do not attribute a mechanism to the sub-proportional coupling
on three of the four parts.

\subsection{Shared-memory bank conflicts}
Blackwell retains Hopper's shared-memory bank geometry (32 banks of 4 bytes) and its serialization
penalty. Sweeping a $k$-way conflicting access (lane $i$ reads word $i{\cdot}k$) degrades throughput
exactly linearly: we measure $1/2/4/8/16/32\times$ slowdown for $k=1,2,4,8,16,32$ (a full
32-way conflict serializes to $1/32$ of the conflict-free ${\sim}128$ B/clk/SM). A full-warp
broadcast (all lanes read one address) runs at the conflict-free rate. The Blackwell dissection work we surveyed
does not report this curve. The layout discipline established on prior generations therefore still holds. It
applies directly to \code{ex2}-heavy softmax staging and to swizzled tensor-core operand tiles, which both depend on
conflict-free shared-memory layout.

\begin{finding}[title={Finding (Family-wide)}]
Blackwell keeps shared-memory latency, L1/shared-memory bandwidth per SM and the 32-bank conflict penalty at Hopper levels; L1 latency is 12--14\% higher.
It raises L2 bandwidth $2.3$--$2.6\times$ (matched 32-bit probe) and HBM bandwidth $\sim2.2\times$, and its
$2.5\times$ larger L2 changes how global-latency benchmarks must be sized.
\end{finding}

\subsection{Dual-die L2 non-uniformity (exploratory)}
Because the \gpuname{B200} is two dies over NV-HBI, we probe per-SM L2 latency. One warp per SM
pointer-chases an L2-resident buffer and records \code{\%smid} with its cycle cost. Across all 148
SMs the distribution is tight (mean 354.8, spread 5 cycles), so this footprint and stride show no strong near/far-die
signal. The mean sits above the isolated single-chaser L2 latency of
291.7 cycles because all 148 chasers run concurrently and queue at the L2 slices. To test for different latency across dies, we examine variation across SMs, which remains small in this probe. A refined probe, the \emph{SM$\times$address-window matrix}, tests combinations of SM and address window. It keeps one resident block per SM and sweeps address windows and strides at footprints up to 124 MiB, which
fills the full 126.5 MiB L2. We test whether the latency difference between address halves changes with the SM half. The
interaction stays ${\leq}0.09$ cycles at every footprint, including the full-L2 point, against a ${\sim}33$-cycle
spread that stays with the SM (not the address half). Even with the entire dual-die L2 stressed, no die-homing
appears. We read this narrowly. The physical address hash alternates the two L2 partitions every 4\,KB, so each address half
holds lines of both partitions and this probe cannot expose a near/far gap; \citet{fan2026diescaling}, who recover the
partition of every page, measure remote hits on \gpuname{B200} at nearly twice the local latency. The same refined probe
on the second dual-die part, \gpuname{GB300} (152 SMs, footprints to 112\,MiB), also finds no stable interaction between SM half and address half. The SM-half $\times$ address-half interaction stays ${\leq}0.09$ cyc in
latency and ${\leq}0.005$ B/clk/SM in bandwidth. The remaining visible pattern is per-SM latency variation (${\sim}27$--$32$ cyc spread) that stays with the SM and does not invert across address
windows. Across two independent dual-die parts we thus observe no stable address-homed near/far
signal. Exposing such an effect, if present, requires partition-aware page or address mapping that this probe does not identify.

A capacity probe adds one constraint. When copies of a GEMM weight that every SM reads are cycled, the engine
kernels keep their L2-resident time up to $54$--$64$\,MiB and reach their DRAM-streaming plateau by $96$--$126$\,MiB
(\Cref{fig:e8reuse}). The effective reuse capacity for an all-SM working set is thus about half the nominal
$126.5$\,MiB ($132{,}644{,}864$ bytes). This is consistent with replication of the set in both dies' L2 partitions,
or with a smaller effective capacity under that access pattern. The latency probe above and this capacity curve
measure different properties, and neither identifies line placement. A pure-read control narrows the choice. A set
that every SM reads loses residency above half the L2, while the same set read by 20 SMs per launch does not
(\Cref{app:x4full}). Replication of shared lines would produce this pattern, but placement itself is still not
observed.

\subsection{Energy efficiency across precisions}
\begin{table*}[tbp]
\centering
\caption{Energy efficiency (\Cref{tab:tensorcore} peaks). \emph{Left:} tensor-core kernel perf/W;
\emph{right:} end-to-end serving energy per token (\gpuname{Llama-3.1-8B} offline). The
GB200/B300/GB300 columns report the ratio to their own BF16, which is the quantity comparable across
chips. Absolute J/token values come from separate runs on a different power basis and compare only within a
column. Board power is the in-load mean of NVML readings at $10$\,Hz, not idle-subtracted. Kernel power is a
3-run mean (range ${\le}0.5\%$); serving J/token is a single GPU-board-only run (directional).
Appendix~C gives the method and the family reproduction (all four parts).}
\label{tab:power}
\small
\setlength{\tabcolsep}{3.4pt}
\begin{tabular}{@{}l r r r r@{\hskip 0.8em} l r r r r r@{}}
\toprule
\multicolumn{5}{c}{Kernel perf/W (B200 / GB200 / GB300)} & \multicolumn{6}{c}{Serving J/tok (8B)} \\
\cmidrule(lr){1-5}\cmidrule(lr){6-11}
Prec & B200 & \multicolumn{3}{c}{perf/W} & Prec & J/tok & \multicolumn{4}{c}{/BF16} \\
      &  W   & B200 & GB200 & GB300 &      & (B200) & B200 & GB200 & B300 & GB300 \\
\midrule
FP16  & 633 & 3.53 & 3.80  & 3.75  & BF16  & 0.0133 & 1.00$\times$ & 1.00$\times$ & 1.00$\times$ & 1.00$\times$ \\
FP8   & 663 & 6.74 & 7.20  & 7.21  & FP8   & 0.0109 & 0.82$\times$ & 0.67$\times$ & 0.71$\times$ & 0.70$\times$ \\
MXFP8 & 662 & 6.73 & 7.23  & 7.26  &       &        &              &              &              &              \\
MXFP4 & 602 & 14.82& 16.16 & 16.35 & NVFP4 & 0.0059 & 0.44$\times$ & 0.41$\times$ & 0.39$\times$ & 0.39$\times$ \\
NVFP4 & 602 & 14.85& 16.16 & 16.30 &       &        &              &              &              &              \\
\bottomrule
\end{tabular}
\end{table*}

The precision ladder pays off in energy as much as in throughput (\Cref{tab:power}). Kernel perf/W roughly doubles per
precision step, from FP16 $3.5$ TFLOPS/W to NVFP4 $14.9$ TOPS/W on \gpuname{B200} ($4.2$--$4.35\times$ on the three
parts measured). The FP4 formats draw lower board power than FP16, and FP8/MXFP8 slightly higher. End-to-end
\gpuname{Llama-3.1-8B} serving spends ${\sim}2.2$--$2.6\times$ less energy per output token at NVFP4 than at BF16 on
every part: ${\sim}2.2\times$ on \gpuname{B200} ($0.0059$ vs $0.0133$ J/token) and ${\sim}2.6\times$ on
\gpuname{GB300}, which draws less board power and runs faster at NVFP4. Kernel figures are three-run means (range
${\le}0.5\%$). The serving J/token figures are single-run, GPU-board-only and not idle-subtracted, and they are
limited to the evaluated workload and checkpoint. We therefore read them as directional; they are not a datacenter
energy model.

\begin{finding}[title={Finding (Family-wide)}]
For workloads with acceptable accuracy trade-offs, low precision improves energy efficiency as well as throughput.
Tensor-core perf/W roughly doubles per precision step (FP16 to NVFP4 ${\sim}4.2\times$; 3-run mean), and NVFP4
serving spends ${\sim}2.2$--$2.6\times$ less energy per token than BF16.
\end{finding}

\begin{table*}[tbp]
\centering
\caption{Why a Hopper-era characterization is insufficient for Blackwell, and the consequence this
paper measures.}
\label{tab:hopvsbw}
\small
\begin{tabular}{@{}p{0.30\textwidth} p{0.33\textwidth} p{0.30\textwidth}@{}}
\toprule
Hopper assumption & Blackwell reality & Consequence \\
\midrule
\code{wgmma} is the tensor-core peak path & \tcgen{}/\tmem{} is the peak path & legacy kernels underuse the hardware \\
FP8 is the main narrow format & FP8 plus block-scaled MXFP/NVFP4 & block scaling becomes a throughput lever \\
memory hierarchy roughly comparable & much larger/wider L2 and HBM3e & latency-benchmark sizing must change \\
one logical, physically simpler die & two reticle dies behind one GPU & on-die L2 locality is a question \\
CPU--GPU over a PCIe/NVLink host path & coherent Grace-C2C on GB300 & data placement becomes a NUMA axis \\
\bottomrule
\end{tabular}
\end{table*}

\section{Working-Set Experiments: Methods and Tables}
\label{app:e6e8}
\subsection{GEMM-gap localization (E6): timing and estimator definitions}
\label{app:methods-e6}
\begin{table}[tbp]
\centering
\caption{The six rungs of \Cref{fig:e6gap}(b) (arm-vs-BF16 speedup). $S_1$ is the direct full-step replay; the
leave-one-site-out marginal-sum estimator is given in parentheses for reference only. $S_5$ is the request-level TPOT
ratio; the output-throughput ratio is listed separately because the two differ.}
\label{tab:e6ladder}
\scriptsize
\setlength{\tabcolsep}{2.2pt}
\begin{tabular}{@{}r l r r r r r r r@{}}
\toprule
$B$ & arm & $S_0$ & $S_1$ (m.s.) & $S_2$ & $S_3$ & $S_4$ & $S_5$ & thr. \\
 & & bridge & replay & engine & +glue & $\Sigma$kernel & TPOT & ratio \\
\midrule
32 & FP8 & 1.86 & 1.63 (1.61) & 1.70 & 1.38 & 1.23 & 1.14 & 1.144 \\
32 & NVFP4 & 3.19 & 2.30 (2.21) & 2.21 & 1.76 & 1.48 & 1.29 & 1.305 \\
128 & FP8 & 1.83 & 1.71 (1.67) & 1.77 & 1.48 & 1.24 & 1.10 & 1.171 \\
128 & NVFP4 & 3.04 & 2.48 (2.43) & 2.26 & 1.87 & 1.58 & 1.37 & 1.295 \\
\bottomrule
\end{tabular}
\end{table}

This subsection defines the timing, share and replication estimators behind \Cref{fig:e6gap}.
\Cref{tab:e6sites,tab:e6ladder} hold the per-site values and the six-rung ladder.

\emph{Timing.} Isolated kernels run under CUDA-graph replay and are timed with CUDA events over ${\geq}20$\,ms per
timing; we report the median of five repetitions. The whole-step working set is the 128 projection weights of a step
in engine order (approximately 14.0/7.0/3.9\,GB for BF16/FP8/NVFP4, excluding embeddings and the output head), timed
as one graph. The leave-one-site-out marginal is $T(\text{all 128})-T(\text{all but that site's 32})$ over 32 layers.
It is a timing difference and not a directly timed kernel; the marginals sum to $0.99$--$1.03\times$ the direct time.
The per-site discrepancy quoted in the companion serving study is $d = T_{\mathrm{marginal}}/T_{\mathrm{engine}} - 1$
over the 12 sites at each of $B{=}32$ and $128$. Over these 24 values the median $|d|$ is $3.9\%$ and the maximum
$17.7\%$; the unrounded values are in the released summaries. In-engine times come from one Kineto-profiled rep per
cell. Each
rep opens two windows at $B{=}32$ and one at $128$ after observing running concurrency $\geq\lfloor0.9B\rfloor$, and we
take medians over decode steps at padded $M{=}B$. The profiled reps' throughput is never used for the request-speedup
rung. Kernel identity is checked per site on the retained record as kernel-name prefix plus grid; the engine-side
summaries keep the first 90 characters of a name, and the replay CSV the first 120. Full names exist only in the engine
traces, and the replay harness exported and then removed its temporary profile, so the historical record does not
establish full replay identity. The separate replication below retains full replay and engine identities within its
stated coverage; it does not recover the historical Hot identity.
\emph{Shares.} The six stages $S_0{,}\dots{,}S_5$ are the isolated single-weight GEMM; the direct full-step replay; the in-engine GEMM; the
GEMM plus incremental producer/quantization glue relative to BF16; the profiled step's summed kernel time; and the
unprofiled request-level TPOT. The summed kernel time is the sum of kernel durations over the selected complete decode
steps, not an interval union. On the same steps and events the union is $0$--$0.7\%$ smaller (FP8 $0$, NVFP4
$0.4$--$0.5$, BF16 $0.7\%$) and moves the rung-5 speedup by $-0.7\%$ (FP8) / $-0.2\%$ (NVFP4). Each rung's share is
$\ln(S_{j-1}/S_j)/\ln(S_0/S_5)$; a different stage order would redistribute the shares. The last difference combines profiled and unprofiled measurements, so we do not interpret it as time spent on a particular operation.
\emph{Cross-part point.} The same six profiled cells on a \gpuname{GB200} ($129.25$\,MiB L2, driver 580.126.20,
2062\,MHz in every window) reproduce the NVFP4 engine/single ratios within $\pm0.05$ at $B{=}32$; across all arms the
spread reaches $0.11$. On the 152-SM part, cuBLASLt selects different BF16 tiles, with durations within $3\%$.

\paragraph{Fresh-process replication of the six-stage ladder (Table~\ref{tab:e6rep})}
The separate three-round campaign uses the frozen protocol described in the companion serving study. It takes fresh
CUDA-event Hot and full-step replay measurements and runs paired profiled/unprofiled serving processes.
Table~\ref{tab:e6rep} reports each round separately and does not pool steps from different processes. Hot exceeds
Replay in all twelve precision/batch/round comparisons. The excess $H/R-1$ is $14.6$--$14.8\%$ (FP8) and
$37.1$--$38.0\%$ (NVFP4) at $B{=}32$, and $4.9$--$6.5\%$ and $21.3$--$22.2\%$ at $B{=}128$.

The profiled NVFP4 job at $B{=}128$ in round 1 opened no window. Its engine, glue, summed-time and profiler-perturbation
entries are unavailable; its unprofiled twin and the separately timed Hot/replay records remain valid. Because no
window opened, the intended profiled job's positive throughput difference is not counted as a profiler benefit.
Valid perturbation pairs at $B{=}128$ span $-54.1$ to $-41.2\%$ across all three precisions, and the lower table block
shows the per-arm differences, including BF16. Request TPOT speedup and throughput speedup use different metrics:
for NVFP4 at $B{=}128$, they span $1.35$--$1.47\times$ and $1.32$--$1.39\times$, respectively.
The separate identity map covers all 72 single-weight/full-step replay comparisons at complete name/grid/block
resolution and all 68 available replay/engine comparisons at complete name/grid resolution. The four missing engine
cases are the same round-1 $B{=}128$ NVFP4 job. The historical 24 cases agree only at retained prefix/grid resolution,
and prefixes are not universally unique. The new Hot CSVs did not export names, grids or blocks, and the engine
summaries did not export blocks. We therefore claim neither complete Hot-to-engine identity nor retrospective recovery
from these records; the paired re-run in \Cref{app:added} verifies complete identity independently
(\Cref{tab:r9paired}). The \code{e6-identity} map stores case keys, source hashes and coverage levels. Replay-event and
engine-summary witnesses support the small anonymous package, and full replay traces and engine launch CSVs support
the repository audit. The three rounds describe repeatability; they do not give a population confidence interval.
The retained per-round records (\codeb{SUMMARY\_e6\_round.json}, the Hot/replay CSVs and the extracted
engine/request records) are under \codeb{raw/p1\_replication/} in the \gpuname{B200} node-06 reproduction tree.
\begin{table*}[tbp]
\centering
\caption{Fresh-process replication preserves the Hot-to-Replay speedup reduction on \gpuname{B200},
while profiling perturbs the serving arms differently. Llama-3.1-8B, TP1; three frozen rounds
(the companion serving study); stage estimators in \Cref{app:methods-e6}. (a) Arm-vs-BF16 speedups within each round and batch.
Hot is the BF16/arm ratio of summed times for four independently measured Hot-bridge projections;
Replay directly times the full step. Both use CUDA events. The 72 identity matches cover single-weight
versus full-step replay, excluding the Hot bridge.
Engine/+Glue/$\Sigma$kernel use the first extracted rank-0 Kineto window with complete steps, and
TPOT and throughput use paired unprofiled fresh servers. Time ratios divide BF16 by the arm; throughput
divides the arm by BF16. $+\mathrm{Glue}=G_{\mathrm{BF16}}/(G_a+Q_a-Q_{\mathrm{BF16}})$, with $G$ the
median step GEMM time and $Q$ the median producer/quantization time. $\Sigma$kernel sums kernel durations
per complete step; $100(H/R-1)$ is Hot's excess over Replay. (b) Per-arm output-token-throughput change
$100(q_{\mathrm{profiled}}/q_{\mathrm{unprofiled}}-1)$ for paired fresh servers with the same workload and flags.
Here $q$ is output tokens/s: total output tokens divided by the vLLM-reported main 300-request ShareGPT benchmark duration,
which includes ramp-up and drain and is not a Kineto window.
Dashes mark round-1 $B{=}128$ NVFP4's failed profiled job (no window, not rerun); its unprofiled results
remain available. These three-round observations are descriptive and are not confidence intervals. Request-level
perturbations do not correct individual kernel times.}
\label{tab:e6rep}
\scriptsize
\setlength{\tabcolsep}{3pt}
\begin{tabular}{@{}r l r rr rrr rr r@{}}
\toprule
\multicolumn{11}{l}{(a) Speedups and Hot/Replay excess, by round} \\
 & & & \multicolumn{2}{c}{CUDA events} & \multicolumn{3}{c}{Kineto} & \multicolumn{2}{c}{Unprofiled requests} & \\
\cmidrule(lr){4-5}\cmidrule(lr){6-8}\cmidrule(lr){9-10}
$B$ & arm & round & Hot & Replay & Engine & +Glue & $\Sigma$kernel & TPOT & throughput & $H/R-1$ (\%) \\
\midrule
32 & FP8 & 1 & 1.866 & 1.626 & 1.701 & 1.365 & 1.209 & 1.137 & 1.142 & 14.8 \\
32 & FP8 & 2 & 1.866 & 1.627 & 1.703 & 1.374 & 1.235 & 1.183 & 1.170 & 14.6 \\
32 & FP8 & 3 & 1.866 & 1.627 & 1.724 & 1.397 & 1.242 & 1.159 & 1.166 & 14.7 \\
\addlinespace[2pt]
32 & NVFP4 & 1 & 3.174 & 2.301 & 2.216 & 1.776 & 1.503 & 1.313 & 1.307 & 38.0 \\
32 & NVFP4 & 2 & 3.174 & 2.315 & 2.216 & 1.778 & 1.487 & 1.322 & 1.318 & 37.1 \\
32 & NVFP4 & 3 & 3.174 & 2.314 & 2.220 & 1.781 & 1.525 & 1.328 & 1.319 & 37.2 \\
\addlinespace[2pt]
128 & FP8 & 1 & 1.831 & 1.719 & 1.784 & 1.493 & 1.178 & 1.243 & 1.225 & 6.5 \\
128 & FP8 & 2 & 1.826 & 1.732 & 1.771 & 1.482 & 1.240 & 1.184 & 1.170 & 5.4 \\
128 & FP8 & 3 & 1.825 & 1.739 & 1.787 & 1.501 & 1.254 & 1.224 & 1.214 & 4.9 \\
\addlinespace[2pt]
128 & NVFP4 & 1 & 3.038 & 2.485 & --- & --- & --- & 1.398 & 1.316 & 22.2 \\
128 & NVFP4 & 2 & 3.032 & 2.490 & 2.276 & 1.874 & 1.572 & 1.472 & 1.353 & 21.8 \\
128 & NVFP4 & 3 & 3.029 & 2.498 & 2.286 & 1.891 & 1.595 & 1.350 & 1.395 & 21.3 \\
\bottomrule
\end{tabular}
\par\smallskip
\begin{tabular}{@{}r l rrr@{}}
\toprule
\multicolumn{5}{l}{(b) Profiling changes output-token throughput (\%)} \\
$B$ & arm & round 1 & round 2 & round 3 \\
\midrule
32 & BF16 & -28.7 & -27.6 & -28.0 \\
32 & FP8 & -27.8 & -31.7 & -33.0 \\
32 & NVFP4 & -36.9 & -36.2 & -34.5 \\
128 & BF16 & -42.1 & -43.1 & -41.2 \\
128 & FP8 & -46.0 & -43.5 & -44.2 \\
128 & NVFP4 & --- & -54.1 & -53.2 \\
\bottomrule
\end{tabular}
\end{table*}

\subsection{Reuse-boundary sweep (E8): harness, baselines and gate}
\label{app:methods-e8}
\begin{table}[tbp]
\centering
\caption{Reuse-boundary sweep per series (\Cref{fig:e8reuse}; $M{=}32$). The upper block is \gpuname{B200} (GPU 3, L2
$126.5$\,MiB), and the lower block is the registered sm\_103 repeat on \gpuname{GB300} (GPU 1, L2 $129.25$\,MiB,
2070\,MHz). Hot = one
copy; ``leave'' = first working set with time ${>}5\%$ above hot; ``reach'' = first within $3\%$ of the plateau (\code{--}
= no hot plateau in the series); plateau = median over ${\geq}1.2\times$ L2. Cold columns are the two $n{=}1$ flush
baselines divided by hot. Last column: largest second-GPU deviation over the series (GPU\,5 on \gpuname{B200}, GPU\,2 on
\gpuname{GB300}). Kernel families are identical on both parts. On the 152-SM part cuBLASLt picks a different BF16
gate--up tile (150 vs 112 CTAs), and the NVFP4 persistent grid is 152 vs 148 CTAs.}
\label{tab:e8series}
\tiny
\setlength{\tabcolsep}{1.9pt}
\begin{tabular}{@{}l l r r r r r r r r r@{}}
\toprule
site & arm & MiB/copy & hot \textmu s & leave & reach & plateau \textmu s & plat./hot & fill/hot & read/hot & dev.\,\% \\
\midrule
o\_proj & NVFP4 & 9.0 & 3.77 & 72 & 108 & 4.78 & 1.27 & 1.94 & 1.63 & 4.9 \\
o\_proj & FP8 & 16.0 & 4.88 & 96 & 112 & 6.41 & 1.31 & 1.55 & 1.40 & 2.3 \\
o\_proj & BF16 & 32.0 & 9.10 & 128 & 96 & 9.64 & 1.06 & 1.25 & 1.14 & 5.3 \\
gate\_up & NVFP4 & 63.0 & 7.09 & 126 & 126 & 12.64 & 1.78 & 2.53 & 2.03 & 2.0 \\
gate\_up & FP8 & 112.0 & 20.89 & -- & 112 & 20.99 & 1.00 & 1.29 & 1.03 & 0.1 \\
gate\_up & BF16 & 224.0 & 36.28 & -- & 224 & 36.73 & 1.01 & 1.40 & 1.01 & 1.0 \\
down & NVFP4 & 31.5 & 8.80 & 95 & 126 & 10.81 & 1.23 & 1.64 & 1.38 & 3.8 \\
\midrule
\multicolumn{11}{@{}l}{\gpuname{GB300} node-11 (sm\_103 repeat; leave/reach in MiB against its own $129.25$\,MiB L2)} \\
o\_proj & NVFP4 & 9.0 & 3.55 & 72 & 108 & 4.50 & 1.27 & 1.86 & 1.62 & 0.3 \\
o\_proj & FP8 & 16.0 & 4.51 & 96 & 112 & 6.18 & 1.37 & 1.60 & 1.57 & 0.2 \\
o\_proj & BF16 & 32.0 & 8.36 & -- & 64 & 8.65 & 1.04 & 1.30 & 1.15 & 0.3 \\
gate\_up & NVFP4 & 63.0 & 6.47 & 126 & 126 & 12.20 & 1.89 & 2.63 & 2.10 & 0.3 \\
gate\_up & FP8 & 112.0 & 21.24 & -- & 112 & 21.31 & 1.00 & 1.25 & 1.03 & 0.1 \\
gate\_up & BF16 & 224.0 & 38.32 & -- & 224 & 38.29 & 1.00 & 1.28 & 1.00 & 0.1 \\
down & NVFP4 & 31.5 & 8.34 & 95 & 126 & 10.29 & 1.23 & 1.64 & 1.40 & 0.2 \\
\bottomrule
\end{tabular}
\end{table}

This subsection documents the harness, baselines and predeclared gate behind \Cref{fig:e8reuse}. \Cref{tab:e8series}
lists every series.

\emph{Harness.} A condition is a site, a precision, $M{=}32$, a copy count $n$ and a call order. We allocate $n$
independent weight tensors (different seeds; weights, block scales and the NVFP4 global scale as the engine stores
them), and one CUDA graph calls the engine's kernel once per copy in the stated order. The period is repeated so that
every graph holds ${\geq}96$ calls, because a one-call graph charges the per-replay launch overhead to the per-call
time ($6.1$ vs $3.8$\,\textmu s at $n{=}1$); that first run is kept and marked as superseded. Time per call is the
CUDA-event graph time over ${\geq}20$\,ms divided by the number of calls. We take five measurements and report the
median and min--max, and the headline conditions were repeated in a fresh process on a second GPU. The kernel name and
grid of every condition equal those of the E6 replay record, and the SM clock is $1965$\,MHz throughout. L2 is
$132{,}644{,}864$ bytes ($126.5$\,MiB, $132.6$\,MB; \codeb{cudaDeviceProp.l2CacheSize}), and every L2 fraction in this
sweep uses that value. The $x$-axis is the summed bytes of the $n$ copies' weights and scales. Activations
($M{\times}K$), outputs and scales are the same tensors for every $n$.
\emph{Copy counts.} o\_proj NVFP4 ($9.0$\,MiB per copy): $n{=}1$--$54$ in 13 steps; o\_proj FP8 ($16.0$): $1$--$30$;
o\_proj BF16 ($32.0$): $1$--$15$; gate--up NVFP4 ($63.0$): $1,2,3,4,8$; gate--up FP8 ($112.0$): $1,2,4$; gate--up
BF16 ($224.0$): $1,2$; down NVFP4 ($31.5$): $1$--$16$ plus $32$. \emph{Cold baselines (differential estimator).}
The cold baseline runs $n{=}1$ with a $512$\,MiB scratch tensor written (predeclared, \code{fill\_}) or read (added,
disclosed) between consecutive calls. The reported cold time is the difference of two graph timings,
$T(\text{call}+\text{flush}) - T(\text{flush only})$, so it inherits the noise of both and can sit below the plateau.
\emph{Direct post-flush timing control.}
We also tried to time the post-flush $M{=}32$ GEMM directly, with checks against a numerical reference and on launch
identity. A gate declared beforehand required the bracketed hot and cycled calls to agree within $\pm5\%$ with the
pipelined aggregate timings. Graph brackets made of CUDA events failed this gate in all seven cases, and two pilots
failed as well: eager CUDA events, and timer stamps with PDL disabled (\Cref{tab:directtiming}). An event pair cost
$3.6$--$3.9$\,\textmu s and a stamp pair about $1.9$\,\textmu s. The flush/cycled ratios measured with the same instrument
are descriptive only. Their denominator is a bracketed cycled call, not the uninstrumented pipelined plateau, so they
cannot validate a direct post-flush/plateau comparison. The installed Triton \code{do\_bench} (3.7.1) was launch-bound
at about $84$\,\textmu s on this stack at this size. The cold-baseline numbers here and in \Cref{sec:workingset}
therefore remain specific to the differential graph estimator. These failed timing controls do not affect the separate hot-to-replay comparison, which uses the same kernels and no profiler.
\begin{table*}[tbp]\centering\scriptsize
\caption{Direct post-flush timing attempts on B200 at a requested 1200\,MHz lock: graph method on node-10, eager pilots
on node-09. Every method fails the predeclared $\pm5\%$ bracket/aggregate gate. The fill and read columns divide
equally bracketed post-flush and cycled calls and are descriptive only; they are not direct/plateau ratios.
Eager-event cells are quotients of separately folded ratios; timer-stamp matched cells are left blank.}
\label{tab:directtiming}
\begin{tabular}{lccccc}
\toprule
method & hot: bracket/aggr. & cycle: bracket/aggr. & fill/cycled bracket & read/cycled bracket & gate $\pm5\%$ \\
\midrule
graph, CUDA events (7 cases, 3 runs) & 1.12--2.25 & 1.13--2.14 & 1.06--1.23 & 0.99--1.04 & fails \\
eager, CUDA events (1-case pilot) & 2.22 & 1.96 & 1.12 & 0.98 & fails \\
eager, timer stamp, PDL off (1-case pilot) & 1.24 & 1.21 & -- & -- & fails \\
\bottomrule
\end{tabular}
\end{table*}

The estimator serves two comparisons. In this sweep the cold baseline is compared with the replay plateau (the gate
below). The companion serving study compares the same estimator, as its read- and write-flush cold baselines, with
engine kernel time in a frozen validation. \emph{Order-vs-capacity.} At ${\approx}0.8\times$ and ${\approx}2\times$ L2
(gate--up: $1.0\times$/$2.0\times$, since $0.8\times$ is not an integer copy count) we run cycle order, paired order
(each copy used twice consecutively, prediction $(\text{hot}+\text{cycle})/2$), and one copy with $(n{-}1)W$ bytes of
unrelated read traffic between calls. The last control is compared by profiler kernel duration, because the
interleaved graph charges an extra inter-kernel gap to the direct time (both timing measurements are retained). \emph{Counters.} We run
\code{ncu} 2025.4.1.0 on the projection kernel only, with application replay, \code{--cache-control none} and
graph-node profiling. It collects L2 read sectors, texture-path lookup hits and misses, and DRAM bytes read. Kernel
durations under \code{ncu} are $2$--$3\times$ the direct ones and are not compared. \emph{Gate (declared before the
run).} Stop if, at every working set ${\geq}1.2\times$ L2, the profiler-free cycled-graph time per call is within $\pm5\%$ of the cold
baseline and the cold baseline orders the precisions as measured. The outcome was $0$ of 19 conditions within
$\pm5\%$ of the write flush and $4$ of 19 of the read flush, with the ordering wrong for both.
\emph{Deviations} (four, all disclosed when they occurred): graph length ${\geq}96$ calls; gate--up control at
$1.0\times$/$2.0\times$ L2; the read-flush baseline added; counters collected on a third GPU after a failed first
attempt. \emph{sm\_103 repeat.} The same unit ran unchanged on \gpuname{GB300} node-11 (GPU 1, repeat on GPU 2; SM
clock $2070$\,MHz). Its L2 of $135{,}528{,}448$ bytes $= 129.25$\,MiB was read from the device before the run and
used for every L2 fraction on that part. The repeat covers the main sweep, both flush baselines and the order
controls; counters were not collected on this part. Its analysis uses the same script with the part's path, L2 and GPU
labels as overrides. Raw data are in \codeb{raw/e8\_reuse\_boundary/} under the B200 node-06 and GB300 node-11
reproduction trees, with a README holding the predeclared table, the aggregated summary in Markdown and JSON, and the
figure data CSV.

\begin{table*}[tbp]
\centering
\caption{Per-site GEMM kernel time (\textmu s per layer, medians) behind \Cref{fig:e6gap}: \gpuname{Llama-3.1-8B} TP1 on
\gpuname{B200}, decode steps at padded $M{=}B$. \emph{single} $=$ one weight reused (the bridge condition),
\emph{cycle32} $=$
that site's 32 layer weights in turn, \emph{marginal} $=$ leave-one-site-out timing difference of the isolated step-order
replay (all 128 projections; a marginal estimate, not a directly timed kernel), \emph{engine} $=$ the kernel inside the
serving
engine (Kineto). The \emph{full step (direct)} rows give the directly timed whole-step replay per layer, which is the
estimator behind \Cref{fig:e6gap}(b); the marginals sum to $0.99$--$1.03\times$ it. W $=$ the site's weight tensor in MB
(payload; NVFP4 includes
block scales) against a $126.5$\,MiB L2. \gpuname{GB200} $=$ the engine/single ratio measured on a GB200 ($129.25$\,MiB
L2). Retained kernel-name prefixes and grids agree across the historical engine/replay records. Complete Hot bridge
identity was not exported in this record; \Cref{app:added} verifies it in a paired re-run (\Cref{tab:r9paired}). On the
152-SM GB200, cuBLASLt picks different BF16 tiles (durations within $3\%$). Five replay repetitions per number and one
profiled rep per cell. The bridge re-run on the serving stack agrees with its
record within $1$--$5\%$.}
\label{tab:e6sites}
\footnotesize
\setlength{\tabcolsep}{3.2pt}
\begin{tabular}{@{}l l r r r r r r r r r r@{}}
\toprule
 & & & \multicolumn{6}{c}{$B{=}32$} & \multicolumn{3}{c}{$B{=}128$} \\
\cmidrule(lr){4-9}\cmidrule(lr){10-12}
Arm & Site & W (MB) & single & cycle32 & marginal & engine & eng./single & GB200 & single & marginal & engine \\
\midrule
BF16 & qkv & 50 & 6.8 & 10.2 & 10.2 & 10.8 & 1.58 & 1.52 & 8.1 & 12.1 & 11.9 \\
 & o\_proj & 34 & 9.2 & 9.7 & 9.5 & 10.5 & 1.14 & 1.11 & 6.7 & 9.3 & 9.8 \\
 & gate\_up & 235 & 38.8 & 38.9 & 38.3 & 39.2 & 1.01 & 0.99 & 49.6 & 49.6 & 45.4 \\
 & down & 117 & 21.4 & 21.5 & 21.5 & 23.4 & 1.09 & 1.11 & 27.1 & 27.9 & 28.6 \\
FP8 & qkv & 25 & 5.2 & 7.3 & 7.2 & 7.3 & 1.40 & 1.51 & 5.8 & 8.6 & 8.1 \\
 & o\_proj & 17 & 5.0 & 6.5 & 6.5 & 6.5 & 1.31 & 1.38 & 5.7 & 7.5 & 7.2 \\
 & gate\_up & 117 & 21.1 & 21.2 & 21.3 & 20.8 & 0.98 & 0.99 & 25.5 & 26.7 & 22.7 \\
 & down & 59 & 9.4 & 14.2 & 14.3 & 14.3 & 1.52 & 1.56 & 11.8 & 16.4 & 16.1 \\
NVFP4 & qkv & 14 & 3.9 & 5.3 & 5.6 & 6.1 & 1.57 & 1.54 & 4.7 & 5.8 & 6.6 \\
 & o\_proj & 9 & 3.9 & 4.8 & 4.9 & 5.8 & 1.49 & 1.48 & 4.4 & 5.6 & 6.3 \\
 & gate\_up & 66 & 7.1 & 12.8 & 14.0 & 14.0 & 1.95 & 1.96 & 10.9 & 16.7 & 16.2 \\
 & down & 33 & 8.9 & 10.9 & 11.5 & 11.8 & 1.32 & 1.35 & 10.0 & 12.6 & 13.2 \\
\midrule
BF16 & full step (direct) & & & & 80.3 & & & & & 98.3 & \\
FP8 & full step (direct) & & & & 49.4 & & & & & 57.5 & \\
NVFP4 & full step (direct) & & & & 34.9 & & & & & 39.6 & \\
\bottomrule
\end{tabular}
\end{table*}

\subsection{X4: shared vs.\ per-SM working set (pure-read control)}
\label{app:x4}
One persistent CTA of 512 threads per SM (unit \codeb{microarch/l2\_ws\_sweep/}, protocol \codeb{planning/X4-PROTOCOL.md}
v1.1) reads a working set of $W$ bytes split into 148 equal slices, for 20 iterations per launch. Each thread keeps eight
independent 16-byte \codeb{ld.global.cg} loads in flight. The resident case is L2-bandwidth-bound (${\sim}10$\,TB/s at
the 1200\,MHz lock). In the \emph{fixed} mapping CTA $b$ reads slice $b$ every iteration; in the \emph{rotating} mapping
it reads slice $(b+\mathrm{iter}) \bmod 148$. Bytes per iteration are identical, and only the SM$\to$line mapping
differs. The working set $W$ spans 0.125--4$\times$ the nominal 126.5\,MiB L2 at 13 points. Both modes are interleaved
ABBA at each point, over five fresh-process rounds on two GPUs, with the best of five launches per process and the SM
clock locked at 1200\,MHz. \Cref{tab:x4} gives the medians. The onset rule takes the first footprint above $0.5\times$
whose median is more than $5\%$ below the $0.5\times$ value.
\begin{table*}[tbp]\centering\footnotesize
\caption{X4: effective read bandwidth (GB/s, median of the two GPUs' round medians) of the fixed and rotating SM$\to$slice
mappings vs.\ working set, 20 steps per launch. Both mappings leave L2 residency at $0.8$--$0.9\times$ the nominal L2, not at
$0.5\times$; the onset order differs between the two GPUs. With one step per SM the rotating mapping leaves at $0.7\times$ (\Cref{app:x4full}).}
\label{tab:x4}
\begin{tabular}{@{}rrrrl@{}}
\toprule
working set / L2 & fixed (GB/s) & rotating (GB/s) & rotating/fixed & GPUs (disjoint) \\
\midrule
0.125 & 5064 & 4886 & 0.965 & 2 (2) \\
0.250 & 8135 & 7734 & 0.951 & 2 (2) \\
0.375 & 9843 & 9530 & 0.968 & 2 (2) \\
0.500 & 9087 & 8845 & 0.973 & 2 (2) \\
0.600 & 10523 & 10143 & 0.964 & 2 (2) \\
0.700 & 10170 & 9195 & 0.904 & 2 (2) \\
0.800 & 8867 & 8441 & 0.952 & 2 (2) \\
0.900 & 7747 & 8305 & 1.072 & 2 (2) \\
1.000 & 5542 & 7210 & 1.301 & 2 (2) \\
1.200 & 5906 & 6123 & 1.037 & 2 (2) \\
1.500 & 5862 & 5810 & 0.991 & 2 (0) \\
2.000 & 6031 & 6016 & 0.997 & 2 (0) \\
4.000 & 6073 & 6061 & 0.998 & 2 (0) \\
\bottomrule
\end{tabular}

\end{table*}
\paragraph{GB300 (sm\_103) repeat.}
The same unit was rebuilt for sm\_103a and run on two \gpuname{GB300} GPUs (bundle \codeb{reproduction/GB300/node-13/}). The run
used 152 slices, one per SM, and fractions of that part's own 129.25\,MiB L2 (\codeb{L2=135528448}). Protocol, lock
(1200\,MHz) and rounds were unchanged (\Cref{tab:x4gb300}). The curve has the shape seen on \gpuname{B200}. Fixed and
rotating agree within $3$--$7\%$ while the set is resident and peak at $0.6\times$ (${\sim}14.7$\,TB/s, against
${\sim}10.5$ on \gpuname{B200} at the same lock). The rotating mapping pulls ahead across the boundary
($1.12$/$1.34$/$1.09\times$ at $0.9$/$1.0$/$1.2\times$; \gpuname{B200} $1.07$/$1.30$/$1.04$), and the two agree within
$1\%$ from $1.5\times$ on. By the onset rule the fixed mapping leaves residency at $0.9\times$ on both GPUs and the
rotating mapping at $1.0\times$ (GPU~0) and $0.8\times$ (GPU~1). With 20 steps per launch, neither mapping shows an
onset at $0.5\times$ on either part. With one step per SM, so that every SM reads every line, the rotating mapping
loses $23$--$33\%$ of its bandwidth at $0.6$--$0.8\times$ L2 (\Cref{app:x4full}).
\begin{table*}[tbp]\centering\footnotesize
\caption{X4 on \gpuname{GB300} (sm\_103a, node-13, 152 slices, fractions of the 129.25\,MiB L2, 1200\,MHz): columns as
\Cref{tab:x4}.}
\label{tab:x4gb300}
\begin{tabular}{@{}rrrrl@{}}
\toprule
working set / L2 & fixed (GB/s) & rotating (GB/s) & rotating/fixed & GPUs (disjoint) \\
\midrule
0.125 & 6105 & 5702 & 0.934 & 2 (2) \\
0.250 & 10186 & 9696 & 0.952 & 2 (2) \\
0.375 & 13766 & 13049 & 0.948 & 2 (2) \\
0.500 & 11973 & 11598 & 0.969 & 2 (2) \\
0.600 & 14678 & 14239 & 0.970 & 2 (2) \\
0.700 & 14000 & 13050 & 0.932 & 2 (2) \\
0.800 & 12024 & 11173 & 0.929 & 2 (1) \\
0.900 & 9621 & 10807 & 1.123 & 2 (2) \\
1.000 & 6674 & 8942 & 1.340 & 2 (2) \\
1.200 & 6998 & 7599 & 1.086 & 2 (2) \\
1.500 & 7034 & 7023 & 0.998 & 2 (0) \\
2.000 & 7151 & 7175 & 1.003 & 2 (0) \\
4.000 & 7211 & 7260 & 1.007 & 2 (2) \\
\bottomrule
\end{tabular}

\end{table*}

\subsection{X3: 70B TP4-shard per-site residency contrast}
\label{app:x3}
The E6 GEMM-replay script (\codeb{bench\_working\_set.py} \code{--family 70b-tp4} under \codeb{apps/features/e6\_gemm\_gap/})
runs the per-GPU shard shapes that vLLM launches for Llama-3.1-70B at TP4: qkv $2560{\times}8192$, o\_proj
$8192{\times}2048$, gate--up $14336{\times}8192$ and down $8192{\times}7168$, over 80 layers. It uses $M{=}32$ and BF16 /
FP8 / NVFP4 with the engine's kernels (cuBLASLt \code{nvjet}, vLLM CUTLASS \code{scaled\_mm}, FlashInfer
\code{mm\_fp4}), and records names and grids per condition. The conditions are \emph{single} (one weight reused),
\emph{cycle} (the 80 layers of that site) and \emph{step} (80 layers $\times$ 4 sites in engine order, with per-site time
from the profiler capture). We ran five fresh-process rounds on one B200 at the platform-default clock and use rounds
3--5. A concurrent job shared the GPU during the second half of round~1 and the start of round~2 and left it
clock-locked (\codeb{COTENANT\_NOTE.md} in the bundle). \Cref{tab:x3} gives medians; the step/single time ratio $d_{\rm step}$ varies by at most $0.5\%$ between rounds. The registered prediction (protocol \codeb{X3-PROTOCOL.md}) was NVFP4 qkv/o\_proj/down
$d_{\rm step} > 1.15$ and BF16 gate--up $\approx 1.0$. The first was met (1.32/1.67/1.67); the second came out at
1.058, just outside the $\pm3\%$ band.
\begin{table*}[tbp]\centering\footnotesize
\caption{X3: Llama-3.1-70B TP4 shard, $M{=}32$, B200: per-site time (\si{\micro\second}) under single-weight, per-site cycle and
whole-step working sets, and the slowdowns $d = t/t_{\rm single}$. Layer rows give the four-site sum and the speedup vs BF16 under
the hot and step conditions.}
\label{tab:x3}
\begin{tabular}{@{}llrrrrrr@{}}
\toprule
prec.\ & site & weight (MB, $\times$L2) & single (\si{\micro\second}) & cycle & step & $d_{\rm cycle}$ & $d_{\rm step}$ \\
\midrule
bf16 & qkv & 42 (0.32) & 7.58 & 10.50 & 14.50 & 1.385 & 1.913 \\
bf16 & o\_proj & 34 (0.25) & 4.19 & 6.88 & 8.38 & 1.641 & 2.001 \\
bf16 & gate--up & 235 (1.77) & 39.09 & 38.74 & 41.34 & 0.991 & 1.058 \\
bf16 & down & 117 (0.89) & 19.08 & 19.11 & 21.06 & 1.002 & 1.103 \\
fp8 & qkv & 21 (0.16) & 6.66 & 8.84 & 9.18 & 1.327 & 1.378 \\
fp8 & o\_proj & 17 (0.13) & 4.71 & 6.26 & 6.50 & 1.328 & 1.378 \\
fp8 & gate--up & 117 (0.89) & 22.61 & 21.88 & 21.86 & 0.968 & 0.967 \\
fp8 & down & 59 (0.44) & 7.58 & 11.63 & 12.29 & 1.536 & 1.622 \\
nvfp4 & qkv & 10 (0.08) & 5.94 & 6.85 & 7.84 & 1.154 & 1.320 \\
nvfp4 & o\_proj & 8 (0.06) & 2.97 & 3.98 & 4.96 & 1.341 & 1.671 \\
nvfp4 & gate--up & 59 (0.44) & 7.00 & 11.75 & 13.15 & 1.678 & 1.879 \\
nvfp4 & down & 29 (0.22) & 5.43 & 7.92 & 9.06 & 1.459 & 1.668 \\
fp8 & layer (4 sites) & -- & 41.6 & 48.6 & 49.8 & \multicolumn{2}{l}{speedup vs BF16: 1.683$\times$ hot $\to$ 1.712$\times$ step} \\
nvfp4 & layer (4 sites) & -- & 21.3 & 30.5 & 35.0 & \multicolumn{2}{l}{speedup vs BF16: 3.278$\times$ hot $\to$ 2.436$\times$ step} \\
\bottomrule
\end{tabular}

\end{table*}

\section{The Epilogue Experiment (X2): Correctness, Resources and Full Results}
\label{app:x2}
The experiment of \Cref{sec:x2} follows a protocol fixed before the runs (\codeb{planning/X2-PROTOCOL.md} v1.2 in the
artifact). This section records what the protocol required us to record. The protocol named five possible
outcomes: (i) staged and direct differ and a wider \tmem{} load shortens kernel time in both arms, as the \tmem{} model
would predict; (ii) staged and direct differ and the load width has no observable effect; (iii) no clear difference in
any factor; (iv) results complete but no mechanism resolved; (v) the experiment not completed in time. Outcome (ii)
occurred. Changing the store design changes time, while wider loads give no observed benefit in these configurations. The experiment does not isolate a TMEM bandwidth limit, because changing the tile also changes registers, shared memory and pipeline stages.
The list records the outcomes the protocol anticipated, and the outcome it expected was a benefit from wider loads.
The long-$K$ null we observed is one of the listed outcomes but was not the predicted one, and the list is separate
from the later frozen short-$K$ test below.

\paragraph{Harness.}
Every binary is one CUTLASS~4.8 sm\_100a \codeb{GemmUniversal} kernel with a fixed mainloop and one of three epilogue
collectives, compiled once per (epilogue schedule, epilogue tile) pair:
\begin{itemize}\setlength{\itemsep}{0pt}\raggedright
\item mainloop \codeb{KernelTmaWarpSpecialized1SmSm100}; MMA tile $128{\times}256{\times}128$, cluster
  $1{\times}1{\times}1$; FP8 e4m3 A/B, FP32 accumulate, BF16 row-major D, no C source;
\item epilogue schedule: direct store \codeb{NoSmemWarpSpecialized1Sm}; staged store \codeb{TmaWarpSpecialized1Sm};
  CUTLASS default \codeb{EpilogueScheduleAuto} with \codeb{EpilogueTileAuto}, which resolves to the staged collective
  at $N{=}32$ with identical resources;
\item epilogue tile: explicit \codeb{EpilogueTile=Shape<\_128,\_N>} for $N\in\{32,64,128,256\}$.
\end{itemize}
\Cref{tab:x2resources} lists what each binary consumes. The \code{tcgen05.ld} variant is read from
\code{cuobjdump -sass}: \codeb{LDTM.x32/.x64/.x128} at $N{=}32/64/128$ (8/4/2 per kernel) and two \code{.x128} at
$N{=}256$ (CUTLASS's repeater caps the variant at \code{.x128}). The direct arm stores with 34 \code{STG} per kernel
and the staged arm with 4--8 \code{UTMASTG}.

\begin{table*}[tbp]\centering\footnotesize
\caption{X2 binaries (all arms: FP8 1-SM, \code{\_bf16}, \code{\_2sm}, \code{\_nvfp4}): registers per thread, spills, mainloop stages,
shared memory, store instructions and the emitted \code{LDTM} variants. In the FP8 1-SM arm, the staged epilogue at $N{\geq}128$ loses
one mainloop stage to the epilogue smem carveout, while the direct arm's stages and smem stay flat across $N$. The NVFP4 arm's
$128{\times}128$ tile emits half as many \code{LDTM} per tile.}
\label{tab:x2resources}
\begin{tabular}{@{}llrrrrrrl@{}}
\toprule
binary & arm & epi.\ tile & regs & spills & mainloop stages & smem (B) & \code{STG} & \code{LDTM} variants \\
\midrule
\code{x2\_auto\_n0} & auto & 128x32 & 77 & 0 & 4 & 214016 & 2 & \code{LDTM.x32:8} \\
\code{x2\_auto\_n0\_2sm} & auto & 128x32 & 76 & 0 & 6 & 214016 & 2 & \code{LDTM.x32:8} \\
\code{x2\_auto\_n0\_bf16} & auto & 128x32 & 77 & 0 & 4 & 214016 & 2 & \code{LDTM.x32:8} \\
\code{x2\_auto\_n0\_nvfp4} & auto & 128x32 & 77 & 0 & 5 & 201728 & 2 & \code{LDTM.x32:4} \\
\code{x2\_direct\_n0} & direct & 128x64 & 113 & 0 & 4 & 196992 & 34 & \code{LDTM.x64:4} \\
\code{x2\_direct\_n0\_2sm} & direct & 128x64 & 111 & 0 & 7 & 229888 & 34 & \code{LDTM.x64:4} \\
\code{x2\_direct\_n0\_bf16} & direct & 128x64 & 113 & 0 & 4 & 196992 & 34 & \code{LDTM.x64:4} \\
\code{x2\_direct\_n0\_nvfp4} & direct & 128x64 & 121 & 0 & 6 & 221696 & 18 & \code{LDTM.x64:2} \\
\code{x2\_direct\_n32} & direct & 128x32 & 78 & 0 & 4 & 196992 & 34 & \code{LDTM.x32:8} \\
\code{x2\_direct\_n32\_2sm} & direct & 128x32 & 76 & 0 & 7 & 229888 & 34 & \code{LDTM.x32:8} \\
\code{x2\_direct\_n32\_bf16} & direct & 128x32 & 78 & 0 & 4 & 196992 & 34 & \code{LDTM.x32:8} \\
\code{x2\_direct\_n32\_nvfp4} & direct & 128x32 & 82 & 0 & 6 & 221696 & 18 & \code{LDTM.x32:4} \\
\code{x2\_direct\_n64} & direct & 128x64 & 113 & 0 & 4 & 196992 & 34 & \code{LDTM.x64:4} \\
\code{x2\_direct\_n64\_2sm} & direct & 128x64 & 111 & 0 & 7 & 229888 & 34 & \code{LDTM.x64:4} \\
\code{x2\_direct\_n64\_bf16} & direct & 128x64 & 113 & 0 & 4 & 196992 & 34 & \code{LDTM.x64:4} \\
\code{x2\_direct\_n64\_nvfp4} & direct & 128x64 & 121 & 0 & 6 & 221696 & 18 & \code{LDTM.x64:2} \\
\code{x2\_direct\_n128} & direct & 128x128 & 174 & 0 & 4 & 196992 & 34 & \code{LDTM.x128:2} \\
\code{x2\_direct\_n128\_2sm} & direct & 128x128 & 172 & 0 & 7 & 229888 & 34 & \code{LDTM.x128:2} \\
\code{x2\_direct\_n128\_bf16} & direct & 128x128 & 174 & 0 & 4 & 196992 & 34 & \code{LDTM.x128:2} \\
\code{x2\_direct\_n128\_nvfp4} & direct & 128x128 & 176 & 0 & 6 & 221696 & 18 & \code{LDTM.x128:1} \\
\code{x2\_direct\_n256} & direct & 128x256 & 228 & 0 & 4 & 196992 & 34 & \code{LDTM.x128:2} \\
\code{x2\_direct\_n256\_2sm} & direct & 128x256 & 228 & 0 & 7 & 229888 & 34 & \code{LDTM.x128:2} \\
\code{x2\_direct\_n256\_bf16} & direct & 128x256 & 228 & 0 & 4 & 196992 & 34 & \code{LDTM.x128:2} \\
\code{x2\_staged\_n0} & staged & 128x32 & 77 & 0 & 4 & 214016 & 2 & \code{LDTM.x32:8} \\
\code{x2\_staged\_n0\_2sm} & staged & 128x32 & 76 & 0 & 6 & 214016 & 2 & \code{LDTM.x32:8} \\
\code{x2\_staged\_n0\_bf16} & staged & 128x32 & 77 & 0 & 4 & 214016 & 2 & \code{LDTM.x32:8} \\
\code{x2\_staged\_n0\_nvfp4} & staged & 128x32 & 77 & 0 & 5 & 201728 & 2 & \code{LDTM.x32:4} \\
\code{x2\_staged\_n32} & staged & 128x32 & 77 & 0 & 4 & 214016 & 2 & \code{LDTM.x32:8} \\
\code{x2\_staged\_n32\_2sm} & staged & 128x32 & 76 & 0 & 6 & 214016 & 2 & \code{LDTM.x32:8} \\
\code{x2\_staged\_n32\_bf16} & staged & 128x32 & 77 & 0 & 4 & 214016 & 2 & \code{LDTM.x32:8} \\
\code{x2\_staged\_n32\_nvfp4} & staged & 128x32 & 77 & 0 & 5 & 201728 & 2 & \code{LDTM.x32:4} \\
\code{x2\_staged\_n64} & staged & 128x64 & 125 & 0 & 4 & 231424 & 2 & \code{LDTM.x64:4} \\
\code{x2\_staged\_n64\_2sm} & staged & 128x64 & 123 & 0 & 6 & 231424 & 2 & \code{LDTM.x64:4} \\
\code{x2\_staged\_n64\_bf16} & staged & 128x64 & 125 & 0 & 4 & 231424 & 2 & \code{LDTM.x64:4} \\
\code{x2\_staged\_n64\_nvfp4} & staged & 128x64 & 121 & 0 & 5 & 219136 & 2 & \code{LDTM.x64:2} \\
\code{x2\_staged\_n128} & staged & 128x128 & 194 & 0 & 3 & 215040 & 2 & \code{LDTM.x128:2} \\
\code{x2\_staged\_n128\_2sm} & staged & 128x128 & 194 & 0 & 5 & 231424 & 2 & \code{LDTM.x128:2} \\
\code{x2\_staged\_n128\_bf16} & staged & 128x128 & 194 & 0 & 3 & 215040 & 2 & \code{LDTM.x128:2} \\
\code{x2\_staged\_n128\_nvfp4} & staged & 128x128 & 191 & 0 & 5 & 219136 & 2 & \code{LDTM.x128:1} \\
\code{x2\_staged\_n256} & staged & 128x256 & 228 & 0 & 3 & 215040 & 2 & \code{LDTM.x128:2} \\
\code{x2\_staged\_n256\_2sm} & staged & 128x256 & 225 & 0 & 5 & 231424 & 2 & \code{LDTM.x128:2} \\
\code{x2\_staged\_n256\_bf16} & staged & 128x256 & 228 & 0 & 3 & 215040 & 2 & \code{LDTM.x128:2} \\
\bottomrule
\end{tabular}

\end{table*}

\paragraph{Correctness.}
Every binary is verified on every (shape, $M$) cell against a naive FP32 device reference. With random FP8 inputs in
$[-2,2]$, the tolerance is 2 bf16 ulp of the reference plus $10^{-2}$ absolute. With exactly representable inputs (values
in $\{-1.5,\dots,1.5\}$ step 0.5, so every partial sum is exact in FP32), the maximum error is 0.5 bf16 ulp, i.e.\ pure
output rounding of the reference. Verification runs in round~1 of every cell, and no cell failed.

\paragraph{Clock discipline.}
The repository standard is a 1400\,MHz lock. At 1400, 1350 and 1300\,MHz, the FP8 gate--up prefill GEMM raised the
software power-cap event (NVML reason \code{0x4}), and the sampled SM clock fell to 1150--1290\,MHz, more on the
faster (staged) arm. The matrix therefore runs at 1200\,MHz. Each JSON records the SM clock, power and event
reasons, sampled once per timed group. A run whose minimum sampled clock is below 99\,\% of its median is excluded;
a run whose reason flag rose while the clock held is kept and counted. At 1200\,MHz, the gate--up prefill cell with a
fresh destination on GPU~0 still sagged on the staged $N{\leq}64$ arms (38 runs excluded). We therefore repeated that
cell at 1100 and 1000\,MHz (\Cref{tab:x2lock1100,tab:x2lock1000}). The main-paper table retains the under-replicated
1200\,MHz cell with a dagger; the text uses the 1100\,MHz repeats for this contrast.

\paragraph{Full results.}
\Cref{tab:x2full} lists every cell $\times$ arm $\times$ width of the 1200\,MHz matrix (six fresh-process rounds,
ABBA/BAAB arm order, seeded width shuffle, 10 groups $\times$ 50 launches per run). Raw JSON, \code{dmon} traces and
the runner snapshot are in the artifact (\codeb{raw/x2\_epilogue\_full\_gemm/} in the B200 node-06 bundle).

\begin{table}[tbp]\centering\scriptsize
\caption{X2 full results at 1200\,MHz, gate--up cells. Each group row names the cell (shape, $M$, destination reuse) and the GPU it
ran on. Rows give the median and min--max of round medians (\si{\micro\second}), the rounds retained after the clock rule and the
verification status; cuBLASLt rows are the FP8 library reference and are not verified against ours. Rows whose
filename slot was the CUTLASS-default reference ran the identical staged-$N{=}32$ build (raw bundle README).}
\label{tab:x2full}
\begin{tabular}{@{}lrrrl@{}}
\toprule
arm / $N$ & rounds & median (\si{\micro\second}) & min--max & verify \\
\midrule
\multicolumn{5}{@{}l}{\emph{gateup $M{=}32$ D-fresh (2)}} \\
cublaslt / auto & 6 & 24.26 & 24.24--24.27 & n/a \\
direct / auto & 6 & 30.83 & 30.83--30.84 & PASS \\
direct / 32 & 6 & 30.84 & 30.83--30.86 & PASS \\
direct / 64 & 6 & 30.83 & 30.82--30.85 & PASS \\
direct / 128 & 6 & 30.84 & 30.83--30.85 & PASS \\
direct / 256 & 6 & 30.85 & 30.83--30.85 & PASS \\
staged / auto & 6 & 31.02 & 31.00--31.05 & PASS \\
staged / 32 & 6 & 31.02 & 31.00--31.04 & PASS \\
staged / 64 & 6 & 30.85 & 30.85--30.87 & PASS \\
staged / 128 & 6 & 33.21 & 33.18--33.23 & PASS \\
staged / 256 & 6 & 33.59 & 33.53--33.68 & PASS \\
\midrule
\multicolumn{5}{@{}l}{\emph{gateup $M{=}32$ D-reused (3)}} \\
cublaslt / auto & 6 & 23.49 & 23.44--23.55 & n/a \\
direct / auto & 6 & 30.83 & 30.82--30.84 & PASS \\
direct / 32 & 6 & 30.84 & 30.82--30.84 & PASS \\
direct / 64 & 6 & 30.84 & 30.82--30.85 & PASS \\
direct / 128 & 6 & 30.83 & 30.83--30.84 & PASS \\
direct / 256 & 6 & 30.84 & 30.83--30.86 & PASS \\
staged / auto & 6 & 30.90 & 30.88--30.93 & PASS \\
staged / 32 & 6 & 30.91 & 30.89--30.92 & PASS \\
staged / 64 & 6 & 30.84 & 30.83--30.86 & PASS \\
staged / 128 & 6 & 33.23 & 33.22--33.27 & PASS \\
staged / 256 & 6 & 33.64 & 33.54--33.71 & PASS \\
\midrule
\multicolumn{5}{@{}l}{\emph{gateup $M{=}8192$ D-fresh (0)}} \\
cublaslt / auto & 6 & 745.25 & 741.57--749.19 & n/a \\
direct / auto & 6 & 882.80 & 882.35--883.03 & PASS \\
direct / 32 & 6 & 882.78 & 882.03--882.99 & PASS \\
direct / 64 & 6 & 882.68 & 882.56--882.88 & PASS \\
direct / 128 & 6 & 883.36 & 882.98--883.51 & PASS \\
direct / 256 & 6 & 912.70 & 912.17--913.40 & PASS \\
staged / 32 & 1 & 806.87 & 806.87--806.87 & PASS \\
staged / 128 & 6 & 935.08 & 934.00--935.54 & PASS \\
staged / 256 & 6 & 936.46 & 936.10--936.86 & PASS \\
\midrule
\multicolumn{5}{@{}l}{\emph{gateup $M{=}8192$ D-reused (1)}} \\
cublaslt / auto & 6 & 716.04 & 708.81--716.99 & n/a \\
direct / auto & 6 & 876.10 & 875.88--876.77 & PASS \\
direct / 32 & 6 & 876.55 & 876.24--876.96 & PASS \\
direct / 64 & 6 & 876.18 & 875.52--876.33 & PASS \\
direct / 128 & 6 & 876.03 & 875.55--876.90 & PASS \\
direct / 256 & 6 & 912.55 & 912.36--912.96 & PASS \\
staged / auto & 6 & 778.62 & 778.23--780.02 & PASS \\
staged / 32 & 6 & 779.25 & 778.23--780.80 & PASS \\
staged / 64 & 6 & 789.99 & 789.86--790.30 & PASS \\
staged / 128 & 6 & 928.85 & 927.98--929.63 & PASS \\
staged / 256 & 6 & 930.34 & 930.27--930.44 & PASS \\
\bottomrule
\end{tabular}

\end{table}
\begin{table}[tbp]\centering\scriptsize
\caption{X2 full results at 1200\,MHz, o\_proj cells (as \Cref{tab:x2full}).}
\label{tab:x2fullb}
\begin{tabular}{@{}lrrrl@{}}
\toprule
arm / $N$ & rounds & median (\si{\micro\second}) & min--max & verify \\
\midrule
\multicolumn{5}{@{}l}{\emph{oproj $M{=}32$ D-fresh (6)}} \\
cublaslt / auto & 6 & 6.71 & 6.50--6.95 & n/a \\
direct / auto & 6 & 22.64 & 22.62--22.64 & PASS \\
direct / 32 & 6 & 22.64 & 22.63--22.65 & PASS \\
direct / 64 & 6 & 22.63 & 22.62--22.64 & PASS \\
direct / 128 & 6 & 22.64 & 22.63--22.65 & PASS \\
direct / 256 & 6 & 22.65 & 22.64--22.65 & PASS \\
staged / auto & 6 & 22.68 & 22.66--22.68 & PASS \\
staged / 32 & 6 & 22.67 & 22.67--22.70 & PASS \\
staged / 64 & 6 & 22.66 & 22.66--22.67 & PASS \\
staged / 128 & 6 & 22.66 & 22.66--22.67 & PASS \\
staged / 256 & 6 & 22.67 & 22.66--22.68 & PASS \\
\midrule
\multicolumn{5}{@{}l}{\emph{oproj $M{=}32$ D-reused (7)}} \\
cublaslt / auto & 6 & 7.15 & 6.97--7.32 & n/a \\
direct / auto & 6 & 22.66 & 22.65--22.66 & PASS \\
direct / 32 & 6 & 22.66 & 22.66--22.67 & PASS \\
direct / 64 & 6 & 22.66 & 22.65--22.66 & PASS \\
direct / 128 & 6 & 22.67 & 22.66--22.69 & PASS \\
direct / 256 & 6 & 22.66 & 22.66--22.68 & PASS \\
staged / auto & 6 & 22.69 & 22.68--22.70 & PASS \\
staged / 32 & 6 & 22.69 & 22.68--22.70 & PASS \\
staged / 64 & 6 & 22.67 & 22.66--22.69 & PASS \\
staged / 128 & 6 & 22.67 & 22.66--22.68 & PASS \\
staged / 256 & 6 & 22.68 & 22.67--22.70 & PASS \\
\midrule
\multicolumn{5}{@{}l}{\emph{oproj $M{=}8192$ D-fresh (4)}} \\
cublaslt / auto & 6 & 103.87 & 103.85--103.92 & n/a \\
direct / auto & 6 & 135.43 & 135.33--135.52 & PASS \\
direct / 32 & 6 & 135.31 & 135.22--135.39 & PASS \\
direct / 64 & 6 & 135.41 & 135.36--135.48 & PASS \\
direct / 128 & 6 & 135.51 & 135.44--135.59 & PASS \\
direct / 256 & 6 & 137.00 & 136.97--137.21 & PASS \\
staged / auto & 6 & 124.05 & 123.93--124.17 & PASS \\
staged / 32 & 6 & 124.03 & 123.87--124.10 & PASS \\
staged / 64 & 6 & 124.97 & 124.81--125.05 & PASS \\
staged / 128 & 6 & 141.80 & 141.61--141.89 & PASS \\
staged / 256 & 6 & 142.51 & 142.12--142.61 & PASS \\
\midrule
\multicolumn{5}{@{}l}{\emph{oproj $M{=}8192$ D-reused (5)}} \\
cublaslt / auto & 6 & 104.89 & 104.88--104.97 & n/a \\
direct / auto & 6 & 135.43 & 135.38--135.49 & PASS \\
direct / 32 & 6 & 135.36 & 135.28--135.50 & PASS \\
direct / 64 & 6 & 135.41 & 135.35--135.49 & PASS \\
direct / 128 & 6 & 135.60 & 135.58--135.66 & PASS \\
direct / 256 & 6 & 136.89 & 136.83--137.00 & PASS \\
staged / auto & 6 & 124.18 & 124.17--124.31 & PASS \\
staged / 32 & 6 & 124.20 & 124.15--124.30 & PASS \\
staged / 64 & 6 & 125.32 & 125.28--125.39 & PASS \\
staged / 128 & 6 & 141.79 & 141.72--141.88 & PASS \\
staged / 256 & 6 & 142.42 & 142.23--142.53 & PASS \\
\bottomrule
\end{tabular}

\end{table}

\paragraph{Clock follow-ups and the CUTLASS-default arm.}
\begin{table*}[tbp]\centering\scriptsize
\caption{Gate--up prefill ($M{=}8192$) across SM-clock conditions. Columns give staged/direct at $N{=}32$ with the sampled clock,
the number of runs excluded by the clock rule (minimum sampled clock below 99\,\% of the run's median), and the rounds
retained. The 1200\,MHz cell on GPU~0 reaches the power cap on the staged arm; 1100 and 1000\,MHz hold on every GPU.}
\label{tab:x2clocks}
\begin{tabular}{@{}llllrrrlrr@{}}
\toprule
lock & $D$ & GPU & sampled clock (median) & direct $N{=}32$ & staged $N{=}32$ & staged/direct & rounds (s/d) & runs & excluded \\
\midrule
1200 & fresh & 0 & 1200 & 882.8 & 806.9 & 0.914$^{\ast}$ & 1/6 & 132 & 38 \\
1200 & reused & 1 & 1200 & 876.6 & 779.3 & 0.889$^{\ast}$ & 6/6 & 132 & 2 \\
1100 & fresh & 0 & 1102 & 958.7 & 843.3 & 0.880$^{\ast}$ & 5/5 & 110 & 0 \\
1100 & fresh & 2 & 1102 & 948.2 & 841.0 & 0.887$^{\ast}$ & 5/5 & 110 & 0 \\
1100 & reused & 1 & 1102 & 951.6 & 839.5 & 0.882$^{\ast}$ & 5/5 & 110 & 0 \\
1100 & reused & 3 & 1102 & 952.4 & 843.3 & 0.885$^{\ast}$ & 5/5 & 110 & 0 \\
1000 & fresh & 4 & 1005 & 1034.9 & 915.6 & 0.885$^{\ast}$ & 5/5 & 110 & 0 \\
1000 & reused & 5 & 1005 & 1049.0 & 920.9 & 0.878$^{\ast}$ & 5/5 & 110 & 0 \\
nominal (power-capped) & fresh & 6 & 1469 & 804.8 & 748.7 & 0.930$^{\ast}$ & 1/2 & 110 & 98 \\
\bottomrule
\end{tabular}

\end{table*}

\Cref{tab:x2lock1100,tab:x2lock1000} give the gate--up prefill cells at 1100\,MHz (two GPUs per destination) and
1000\,MHz (one each), where no run failed the clock rule. \Cref{tab:x2nominal} gives the nominal-clock repeat, in which the
power cap engaged during most runs; its rows show the retained rounds. \Cref{tab:x2auto} is the true \codeb{EpilogueScheduleAuto}
binary on all eight cells. It reproduces the staged $N{=}32$ configuration within $0.1$--$0.3\%$, so the
reference arm and the staged $N{=}32$ arm are the same kernel.
\begin{table}[tbp]\centering\scriptsize\caption{X2 gate--up prefill at 1100\,MHz (5 rounds).}\label{tab:x2lock1100}\begin{tabular}{@{}lrrrl@{}}
\toprule
arm / $N$ & rounds & median (\si{\micro\second}) & min--max & verify \\
\midrule
\multicolumn{5}{@{}l}{\emph{gateup $M{=}8192$ D-fresh (0)}} \\
auto / auto & 5 & 843.35 & 843.14--844.20 & PASS \\
cublaslt / auto & 5 & 760.23 & 756.20--766.06 & n/a \\
direct / auto & 5 & 958.54 & 958.21--958.73 & PASS \\
direct / 32 & 5 & 958.74 & 958.23--958.86 & PASS \\
direct / 64 & 5 & 958.60 & 958.11--959.02 & PASS \\
direct / 128 & 5 & 958.96 & 958.41--959.45 & PASS \\
direct / 256 & 5 & 981.69 & 980.86--982.23 & PASS \\
staged / auto & 5 & 843.10 & 842.95--843.32 & PASS \\
staged / 32 & 5 & 843.25 & 843.07--843.51 & PASS \\
staged / 64 & 5 & 854.54 & 854.07--854.60 & PASS \\
staged / 128 & 5 & 1009.99 & 1009.65--1010.70 & PASS \\
staged / 256 & 5 & 1012.53 & 1011.47--1012.88 & PASS \\
\midrule
\multicolumn{5}{@{}l}{\emph{gateup $M{=}8192$ D-fresh (2)}} \\
auto / auto & 5 & 841.10 & 840.72--841.52 & PASS \\
cublaslt / auto & 5 & 735.68 & 735.62--735.81 & n/a \\
direct / auto & 5 & 947.97 & 946.98--948.53 & PASS \\
direct / 32 & 5 & 948.17 & 946.70--949.14 & PASS \\
direct / 64 & 5 & 948.04 & 947.52--948.95 & PASS \\
direct / 128 & 5 & 949.16 & 947.61--949.50 & PASS \\
direct / 256 & 5 & 968.36 & 968.00--969.14 & PASS \\
staged / auto & 5 & 841.04 & 840.68--841.23 & PASS \\
staged / 32 & 5 & 841.02 & 840.68--841.31 & PASS \\
staged / 64 & 5 & 851.81 & 851.42--851.86 & PASS \\
staged / 128 & 5 & 1004.78 & 1004.65--1006.04 & PASS \\
staged / 256 & 5 & 1006.48 & 1005.43--1007.69 & PASS \\
\midrule
\multicolumn{5}{@{}l}{\emph{gateup $M{=}8192$ D-reused (1)}} \\
auto / auto & 5 & 839.55 & 839.44--839.85 & PASS \\
cublaslt / auto & 5 & 736.19 & 736.16--736.22 & n/a \\
direct / auto & 5 & 951.80 & 951.62--952.32 & PASS \\
direct / 32 & 5 & 951.55 & 951.36--951.77 & PASS \\
direct / 64 & 5 & 952.06 & 951.62--952.19 & PASS \\
direct / 128 & 5 & 951.37 & 951.10--951.65 & PASS \\
direct / 256 & 5 & 976.97 & 976.64--977.62 & PASS \\
staged / auto & 5 & 839.45 & 839.41--839.55 & PASS \\
staged / 32 & 5 & 839.51 & 839.21--839.62 & PASS \\
staged / 64 & 5 & 850.92 & 850.73--851.03 & PASS \\
staged / 128 & 5 & 1005.10 & 1004.92--1006.16 & PASS \\
staged / 256 & 5 & 1006.92 & 1006.43--1007.76 & PASS \\
\midrule
\multicolumn{5}{@{}l}{\emph{gateup $M{=}8192$ D-reused (3)}} \\
auto / auto & 5 & 843.25 & 843.10--843.45 & PASS \\
cublaslt / auto & 5 & 746.13 & 738.24--747.83 & n/a \\
direct / auto & 5 & 952.68 & 951.75--953.02 & PASS \\
direct / 32 & 5 & 952.45 & 951.83--952.75 & PASS \\
direct / 64 & 5 & 952.08 & 951.62--952.80 & PASS \\
direct / 128 & 5 & 953.41 & 952.95--953.69 & PASS \\
direct / 256 & 5 & 973.91 & 973.28--974.64 & PASS \\
staged / auto & 5 & 843.26 & 843.13--843.32 & PASS \\
staged / 32 & 5 & 843.26 & 843.23--843.35 & PASS \\
staged / 64 & 5 & 855.29 & 854.99--855.36 & PASS \\
staged / 128 & 5 & 1009.46 & 1008.32--1009.65 & PASS \\
staged / 256 & 5 & 1010.41 & 1009.45--1011.13 & PASS \\
\bottomrule
\end{tabular}
\end{table}
\begin{table}[tbp]\centering\scriptsize\caption{X2 gate--up prefill at 1000\,MHz (5 rounds).}\label{tab:x2lock1000}\begin{tabular}{@{}lrrrl@{}}
\toprule
arm / $N$ & rounds & median (\si{\micro\second}) & min--max & verify \\
\midrule
\multicolumn{5}{@{}l}{\emph{gateup $M{=}8192$ D-fresh (4)}} \\
auto / auto & 5 & 915.43 & 915.37--915.76 & PASS \\
cublaslt / auto & 5 & 811.67 & 811.03--811.80 & n/a \\
direct / auto & 5 & 1034.46 & 1034.02--1035.47 & PASS \\
direct / 32 & 5 & 1034.92 & 1034.39--1035.01 & PASS \\
direct / 64 & 5 & 1034.80 & 1033.95--1035.36 & PASS \\
direct / 128 & 5 & 1035.53 & 1035.06--1035.94 & PASS \\
direct / 256 & 5 & 1052.86 & 1051.35--1053.28 & PASS \\
staged / auto & 5 & 915.59 & 915.22--915.84 & PASS \\
staged / 32 & 5 & 915.57 & 915.40--915.91 & PASS \\
staged / 64 & 5 & 926.29 & 926.12--926.65 & PASS \\
staged / 128 & 5 & 1087.88 & 1086.60--1088.65 & PASS \\
staged / 256 & 5 & 1088.61 & 1088.21--1088.88 & PASS \\
\midrule
\multicolumn{5}{@{}l}{\emph{gateup $M{=}8192$ D-reused (5)}} \\
auto / auto & 5 & 920.93 & 920.48--921.30 & PASS \\
cublaslt / auto & 5 & 810.85 & 810.48--811.60 & n/a \\
direct / auto & 5 & 1048.85 & 1046.80--1051.66 & PASS \\
direct / 32 & 5 & 1049.03 & 1047.26--1049.57 & PASS \\
direct / 64 & 5 & 1048.74 & 1046.40--1051.00 & PASS \\
direct / 128 & 5 & 1048.78 & 1047.24--1050.07 & PASS \\
direct / 256 & 5 & 1062.97 & 1062.53--1063.36 & PASS \\
staged / auto & 5 & 920.91 & 919.65--921.20 & PASS \\
staged / 32 & 5 & 920.92 & 920.62--921.06 & PASS \\
staged / 64 & 5 & 930.47 & 930.10--930.64 & PASS \\
staged / 128 & 5 & 1095.01 & 1094.09--1095.39 & PASS \\
staged / 256 & 5 & 1095.99 & 1094.97--1096.81 & PASS \\
\bottomrule
\end{tabular}
\end{table}
\begin{table}[tbp]\centering\scriptsize\caption{X2 gate--up prefill at the nominal clock (power-capped; rounds retained after the clock rule).}\label{tab:x2nominal}\begin{tabular}{@{}lrrrl@{}}
\toprule
arm / $N$ & rounds & median (\si{\micro\second}) & min--max & verify \\
\midrule
\multicolumn{5}{@{}l}{\emph{gateup $M{=}8192$ D-fresh (6)}} \\
cublaslt / auto & 5 & 690.71 & 689.85--691.18 & n/a \\
direct / 32 & 2 & 804.79 & 799.77--809.82 & PASS \\
staged / 32 & 1 & 748.66 & 748.66--748.66 & PASS \\
staged / 256 & 2 & 807.47 & 802.16--812.77 & PASS \\
\midrule
\multicolumn{5}{@{}l}{\emph{gateup $M{=}8192$ D-reused (7)}} \\
auto / auto & 1 & 746.95 & 746.95--746.95 & PASS \\
cublaslt / auto & 5 & 697.70 & 692.89--698.51 & n/a \\
direct / 32 & 1 & 802.19 & 802.19--802.19 & PASS \\
staged / 128 & 1 & 800.34 & 800.34--800.34 & PASS \\
\bottomrule
\end{tabular}
\end{table}
\begin{table}[tbp]\centering\scriptsize\caption{X2 CUTLASS-default (\codeb{EpilogueScheduleAuto}) arm on all eight cells, 6 rounds at 1200\,MHz.}\label{tab:x2auto}\begin{tabular}{@{}lrrrl@{}}
\toprule
arm / $N$ & rounds & median (\si{\micro\second}) & min--max & verify \\
\midrule
\multicolumn{5}{@{}l}{\emph{gateup $M{=}32$ D-fresh (2)}} \\
auto / auto & 6 & 31.02 & 31.00--31.04 & PASS \\
\midrule
\multicolumn{5}{@{}l}{\emph{gateup $M{=}32$ D-reused (3)}} \\
auto / auto & 6 & 30.90 & 30.89--30.92 & PASS \\
\midrule
\multicolumn{5}{@{}l}{\emph{gateup $M{=}8192$ D-reused (1)}} \\
auto / auto & 6 & 778.47 & 778.35--779.48 & PASS \\
\midrule
\multicolumn{5}{@{}l}{\emph{oproj $M{=}32$ D-fresh (6)}} \\
auto / auto & 6 & 22.67 & 22.66--22.69 & PASS \\
\midrule
\multicolumn{5}{@{}l}{\emph{oproj $M{=}32$ D-reused (7)}} \\
auto / auto & 6 & 22.69 & 22.69--22.70 & PASS \\
\midrule
\multicolumn{5}{@{}l}{\emph{oproj $M{=}8192$ D-fresh (4)}} \\
auto / auto & 6 & 123.98 & 123.89--124.08 & PASS \\
\midrule
\multicolumn{5}{@{}l}{\emph{oproj $M{=}8192$ D-reused (5)}} \\
auto / auto & 6 & 124.22 & 124.19--124.25 & PASS \\
\bottomrule
\end{tabular}
\end{table}

\paragraph{Input-precision and 2-SM arms.}
Every binary in these arms passes the same correctness gate (264/264 over FP8+BF16+2-SM binaries $\times$ 4 cells
$\times$ 2 input modes). The same harness is rebuilt with two switches:
\begin{itemize}\setlength{\itemsep}{0pt}\raggedright
\item BF16 inputs (\code{-DX2\_IN=1}): MMA tile $128{\times}256{\times}64$, everything else unchanged;
\item 2-SM schedule (\codeb{-DX2\_TWO\_SM=1}): mainloop \codeb{KernelTmaWarpSpecialized2SmSm100}, epilogues
  \codeb{NoSmemWarpSpecialized2Sm} / \codeb{TmaWarpSpecialized2Sm}, cluster $2{\times}1{\times}1$, MMA tile
  $256{\times}256{\times}128$, epilogue tile $128{\times}N$ per CTA.
\end{itemize}
With BF16 inputs, all eight cells ran at 1200\,MHz (\Cref{tab:x2bf16}). The gate--up prefill cells were power-capped
there (85/60 runs excluded) and were repeated at 1000\,MHz (\Cref{tab:x2bf16lock}). With the 2-SM schedule, the four
prefill cells ran at 1200\,MHz (\Cref{tab:x2twosm}). The 2-SM gate--up cells were power-capped (46/77 excluded) and were
repeated at 1000\,MHz, with no exclusions and staged/direct $0.996$--$0.997$ (\Cref{tab:x2twosmlock}).
\begin{table}[tbp]\centering\scriptsize\caption{X2 with BF16 inputs, 1200\,MHz, gate--up cells (prefill rows are power-capped: see \Cref{tab:x2bf16lock}).}\label{tab:x2bf16}\begin{tabular}{@{}lrrrl@{}}
\toprule
arm / $N$ & rounds & median (\si{\micro\second}) & min--max & verify \\
\midrule
\multicolumn{5}{@{}l}{\emph{gateup $M{=}32$ D-fresh (4)}} \\
auto / auto & 5 & 52.38 & 52.32--52.46 & PASS \\
cublaslt / auto & 5 & 24.41 & 24.39--24.42 & n/a \\
direct / auto & 5 & 51.34 & 51.33--51.35 & PASS \\
direct / 32 & 5 & 51.38 & 51.34--51.38 & PASS \\
direct / 64 & 5 & 51.33 & 51.33--51.37 & PASS \\
direct / 128 & 5 & 51.40 & 51.39--51.44 & PASS \\
direct / 256 & 5 & 51.63 & 51.58--51.68 & PASS \\
staged / auto & 5 & 52.36 & 52.32--52.41 & PASS \\
staged / 32 & 5 & 52.40 & 52.34--52.43 & PASS \\
staged / 64 & 5 & 51.63 & 51.59--51.66 & PASS \\
staged / 128 & 5 & 57.65 & 57.59--57.67 & PASS \\
staged / 256 & 5 & 57.84 & 57.80--57.86 & PASS \\
\midrule
\multicolumn{5}{@{}l}{\emph{gateup $M{=}32$ D-reused (5)}} \\
auto / auto & 5 & 51.99 & 51.95--52.05 & PASS \\
cublaslt / auto & 5 & 24.50 & 24.48--24.52 & n/a \\
direct / auto & 5 & 51.32 & 51.31--51.33 & PASS \\
direct / 32 & 5 & 51.32 & 51.31--51.33 & PASS \\
direct / 64 & 5 & 51.31 & 51.29--51.32 & PASS \\
direct / 128 & 5 & 51.34 & 51.32--51.35 & PASS \\
direct / 256 & 5 & 51.44 & 51.40--51.44 & PASS \\
staged / auto & 5 & 51.97 & 51.92--52.03 & PASS \\
staged / 32 & 5 & 51.96 & 51.93--52.01 & PASS \\
staged / 64 & 5 & 51.45 & 51.42--51.46 & PASS \\
staged / 128 & 5 & 57.50 & 57.49--57.51 & PASS \\
staged / 256 & 5 & 57.58 & 57.55--57.62 & PASS \\
\midrule
\multicolumn{5}{@{}l}{\emph{gateup $M{=}8192$ D-fresh (0)}} \\
cublaslt / auto & 5 & 744.47 & 740.57--750.52 & n/a \\
staged / 128 & 5 & 2016.81 & 2016.33--2017.09 & PASS \\
staged / 256 & 5 & 2026.77 & 2026.27--2026.81 & PASS \\
\midrule
\multicolumn{5}{@{}l}{\emph{gateup $M{=}8192$ D-reused (1)}} \\
cublaslt / auto & 5 & 712.41 & 707.68--715.39 & n/a \\
direct / auto & 3 & 1656.83 & 1656.18--1657.49 & PASS \\
direct / 32 & 3 & 1656.80 & 1656.44--1658.15 & PASS \\
direct / 64 & 3 & 1658.21 & 1655.47--1660.23 & PASS \\
direct / 128 & 2 & 1655.79 & 1655.50--1656.09 & PASS \\
direct / 256 & 5 & 1703.34 & 1702.24--1703.85 & PASS \\
staged / 128 & 5 & 2009.87 & 2009.45--2010.40 & PASS \\
staged / 256 & 5 & 2019.72 & 2019.29--2020.06 & PASS \\
\bottomrule
\end{tabular}
\end{table}
\begin{table}[tbp]\centering\scriptsize\caption{X2 with BF16 inputs, 1200\,MHz, o\_proj cells.}\label{tab:x2bf16b}\begin{tabular}{@{}lrrrl@{}}
\toprule
arm / $N$ & rounds & median (\si{\micro\second}) & min--max & verify \\
\midrule
\multicolumn{5}{@{}l}{\emph{oproj $M{=}32$ D-fresh (7)}} \\
auto / auto & 5 & 37.00 & 36.99--37.01 & PASS \\
cublaslt / auto & 5 & 6.91 & 6.77--7.07 & n/a \\
direct / auto & 5 & 35.91 & 35.89--35.93 & PASS \\
direct / 32 & 5 & 36.03 & 36.01--36.05 & PASS \\
direct / 64 & 5 & 35.90 & 35.86--35.96 & PASS \\
direct / 128 & 5 & 36.07 & 36.06--36.13 & PASS \\
direct / 256 & 5 & 36.85 & 36.80--36.86 & PASS \\
staged / auto & 5 & 37.01 & 37.00--37.02 & PASS \\
staged / 32 & 5 & 37.03 & 36.99--37.06 & PASS \\
staged / 64 & 5 & 36.99 & 36.97--37.00 & PASS \\
staged / 128 & 5 & 36.90 & 36.84--36.92 & PASS \\
staged / 256 & 5 & 37.00 & 36.99--37.01 & PASS \\
\midrule
\multicolumn{5}{@{}l}{\emph{oproj $M{=}32$ D-reused (6)}} \\
auto / auto & 5 & 37.01 & 37.00--37.02 & PASS \\
cublaslt / auto & 5 & 7.16 & 7.00--7.33 & n/a \\
direct / auto & 5 & 34.97 & 34.96--35.00 & PASS \\
direct / 32 & 5 & 34.98 & 34.97--34.99 & PASS \\
direct / 64 & 5 & 34.98 & 34.96--34.99 & PASS \\
direct / 128 & 5 & 34.99 & 34.98--34.99 & PASS \\
direct / 256 & 5 & 35.30 & 35.28--35.31 & PASS \\
staged / auto & 5 & 37.00 & 36.99--37.02 & PASS \\
staged / 32 & 5 & 36.99 & 36.99--37.01 & PASS \\
staged / 64 & 5 & 36.51 & 36.48--36.54 & PASS \\
staged / 128 & 5 & 35.63 & 35.62--35.66 & PASS \\
staged / 256 & 5 & 36.99 & 36.98--37.01 & PASS \\
\midrule
\multicolumn{5}{@{}l}{\emph{oproj $M{=}8192$ D-fresh (2)}} \\
auto / auto & 5 & 239.21 & 239.13--239.37 & PASS \\
cublaslt / auto & 5 & 103.66 & 103.61--103.76 & n/a \\
direct / auto & 5 & 249.14 & 248.88--249.24 & PASS \\
direct / 32 & 5 & 248.87 & 248.75--249.01 & PASS \\
direct / 64 & 5 & 249.07 & 249.03--249.16 & PASS \\
direct / 128 & 5 & 249.43 & 249.30--249.47 & PASS \\
direct / 256 & 5 & 250.87 & 250.67--250.90 & PASS \\
staged / auto & 5 & 239.18 & 239.07--239.23 & PASS \\
staged / 32 & 5 & 239.26 & 239.04--239.34 & PASS \\
staged / 64 & 5 & 240.54 & 240.25--240.56 & PASS \\
staged / 128 & 5 & 267.81 & 267.77--267.91 & PASS \\
staged / 256 & 5 & 268.23 & 268.03--268.28 & PASS \\
\midrule
\multicolumn{5}{@{}l}{\emph{oproj $M{=}8192$ D-reused (3)}} \\
auto / auto & 5 & 240.43 & 240.27--240.57 & PASS \\
cublaslt / auto & 5 & 103.46 & 103.31--103.52 & n/a \\
direct / auto & 5 & 250.69 & 250.57--250.73 & PASS \\
direct / 32 & 5 & 250.45 & 250.38--250.49 & PASS \\
direct / 64 & 5 & 250.60 & 250.55--250.66 & PASS \\
direct / 128 & 5 & 251.00 & 250.83--251.04 & PASS \\
direct / 256 & 5 & 252.41 & 252.26--252.48 & PASS \\
staged / auto & 5 & 240.48 & 240.45--240.59 & PASS \\
staged / 32 & 5 & 240.47 & 240.30--240.54 & PASS \\
staged / 64 & 5 & 241.76 & 241.65--241.89 & PASS \\
staged / 128 & 5 & 267.63 & 267.60--267.71 & PASS \\
staged / 256 & 5 & 268.17 & 268.06--268.25 & PASS \\
\bottomrule
\end{tabular}
\end{table}
\begin{table}[tbp]\centering\scriptsize\caption{X2 with BF16 inputs, gate--up prefill at 1000\,MHz (no clock exclusions).}\label{tab:x2bf16lock}\begin{tabular}{@{}lrrrl@{}}
\toprule
arm / $N$ & rounds & median (\si{\micro\second}) & min--max & verify \\
\midrule
\multicolumn{5}{@{}l}{\emph{gateup $M{=}8192$ D-fresh (0)}} \\
auto / auto & 5 & 1797.11 & 1796.85--1797.56 & PASS \\
cublaslt / auto & 5 & 811.17 & 811.07--811.30 & n/a \\
direct / auto & 5 & 1917.93 & 1917.76--1918.34 & PASS \\
direct / 32 & 5 & 1917.76 & 1917.49--1918.32 & PASS \\
direct / 64 & 5 & 1918.21 & 1917.60--1918.77 & PASS \\
direct / 128 & 5 & 1917.28 & 1916.92--1917.52 & PASS \\
direct / 256 & 5 & 1952.29 & 1951.99--1952.52 & PASS \\
staged / auto & 5 & 1797.16 & 1796.93--1797.42 & PASS \\
staged / 32 & 5 & 1797.03 & 1796.76--1797.36 & PASS \\
staged / 64 & 5 & 1821.57 & 1821.19--1821.62 & PASS \\
staged / 128 & 5 & 2301.26 & 2300.92--2301.50 & PASS \\
staged / 256 & 5 & 2312.36 & 2312.21--2312.74 & PASS \\
\midrule
\multicolumn{5}{@{}l}{\emph{gateup $M{=}8192$ D-reused (1)}} \\
auto / auto & 5 & 1798.89 & 1798.14--1798.95 & PASS \\
cublaslt / auto & 5 & 809.79 & 809.60--810.26 & n/a \\
direct / auto & 5 & 1913.60 & 1912.35--1915.57 & PASS \\
direct / 32 & 5 & 1913.16 & 1912.39--1916.01 & PASS \\
direct / 64 & 5 & 1914.68 & 1912.04--1915.54 & PASS \\
direct / 128 & 5 & 1912.90 & 1911.55--1914.31 & PASS \\
direct / 256 & 5 & 1936.63 & 1935.98--1938.33 & PASS \\
staged / auto & 5 & 1798.46 & 1797.70--1798.68 & PASS \\
staged / 32 & 5 & 1798.63 & 1797.87--1799.31 & PASS \\
staged / 64 & 5 & 1821.50 & 1821.24--1821.97 & PASS \\
staged / 128 & 5 & 2308.26 & 2308.14--2308.68 & PASS \\
staged / 256 & 5 & 2318.70 & 2317.99--2319.20 & PASS \\
\bottomrule
\end{tabular}
\end{table}
\begin{table}[tbp]\centering\scriptsize\caption{X2 with the 2-SM schedule (FP8), prefill cells at 1200\,MHz; gate--up rows partly power-capped.}\label{tab:x2twosm}\begin{tabular}{@{}lrrrl@{}}
\toprule
arm / $N$ & rounds & median (\si{\micro\second}) & min--max & verify \\
\midrule
\multicolumn{5}{@{}l}{\emph{gateup $M{=}8192$ D-fresh (5)}} \\
auto / auto & 5 & 683.91 & 683.88--683.95 & PASS \\
cublaslt / auto & 5 & 685.23 & 685.18--685.28 & n/a \\
direct / 32 & 1 & 692.54 & 692.54--692.54 & PASS \\
direct / 128 & 1 & 694.71 & 694.71--694.71 & PASS \\
direct / 256 & 2 & 702.85 & 701.93--703.78 & PASS \\
staged / auto & 5 & 683.91 & 683.91--683.95 & PASS \\
staged / 32 & 5 & 683.90 & 683.84--683.95 & PASS \\
staged / 64 & 5 & 697.83 & 697.66--697.91 & PASS \\
staged / 128 & 5 & 739.28 & 739.08--739.36 & PASS \\
staged / 256 & 5 & 742.62 & 742.56--742.86 & PASS \\
\midrule
\multicolumn{5}{@{}l}{\emph{gateup $M{=}8192$ D-reused (6)}} \\
cublaslt / auto & 5 & 706.78 & 702.88--707.38 & n/a \\
direct / 64 & 1 & 718.79 & 718.79--718.79 & PASS \\
direct / 128 & 1 & 716.71 & 716.71--716.71 & PASS \\
staged / auto & 1 & 695.49 & 695.49--695.49 & PASS \\
staged / 32 & 3 & 693.88 & 691.97--695.41 & PASS \\
staged / 64 & 1 & 709.94 & 709.94--709.94 & PASS \\
staged / 128 & 5 & 739.85 & 739.61--740.01 & PASS \\
staged / 256 & 5 & 743.46 & 743.08--743.56 & PASS \\
\midrule
\multicolumn{5}{@{}l}{\emph{oproj $M{=}8192$ D-fresh (2)}} \\
auto / auto & 5 & 108.81 & 108.77--108.84 & PASS \\
cublaslt / auto & 5 & 103.70 & 103.67--103.75 & n/a \\
direct / auto & 5 & 111.26 & 111.07--111.63 & PASS \\
direct / 32 & 5 & 111.61 & 111.15--111.80 & PASS \\
direct / 64 & 5 & 111.57 & 111.25--111.83 & PASS \\
direct / 128 & 5 & 111.83 & 111.67--112.21 & PASS \\
direct / 256 & 5 & 112.89 & 112.83--112.93 & PASS \\
staged / auto & 5 & 108.79 & 108.78--109.02 & PASS \\
staged / 32 & 5 & 108.91 & 108.76--109.01 & PASS \\
staged / 64 & 5 & 111.62 & 110.86--111.92 & PASS \\
staged / 128 & 5 & 117.94 & 117.11--118.07 & PASS \\
staged / 256 & 5 & 119.71 & 119.09--119.74 & PASS \\
\midrule
\multicolumn{5}{@{}l}{\emph{oproj $M{=}8192$ D-reused (3)}} \\
auto / auto & 5 & 108.83 & 108.77--108.86 & PASS \\
cublaslt / auto & 5 & 103.38 & 103.36--103.49 & n/a \\
direct / auto & 5 & 111.07 & 110.94--111.09 & PASS \\
direct / 32 & 5 & 111.08 & 111.00--111.12 & PASS \\
direct / 64 & 5 & 111.02 & 110.95--111.06 & PASS \\
direct / 128 & 5 & 111.06 & 110.94--111.14 & PASS \\
direct / 256 & 5 & 112.84 & 112.79--112.86 & PASS \\
staged / auto & 5 & 108.87 & 108.85--108.89 & PASS \\
staged / 32 & 5 & 108.86 & 108.84--108.90 & PASS \\
staged / 64 & 5 & 112.23 & 111.81--112.57 & PASS \\
staged / 128 & 5 & 118.66 & 118.40--118.74 & PASS \\
staged / 256 & 5 & 119.98 & 119.94--120.31 & PASS \\
\bottomrule
\end{tabular}
\end{table}
\begin{table}[tbp]\centering\scriptsize\caption{X2 with the 2-SM schedule (FP8), gate--up prefill at 1000\,MHz (no clock exclusions).}\label{tab:x2twosmlock}\begin{tabular}{@{}lrrrl@{}}
\toprule
arm / $N$ & rounds & median (\si{\micro\second}) & min--max & verify \\
\midrule
\multicolumn{5}{@{}l}{\emph{gateup $M{=}8192$ D-fresh (0)}} \\
auto / auto & 5 & 817.09 & 817.08--817.15 & PASS \\
cublaslt / auto & 5 & 811.17 & 811.13--811.28 & n/a \\
direct / auto & 5 & 819.45 & 819.44--819.74 & PASS \\
direct / 32 & 5 & 819.49 & 819.43--819.58 & PASS \\
direct / 64 & 5 & 819.50 & 819.47--819.56 & PASS \\
direct / 128 & 5 & 819.65 & 819.59--819.72 & PASS \\
direct / 256 & 5 & 823.35 & 823.20--823.55 & PASS \\
staged / auto & 5 & 817.13 & 817.05--817.21 & PASS \\
staged / 32 & 5 & 817.15 & 817.10--817.19 & PASS \\
staged / 64 & 5 & 832.81 & 832.68--833.00 & PASS \\
staged / 128 & 5 & 884.85 & 884.66--885.22 & PASS \\
staged / 256 & 5 & 889.28 & 888.70--889.78 & PASS \\
\midrule
\multicolumn{5}{@{}l}{\emph{gateup $M{=}8192$ D-reused (1)}} \\
auto / auto & 5 & 816.27 & 816.10--816.93 & PASS \\
cublaslt / auto & 5 & 809.98 & 809.85--810.01 & n/a \\
direct / auto & 5 & 819.62 & 819.42--819.81 & PASS \\
direct / 32 & 5 & 819.66 & 819.61--819.71 & PASS \\
direct / 64 & 5 & 819.63 & 819.55--819.85 & PASS \\
direct / 128 & 5 & 820.10 & 819.90--820.21 & PASS \\
direct / 256 & 5 & 825.38 & 824.98--825.51 & PASS \\
staged / auto & 5 & 816.36 & 816.35--816.86 & PASS \\
staged / 32 & 5 & 816.49 & 816.25--816.70 & PASS \\
staged / 64 & 5 & 832.16 & 831.97--832.33 & PASS \\
staged / 128 & 5 & 885.74 & 885.47--885.83 & PASS \\
staged / 256 & 5 & 890.43 & 890.38--890.56 & PASS \\
\bottomrule
\end{tabular}
\end{table}

\paragraph{NVFP4 arm.}
The third input mode (\code{-DX2\_IN=2}) uses block-scaled inputs:
\begin{itemize}\setlength{\itemsep}{0pt}\raggedright
\item A/B \codeb{nv\_float4\_t<e2m1>} with ue4m3 scale factors, held at 1.0 so that the FP32 device reference needs no
  scale-factor layout; the scale-factor path (TMA loads and \tmem{} scale reads) is exercised regardless;
\item mainloop \codeb{KernelTmaWarpSpecialized1SmNvf4Sm100}; MMA tile $128{\times}128{\times}256$, because a
  $128{\times}256$ tile faults: two accumulator stages fill \tmem{} and leave no columns for the scale factors. The
  width factor therefore has $N\in\{32,64,128\}$.
\end{itemize}
All nine binaries pass the gate (72/72). \Cref{tab:x2nvfp4} gives all eight cells at 1200\,MHz, with no clock exclusions. The
``cuBLASLt'' column of this table is the library's FP8 kernel on the same shapes, because the harness's maturity reference
is FP8 for every arm. For this arm the column therefore reads above 1.
\begin{table}[tbp]\centering\scriptsize\caption{X2 with NVFP4 inputs (tile $128{\times}128{\times}256$), 1200\,MHz, gate--up cells; the cuBLASLt rows are the FP8 library kernel.}\label{tab:x2nvfp4}\begin{tabular}{@{}lrrrl@{}}
\toprule
arm / $N$ & rounds & median (\si{\micro\second}) & min--max & verify \\
\midrule
\multicolumn{5}{@{}l}{\emph{gateup $M{=}32$ D-fresh (2)}} \\
auto / auto & 5 & 34.99 & 34.98--35.02 & PASS \\
cublaslt / auto & 5 & 24.26 & 24.26--24.27 & n/a \\
direct / auto & 5 & 33.61 & 33.55--33.65 & PASS \\
direct / 32 & 5 & 33.62 & 33.59--33.72 & PASS \\
direct / 64 & 5 & 33.63 & 33.55--33.63 & PASS \\
direct / 128 & 5 & 33.78 & 33.74--33.84 & PASS \\
staged / auto & 5 & 34.99 & 34.98--35.00 & PASS \\
staged / 32 & 5 & 35.01 & 35.00--35.02 & PASS \\
staged / 64 & 5 & 34.97 & 34.97--34.99 & PASS \\
staged / 128 & 5 & 34.98 & 34.97--34.99 & PASS \\
\midrule
\multicolumn{5}{@{}l}{\emph{gateup $M{=}32$ D-reused (3)}} \\
auto / auto & 5 & 31.93 & 31.90--31.95 & PASS \\
cublaslt / auto & 5 & 23.49 & 23.43--23.51 & n/a \\
direct / auto & 5 & 31.91 & 31.90--31.91 & PASS \\
direct / 32 & 5 & 31.92 & 31.90--31.92 & PASS \\
direct / 64 & 5 & 31.91 & 31.89--31.92 & PASS \\
direct / 128 & 5 & 31.90 & 31.89--31.91 & PASS \\
staged / auto & 5 & 31.92 & 31.92--31.94 & PASS \\
staged / 32 & 5 & 31.91 & 31.91--31.92 & PASS \\
staged / 64 & 5 & 31.80 & 31.75--31.84 & PASS \\
staged / 128 & 5 & 31.89 & 31.88--31.91 & PASS \\
\midrule
\multicolumn{5}{@{}l}{\emph{gateup $M{=}8192$ D-fresh (0)}} \\
auto / auto & 5 & 604.92 & 604.85--605.21 & PASS \\
cublaslt / auto & 5 & 747.94 & 745.17--753.83 & n/a \\
direct / auto & 5 & 660.88 & 660.84--661.17 & PASS \\
direct / 32 & 5 & 663.02 & 662.81--663.24 & PASS \\
direct / 64 & 5 & 661.28 & 660.65--661.34 & PASS \\
direct / 128 & 5 & 660.36 & 660.25--660.38 & PASS \\
staged / auto & 5 & 604.88 & 604.82--604.95 & PASS \\
staged / 32 & 5 & 604.95 & 604.74--605.00 & PASS \\
staged / 64 & 5 & 603.08 & 603.06--603.12 & PASS \\
staged / 128 & 5 & 608.16 & 608.11--608.18 & PASS \\
\midrule
\multicolumn{5}{@{}l}{\emph{gateup $M{=}8192$ D-reused (1)}} \\
auto / auto & 5 & 604.40 & 604.25--604.48 & PASS \\
cublaslt / auto & 5 & 713.61 & 711.43--717.21 & n/a \\
direct / auto & 5 & 658.46 & 658.15--658.78 & PASS \\
direct / 32 & 5 & 660.48 & 659.99--660.73 & PASS \\
direct / 64 & 5 & 658.52 & 658.46--659.05 & PASS \\
direct / 128 & 5 & 657.04 & 657.00--657.32 & PASS \\
staged / auto & 5 & 604.39 & 604.36--604.61 & PASS \\
staged / 32 & 5 & 604.41 & 604.26--604.47 & PASS \\
staged / 64 & 5 & 602.55 & 602.40--602.59 & PASS \\
staged / 128 & 5 & 607.39 & 607.28--607.47 & PASS \\
\bottomrule
\end{tabular}
\end{table}
\begin{table}[tbp]\centering\scriptsize\caption{X2 with NVFP4 inputs, 1200\,MHz, o\_proj cells.}\label{tab:x2nvfp4b}\begin{tabular}{@{}lrrrl@{}}
\toprule
arm / $N$ & rounds & median (\si{\micro\second}) & min--max & verify \\
\midrule
\multicolumn{5}{@{}l}{\emph{oproj $M{=}32$ D-fresh (6)}} \\
auto / auto & 5 & 12.44 & 12.42--12.45 & PASS \\
cublaslt / auto & 5 & 6.71 & 6.54--6.90 & n/a \\
direct / auto & 5 & 12.43 & 12.41--12.44 & PASS \\
direct / 32 & 5 & 12.43 & 12.41--12.43 & PASS \\
direct / 64 & 5 & 12.42 & 12.40--12.43 & PASS \\
direct / 128 & 5 & 12.42 & 12.41--12.43 & PASS \\
staged / auto & 5 & 12.44 & 12.42--12.44 & PASS \\
staged / 32 & 5 & 12.46 & 12.44--12.46 & PASS \\
staged / 64 & 5 & 12.44 & 12.42--12.44 & PASS \\
staged / 128 & 5 & 12.43 & 12.42--12.44 & PASS \\
\midrule
\multicolumn{5}{@{}l}{\emph{oproj $M{=}32$ D-reused (7)}} \\
auto / auto & 5 & 12.45 & 12.44--12.46 & PASS \\
cublaslt / auto & 5 & 7.11 & 7.03--7.53 & n/a \\
direct / auto & 5 & 12.43 & 12.43--12.43 & PASS \\
direct / 32 & 5 & 12.43 & 12.43--12.44 & PASS \\
direct / 64 & 5 & 12.43 & 12.43--12.44 & PASS \\
direct / 128 & 5 & 12.44 & 12.43--12.45 & PASS \\
staged / auto & 5 & 12.45 & 12.44--12.46 & PASS \\
staged / 32 & 5 & 12.44 & 12.44--12.45 & PASS \\
staged / 64 & 5 & 12.44 & 12.43--12.46 & PASS \\
staged / 128 & 5 & 12.45 & 12.44--12.45 & PASS \\
\midrule
\multicolumn{5}{@{}l}{\emph{oproj $M{=}8192$ D-fresh (4)}} \\
auto / auto & 5 & 95.85 & 95.79--95.89 & PASS \\
cublaslt / auto & 5 & 103.92 & 103.89--104.73 & n/a \\
direct / auto & 5 & 102.78 & 102.69--102.82 & PASS \\
direct / 32 & 5 & 102.69 & 102.56--102.76 & PASS \\
direct / 64 & 5 & 102.67 & 102.65--102.78 & PASS \\
direct / 128 & 5 & 102.87 & 102.81--102.92 & PASS \\
staged / auto & 5 & 95.86 & 95.80--95.91 & PASS \\
staged / 32 & 5 & 95.81 & 95.78--95.85 & PASS \\
staged / 64 & 5 & 97.78 & 97.70--97.81 & PASS \\
staged / 128 & 5 & 98.85 & 98.80--98.92 & PASS \\
\midrule
\multicolumn{5}{@{}l}{\emph{oproj $M{=}8192$ D-reused (5)}} \\
auto / auto & 5 & 95.23 & 95.17--95.27 & PASS \\
cublaslt / auto & 5 & 104.84 & 104.81--104.97 & n/a \\
direct / auto & 5 & 101.06 & 101.02--101.09 & PASS \\
direct / 32 & 5 & 101.01 & 100.99--101.05 & PASS \\
direct / 64 & 5 & 101.03 & 101.02--101.13 & PASS \\
direct / 128 & 5 & 101.25 & 101.17--101.32 & PASS \\
staged / auto & 5 & 95.23 & 95.22--95.30 & PASS \\
staged / 32 & 5 & 95.27 & 95.16--95.37 & PASS \\
staged / 64 & 5 & 97.16 & 96.95--97.21 & PASS \\
staged / 128 & 5 & 98.41 & 98.37--98.42 & PASS \\
\bottomrule
\end{tabular}
\end{table}

\paragraph{GB300 (sm\_103) repeat.}
The FP8 1-SM and NVFP4 arms were repeated on one \gpuname{GB300} tray (bundle \codeb{reproduction/GB300/node-13/}, four GPUs,
1400\,W power limit). The same sources were rebuilt for sm\_103a (CUTLASS \codeb{d907cad0}, nvcc 13.0.88). The 20 binaries match
their sm\_100a counterparts in mainloop stages, shared memory, \code{LDTM} variants and spills. The FP8 binaries carry two more
\code{STG} each, and three staged binaries use 1--2 fewer registers. All pass the correctness gate (160/160: 20 binaries $\times$ 4
cells $\times$ 2 input modes). A clock probe on the gate--up prefill cell (staged and direct $N{=}32$, every GPU) found that the
1400\,MHz lock held (sampled minimum 1402\,MHz, no NVML event reason). This matrix therefore runs at 1400\,MHz instead of 1200. Both arms
ran all eight cells, one cell per GPU per wave (FP8: six rounds; NVFP4: five), and no run was excluded by the clock rule. The
cuBLASLt reference binary was not built on this tray, so its column reads ``--''. \Cref{tab:x2gb300,tab:x2nvfp4gb300} use the
format of \Cref{tab:x2}. The prefill contrast replicates. FP8 staged/direct at $N{=}32$ is $0.885$--$0.894$ on gate--up and
$0.907$--$0.909$ on o\_proj, and NVFP4 is $0.875$--$0.884$ and $0.934$--$0.942$. Each of these ranges is disjoint, and the
NVFP4 gate--up advantage is $3$--$4$ points larger than on \gpuname{B200}. From $N{=}32$ to $128$, the direct arm's width is flat
within $0.4\%$ in every prefill cell ($\leq0.9\%$ at decode), and FP8 $N{=}256$ costs $1.6$--$2.1\%$ at prefill. At decode the arms
are within $0.1$--$1.5\%$ in seven of the eight cells. The exception is the FP8 o\_proj $M{=}32$ fresh-destination cell, where the
staged arm is $3.9\%$ slower with disjoint ranges ($1.002$ on \gpuname{B200}). The reused-destination cell on the next GPU reads
$1.001$. An earlier \gpuname{GB300} attempt (bundle \codeb{node-12}) measured only the FP8 prefill wave before a co-tenant took the
tray. It is kept in the artifact as a partial replicate and is not tabulated.
\begin{table*}[tbp]\centering\footnotesize
\caption{X2 FP8 1-SM on \gpuname{GB300} (sm\_103a, node-13), 1400\,MHz, six rounds per cell, no clock exclusions; columns as
\Cref{tab:x2}. cuBLASLt not measured on this tray.}
\label{tab:x2gb300}
\begin{tabular}{@{}llrrrlrrr@{}}
\toprule
site & $M$ / $D$ & \multicolumn{2}{c}{$N{=}32$ (\si{\micro\second})} & staged/direct & \multicolumn{2}{c}{CUTLASS default (\si{\micro\second})} & direct width span & cuBLASLt \\
 & & direct & staged & at $N{=}32$ & direct $N{=}64$ & staged $N{=}32$ & $N{=}32..128$ / $256$ & vs default \\
\midrule
gate--up & 32 / fresh & 26.7 & 26.9 & 1.007$^{\ast}$ & 26.7 & 26.9 & 1.000 / 1.002 & -- \\
gate--up & 32 / reused & 26.7 & 26.9 & 1.007$^{\ast}$ & 26.7 & 26.9 & 1.000 / 1.003 & -- \\
gate--up & 8192 / fresh & 716.6 & 640.3 & 0.894$^{\ast}$ & 716.5 & 640.0 & 1.001 / 1.019 & -- \\
gate--up & 8192 / reused & 724.8 & 641.3 & 0.885$^{\ast}$ & 724.7 & 641.4 & 1.001 / 1.021 & -- \\
o\_proj & 32 / fresh & 18.5 & 19.3 & 1.039$^{\ast}$ & 18.5 & 19.3 & 1.002 / 1.001 & -- \\
o\_proj & 32 / reused & 18.5 & 18.6 & 1.001$^{\ast}$ & 18.5 & 18.6 & 1.000 / 1.000 & -- \\
o\_proj & 8192 / fresh & 113.0 & 102.7 & 0.909$^{\ast}$ & 113.2 & 102.9 & 1.001 / 1.016 & -- \\
o\_proj & 8192 / reused & 113.2 & 102.7 & 0.907$^{\ast}$ & 113.4 & 102.7 & 1.004 / 1.016 & -- \\
\bottomrule
\end{tabular}

\end{table*}
\begin{table*}[tbp]\centering\footnotesize
\caption{X2 NVFP4 on \gpuname{GB300} (sm\_103a, node-13), 1400\,MHz, five rounds per cell, no clock exclusions; the NVFP4 arm
has no $N{=}256$ build. Columns as \Cref{tab:x2}.}
\label{tab:x2nvfp4gb300}
\begin{tabular}{@{}llrrrlrrr@{}}
\toprule
site & $M$ / $D$ & \multicolumn{2}{c}{$N{=}32$ (\si{\micro\second})} & staged/direct & \multicolumn{2}{c}{CUTLASS default (\si{\micro\second})} & direct width span & cuBLASLt \\
 & & direct & staged & at $N{=}32$ & direct $N{=}64$ & staged $N{=}32$ & $N{=}32..128$ / $256$ & vs default \\
\midrule
gate--up & 32 / fresh & 23.6 & 23.7 & 1.001$^{\ast}$ & 23.6 & 23.7 & 1.000 / -- & -- \\
gate--up & 32 / reused & 23.3 & 23.7 & 1.015$^{\ast}$ & 23.2 & 23.7 & 1.009 / -- & -- \\
gate--up & 8192 / fresh & 537.0 & 474.5 & 0.884$^{\ast}$ & 536.6 & 474.5 & 1.001 / -- & -- \\
gate--up & 8192 / reused & 544.9 & 477.0 & 0.875$^{\ast}$ & 544.0 & 477.0 & 1.003 / -- & -- \\
o\_proj & 32 / fresh & 10.3 & 10.4 & 1.002 & 10.3 & 10.4 & 1.000 / -- & -- \\
o\_proj & 32 / reused & 10.3 & 10.4 & 1.004$^{\ast}$ & 10.3 & 10.3 & 1.001 / -- & -- \\
o\_proj & 8192 / fresh & 86.1 & 80.4 & 0.934$^{\ast}$ & 86.1 & 80.4 & 1.000 / -- & -- \\
o\_proj & 8192 / reused & 85.3 & 80.3 & 0.942$^{\ast}$ & 85.3 & 80.4 & 1.003 / -- & -- \\
\bottomrule
\end{tabular}

\end{table*}

\paragraph{Short-$K$ boundary and a later frozen prediction test.}
The X2 protocol above and its width null concern the original long-$K$ experiments. A later, separate study looks for
the boundary by shortening $K$ at $M{=}8192$, $N{=}4096$. It uses the FP8 1-SM $128{\times}256$ tile, holds both
designs at three mainloop stages, and cycles the output buffers over more than $2\times$ L2. Each of two B200 nodes
runs every $K$ on one GPU, in a seeded order, for five fresh-process rounds at a 1200\,MHz lock, with exact and
random known-input checks for every binary and $K$. Width also changes registers and shared memory, so the study
compares complete configurations. It does not isolate a \tmem{} cause, and it does not measure a production 2-SM or
library speedup. The records are under \codeb{raw/review-2026-10-28/} (runs M03 and M04) in the B200 node-10 and
node-09 bundles.

The fastest configuration moves from staged/128 at $K{=}384$ to staged/64 at $768$ and staged/32 at $1536$
(\Cref{tab:shortk}). At $K{=}384$, staged/128 takes about $14\%$ less time than staged/32, so the matched fixed-stage
1-SM default has a regret of $16.7$--$16.9\%$. The large benefit of width 128 sits in the staged design, although
direct/64 also takes $2.18$--$2.45\%$ less time than direct/32 at $K{=}768$. At the calibration point $K{=}4096$, all
six configurations lie within the $2\%$ practical tie band declared in advance. Across all configurations, the two
nodes' medians differ by at most $1.4\%$, paired width ratios by at most $0.004$, and full five-round ranges span at
most $0.4\%$ of the median.

Calibration had already contradicted the law's width sign at $K{=}1024$: node-10's calibration runs measured w128/w32
of $1.050$ (direct) and $1.081$ (staged) against the law's $0.99$, and the frozen protocol records this before any
held-out run. We calibrated at $K\in\{1024,4096\}$ and then froze two selectors that use the \tmem{} law before timing the held-out
$K\in\{384,768,1536\}$: a zero-parameter \textsc{Rule} and a four-parameter \textsc{Model} that predicts time. Both make the same choices on the three test sizes and fail the success criterion fixed before testing. To pass, a selector had to beat
all three baselines (the matched default, the long-$K$ choice and a two-point $aK{+}b$ fit) on at least two of the
three held-out $K$, by at least two percentage points of tie-adjusted regret and with disjoint round ranges. A
configuration is in the measured tie set if its round range overlaps that of the fastest configuration or its median
is within $2\%$ of the fastest time, and choosing any configuration in this set counts as zero regret. The selectors
win at $384$, lose at $1536$, and differ from the baselines by less than two percentage points at $768$.
\textsc{Rule} classifies the width effect correctly in one of six held-out cells per node. \textsc{Model}'s held-out
mean and maximum relative time errors are $5.73/14.72\%$ and $5.83/15.00\%$ on node-10 and node-09, against
$6.83/17.29\%$ and $6.90/17.43\%$ for the $aK{+}b$ fit. At the calibration point $K{=}4096$, \textsc{Rule} abstains
on width and \textsc{Model} picks staged/128, whose raw regret of $1.4$--$1.6\%$ lies within the tie band. Under the declared criterion, the measured TMEM transfer model alone therefore does not reliably select the fastest complete-kernel configuration.
\begin{table*}[tbp]\centering\scriptsize
\caption{Replicated synthetic short-$K$ boundary and frozen held-out decisions, node-10 / node-09. ``Best'' is the
minimum median before practical-tie adjustment; both nodes choose the listed configuration. Width ratios are
medians of paired per-round ratios relative to staged/32; full round ranges are $\leq0.4\%$ of the median.
Regret is $100[T(\mathrm{choice})/T(\mathrm{best})-1]$ before tie adjustment, with $T$ the median of the five round values. \textsc{Rule} and \textsc{Model} share
the three held-out choices. $^{c}$ marks calibration: its timing ratios are shown but excluded from held-out regret
columns. The long-$K$ baseline matches the default here.}
\label{tab:shortk}
\begin{tabular}{llccccc}
\toprule
$K$ & best (both nodes) & staged w64/w32 & staged w128/w32 & \textsc{Rule}/\textsc{Model} regret \% & default \% & $aK{+}b$ \% \\
\midrule
384 & staged/128 & 0.901 / 0.901 & 0.856 / 0.857 & 0.0 / 0.0 & 16.9 / 16.7 & 16.9 / 16.7 \\
768 & staged/64 & 0.971 / 0.968 & 1.003 / 1.002 & 3.3 / 3.5 & 2.9 / 3.3 & 2.9 / 3.3 \\
1024$^{c}$ & staged/32 & 1.031 / 1.032 & 1.080 / 1.079 & -- & -- & -- \\
1536 & staged/32 & 1.015 / 1.017 & 1.034 / 1.037 & 3.4 / 3.7 & 0.0 / 0.0 & 0.0 / 0.0 \\
4096$^{c}$ & staged/32 & 1.011 / 1.009 & 1.016 / 1.014 & -- & -- & -- \\
\bottomrule
\end{tabular}
\end{table*}

\section{Blackwell Ultra: CUDA-Core and ISA Probes}
\label{app:ultra}

\begin{table*}[tbp]
\centering
\caption{CUDA-core (non-tensor) throughput (flop/clk/SM) and instruction latency (cycles) across the
family. FP16$\approx$FP32 on both Blackwell parts (packed \code{HFMA2}, SASS-verified).
\gpuname{GB300} (Blackwell Ultra) cuts CUDA-core FP64 by ${\sim}32\times$, while B200 keeps near-H100
FP64. \gpuname{GB200} (also sm\_100) shows that the cut is Ultra-specific: it retains the 1:2 FP64
rate (127.0 flop/clk/SM) and the 16 op/clk/SM \code{ex2}. The FP64 cut and the doubled
\codeb{ex2.approx.f32} (attention-softmax path) are therefore \gpuname{GB300}/sm\_103 traits. The
standalone \gpuname{B300} (sm\_103, no Grace) reproduces the FP64 cut (4.00 flop/clk/SM, 66.4-cyc
latency), the doubled \code{ex2} (32.0 op/clk/SM), and FP16$\approx$FP32, so all three are die traits,
independent of the Grace host. FP16 row: the \gpuname{B200} cell uses the hardened
four-independent-chain probe; the earlier single-dependent-chain variant was latency-bound and read
${\sim}6\%$ low. All four Blackwell parts have been re-measured with the hardened probe (251--252 on
sm\_100, 249--251 on sm\_103). The \textit{italicized} \gpuname{H100} cell is the pre-fix probe value,
and no re-measurement window is planned.}
\label{tab:cudacore}
\small
\setlength{\tabcolsep}{3.5pt}
\begin{tabular}{@{}l r r r r r@{}}
\toprule
Metric & H100 & \textbf{B200} & \textbf{GB200} & \textbf{B300} & \textbf{GB300} \\
\midrule
FP32 throughput (flop/clk/SM) & 248.3 & \textbf{246.6} & \textbf{246.1} & \textbf{246.6} & \textbf{238.5} \\
FP16 throughput (flop/clk/SM) & \textit{417.3} & \textbf{252.0} & \textbf{251.6} & \textbf{251.0} & \textbf{248.9} \\
FP64 throughput (flop/clk/SM) & 126.2 & \textbf{127.0} & \textbf{127.0} & \textbf{4.00} & \textbf{4.00} \\
SFU \code{ex2} throughput (op/clk/SM) & --- & \textbf{16.0} & \textbf{16.0} & \textbf{32.0} & \textbf{32.0} \\
\midrule
FP32 latency (cyc)            & 4.07  & \textbf{8.49}  & \textbf{8.78}  & ---    & \textbf{8.99} \\
FP64 latency (cyc)            & 8.04  & \textbf{10.22} & \textbf{10.45} & \textbf{66.4} & \textbf{66.96} \\
\bottomrule
\end{tabular}
\end{table*}

Away from the tensor core, two CUDA-core behaviors stand out (\Cref{tab:cudacore}), and SASS from
identical B200/GB300 kernel sources confirms both. First, FP16 CUDA-core throughput on both Blackwell
parts is ${\approx}$FP32, against $2\times$ on H100. The FP16 kernel already emits packed
\code{HFMA2}, which issues at ${\sim}0.51\times$ the \code{FFMA} rate, so the halved issue rate cancels
the doubled work per instruction. The compiler does not scalarize the code; the limit is in the
hardware. Second, \gpuname{GB300} cuts CUDA-core FP64 throughput ${\sim}32\times$ (127.0 $\to$ 4.00
flop/clk/SM). Its FP64 kernel emits the same loop as the FP32 kernel, with \code{DFMA} in place of
\code{FFMA}, yet sustains only ${\sim}2$ \code{DFMA}/SM/clk. That places FP64 in the consumer-style
$1{:}64$ FP64:FP32 architectural class (measured ${\sim}1{:}60$ against this part's FP32 rate), while
B200 keeps the datacenter $1{:}2$ (${\sim}64$/SM/clk). Since code generation is the same, the
reduction lies in the FP64 execution units. FP64 latency also lengthens ${\sim}6.5\times$ (10.2 $\to$
67.0 cyc), consistent with a narrow, deeply pipelined path. B200 retains near-H100 full-rate FP64.
The standalone \gpuname{B300} (sm\_103, no Grace) shows the same cut: 4.00 flop/clk/SM at 66.4-cyc
latency, matching GB300 to ${<}1\%$. The FP64 cut therefore belongs to the sm\_103 die and does not
depend on the Grace pairing. This is the largest microarchitectural difference between the two
parts. It is consistent with a rebalancing away from datacenter FP64, in which the tensor rate scales
with SM count and clock while CUDA-core FP64 is heavily reduced.

The special-function unit shows a second rebalancing, in the opposite direction. \gpuname{GB300}
doubles \codeb{ex2.approx.f32} throughput to 32.0 op/clk/SM, against 16.0 on B200. The standalone
\gpuname{B300} (sm\_103, no Grace) reproduces the doubling at 32.0 (31.97 measured), which ties it to
the sm\_103 die regardless of host. Every other transcendental (\code{lg2}, \code{rsqrt}, \code{sin},
\code{cos}) is unchanged at 16, and \code{rcp} stays at ${\sim}14.7$ on every part
(\Cref{tab:cudacore,tab:mufu}). Because the softmax exponential in attention lowers to \code{ex2},
this doubled-exp path is a measured hardware change that bears directly on Blackwell Ultra's
advertised $2\times$ attention throughput. The reducing TMEM load (\Cref{app:tmem}) is a second such
change. How much the two contribute to complete attention kernels depends on the kernel and the
workload. The uplift is confined to one SFU op and does not extend to the tensor core or to the SFU
as a whole. NVIDIA's Rubin material quotes exponential throughput doubled again ($2\times$ FP32,
$4\times$ BF16/FP16 over Blackwell)~\cite{nvidia_rubin_blog}. Rubin is thus the second consecutive
generation to invest in the attention-softmax path, consistent with the product-balance reading
(\Cref{app:outlook}).

\begin{finding}[title={Finding (Die-specific)}]
\gpuname{GB300} (Blackwell Ultra) changes several instruction rates relative to B200. Its measured per-SM tensor-core throughput matches B200 at every shared shape. The added $K{=}96$ dense-FP4 shape gives $1.33\times$ per SM per clock in the 1-SM probe
(\Cref{app:k96}) and $1.50\times$ in the later 2-SM check (\Cref{app:added}). It drops the INT8 \tcgen{} path and full-rate FP64, so FP64-dependent code that runs
on B200 is sharply slower on GB300. It adds two attention accelerators: doubled \code{ex2} throughput
and \codeb{tcgen05.ld.red}, a fused max-reducing Tensor-Memory load whose per-lane max is the
online-softmax row-max. All four traits appear on both sm\_103 parts, with or without Grace, and on
neither sm\_100 part (\gpuname{B200} on x86, \gpuname{GB200} on Grace). The $2{\times}2$ die $\times$
host design therefore ties them to the sm\_103a die (\Cref{tab:tensorcore,tab:cudacore,tab:coverage}).
\end{finding}

\begin{table}[tbp]
\centering
\caption{Attention forward throughput on the \gpuname{B200} reference (BF16, causal, 32 query heads,
batch 4), in TFLOPS across sequence length $\times$ head dim, for cuDNN (PyTorch SDPA) and
FlashAttention-4~\cite{flashattn4} (CuTeDSL). Per-part grids are in the artifact. Family-wide, the two
kernels track each other at $d{\le}128$ for sequences of 2k and longer, but not at 1{,}024 tokens
($d{=}64$: 396 vs 299). MHA/GQA/MQA agree to ${\sim}5\%$, and cuDNN collapses at $d{=}256$. FA4 lifts
that ceiling at long sequences wherever it ran (\gpuname{B200} ${\sim}3.3\times$, \gpuname{GB200}
${\sim}3.6\times$, \gpuname{B300} ${\sim}1.7\times$; not installed on \gpuname{GB300}). At 1{,}024
tokens and $d{=}256$, however, FA4 is the slower kernel (174 vs 293). The cuDNN peak as a fraction of
each part's own GEMM peak varies by part ($65/72/66/82\%$ on \gpuname{B200}/\gpuname{GB200}/\gpuname{B300}/%
\gpuname{GB300}). The companion serving study finds this spread library-confounded and not a die
effect. FA4 installs natively on x86 and aarch64.}
\label{tab:attnsweep}
\small
\begin{tabular}{@{}l r r r@{}}
\toprule
 & \multicolumn{3}{c}{head dim (cuDNN / FA4)} \\
\cmidrule(lr){2-4}
Seq len & 64 & 128 & 256 \\
\midrule
1{,}024  & 396 / 299 & 672 / 600 & 293 / 174 \\
4{,}096  & 779 / 719 & 1225 / 1215 & 375 / \textbf{600} \\
16{,}384 & 922 / 896 & 1357 / \textbf{1435} & 399 / \textbf{1092} \\
65{,}536 & 874 / 843 & 1306 / 1301 & 405 / \textbf{1315} \\
\bottomrule
\end{tabular}
\end{table}

\section{Hopper-Era Units on Blackwell: TMA, DSM, DPX}
\label{app:hopperera}

Blackwell retains the Hopper-era asynchronous-copy (TMA), thread-block-cluster (DSM), and
dynamic-programming (DPX) units. We re-evaluate them across the family to check continuity and flag
tuning-relevant differences. Their behavior is family-wide, and \Cref{tab:tma,tab:dsm,tab:dpx} give the per-part
values. None of the three is the focus of this paper, but each still matters for kernel tuning.

\subsection{Tensor Memory Accelerator (TMA)}

\begin{table*}[tbp]
\centering
\caption{Tensor Memory Accelerator (TMA) across the family. All cells are measured with the current
hardened probes (2026-07: a wider block sweep, which raised the 1D/2D peaks). Throughput is the peak
across the transfer-size sweep, and copy dimensionality dominates efficiency.
\gpuname{GB200}/\gpuname{GB300} track \gpuname{B200}. The standalone \gpuname{B300} node's
dimensioned-copy probes abort in \codeb{cuTensorMapEncodeTiled} (\code{invalid argument}, marked ---)
under both CUDA 13.0 and 13.1. The same probes pass on Grace-hosted sm\_103 under 13.0 (the
\Cref{tab:coverage} caption details the support matrix), so \gpuname{GB300} covers the sm\_103 die.
Uniform-access latency: all cells come from the icache-clean probe (\code{unroll 1}); fully unrolling
the timed chase added ${\sim}20$ cycles of instruction-fetch contamination on \gpuname{B200}. The
probe's cross-node/GPU spread is ${\sim}{\pm}2\%$, so single-digit-cycle cross-part deltas are noise.}
\label{tab:tma}
\small
\setlength{\tabcolsep}{4pt}
\begin{tabular}{@{}l r r r r@{}}
\toprule
Metric & \textbf{B200} & \textbf{GB200} & \textbf{B300} & \textbf{GB300} \\
\midrule
Uniform-access latency (cyc)   & 461.1 & 482.9 & 489.5 & 484.0 \\
1D copy throughput (TB/s)      & \textbf{0.81} & \textbf{0.85} & --- & \textbf{0.85} \\
2D copy throughput (TB/s)      & \textbf{6.73} & \textbf{6.92} & --- & \textbf{6.82} \\
3D copy throughput (TB/s)      & \textbf{2.32} & \textbf{2.49} & --- & \textbf{2.50} \\
\bottomrule
\end{tabular}
\end{table*}

The Tensor Memory Accelerator, introduced in Hopper for asynchronous bulk tensor copies, persists in
Blackwell. We re-evaluate it on sm\_100 with a uniform-access latency probe and throughput kernels
over 1D/2D/3D copies (\Cref{tab:tma}). Two observations carry over from Hopper. First, copy
dimensionality dominates achieved throughput. The 2D path peaks at
${\sim}\SI{6.73}{\tera\byte\per\second}$, the 3D path at ${\sim}\SI{2.32}{\tera\byte\per\second}$, and
the 1D path at only ${\sim}\SI{0.81}{\tera\byte\per\second}$, so tile-shape selection remains a
first-order tuning knob. Second, the uniform-access latency (${\sim}461$ cycles) sits above the L2
hit latency. This is consistent with TMA operating as an independent asynchronous engine rather than
as a low-latency load path.

\subsection{Distributed Shared Memory (DSM)}

\begin{table*}[tbp]
\centering
\caption{Distributed shared memory (DSM) across the family. Latency is SM$\to$SM within a cluster
(remote range over a size-4 cluster). Throughput is the peak at cluster size 2 and falls as the
cluster grows. Own-SM latency and peak DSM bandwidth are stable across the generation, and bandwidth
tracks SM count$\times$clock.}
\label{tab:dsm}
\small
\setlength{\tabcolsep}{4pt}
\begin{tabular}{@{}l r r r r@{}}
\toprule
Metric & \textbf{B200} & \textbf{GB200} & \textbf{B300} & \textbf{GB300} \\
\midrule
Latency, own SM (cyc)              & 38 & 32 & 38 & 32 \\
Latency, remote SM in cluster (cyc)& 207--236 & 207--226 & 227--235 & 213--226 \\
Throughput, pair (TB/s)            & 4.67 & 5.01 & 4.81 & 5.05 \\
Throughput, ring (TB/s)            & 4.67 & 5.02 & 4.81 & 5.05 \\
Throughput, broadcast (TB/s)       & 3.20 & 3.32 & 3.21 & 3.41 \\
\bottomrule
\end{tabular}
\end{table*}

Blackwell retains thread-block clusters and distributed shared memory, which lets an SM directly
access peer SMs' shared memory within a cluster. We measure SM-to-SM latency (one-to-all) and
throughput (pair, ring, broadcast) on sm\_100 (\Cref{tab:dsm}). Accessing an SM's own shared memory
costs ${\sim}38$ cycles, and reaching a peer SM in the same cluster costs ${\sim}207$--$236$ cycles.
That is roughly a $6\times$ increase, but it is still far below a global round trip through L2/DRAM,
which is the purpose of DSM. Throughput reaches ${\sim}\SI{4.67}{\tera\byte\per\second}$ for pair and
ring patterns at cluster size 2 and falls as the cluster grows. Broadcast is lower
(${\sim}\SI{3.2}{\tera\byte\per\second}$) due to contention at the source. This matches the Hopper
observation that DSM performance depends on the access pattern and the cluster size.

\subsection{DPX Instructions}

\begin{table*}[tbp]
\centering
\caption{DPX latency and aggregate throughput across the family (representative 32-bit
ops; 16-bit \code{s16x2} forms are within a few percent). Latency splits into two tiers by operation
complexity, independent of width and of chip: two-operand compares take $\sim$2 cyc, and fused
add--max/min and three-way ops take $\sim$4 cyc. Aggregate throughput (global-memory operands,
$2{\times}$SM blocks) mirrors those tiers. Throughput tracks SM count$\times$clock: \gpuname{GB200}
and both sm\_103 parts lead \gpuname{B200} at an unchanged per-SM rate.}
\label{tab:dpx}
\small
\setlength{\tabcolsep}{4pt}
\begin{tabular}{@{}l r r r r r@{}}
\toprule
 & Latency & \multicolumn{4}{c}{Throughput (inst/cyc)} \\
\cmidrule(lr){3-6}
Instruction (representative) & (cyc) & \textbf{B200} & \textbf{GB200} & \textbf{B300} & \textbf{GB300} \\
\midrule
\code{vibmax\_s32}      & 2.0 & 10120 & 10462 & 10271 & 10473 \\
\codeb{vimax\_s32.relu}  & 2.0 & 10104 & 10417 & 10287 & 10479 \\
\codeb{viaddmax\_s32}    & 4.0 & 8983  & 9440  & 9355  & 9525  \\
\codeb{viaddmin\_s32}    & 4.0 & 9158  & 9533  & 9369  & 9539  \\
\code{vimax3\_s32}      & 4.0 & 9128  & 9538  & 9364  & 9539  \\
\bottomrule
\end{tabular}
\end{table*}

DPX instructions accelerate dynamic-programming primitives on 16- and 32-bit integers: fused
add--max/min and three-way max, with optional ReLU (\Cref{tab:dpx}). Latency falls into two tiers by
operation complexity. Two-operand compares (\code{vibmax}, \code{vimax.relu}) complete in ${\sim}2$
cycles, while fused add--max/min and three-way operations (\code{viaddmax}, \code{viaddmin},
\code{vimax3}) take ${\sim}4$ cycles. On \gpuname{B200} we observe no latency difference between the
16-bit (\code{s16x2}) and 32-bit (\code{s32}) forms, and no extra cost for the ReLU variants.
Aggregate throughput (right columns of \Cref{tab:dpx}; all SMs, global-memory operands, $2{\times}$SM
blocks) mirrors the latency tiers. Two-operand compares sustain ${\sim}10.1$k inst/cycle, and fused or
three-way ops ${\sim}9.0$--$9.2$k. \gpuname{GB300} keeps the same ordering at higher absolute rates
(${\sim}10.5$k vs ${\sim}9.5$k), in line with its larger SM count. (These probes are driven at
$2{\times}$ the SM count so that they scale with the chip. An earlier fixed block count under-drove
them by ${\sim}11$--$15\%$.)

\begin{finding}[title={Finding (Family-wide)}]
The Hopper-era units keep their tuning-relevant behavior on Blackwell. Copy shape still dominates TMA
throughput, peer-SM access over DSM stays far cheaper than a global round trip, and DPX latency
depends on operation complexity but not on operand width.
\end{finding}

\subsection{Additional microarchitectural coverage}
\label{app:coverage}
For completeness, we characterize several further Blackwell features that lie outside the paper's
tensor-core and memory focus (\Cref{tab:coverage}). The \emph{special-function unit} (MUFU) issues
the transcendental approximations at a measured ${\sim}16$ op/clk/SM (issue throughput from a long
independent-issue chain; one per bank, matching the FMA-quarter SFU width). Its dependent-chain
latency, measured separately for each opcode family, is ${\sim}39$--$41$ cycles for
\code{ex2}/\code{lg2}/\code{rcp}/\code{rsqrt} and ${\sim}23$ for \code{sin}/\code{cos}. This path is on
the critical loop of LLM kernels: \code{ex2} backs FlashAttention softmax
($e^{x}{=}\code{ex2}(x\log_2 e)$), and \code{sin}/\code{cos} back RoPE.
\begin{table}[tbp]
\centering
\caption{Special-function unit (MUFU) \code{approx.f32} throughput and latency across the family. Most
ops issue at 16 op/clk/SM (a quarter-warp per clock), and \code{rcp} is the only op below peak
(${\sim}14.7$) on every part. On the Ultra (sm\_103) parts \gpuname{B300}/\gpuname{GB300}, the
\code{ex2} rate doubles to 32 while \code{lg2}/\code{rsqrt}/\code{sin}/\code{cos} stay at 16. This
\code{ex2}-specific uplift backs the attention-softmax path (\code{exp}$=$\code{ex2}$(x\log_2 e)$) and
matches the SFU row of \Cref{tab:cudacore}. On sm\_103 the \code{rcp}/\code{rsqrt} latencies are
${\sim}1$ cyc higher and the \code{ex2}/\code{lg2} chain ${\sim}1$ cyc lower ($39.1\to38.1$). (By
construction, \code{ex2} and \code{lg2} share one combined dependent-chain latency.)}
\label{tab:mufu}
\small
\setlength{\tabcolsep}{5pt}
\begin{tabular}{@{}l r r r r@{}}
\toprule
\code{approx.f32} op & \textbf{B200} & \textbf{GB200} & \textbf{B300} & \textbf{GB300} \\
\midrule
\multicolumn{5}{@{}l}{\emph{Throughput (op/clk/SM)}}\\
\code{ex2}   & 16.0 & 16.0 & \textbf{32.0} & \textbf{32.0} \\
\code{lg2}   & 16.0 & 16.0 & 16.0 & 16.0 \\
\code{rcp}   & 14.7 & 14.6 & 14.8 & 14.8 \\
\code{rsqrt} & 16.0 & 16.0 & 16.0 & 16.0 \\
\code{sin}   & 16.0 & 16.0 & 16.0 & 16.0 \\
\code{cos}   & 16.0 & 16.0 & 16.0 & 16.0 \\
\midrule
\multicolumn{5}{@{}l}{\emph{Latency (clk/op)}}\\
\code{ex2}/\code{lg2} & 39.1 & 39.1 & 38.1 & 38.1 \\
\code{rcp}            & 41.1 & 41.2 & 42.2 & 42.2 \\
\code{rsqrt}          & 39.1 & 39.2 & 40.2 & 40.2 \\
\code{sin}            & 23.0 & 23.0 & 24.0 & 24.0 \\
\code{cos}            & 23.0 & 23.0 & 24.0 & 24.0 \\
\bottomrule
\end{tabular}
\end{table}

We measure all six \code{approx.f32} ops across the family (\Cref{tab:mufu}). On every part, \code{rcp}
is the one op below the 16-lane peak (${\sim}14.7$ op/clk/SM). On the Blackwell-Ultra (sm\_103) parts
\gpuname{B300}/\gpuname{GB300}, the \code{ex2} rate doubles to $32$ op/clk/SM while
\code{lg2}/\code{rsqrt}/\code{sin}/\code{cos} hold at $16$. This \code{ex2}-specific uplift on the
attention-softmax path is the effect seen in \Cref{tab:cudacore} and analyzed in \Cref{app:ultra}.

\emph{Atomics} show the expected contention structure. Scattered global \code{atomicAdd} peaks at
${\sim}1077$ G-atomics/s, but a single contended address serializes to $49$ G/s (\code{int}).
Contended \code{float} collapses much further, to $0.65$ G/s under the same all-lanes-one-address
pattern, consistent with a serialized floating-point retry path. Shared-memory \code{int} atomics
show no contention penalty (hardware aggregation). These results are a concrete warning for
reduction and histogram kernels. The hardware \emph{warp reduction} \code{redux.sync} (add/min/max
measured separately) costs 18 (min/max) to 44 (add) cycles, against 145 for the standard five-step
shfl-xor tree over a warp that it replaces. The $3$--$8\times$ gain is worth taking in
block-reduction epilogues. \emph{Persisting L2}: Blackwell can set aside up to 79 of the 126.5 MB L2
(\code{cudaAccess\allowbreak PolicyWindow}). In a controlled hot/cold-reuse benchmark (hardened
full-256-MiB cold-stream variant, $N{=}8$), marking a reused 64 MB region as persisting keeps it
resident against a competing 256 MB stream. The resulting throughput gain is $1.09\times$, identical
on all four parts. The gain is specific to this benchmark; an earlier $1.26$ figure predated the
probe hardening. Persisting L2 therefore modestly improves cache retention in this benchmark.

On the \emph{TMA} egress and cluster paths, tile stores reach $8.0$ TB/s (against $6.73$ TB/s for 2D
tile loads), and async reduction-stores reach $6.4$ TB/s, on par with the plain-load rate. The
convolution-oriented im2col load runs at $3.89$ TB/s, a ${\sim}40\%$ gather penalty relative to tiled
loads. \gpuname{GB200} reproduces the penalty (4.06 vs 6.92 TB/s, ${\sim}41\%$); an earlier $8.9$
figure predated the cold-walk probe fix and was inflated by L2 row reuse. Multicast delivers one
global tile to a whole CTA cluster and cuts HBM-read traffic by the cluster size ($8\times$ at
cluster $8$) for the same shared-memory fill. It acts as a bandwidth multiplier for cluster-broadcast
operands and complements the DSM results (\Cref{app:hopperera}).

At the system level, fifth-generation \emph{NVLink} sustains ${\sim}779$ GB/s per direction ($1.55$
TB/s bidirectional) GPU-to-GPU. The rate is uniform across pairs (a flat NVSwitch fabric) and is
${\sim}3.7\times$ the Grace--C2C link (\Cref{app:platform}). The host link on the x86 parts is
\emph{PCIe} Gen5. Pinned transfers reach ${\sim}52$/$53$ (\gpuname{B200}) and ${\sim}56$/$57$ GB/s
(\gpuname{B300}) H2D/D2H, ${\sim}2$--$5\times$ the pageable rate, which is the standard staging
penalty. On the Grace parts (\gpuname{GB200}/\gpuname{GB300}), the same \code{cudaMemcpy} host path
traverses coherent NVLink-C2C instead of a discrete PCIe link. The pinned${\approx}$pageable rates
show this, since pinning barely helps a coherent link. The on-package Grace--C2C path
(\Cref{app:platform}) replaces PCIe entirely and runs at roughly $2$--$4\times$ the x86 parts' Gen5
host-link rates (\Cref{tab:gracec2c}).

Two multi-GPU communication layers round out the interconnect picture, one per programming model.
\emph{NCCL} collectives, which carry tensor-parallel traffic, reach an all-reduce bus bandwidth of
${\sim}718$ GB/s at 1\,GiB across all eight GPUs. That is ${\sim}92\%$ of the point-to-point NVLink
bandwidth, so this collective uses most of the measured point-to-point NVLink bandwidth. The largest messages climb further, to
${\sim}812$ GB/s at the 8--32\,GiB knee. All-gather and reduce-scatter sustain ${\sim}619$/$643$ GB/s
at the same 1\,GiB point ($671$/$694$ at 32\,GiB), and small messages are latency-bound. NCCL's
default tuner picks NVLS only where it wins. Forcing \codeb{NCCL\_ALGO=NVLS} on \gpuname{B200}
matches the default on all-reduce ($814$ vs $812$) but degrades all-gather/reduce-scatter
($461$/$582$ vs $671$/$694$). On the 8-GPU \gpuname{B300}, NVLS wins all-reduce outright ($843$ vs
Ring $691$, $+22\%$), and on the 4-GPU Grace parts it wins nothing. This pattern is consistent with
the in-switch reduction's advantage growing with ring length. \emph{NVSHMEM} exposes the
complementary GPU-initiated, one-sided model on which MoE expert-parallel dispatch (e.g.\ DeepEP)
and transfer libraries such as NIXL build. A ring \code{put} saturates a single NVLink at
${\sim}760$ GB/s, and an eight-way all-to-all dispatch sustains ${\sim}441$ GB/s per-PE egress. A
GPU-issued small \code{put}+\code{quiet} completes in ${\sim}1.9\,\mu$s. This fine-grained,
kernel-issued latency suits latency-sensitive expert routing, where a host-launched collective
would stall the SM.

Underneath both sits the NVLink-SHARP \emph{NVLS multicast} primitive. With a multicast object
(\code{cuMulticast}) bound across all eight GPUs, \codeb{multimem.ld\_reduce} (in-switch all-reduce)
and \code{multimem.st} (broadcast) sustain ${\sim}725$ and ${\sim}718$ GB/s aggregate. These rates
match the NCCL all-reduce bus bandwidth above, which is built on this same hardware in-network
reduction. The primitive also works at rack scale. On the \gpuname{GB200} NVL72 rack, a single
multicast object bound across nodes asymptotes at ${\sim}746$ GB/s aggregate by 68 GPUs, within $3\%$
of its 8-rank value (\Cref{fig:commmultimem}). Forcing NCCL's algorithm choice shows the NVLS
advantage over software Ring growing from $+21\%$ at 8 GPUs to $+33\%$ at 68 (\Cref{fig:commalgo}).
The same rack also shows what the NVLink domain is worth against the node-crossing alternative. With
the ComputeDomain removed, the identical 8-GPU/2-node collectives ride InfiniBand at its own 4-rail
line rate and lose $2.5$--$8\times$ per op (\Cref{fig:commib}, \Cref{fig:commscaling}).
\Cref{fig:commplateau} shows the residual AG/A2A rank-count plateaus.

On the standalone \gpuname{B200}'s InfiniBand fabric (\Cref{app:platform},
\Cref{fig:commb200scaleout}), SHARP in-network reduction is real but bounded, and it is easy to
mismeasure. Under NCCL's default tuner, our two-node probe allocates a SHARP tree (genuine
\codeb{sharp\_job\_id}/quota grants) yet leaves traffic on Ring ($378.9$ vs.\ $377$--$384$ GB/s). The
offload engages only when CollNet is explicitly selected, as in the imported 64-node sweeps of
\Cref{fig:commb200scaleout} ($546$--$606$ GB/s on 32\,GiB all-reduce). Even when engaged, it does not
help all-gather (${\sim}330$ vs.\ Ring's ${\sim}380$), which has no reduction step to offload. The
same cluster's operational logs record a $9$--$13\%$ regression on an FSDP-heavy 70B training run
under the SHARP environment (SHARP-on 1412 vs ring-only 1557--1614 TFLOP/s/GPU across the series'
two controls). Training emits small fp32 and gather/scatter-shaped messages, which the tuner never
routes to CollNet. NVSHMEM's GPU-initiated IBGDA transport likewise performs on par with the default
proxy-thread IBRC path for the expert-parallel dispatch pattern ($196.3$ vs.\ $192.8$ GB/s put
bandwidth; all-to-all identical).

At the library tier, \emph{DeepEP}, the standard MoE expert-parallel dispatch/combine library, is
itself built on NVSHMEM. Its legacy path runs on \gpuname{B200} at ${\sim}490$/$383$ GB/s
dispatch/combine for the DeepSeek-V3 MoE shape (4096 tokens, hidden 7168, top-8, 256 experts; all
correctness cases pass). This tracks the raw all-to-all primitive it rides on. Its optimized V2
(``elastic'') backend uses counted-write dispatch/combine kernels. These require the fabric PTX
gated on CUDA${\geq}13.3$ together with NVIDIA's NCCL-EP source release
(\codeb{ncclCommProperties}/GIN device APIs). Both are absent in our pinned CUDA-13.1
environment. On a CUDA-13.3 \gpuname{B200} node, V2 raises dispatch/combine to ${\sim}740$/$725$ GB/s
(${\sim}1.5\times$/$1.9\times$ over legacy, ${\sim}2.1\times$ on format-matched FP8 dispatch), which
matches DeepEP's published SM100 peak. The full \num{144}-mode sweep ran without error. V2 thus
roughly doubles per-format dispatch and lifts the library tier to the NVLS/NCCL ceiling of
\Cref{tab:commladder}. We report V2 on \gpuname{B200} only, because its CUDA-13.3 and NVLink-fabric
(IMEX) prerequisites leave cross-chip V2 as future work. \Cref{tab:commladder} summarizes the full
transport$\to$runtime$\to$library layering.

The hardware \emph{Decompression Engine} (exposed via \code{cuMemBatch\allowbreak DecompressAsync})
supports DEFLATE, Snappy, and LZ4. It decompresses DEFLATE at ${\sim}101$ GB/s of decompressed output,
fully offloaded from the SMs. The test decompresses a \num{256}\,MiB batch of a semi-repetitive,
${\sim}3$--$4\times$-compressible corpus into a device-resident, HW-decompress-capable memory pool
(\codeb{cudaMemPoolCreateUsageHwDecompress}).

We also benchmarked \emph{Cluster Launch Control} (\codeb{clusterlaunchcontrol.try\_cancel}) against
fixed-grid and manual grid-stride baselines under uniform and skewed (heavy-tail) work. The grid is
oversubscribed to $3\times$ the resident-block capacity so that cancellations actually occur. The
probe prints its steal count ($4{,}736$ of $7{,}104$ logical blocks stolen per run on \gpuname{B200}).
It rejects a run with zero steals, because a grid that fits into residency silently reduces the CLC
schedule to the fixed grid. An earlier revision of this probe had that defect. With real
cancellations, the hardware steal path has a cost on compute-bound blocks. Stolen work executes in
the canceling CTA instead of where the scheduler would place a fresh block. CLC runs
${\sim}1.3\times$ slower than the plain grid on uniform work and $1.5$--$1.9\times$ slower under heavy
skew, while manual grid-stride stealing pays a global-atomic contention cost ($4.1\times$ on uniform).
All three other parts reproduce both ratios ($1.3\times$ uniform, $1.8$--$1.9\times$ skewed) with the
same two-thirds steal fraction ($4{,}864$ of $7{,}296$ on the 152-SM Grace parts). The behavior is
therefore family-wide, across both dies and both hosts. For compute-bound blocks, the plain-grid hardware
scheduler is already the best placement engine. These compute-bound tests favor the plain grid; possible benefits for other workloads or launch-limited waves require separate measurement. These are scope-limited coverage points;
scripts and raw data are in the artifact.
\begin{table*}[tbp]
\centering
\caption{Additional microarchitectural coverage across the family: SFU, atomics, register-file
operand bandwidth, TMA egress and cluster/convolution modes, interconnect, and the decompression
engine; analysis in Appendix~\ref{app:hopperera}. Columns are grouped by die (sm\_100:
\gpuname{B200}/\gpuname{GB200}; sm\_103: \gpuname{B300}/\gpuname{GB300}). The sm\_103 \code{ex2}
doubling and \codeb{tcgen05.ld.red} addition mirror its INT8 drop (\Cref{tab:tensorcore},
\Cref{app:ultra}). \textbf{---}~= probe did not run there. The \gpuname{B300} TMA-variant and
decompression dashes come from an x86-host driver-API quirk. The \codeb{cuTensorMapEncodeTiled}\,/\,%
\codeb{cuMemBatchDecompressAsync} calls fail on x86 sm\_103 under CUDA 13.0 and 13.1 but pass on
Grace sm\_103 under 13.0 and on sm\_100 under both. \gpuname{GB300} therefore covers the die. NVSHMEM was
not built on \gpuname{GB300}.
$^\S$~The Grace parts' \code{cudaMemcpy} host path is coherent NVLink-C2C instead of PCIe
(pinned${\approx}$pageable; \Cref{tab:gracec2c}); the x86 parts show the true PCIe Gen5 signature.
$^\dagger$~8 GPUs (\gpuname{B200}/\gpuname{B300}) vs 4 (\gpuname{GB200}/\gpuname{GB300});
busbw is not directly comparable. $^{\ddagger}$~Extended collectives at 32\,GiB, default algorithm
(same GPU-count caveat).}
\label{tab:coverage}
\small
\setlength{\tabcolsep}{3.5pt}
\begin{tabular}{@{}l l r r r r@{}}
\toprule
Feature & Metric & \gpuname{B200} & \gpuname{GB200} & \gpuname{B300} & \gpuname{GB300} \\
\midrule
SFU \code{ex2}            & throughput (op/clk/SM)   & 16 & 16 & \textbf{32} & \textbf{32} \\
SFU (\code{ex2};\,\code{sin}) & latency (cyc)        & 39/23 & 39/23 & 38/24 & 38/24 \\
Atomics (global \code{int}) & scatter/same (G/s)     & 1077/49 & 1175/47 & 1106/49 & 1246/50 \\
Atomics (global \code{f32}) & scatter/same (G/s)     & 1077/0.65 & 1179/0.64 & 1108/0.66 & 1247/0.67 \\
Warp reduce               & \code{redux}/shfl (cyc)  & 18--44/145 & 18--44/145 & 18--44/145 & 18--44/145 \\
Persisting L2             & hot-reuse ($\times$)     & \textbf{1.09} & \textbf{1.09} & \textbf{1.09} & \textbf{1.09} \\
Register file (FFMA)      & operand BW (B/clk/SM)    & 1982 & 1988 & 1990 & 1988 \\
TMEM copy (\code{cp})     & smem$\to$TMEM (TB/s)     & 17.7 & 19.1 & 18.3 & 19.2 \\
TMEM \code{ld.red} (max)  & lat;\,BW vs plain \code{ld} & \emph{unsup.} & \emph{unsup.} & \textbf{$+2.0$c;\,$-9\%$} & \textbf{$+2.0$c;\,$-9\%$} \\
TMA load (2D tile)        & BW (TB/s)                & \textbf{6.73} & \textbf{6.92} & --- & \textbf{6.82} \\
TMA store (2D tile)       & BW (TB/s)                & 8.0 & 8.3 & --- & 8.5 \\
TMA reduce-store (add)    & BW (TB/s)                & 6.4 & 6.6 & --- & 6.8 \\
TMA im2col load           & BW (TB/s)                & \textbf{3.89} & \textbf{4.06} & --- & \textbf{4.16} \\
TMA multicast             & read amp.\ (clstr 8)     & $8\times$ & $8\times$ & --- & $8\times$ \\
NVLink-5 P2P              & uni/bidir (GB/s)         & 779/1551 & 780/1551 & 779/1550 & 780/1552 \\
PCIe host (pinned)        & H2D/D2H;bidir (GB/s)     & \textbf{55/57;98} & 211/193;342$^\S$ & 56/57;98 & 126/124;223$^\S$ \\
PCIe host (pageable)      & H2D/D2H (GB/s)           & \textbf{13/17} & \textbf{191/192}$^\S$ & \textbf{12/9} & \textbf{136/138}$^\S$ \\
NCCL all-reduce$^\dagger$ & busbw @1 GiB (GB/s)      & 718 & 638 & 735 & 654 \\
NCCL AG/RS/A2A$^{\ddagger}$ & busbw @32 GiB (GB/s)   & 671/694/664 & 648/664/616 & 675/696/651 & 652/678/622 \\
NCCL bcast/reduce$^{\ddagger}$ & busbw @32 GiB (GB/s) & 687/705 & 654/686 & 679/697 & 685/699 \\
NVSHMEM                   & put BW; lat ($\mu$s)     & 760; 1.9 & 761; 2.1 & 759; 2.2 & --- \\
NVLS$^\dagger$            & ld\_reduce/bcast (GB/s)  & 725/718 & 702/717 & 586/601 & 699/718 \\
Decompression Engine      & DEFLATE (GB/s)           & 101 & 100 & --- & 104 \\
\bottomrule
\end{tabular}
\end{table*}

\section{Platform Integration: Grace-C2C, NVLink, GPUDirect}
\label{app:platform}

Half of the Blackwell family is Grace-hosted: \gpuname{GB200} and \gpuname{GB300} replace the x86
host and its PCIe link with a Grace CPU over coherent NVLink-C2C. This section asks what that host
integration changes. The evidence throughout is the matched same-die contrast: \gpuname{B200}
vs.\ \gpuname{GB200} on the sm\_100 die and \gpuname{B300} vs.\ \gpuname{GB300} on
sm\_103. We call a pattern host-related when it appears on both Grace systems and neither x86 system; the configurations are not otherwise identical. The section covers three host-side behaviors: the coherent C2C path
itself, what that path is worth end-to-end in beyond-HBM serving, and the host's I/O topology. On
the C2C path, the GPU dereferences Grace LPDDR5X directly with a per-socket NUMA gradient. The
\code{cudaMemcpy} host path shows pinned${\approx}$pageable, unlike the PCIe signature on the x86
parts (\Cref{tab:coverage}). The I/O topology covers GPUDirect RDMA and storage and, on the
\gpuname{GB200} NVL72 platform, the rack-scale NVLink domain. Die-attributed behaviors are covered
with their subsystems (\Cref{app:tmem,app:ultra}); \Cref{sec:datamovement} consolidates the
attribution.

\subsection{\texorpdfstring{Grace$\leftrightarrow$Blackwell NVLink-C2C}{Grace-Blackwell NVLink-C2C}}
\begin{table*}[tbp]
\centering
\caption{Grace$\leftrightarrow$Blackwell coherent NVLink-C2C on both Grace-hosted parts: the GPU
dereferences Grace LPDDR5X directly via ATS; \emph{local} = the GPU's own Grace socket,
\emph{remote} = the far socket. Latency ratios use the randomized cold-line probe (the cold-line rows).
Every row of that probe pays DRAM plus address translation identically. Its on-package HBM reference
($372$/$369$\,ns) therefore sits above \Cref{tab:memory}'s warmed asymptote by the per-hop
translation cost, and the C2C/HBM ratios are like-for-like. The managed Grace-resident row is
measured under rapid back-to-back \codeb{cudaMallocManaged}; \Cref{app:platform} analyzes it,
including the sm\_103-only $211\!\to\!91$ collapse.}
\label{tab:gracec2c}
\small
\begin{tabular}{@{}l r r r r@{}}
\toprule
 & \multicolumn{2}{c}{\gpuname{GB200}} & \multicolumn{2}{c}{\gpuname{GB300}} \\
\cmidrule(lr){2-3}\cmidrule(lr){4-5}
Probe & local & remote & local & remote \\
\midrule
\code{cudaMemcpy} H2D / D2H (GB/s)     & \textbf{211 / 194} & 125 / 124 & \textbf{211 / 194} & 126 / 124 \\
\code{cudaMemcpy} bidirectional (GB/s) & \textbf{342}       & 222       & \textbf{342}       & 221 \\
Kernel stream read / write (GB/s)      & \textbf{211 / 194} & 126 / 122 & \textbf{211 / 194} & 126 / 122 \\
Load latency, seq.\ probe (ns)         & \textbf{666}       & 1029      & \textbf{516}       & 879 \\
Load latency, seq.\ probe (cycles)     & \textbf{1374}      & 2123      & \textbf{1068}      & 1820 \\
Load latency, cold-line probe (ns)     & \textbf{903}       & 1286      & \textbf{809}       & 1110 \\
\quad same-probe HBM ref.\ (ns / ratio) & \multicolumn{2}{c}{372\quad ($2.4\times$ / $3.5\times$)} & \multicolumn{2}{c}{369\quad ($2.2\times$ / $3.0\times$)} \\
Managed cold migrate CPU$\to$GPU (GB/s)& \textbf{7.4}       & ---       & \textbf{8.3}       & --- \\
Managed Grace-resident read (GB/s)     & \textbf{211}       & ---       & \textbf{91}        & --- \\
\bottomrule
\end{tabular}
\end{table*}

\begin{figure}[tbp]
\centering
\begin{tikzpicture}
\begin{axis}[
    width=\columnwidth, height=4.8cm,
    ybar, bar width=11pt,
    ylabel={Bandwidth (GB/s)},
    ymin=0, ymax=470,
    symbolic x coords={H2D,D2H,Bidir.},
    xtick=data,
    nodes near coords, nodes near coords style={font=\scriptsize, /pgf/number format/1000 sep={}},
    every node near coord/.append style={anchor=west, rotate=90},
    enlarge x limits=0.3,
    tick label style={font=\small},
    label style={font=\small},
    legend style={at={(0.98,0.98)}, anchor=north east, font=\small, draw=none, fill=none},
    legend cell align=left,
    ymajorgrids, grid style={gray!20},
]
\addplot[fill=cFP8, draw=cFP8!70!black] coordinates {(H2D,211) (D2H,194) (Bidir.,342)};
\addlegendentry{Local Grace}
\addplot[fill=cNVFP4, draw=cNVFP4!80!black, postaction={pattern=north east lines, pattern color=white}] coordinates {(H2D,126) (D2H,124) (Bidir.,221)};
\addlegendentry{Remote Grace}
\end{axis}
\end{tikzpicture}
\caption{Grace$\leftrightarrow$Blackwell coherent C2C copy bandwidth on \gpuname{GB300} by NUMA
distance (\code{cudaMemcpy}; kernel-streaming agrees at 211/194 vs 126/122 GB/s read/write). The
GPU's local Grace socket sustains ${\sim}1.7\times$ the far socket's bandwidth. GPU$\to$Grace load
latency shows the same gradient. The randomized cold-line probe puts it at $2.2\times$ (local) /
$3.0\times$ (remote) relative to its own same-probe HBM reference on \gpuname{GB300}
($2.4\times$/$3.5\times$ on \gpuname{GB200}; \Cref{tab:gracec2c}). Local C2C read
(${\sim}211$ GB/s) is ${\sim}4\times$ a PCIe-Gen5 host link but only ${\sim}3\%$ of local HBM
($7.0$ TB/s).}
\label{fig:c2cnuma}
\end{figure}
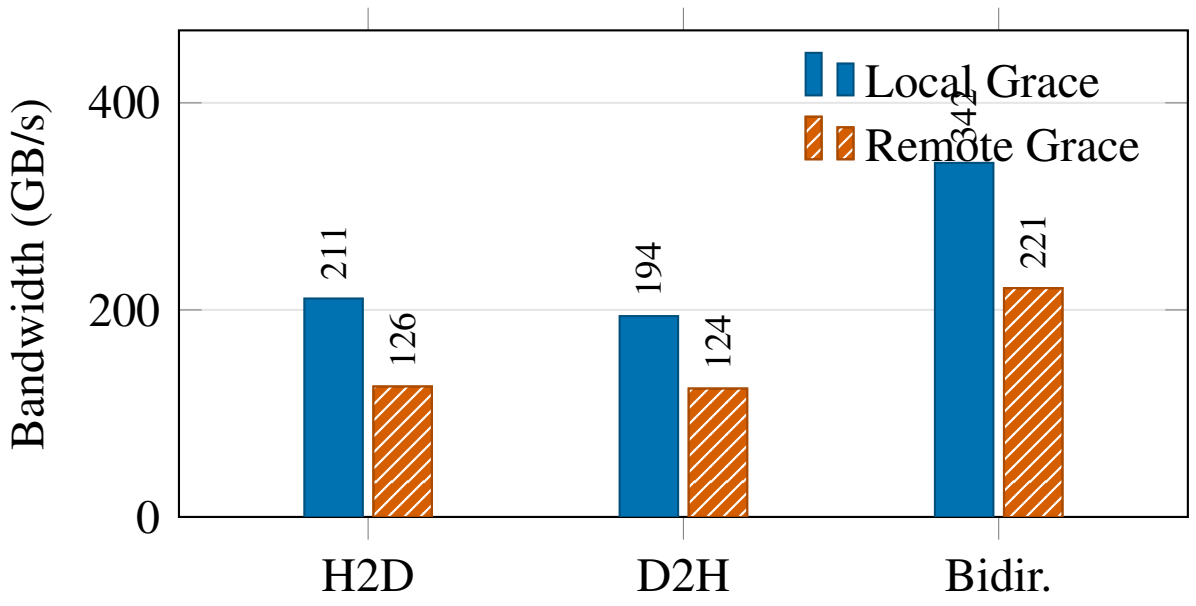

\gpuname{GB300} joins a Grace CPU (Neoverse-V2, dual LPDDR5X NUMA nodes) to Blackwell over coherent
NVLink-C2C; the GPU dereferences pageable Grace memory directly via ATS. \Cref{tab:gracec2c}
characterizes this path and \Cref{fig:c2cnuma} plots the bandwidth by NUMA distance. Local-socket
copy bandwidth reaches 211/194 GB/s H2D/D2H (${\sim}4\times$ a PCIe-Gen5 host link) with a 342 GB/s
bidirectional peak. GPU$\to$Grace load latency is 516 ns local / 879 ns remote (sequential probe).
An on-package HBM reference, measured by the same randomized cold-line pointer-chase, takes 372 ns
on \gpuname{GB200}. That probe pays address translation on every hop, so all rows compare
like-for-like. Against this reference, C2C costs $2.4\times$ (local) / $3.5\times$
(remote) the HBM latency. Unlike our L2 probe (\Cref{sec:datamovement}), C2C shows a clear near/far NUMA signal: the
local socket has ${\sim}1.7\times$ the remote's bandwidth and ${\sim}0.6\times$ its latency. A second
Grace-Blackwell node, \gpuname{GB200} (sm\_100), reproduces the gradient (local $666$ / remote $1029$
ns, identical $211/194$ GB/s copy BW; \Cref{tab:gracec2c}). The C2C behavior therefore holds on both
the sm\_100 and the sm\_103 Grace part. The one divergence is the managed (\codeb{cudaMallocManaged})
Grace-resident read. Under rapid back-to-back allocation, \gpuname{GB300} drops
from $211$ to $91$ GB/s, whereas \gpuname{GB200} holds the full $211$ GB/s under the identical
protocol. This slowdown is therefore not shared by both Grace systems under the tested protocol.
However, no x86 platform exposes the same coherent host-memory path, and driver and firmware differ
by platform. We therefore report a slowdown specific to the tested \gpuname{GB300} platform, with unresolved hardware or software causes (\Cref{sec:datamovement}).

\begin{finding}[title={Finding (Host-specific)}]
On Grace-Blackwell parts, coherent NVLink-C2C gives the GPU direct access to Grace LPDDR5X at
${\sim}211$ GB/s (${\sim}4\times$ PCIe-Gen5) with a clean per-socket NUMA gradient. NUMA placement therefore needs to be measured when the working set exceeds HBM capacity.
\end{finding}

We also probed whether LLM serving exercises this link. At 8B we could not put it on the path:
\gpuname{Llama-3.1-8B} batch-1 decode was flat across socket and nominal offload budget
(${\sim}3.53$ ms/tok, ${\pm}0.3\%$; \texttt{-{}-cpu-offload-gb} 0--15). The model fitting in HBM
does not explain this flatness. vLLM 0.24.0's UVA offloader is budget-driven and pins the first $N$
GiB of decoder-layer parameters in host memory regardless of HBM headroom. A 15 GiB budget actually
streamed over C2C would cost ${\ge}66$ ms/tok at 211 GB/s. Those runs were logged at WARNING level
and record neither offloaded bytes nor GPU-resident weight memory. Weight residency is therefore
unverified, and we treat the 8B result as an inconclusive null. The beyond-HBM analysis rests
instead on the MoE runs, where the engine log confirms the spill (\emph{Total CPU offloaded
parameters: 200.24 GiB}; \emph{Model loading took 213.17 GiB} GPU-resident against a ${\sim}413$ GiB
model).

We force the beyond-HBM regime with a ${\sim}413$ GiB MXFP8 MoE (Minimax-M3) on one GB300. The
offload budget (\texttt{-{}-cpu-offload-gb}) must then place ${\sim}200$ GiB on Grace (verified: 213
GiB GPU-resident $\ll$ model size), which puts C2C on the critical path. Batch-1 decode runs at
${\sim}161$ ms/tok, ${\sim}45\times$ the HBM-resident 8B rate. This cross-model comparison does not isolate the C2C cost; the same-model control is described below. \Cref{tab:gracec2cserving} sweeps this regime over batch size and
Grace-socket placement. The near/far gradient appears end-to-end, and its size depends on
concurrency. At batch~1, decode is latency-bound and the remote hop barely registers ($1.10\times$).
As concurrency rises, decode becomes bandwidth-bound on the C2C stream.

The ${\sim}200$ GiB spill is a pool, and a decode step reads only part of it. vLLM 0.24.0's
offloader pins decoder layers in index order until the budget is met, so roughly the first 28 of the
57 MoE layers live on Grace. Only the experts routed in those layers cross the link in each step. We
have not measured that traffic. An expected-value estimate rests on stated assumptions: uniform,
independent top-4 routing over 128 experts, layer-ordered offload, no routing correlation or expert
caching, and ${\sim}60$ MB per MXFP8 expert (pool$/(28{\cdot}128)$). It gives
$128\,[1-(1-4/128)^{B}]\approx 4/15/29$ distinct experts per layer at batch $B{=}1/4/8$, i.e.\
${\sim}7/26/48$ GB per decode step (${\sim}30/120/230$ ms at 211 GB/s). The architecture comes from
the public MiniMax-M3 config (60 layers, 128 routed experts, top-4, one shared expert); the served
checkpoint is a private MXFP8 snapshot of the same architecture.

The measurement is consistent with routed C2C traffic growing with batch. Pinning the pool to the
remote Grace socket costs $1.10\times$ at batch~1 but $1.84\times$ and $1.82\times$ at batch~4 and~8.
At batch~8 it cuts total-token (in$+$out) throughput from 71.7 to 39.5 tok/s. The agreement is only
qualitative. Under a same-bytes model,
$T_{\mathrm{far}}/T_{\mathrm{near}}=(T_0+D/126)/(T_0+D/211)\le1.675$ for any socket-independent
$T_0\ge0$, yet the measured ratio exceeds that bound. The per-step increment from batch~1 to~4 is also
$5.8\times$ larger on the far socket ($+178$ vs $+31$ ms/step; $2.7\times$ on \gpuname{GB200}), where
the same model bounds it by the link ratio. The far socket therefore costs more than its streaming or
load-latency constant predicts. Candidate mechanisms include latency-bound expert gathers,
address-translation misses, and the host process (scheduler, eager launches) being pinned to the far
socket by \texttt{-{}-cpunodebind}; we do not separate them here. \gpuname{GB200} (sm\_100) reproduces
the same shape ($1.19\times/1.71\times/1.73\times$ at batch $1/4/8$) despite forcing a larger
269~GiB spill (budget 265) onto its smaller 184~GiB HBM part. This is consistent with a Grace-C2C
placement effect shared across the family rather than an sm\_103 quirk. \gpuname{GB200}'s
$1.71$--$1.73\times$ also sits at or above its $211/125=1.69$ streaming bound.

The same-model HBM-resident (zero-C2C) control gives a counterintuitive result. Serving the full
413~GiB model HBM-resident across two GPUs (TP${=}2$, 207~GiB each, nothing on Grace) yields a
batch-1 whole-generation-call time of $10.96$\,s for the in128/out64 workload. That is ${\sim}13\%$
slower than the single-GPU local-Grace-spill case ($9.72$\,s) and on par with remote spill
($11.14$\,s). At low batch, spill-on-one-GPU is no slower than shard-on-two. Under the routing
assumptions above, MoE sparsity bounds the expected per-token bytes streamed from Grace to
${\sim}7$ GB (${\sim}30$ ms at 211 GB/s). The link can hide this behind the ${\sim}32$ GB/token HBM
weight read and attention, while TP${=}2$ pays an unamortized per-layer sync. This is a
deployment-configuration comparison. As it removes C2C, it swaps in TP${=}2$ communication and
different per-GPU kernel shapes, so it bounds the deployment trade-off but does not isolate the spill
cost. Both tested batch-1 deployments take about $150$--$170$ ms/token, but they differ in GPU count as well as weight placement. The internally controlled C2C signal is the near/far gradient
above, and we do not report an absolute ``spill tax.''

Three scoping notes apply. First, a pure TP${=}1$ HBM control cannot exist, because the model
exceeds one 277~GiB GPU. The control therefore compares the two ways a beyond-HBM model can actually
be served, spill-on-one-GPU and shard-on-two. Higher batch, where TP amortizes, may shift the balance.
Second, the async \texttt{vllm serve} path crashes on this VL-MoE under 0.24.0, so these are offline
\texttt{bench latency} points: one wall time per full in128/out64 generate call, with no TTFT/TPOT.
Third, periodic engine statistics isolate pure-decode step times only where a logging window contains
no prefill. On \gpuname{GB200}, the decode-only near/far ratio is $1.71\times$/$1.73\times$ at batch
4/8, matching the whole-run ratio. Prefill, which touches essentially every offloaded expert, plus
per-iteration overhead accounts for ${\sim}3$--$8$ s of each 17--51 s iteration. \gpuname{GB300}'s
near-socket logs contain no prefill-free window, so its split cannot be recovered from the existing
logs.

\begin{table*}[tbp]
\centering
\caption{Grace-C2C beyond-HBM serving: a ${\sim}413$ GiB MXFP8 MoE (Minimax-M3) on a single GPU,
with ${\sim}200$ GiB of expert weights (the first ${\sim}28$ of 57 MoE layers) resident on Grace
LPDDR5X. Each decode step streams only the experts routed in those layers over C2C (expected
${\sim}7/26/48$ GB at batch 1/4/8 under uniform independent top-4 routing; an unmeasured estimate).
Pinning the spill to the remote vs local Grace socket isolates the near/far C2C cost. Only the
penalty ratio is comparable across parts (\gpuname{GB300} offloads 200\,GiB of a 277\,GiB part;
\gpuname{GB200} 269\,GiB, budget 265, of 184\,GiB). tok/s is whole-run total-token (input$+$output)
throughput $=\mathrm{bs}\cdot(128{+}64)/$latency, where latency is one full offline generate call
including the 128-token prefill. It is neither output-token throughput nor a pure-decode rate, and the
penalty column is a whole-run latency ratio. Runs use vLLM 0.24.0 offline, in128/out64, TP$=1$,
enforce-eager. \gpuname{GB200} uses soft (\texttt{-{}-preferred}) socket affinity ($89$--$94\%$
on-target), so its penalty is a mild lower bound. The TP$=2$ HBM-resident control and its scoping
are analyzed in \Cref{app:platform}.}
\label{tab:gracec2cserving}
\small
\begin{tabular}{@{}c r r c r r c@{}}
\toprule
& \multicolumn{3}{c}{\gpuname{GB300} (sm\_103, offload 200~GiB)} & \multicolumn{3}{c}{\gpuname{GB200} (sm\_100, offload 269~GiB)} \\
\cmidrule(lr){2-4}\cmidrule(lr){5-7}
Batch & Local total tok/s & Remote total tok/s & Penalty & Local total tok/s & Remote total tok/s & Penalty \\
\midrule
1 & 18.7 & 17.0 & $1.10\times$ & 16.8 & 14.1 & $1.19\times$ \\
4 & 62.9 & 34.1 & $1.84\times$ & 43.8 & 25.6 & $1.71\times$ \\
8 & \textbf{71.7} & \textbf{39.5} & $\mathbf{1.82\times}$ & \textbf{51.8} & \textbf{29.9} & $\mathbf{1.73\times}$ \\
\bottomrule
\end{tabular}
\end{table*}

\begin{finding}[title={Finding (Host-specific)}]
Once a model exceeds HBM capacity, placing it on the cross-socket Grace costs ${\sim}1.1$--$1.2\times$
at batch~1 and ${\sim}1.7$--$1.8\times$ under concurrent requests, on both \gpuname{GB300} and
\gpuname{GB200}. The concurrent penalty exceeds the pure-streaming bound $211/126$, and its mechanism
is open (CPU and memory affinity were not separated). At batch~1, local-Grace spill on one GPU takes $0.89\times$ the wall time of TP${=}2$ HBM residency. This compares two deployment configurations and does not isolate the cost of C2C.
\end{finding}

\subsection{Rack-scale NVLink: one flat domain to 68 GPUs}
\begin{figure}[tbp]
\centering
\begin{tikzpicture}
\begin{axis}[
    name=busbwpanel,
    width=\columnwidth, height=4.3cm,
    xmode=log, log basis x=2,
    xtick={4,8,16,32,64}, xticklabels={4,8,16,32,64},
    xmin=3.4, xmax=80,
    ylabel={busbw (GB/s)}, ylabel style={font=\small},
    ymin=580, ymax=1000,
    ytick={600,700,800,900,1000},
    tick label style={font=\scriptsize}, label style={font=\small},
    xticklabel=\empty,
    tick style={draw=none}, axis line style={cInk!60},
    ymajorgrids, grid style={cInk!15, thin},
    legend style={font=\scriptsize, at={(0.98,0.5)}, anchor=east, draw=none, fill=none},
    legend cell align=left, clip=false,
]
\draw[dashed, semithick, cInk!70] ({rel axis cs:0,0}|-{axis cs:4,928.2}) -- ({rel axis cs:1,0}|-{axis cs:4,928.2})
    node[anchor=south east, font=\scriptsize, cInk, inner sep=1pt, xshift=-2pt] {rack-acceptance baseline (928.2)};
\addplot[cFP8, thick, mark=*, mark size=1.6pt] coordinates {
    (4,680.9) (8,838.5) (16,915.0) (32,933.0) (64,932.4) (68,926.2)};
\addlegendentry{all-reduce}
\addplot[cInk!55, thin, mark=triangle*, mark size=1.1pt] coordinates {
    (4,675.6) (8,694.9) (16,707.2) (32,703.9) (64,703.4)};
\addlegendentry{reduce-scatter}
\addplot[cInk!55, thin, dash pattern=on 3pt off 1.5pt, mark=square*, mark size=1.0pt] coordinates {
    (4,649.8) (8,678.4) (16,691.7) (32,678.7) (64,680.6)};
\addlegendentry{all-gather}
\addplot[cInk!55, thin, dotted, mark=o, mark size=1.1pt] coordinates {
    (4,624.0) (8,671.4) (16,665.1) (32,624.3) (64,617.4)};
\addlegendentry{all-to-all}
\end{axis}
\begin{axis}[
    at={(busbwpanel.below south west)}, anchor=north west, yshift=-2pt,
    width=\columnwidth, height=3.4cm,
    xmode=log, log basis x=2,
    xtick={4,8,16,32,64}, xticklabels={4,8,16,32,64},
    xmin=3.4, xmax=80,
    xlabel={GPUs (log$_2$; last point 68)}, xlabel style={font=\small},
    ylabel={algbw (GB/s)}, ylabel style={font=\small},
    ymin=420, ymax=520, ytick={440,470,500},
    tick label style={font=\scriptsize}, label style={font=\small},
    tick style={draw=none}, axis line style={cInk!60},
    ymajorgrids, grid style={cInk!15, thin},
    clip=false,
]
\path[fill=cFP8!12] ({axis cs:3.4,446.5}) rectangle ({axis cs:80,493.5});
\node[font=\scriptsize, cFP8!60!black, anchor=south west] at ({axis cs:3.6,494}) {scale-invariant in-switch reduction ($470\pm5\%$)};
\addplot[cFP8, thick, mark=*, mark size=1.6pt] coordinates {
    (4,453.9) (8,479.1) (16,488.0) (32,481.5) (64,473.6) (68,470.0)};
\end{axis}
\end{tikzpicture}
\caption{NVL72 rack-scale all-reduce on \gpuname{GB200} (17-node rack, 32\,GiB messages).
\emph{Top:} bus bandwidth climbs $681\!\to\!933$ GB/s and holds to 68 GPUs, matching the
rack-acceptance baseline (dashed). Gather/scatter/all-to-all stay ring-bound (${\sim}620$--$707$
GB/s, shown to 64 ranks); \Cref{fig:commplateau} covers the 68-rank AG/A2A droop.
\emph{Bottom:} the same runs' algorithm bandwidth is flat ($454$--$488$, ${<}7\%$ ripple). Since
busbw $=$ algbw $\times\,2(n{-}1)/n$, the climb is the accounting factor, and the NVSwitch in-switch
reduction is scale-invariant across the rack. 68 GPUs $=$ 17 of 18 nodes (one host fault); per-op
ladder in \Cref{tab:commladder}.}
\label{fig:commscaling}
\end{figure}
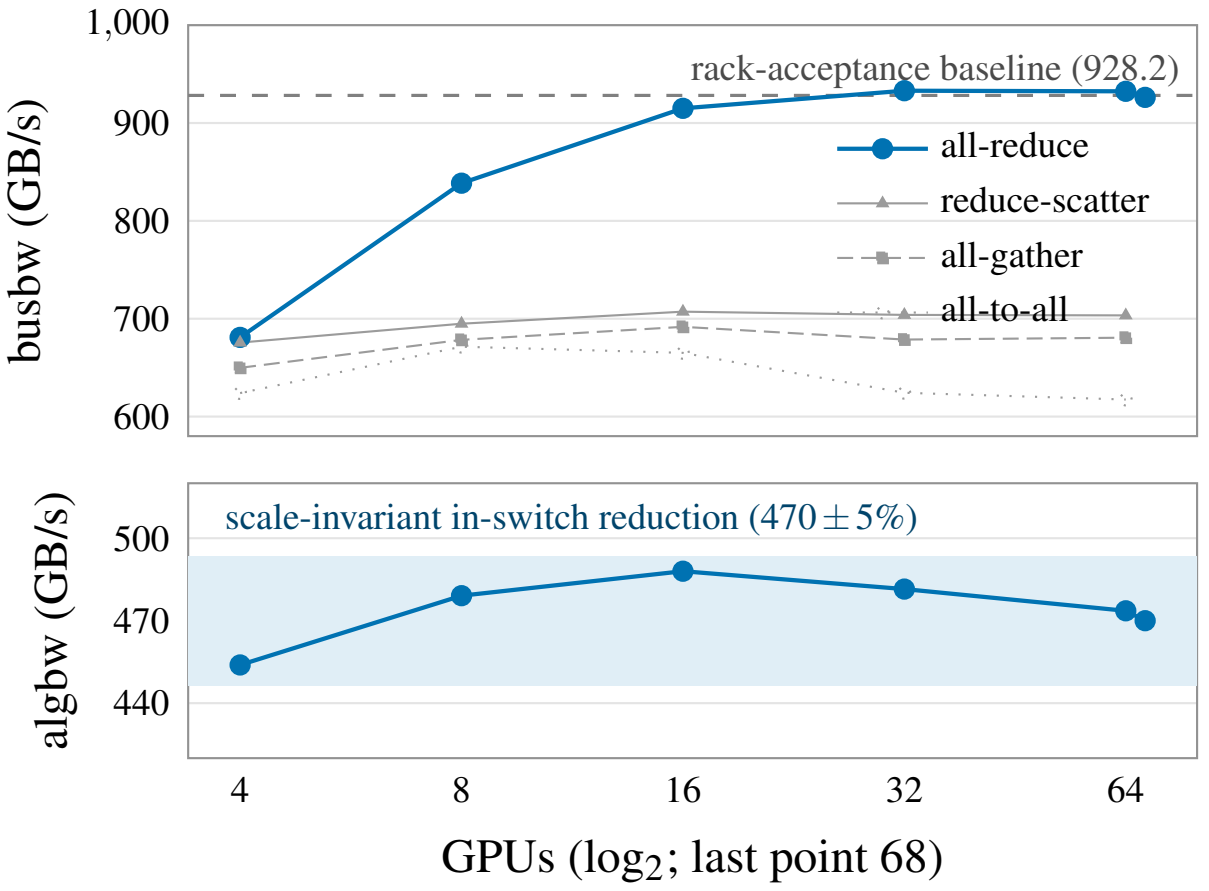
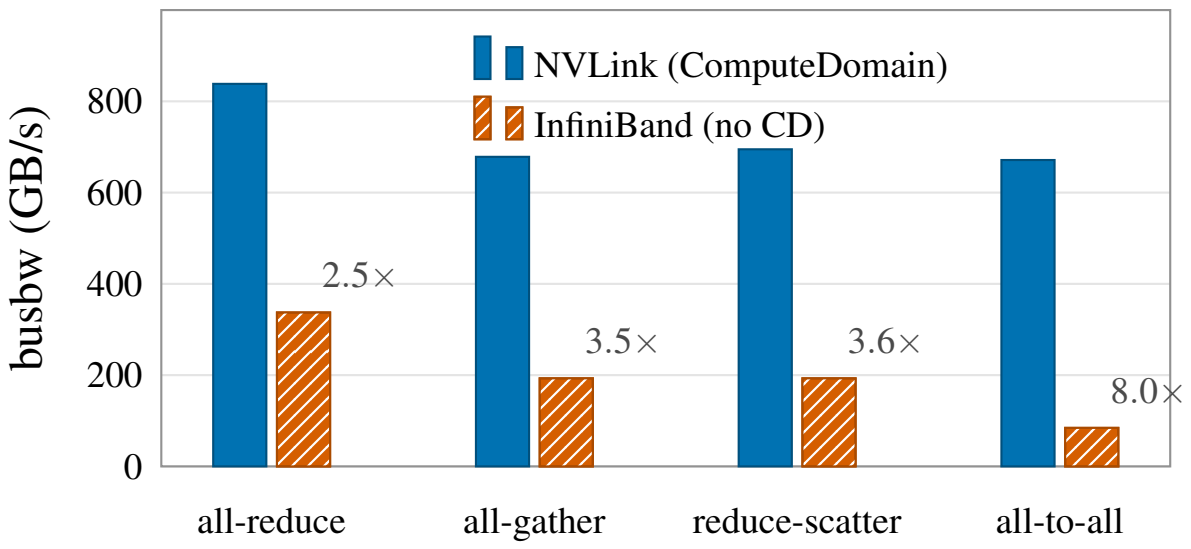
\begin{figure}[tbp]
\centering
\begin{tikzpicture}
\begin{axis}[
    width=\columnwidth, height=4.6cm,
    ybar, bar width=10pt,
    ylabel={busbw (GB/s)}, ylabel style={font=\small},
    ymin=0, ymax=1000, ytick={0,200,400,600,800},
    symbolic x coords={all-reduce, all-gather, reduce-scatter, all-to-all},
    xtick=data, xticklabel style={font=\scriptsize},
    enlarge x limits=0.14,
    tick label style={font=\scriptsize},
    tick style={draw=none}, axis line style={cInk!60},
    ymajorgrids, grid style={cInk!15, thin},
    legend style={font=\scriptsize, at={(0.55,0.97)}, anchor=north, draw=none, fill=none},
    legend cell align=left, clip=false,
]
\addplot[fill=cFP8, draw=cFP8!70!black] coordinates {
    (all-reduce,838.3) (all-gather,678.4) (reduce-scatter,694.9) (all-to-all,671.4)};
\addlegendentry{NVLink (ComputeDomain)}
\addplot[fill=cNVFP4, draw=cNVFP4!80!black, postaction={pattern=north east lines, pattern color=white}] coordinates {
    (all-reduce,337.3) (all-gather,193.0) (reduce-scatter,193.0) (all-to-all,84.4)};
\addlegendentry{InfiniBand (no CD)}
\node[font=\scriptsize, cInk, anchor=south west, xshift=6pt] at ({axis cs:all-reduce,345})     {$2.5\times$};
\node[font=\scriptsize, cInk, anchor=south west, xshift=6pt] at ({axis cs:all-gather,200})     {$3.5\times$};
\node[font=\scriptsize, cInk, anchor=south west, xshift=6pt] at ({axis cs:reduce-scatter,200}) {$3.6\times$};
\node[font=\scriptsize, cInk, anchor=south west, xshift=6pt] at ({axis cs:all-to-all,92})      {$8.0\times$};
\end{axis}
\end{tikzpicture}
\caption{NVLink vs InfiniBand, controlled (\gpuname{GB200}, 8 GPUs across 2 nodes, 32\,GiB). The
nodes and binary are the same and only the ComputeDomain is removed, so cross-node traffic rides
the IB fabric. The NVLink advantage is $2.5\times$ (all-reduce) to $8.0\times$ (all-to-all). The IB
side is properly configured: all-reduce and all-to-all run at the 4-rail line rate (algbw
${\approx}193$ of 200 GB/s; all-to-all ${\sim}97\%$ of wire), and SHARP/QP tuning shows no
all-reduce headroom. The headline gaps are therefore the fabric difference. The
all-gather/reduce-scatter legs run a hierarchical schedule below wire, so their $3.5$--$3.6\times$ is
part fabric, part software.}
\label{fig:commib}
\end{figure}
\begin{figure}[tbp]
\centering
\begin{tikzpicture}
\begin{axis}[
    width=\columnwidth, height=4.6cm,
    xmode=log, log basis x=2,
    xtick={8,16,32,64,128,256,512}, xticklabels={8,16,32,64,128,256,512},
    xmin=6.8, xmax=600,
    xlabel={GPUs (log$_2$; 8 GPUs/node)}, xlabel style={font=\small},
    ylabel={all-reduce busbw (GB/s)}, ylabel style={font=\small},
    ymin=0, ymax=950, ytick={0,200,400,600,800},
    tick label style={font=\scriptsize}, label style={font=\small},
    tick style={draw=none}, axis line style={cInk!60},
    ymajorgrids, grid style={cInk!15, thin},
    legend style={font=\scriptsize, at={(0.98,0.97)}, anchor=north east, draw=none, fill=none},
    legend cell align=left, clip=false,
]
\draw[dashed, semithick, cInk!70] ({rel axis cs:0,0}|-{axis cs:8,926}) -- ({rel axis cs:1,0}|-{axis cs:8,926});
\node[anchor=north west, font=\scriptsize, cInk, inner sep=1pt] at ({axis cs:10,918}) {GB200 NVL72 @68 GPUs (926)};
\addplot[cFP8, thick, mark=*, mark size=1.6pt] coordinates {
    (8,844.4) (16,719.7) (32,388.4) (64,389.9) (128,388.9) (256,389.5) (512,389.7)};
\addlegendentry{NVLS / NVLSTree}
\addplot[cNVFP4, thick, mark=square*, mark size=1.3pt] coordinates {
    (16,598.0) (32,605.9) (64,546.3) (128,588.8) (256,565.1) (512,545.8)};
\addlegendentry{CollNet (SHARP)}
\addplot[cInk!55, thick, dash pattern=on 3pt off 1.5pt, mark=triangle*, mark size=1.3pt] coordinates {
    (8,698.4) (16,388.4) (32,389.3) (64,389.2) (128,388.3) (256,390.0) (512,389.8)};
\addlegendentry{Ring}
\end{axis}
\end{tikzpicture}
\caption{The family counter-example to \Cref{fig:commscaling}: all-reduce scale-out on a standalone
x86 \gpuname{B200} cluster (32\,GiB messages, 8 GPUs/node, NDR-400 InfiniBand), where no multi-node
NVLink domain exists. NVLink-side algorithms (NVLS/NVLSTree) collapse to Ring level beyond 2 nodes,
and software Ring is flat at ${\sim}389$ GB/s from 2 through 64 nodes. In-network SHARP reduction
(CollNet, best of Direct/Chain per point) lifts the ceiling to $546$--$606$ GB/s ($+40$--$56\%$ over
Ring at ${\geq}4$ nodes). It still sits $28$--$35\%$ below the single-node in-switch figure and
$1.5$--$1.7\times$ below the NVL72 rack (dashed). Data are imported from the same cluster's May-2026
64-node operational sweeps (NCCL 2.28.9, 12 IB rails; \Cref{tab:provenance}). Our own two-node runs
reproduce the 2-node points (Ring $384$ vs $388$; default $703$ vs NVLSTree $720$, on 8 of the
original 12 rails).}
\label{fig:commb200scaleout}
\end{figure}
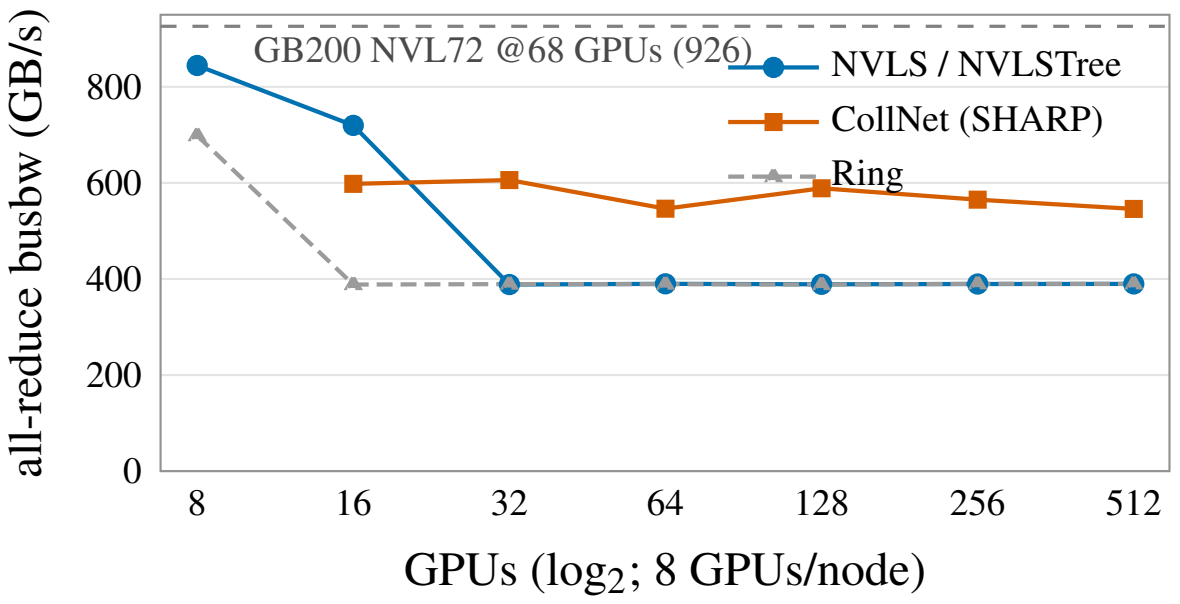
Beyond one node, \gpuname{GB200}'s NVL72 rack couples up to 72 GPUs into a single NVLink domain
through NVSwitch. On a 17-node rack (68 GPUs; one host faulted) we sweep NCCL collectives from 4 to
68 GPUs at 32\,GiB (\Cref{fig:commscaling}). All-reduce bus bandwidth climbs $681{\to}933$ GB/s and
holds through 68 GPUs, matching the rack-acceptance baseline. The same runs' algorithm bandwidth,
however, is flat ($454$--$488$ GB/s, ${<}7\%$ ripple), so the climb is the $2(n{-}1)/n$ accounting
factor. The NVSwitch in-switch (NVLS) reduction is scale-invariant across the rack, and node
boundaries are invisible in the curve: the rack behaves as one flat domain. The in-switch primitive
itself is rack-scale. A single \code{multimem} multicast object sustains ${\sim}746$ GB/s aggregate
at 68 GPUs, essentially flat from its 8-rank, two-tray value of 727 GB/s (\Cref{fig:commmultimem}).
NVLS's advantage over software Ring also grows with scale, from $+21\%$ at 8 GPUs to $+33\%$ at 68
(\Cref{fig:commalgo}).

A controlled ablation isolates what the fabric is worth. We rerun the identical 8-GPU/2-node job with
the ComputeDomain removed, so cross-node traffic rides the 4-rail InfiniBand instead of NVLink. This
costs $2.5\times$ (all-reduce) to $8.0\times$ (all-to-all), with the IB side at its own line rate
(\Cref{fig:commib}). The gap is the fabric together with the algorithms it enables; the
all-gather/reduce-scatter differences mix fabric and software effects. The standalone x86
\gpuname{B200} is the natural-experiment complement to this same-rack ablation. The part has no
multi-node NVLink hardware, so on a plain two-node 16-GPU cluster InfiniBand is the only cross-node
transport. All-reduce degrades gracefully ($617$--$703$ GB/s bus bandwidth against $812{+}$
intra-node); hierarchical rings keep most traffic on NVSwitch. All-to-all, in contrast, collapses to
a flat ${\sim}87$ GB/s ceiling from the first cross-node hop. Imported operational sweeps from the
same cluster's earlier 64-node deployment extend these measurements to 512 GPUs
(\Cref{fig:commb200scaleout}; provenance in \Cref{tab:provenance}). Software Ring is flat at
${\sim}389$ GB/s from 2 through 64 nodes, and the NVLink-side NVLS/NVLSTree algorithms collapse to
Ring level beyond 2 nodes. With the fabric's SHARP daemon enabled, in-network SHARP reduction
(CollNet) lifts all-reduce to $546$--$606$ GB/s ($+40$--$56\%$ over Ring at ${\geq}4$ nodes). That is
still a third below the single-node in-switch figure. The NVL72 flat domain is thus a GB-part
capability. None of the tested InfiniBand configurations recovers that rack-wide bandwidth, including in-network reduction.

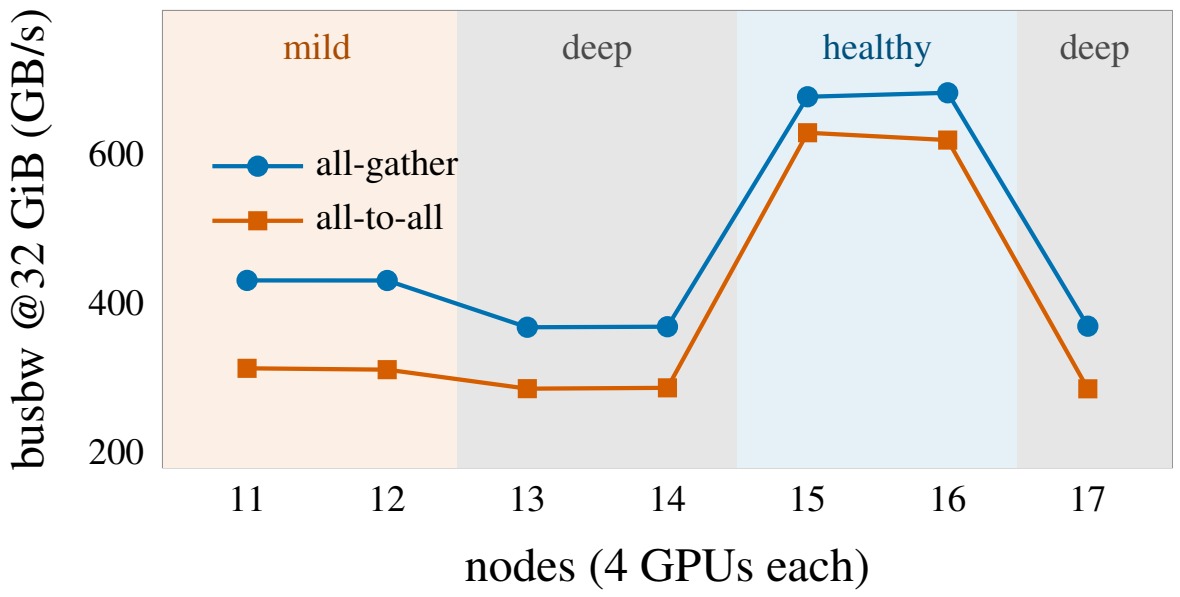
\begin{figure}[tbp]
\centering
\begin{tikzpicture}
\begin{axis}[
    width=\columnwidth, height=4.6cm,
    xlabel={nodes (4 GPUs each)}, xlabel style={font=\small},
    ylabel={busbw @32 GiB (GB/s)}, ylabel style={font=\small},
    xmin=10.4, xmax=17.6, xtick={11,12,13,14,15,16,17},
    ymin=180, ymax=790,
    tick label style={font=\scriptsize}, label style={font=\small},
    tick style={draw=none}, axis line style={cInk!60},
    ymajorgrids, grid style={cInk!15, thin},
    legend style={font=\scriptsize, at={(0.03,0.60)}, anchor=west, draw=none, fill=none},
    legend cell align=left, clip=false,
]
\path[fill=cNVFP4!10] ({axis cs:10.4,180}) rectangle ({axis cs:12.5,790});
\path[fill=cInk!14]   ({axis cs:12.5,180}) rectangle ({axis cs:14.5,790});
\path[fill=cFP8!10]   ({axis cs:14.5,180}) rectangle ({axis cs:16.5,790});
\path[fill=cInk!14]   ({axis cs:16.5,180}) rectangle ({axis cs:17.6,790});
\node[font=\scriptsize, cNVFP4!80!black, anchor=north] at ({axis cs:11.5,785}) {mild};
\node[font=\scriptsize, cInk,            anchor=north] at ({axis cs:13.5,785}) {deep};
\node[font=\scriptsize, cFP8!70!black,   anchor=north] at ({axis cs:15.5,785}) {healthy};
\node[font=\scriptsize, cInk,            anchor=north] at ({axis cs:17.05,785}) {deep};
\addplot[cFP8, thick, mark=*, mark size=1.6pt] coordinates {
    (11,429.8) (12,429.7) (13,367.2) (14,367.9) (15,675.3) (16,680.6) (17,368.6)};
\addlegendentry{all-gather}
\addplot[cNVFP4, thick, mark=square*, mark size=1.4pt] coordinates {
    (11,312.3) (12,310.5) (13,285.1) (14,286.2) (15,627.2) (16,617.4) (17,284.9)};
\addlegendentry{all-to-all}
\end{axis}
\end{tikzpicture}
\caption{The all-gather/all-to-all droop is quantized. Across 11--17 nodes both ops occupy three
discrete plateaus (healthy/mild/deep, shaded), and adjacent pairs match ($11{\approx}12$,
$13{\approx}14$), which rules out a number-theoretic (prime-rank) explanation. Channel-layout
diagnosis exonerates the topology: the deep and healthy points build identical 32-channel
minimal-hop rings. That leaves NCCL's per-rank-count protocol/chunk tuning as the open question.
All-reduce (NVLS) is immune at every point ($936$ GB/s even at 12 nodes).}
\label{fig:commplateau}
\end{figure}

One caveat remains. At 11--14- and 17-node counts, the gather/scatter-family ops (all-gather,
all-to-all) drop onto discrete lower-bandwidth plateaus, while all-reduce is immune. Channel-layout comparisons do not support ring topology as the cause; protocol or chunk tuning at specific rank counts remains a possible explanation. We leave this
question open and report the data in \Cref{fig:commplateau}. Imported acceptance
sweeps across six racks of the same deployment (2--3 runs each; \Cref{tab:provenance}) bound
rack-to-rack variance. The 72-GPU NVLS all-reduce spans $918.7$--$927.6$ GB/s at 32\,GiB (a $1.0\%$
spread, ${<}0.2\%$ run-to-run), and 64-GPU Qwen-2.5-72B training throughput spans
$708.7$--$735.0$ TFLOP/s/GPU ($3.7\%$). The flat domain of \Cref{fig:commscaling} therefore holds
across racks of the product.

\begin{finding}[title={Finding (Platform-specific (NVL72))}]
NVL72 behaves as one NVLink domain from 4 to 68 GPUs: in-switch all-reduce holds $926$--$933$ GB/s
bus bandwidth at rack scale, and removing the NVLink domain costs $2.5$--$8\times$ per collective.
For tensor/expert-parallel placement inside a rack, node boundaries cause no bandwidth cliff;
gather/scatter collectives, however, show a rank-count-sensitive tuning droop worth checking at
deployment sizes.
\end{finding}

\subsection{Feeding HBM directly: GPUDirect RDMA and storage}
\begin{table}[tbp]
\centering
\caption{GPUDirect RDMA placement matrix: two \gpuname{B200} nodes over one 400\,Gb/s NDR InfiniBand
rail (RDMA write, single QP, 8\,MiB, \code{perftest}). GPU memory is registered via dma-buf because
the Blackwell driver no longer ships \codeb{nvidia\_peermem}. An \gpuname{H100} control shows the
retirement is free (peermem${\,\approx\,}$dma-buf within $0.06\%$). Requester-side placement,
aggregate scaling, and the Grace-host contrast are analyzed in \Cref{app:platform}.}
\label{tab:gpudirectrdma}
\small
\begin{tabular}{@{}l r r@{}}
\toprule
RDMA write (src$\to$dst) & Gb/s & \% of 400G \\
\midrule
host $\to$ host                   & 371.9 & 93.0 \\
\textbf{GPU $\to$ GPU} (dma-buf)  & \textbf{390.8} & \textbf{97.7} \\
GPU $\to$ host                    & 390.8 & 97.7 \\
host $\to$ GPU                    & 372.0 & 93.0 \\
GPU $\leftrightarrow$ GPU bidirectional & 769.0 & 96.1 of $2\times$ \\
GPU $\to$ GPU, cross-socket rail  & 239.5 & 59.9 \\
\midrule
8 rails concurrent (per rail / sum) & 390.8 / 3126 & 97.7 \\
\bottomrule
\end{tabular}
\end{table}

\begin{table}[tbp]
\centering
\caption{GPUDirect Storage vs.\ the host-bounce path (\code{Storage$\to$CPU$\to$GPU}),
node-local $4\times$ PCIe Gen5 NVMe RAID-0 $\to$ \gpuname{B200} HBM, 16 threads. GDS wins on
small-block random reads, the KV-cache-tiering region, by a fixed $\sim$6\,\textmu s/op saving (QD1:
$124$ vs $130$\,\textmu s), while bulk streaming favors staging through host DRAM. Every GDS row is
kernel-verified against \code{nvidia-fs} IO counters. On this deployment, cuFile silently degrades to
the bounce path at five independent layers, including a missing udev daemon, missing per-member RAID udev
properties, and an ext4 journal-mode mount-table check that a default mount can never pass. The benchmark tool still
labels the run \code{GPUD}, so GDS numbers taken without kernel-level verification may measure the
bounce path.}
\label{tab:gpudirectstorage}
\small
\setlength{\tabcolsep}{3.0pt}%
\begin{tabular}{@{}l r r r@{}}
\toprule
Access (GiB/s) & GDS & bounce & $\Delta$GDS \\
\midrule
rand read 64\,KiB   & \textbf{9.72}  & 8.54  & $+13.9\%$ \\
rand read 256\,KiB  & \textbf{23.97} & 22.10 & $+8.4\%$ \\
rand read 1\,MiB    & \textbf{37.03} & 35.81 & $+3.4\%$ \\
rand read 4\,MiB    & 39.21 & \textbf{43.60} & $-10.1\%$ \\
seq read 16\,MiB    & 37.83 & \textbf{45.31} & $-16.5\%$ \\
seq write 16\,MiB   & 20.26 & \textbf{21.74} & $-6.8\%$ \\
rand read 1\,MiB, far-socket GPU & 29.98 & --- & $-19\%$ vs.\ loc.\ \\
\bottomrule
\end{tabular}
\end{table}

Every collective above rides NIC$\to$HBM DMA implicitly, and serving systems increasingly also tier
KV-cache state to NVMe. We attribute both data paths explicitly at the verbs and \code{cuFile} level
on the two-node \gpuname{B200} system (\Cref{tab:gpudirectrdma,tab:gpudirectstorage}). Two platform
facts frame the results. First, the Blackwell driver builds we measured (580.x, the
open-kernel-module line Blackwell mandates) do not provide \codeb{nvidia\_peermem}. The legacy
peer-direct registration path is absent, and dma-buf registration (\codeb{ibv\_reg\_dmabuf\_mr}) is
the only path. The absence is a matter of driver packaging: an open-kernel-module \gpuname{H100}
driver (575.x) still ships \codeb{nvidia-peermem.ko}. That platform provides the control the claim
needs. A peermem-vs-dma-buf A/B on the same H100 node, with both paths coexisting, is
performance-identical: RDMA-write D2D $-0.06\%$, bidirectional $-0.05\%$, 8-rail aggregate
$-0.01\%$. In the measured driver packages, retiring peermem costs nothing measurable. dma-buf is
also sufficient in absolute terms. A single default-tuned QP moves $390.8$\,Gb/s of GPU memory over a
400G NDR rail ($97.7\%$ of line rate), above the same test on host memory ($372$\,Gb/s). All eight
rails sustain that rate concurrently ($3.13$\,Tb/s, $\sim$391\,GB/s NIC$\to$HBM into one node) with
zero cross-rail contention. This is the verbs-level ceiling under the NCCL bus bandwidths of the
previous subsection. The requester-side memory sets the rate (both GPU-source placements win). Small
messages pay $+1.1$\,\textmu s to target GPU memory, and from 64\,KiB up GPU memory is faster than
host memory. Rail affinity is the one thing the deployment must get right: pairing a GPU with the far
socket's rail costs $39\%$.

The same probe on the Grace-hosted \gpuname{GB300} attributes all of these behaviors to the host.
There, GPUDirect tops out at ${\sim}402$\,Gb/s, half the node's 800\,Gb/s XDR rail. The NIC hangs off
a PCIe~Gen5~$\times$16 host link under the Grace root complex, and that link is the limiter. Every NIC
sits at SYS distance from every GPU (no GPU-local rail exists). The requester-side GPU-memory
advantage therefore vanishes (GPU-source $402.6 \approx$ host-source $401.9$\,Gb/s), and the
cross-socket rail penalty collapses to $-2.8\%$ (vs $-39\%$ on \gpuname{B200}) because every path
already crosses the root complex. Four rails aggregate $1.64$\,Tb/s. The x86 platform's rail-affinity
rules and GPU-source asymmetry are thus properties of its PCIe topology; on Grace the binding
constraint moves to the NIC's host link width.

Second, on the storage side, GPUDirect Storage benefits the small-block random-read regime relevant
to KV-cache tiering. This finding is scoped to the evaluated storage stack (RAID, filesystem, queue
depth, and \code{nvidia-fs} versions per \Cref{tab:gpudirectstorage}). Small-block random reads gain
$8$--$14\%$ bandwidth and $8$--$12\%$ latency from a fixed $\sim$6\,\textmu s/op saving, with zero
host-DRAM staging. Bulk streaming instead favors the bounce path by up to $20\%$. Staging pipelines
NVMe DMA and PCIe H2D independently, whereas direct P2P serializes through the root complex.
KV-tiering engines should therefore pick the path per block size and shard KV files NUMA-locally;
cross-socket GDS costs $19\%$, the storage counterpart of the rail-affinity result. The storage probe
also exposed a methodological hazard. cuFile degrades to the bounce path silently at five independent
deployment layers, while the tool still reports a GPUDirect transfer type. We therefore gate every GDS
number on kernel-side \code{nvidia-fs} IO counters. Published GDS results without such verification
may measure the bounce path.

\begin{finding}[title={Finding (Host-specific)}]
On the measured Blackwell 580.x driver packages, dma-buf is the only GPUDirect registration path, and
an H100 control shows that it matches the legacy \codeb{nvidia\_peermem} path within $0.06\%$.
GPUDirect Storage helps in the small-block random-read regime of KV-cache tiering and loses on bulk
streaming. The GPU-source advantage and the cross-socket penalty are host properties: on the
Grace-hosted part, the NIC's PCIe~Gen5~$\times$16 host link caps GPUDirect at half the 800G rail, and
both effects are much smaller.
\end{finding}

\begin{figure}[tbp]
\centering
\begin{tikzpicture}
\begin{axis}[
    width=\columnwidth, height=4.2cm,
    xmode=log, log basis x=2,
    xtick={4,8,16,32,64}, xticklabels={4,8,16,32,64},
    xmin=3.4, xmax=80,
    xlabel={ranks (log$_2$; last point 68)}, xlabel style={font=\small},
    ylabel={\code{ld\_reduce} aggregate (GB/s)}, ylabel style={font=\small},
    ymin=670, ymax=775, ytick={680,710,740,770},
    tick label style={font=\scriptsize}, label style={font=\small},
    tick style={draw=none}, axis line style={cInk!60},
    ymajorgrids, grid style={cInk!15, thin},
    legend style={font=\scriptsize, at={(0.98,0.05)}, anchor=south east, draw=none, fill=none},
    legend cell align=left, clip=false,
]
\draw[dashed, semithick, cInk!70] ({rel axis cs:0,0}|-{axis cs:4,746}) -- ({rel axis cs:1,0}|-{axis cs:4,746})
    node[pos=0.5, anchor=south, font=\scriptsize, cInk, inner sep=1.5pt] {asymptote ${\sim}746$};
\addplot[cFP8, thick, mark=*, mark size=1.6pt] coordinates {
    (4,696.3) (8,727.3) (16,737.8) (32,742.4) (64,746.3) (68,746.2)};
\addlegendentry{cross-node (NVL72 rack)}
\end{axis}
\end{tikzpicture}
\caption{Raw \codeb{multimem.ld\_reduce} on a single multicast object bound across the whole
communicator, \gpuname{GB200} NVL72 rack. Aggregate in-switch reduction bandwidth saturates at
${\sim}746$ GB/s and is near-flat from 8 ranks (727 GB/s, already two trays at 4 GPUs/node) onward.
Crossing trays costs nothing, and the level matches the single-node \gpuname{B200} NVLS-primitive
figure (725 GB/s, \Cref{tab:commladder}). NCCL-NVLS exceeds this single-object rate (926 GB/s at
68 ranks, \Cref{fig:commscaling}) through channel parallelism over multiple multicast objects.}
\label{fig:commmultimem}
\end{figure}
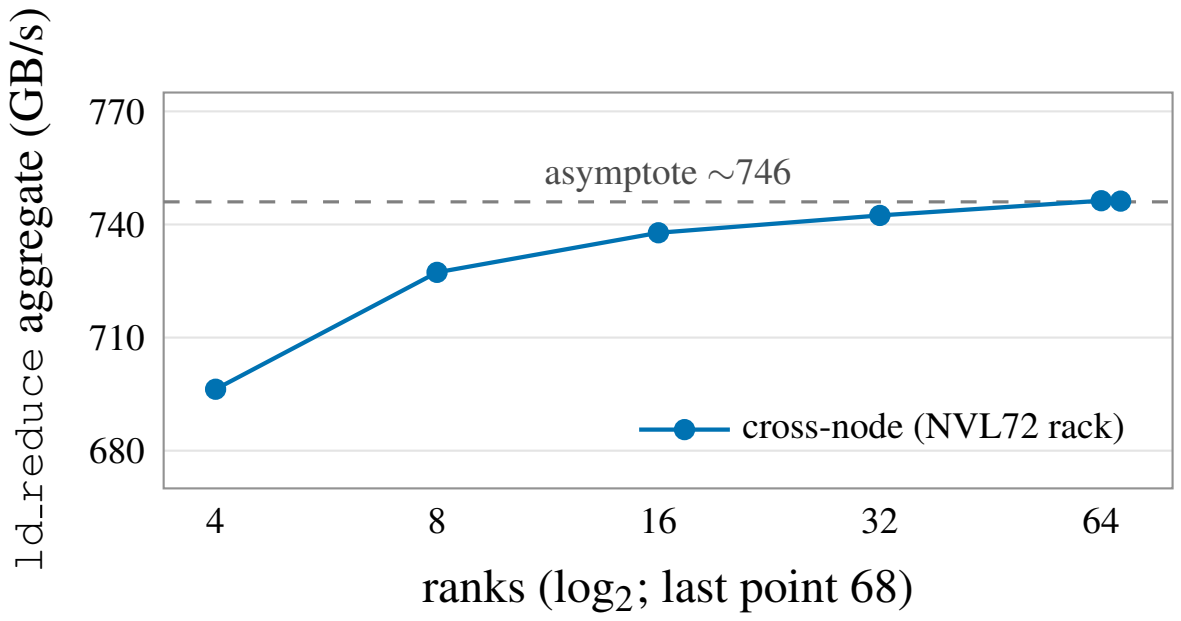
\begin{figure}[tbp]
\centering
\begin{tikzpicture}
\begin{axis}[
    width=\columnwidth, height=4.6cm,
    ybar, bar width=13pt,
    ylabel={all-reduce busbw (GB/s)}, ylabel style={font=\small},
    ymin=0, ymax=1120, ytick={0,250,500,750,1000},
    symbolic x coords={8 GPUs, 68 GPUs}, xtick=data, xticklabel style={font=\small},
    enlarge x limits=0.45,
    tick label style={font=\scriptsize},
    tick style={draw=none}, axis line style={cInk!60},
    ymajorgrids, grid style={cInk!15, thin},
    nodes near coords, nodes near coords style={font=\scriptsize, cInk, /pgf/number format/1000 sep={}, /pgf/number format/fixed, /pgf/number format/precision=0},
    every node near coord/.append style={anchor=south, yshift=-1pt},
    legend style={font=\scriptsize, at={(0.02,0.97)}, anchor=north west, draw=none, fill=none},
    legend cell align=left, clip=false,
]
\addplot[fill=cInk!35, draw=cInk!70] coordinates {(8 GPUs,696.4) (68 GPUs,694.5)};
\addlegendentry{Ring}
\addplot[fill=cFP8, draw=cFP8!70!black] coordinates {(8 GPUs,539.7) (68 GPUs,600.6)};
\addlegendentry{Tree}
\addplot[fill=cNVFP4, draw=cNVFP4!80!black, postaction={pattern=north east lines, pattern color=white}]
    coordinates {(8 GPUs,840.7) (68 GPUs,924.7)};
\addlegendentry{NVLS}
\node[font=\scriptsize, cNVFP4!85!black, xshift=13pt] at ({axis cs:8 GPUs,1060}) {$+21\%$};
\node[font=\scriptsize, cNVFP4!85!black, xshift=13pt] at ({axis cs:68 GPUs,1060}) {$+33\%$};
\end{axis}
\end{tikzpicture}
\caption{NCCL algorithm comparison on the \gpuname{GB200} NVL72 rack (all-reduce busbw at 32\,GiB,
forced \code{NCCL\_ALGO}). Ring is scale-invariant at its wire bound ($696\!\approx\!695$ GB/s at
both scales), and Tree never wins inside an NVLink domain. NVLS, the default's choice, widens its
lead over Ring from $+21\%$ (8 GPUs) to $+33\%$ (68 GPUs, annotated) as the in-switch reduction
advantage grows with scale. NVLSTree is unforceable on all-reduce/all-gather/reduce-scatter in NCCL
2.29.2 (\codeb{ncclInvalidUsage}) and is skipped by design.}
\label{fig:commalgo}
\end{figure}
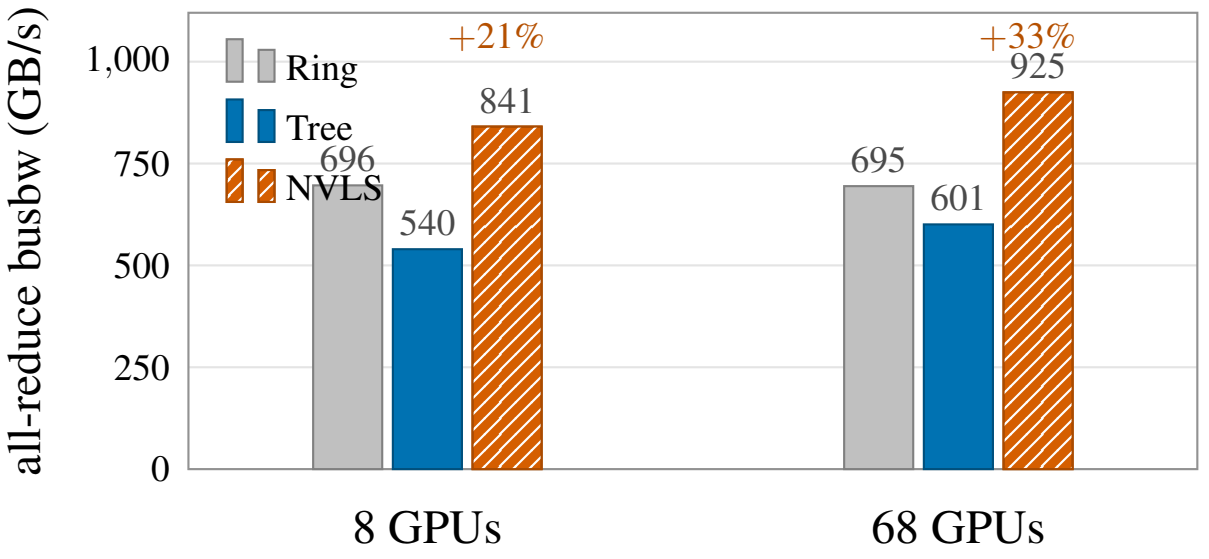
\begin{table}[tbp]
\centering
\caption{Multi-GPU communication ladder on \gpuname{B200} ($8$ GPUs, measured in this work), with one
representative operation per layer. DeepEP has two: its legacy NVSHMEM-only path and the optimized V2
counted-dispatch backend (CUDA${\geq}13.3$). The layers stack bottom-up. The NCCL and NVSHMEM runtimes
ride the NVLink transport, NVLS is the in-switch reduce/broadcast beneath one-shot collectives, and
DeepEP is the MoE library on top. Full per-primitive figures are in \Cref{tab:coverage}, and the
rack-scale (4${\to}$68 GPU) behavior of the NCCL/NVLS layers is in \Cref{fig:commscaling}.}
\label{tab:commladder}
\small
\setlength{\tabcolsep}{2.5pt}
\begin{tabular}{@{}l l r@{}}
\toprule
Layer (primitive) & Representative op & \gpuname{B200} \\
\midrule
NVLink-5 P2P (transport)  & bidir copy            & 1551 GB/s \\
NVLS (in-switch)          & \code{multimem} all-reduce & 725 GB/s \\
NCCL (collective)         & all-reduce busbw, 1\,GiB & 718 GB/s \\
NVSHMEM (one-sided)       & all-to-all dispatch   & 441 GB/s \\
DeepEP (MoE library)      & dispatch (legacy)     & 490 GB/s \\
DeepEP V2 (counted)       & dispatch (CUDA 13.3)  & 740 GB/s \\
\bottomrule
\end{tabular}
\end{table}

\section{Outlook and an Imported Training-at-Scale Case Study}
\label{app:outlook}
\begin{table*}[tbp]
\centering
\caption{Training at scale on \gpuname{B200} (\emph{imported} operational data, \Cref{tab:provenance};
NeMo/Megatron-Bridge, steady-state medians/means per source reports); analysis in
\Cref{app:training}. Blocks come from different deployments and FP8 recipes (current-scaling vs
MXFP8), so compare values only within a block. $^{a}$Most communication-bound entry (only DP crosses
nodes at $2\times$ scale); its $-47\%$ deficit vs a SHARP-active sibling deployment is the
workload-level image of \Cref{fig:commb200scaleout}'s Ring-vs-CollNet gap. $^{b}$MoE with EP$=8$:
expert groups keep their size as DP doubles, so added GPUs do near-pure data-parallel work
(superlinear vs the 256-GPU config).}
\label{tab:trainingscale}
\small
\begin{tabular}{@{}l l r r l r@{}}
\toprule
Workload (parallelism) & Precision & GPUs & TFLOP/s/GPU & Scaling / vs BF16 & \%peak \\
\midrule
\multicolumn{6}{@{}l}{\emph{Single node (8$\times$\gpuname{B200}, NeMo 26.02; raw logs in source repo)}} \\
Llama-3.1 8B (TP1 PP1) & BF16  & 8 & 1{,}183.5 & $1.00\times$ & 53\% \\
                       & FP8   & 8 & 1{,}637.0 & $1.38\times$ & 37\% \\
                       & NVFP4 & 8 & 2{,}001.6 & $1.69\times$ & 22\% \\
\midrule
\multicolumn{6}{@{}l}{\emph{Weak scaling (Llama-3 70B FP8 current-scaling, Megatron-FSDP, GBS $=2$/GPU; 74-node deployment)}} \\
Llama-3 70B (FSDP) & FP8 & 64  & 1{,}589.7 & baseline  & 36\% \\
                   & FP8 & 128 & 1{,}591.5 & 100.1\%   & 36\% \\
                   & FP8 & 256 & 1{,}498.8 & 94.3\%    & 34\% \\
                   & FP8 & 512 & 1{,}366.6 & 86.0\%    & 31\% \\
                   & FP8 & 592 & 1{,}318.5 & 82.9\%    & 30\% \\
\midrule
\multicolumn{6}{@{}l}{\emph{512-GPU sweep (64-node deployment of \Cref{fig:commb200scaleout}, SHARP inactive at sweep time; eff.\ $=256{\to}512$)}} \\
Llama-3 70B (FSDP)          & FP8 (MX) & 512 & 1{,}614.1 & 88.2\%  & 36\% \\
Llama-3 70B (FSDP)          & NVFP4    & 512 & 1{,}946.5 & 94.3\%  & 22\% \\
Nemotron-4 340B             & BF16     & 512 & 789.4     & 92.5\%  & 35\% \\
Nemotron-4 340B             & FP8      & 512 & 1{,}056.4 & 77\%    & 24\% \\
Qwen3-235B (MoE, EP8)       & BF16     & 512 & 490.6     & 102.4\%$^{b}$ & 22\% \\
Llama-3.1 405B (TP4 PP8 CP2) & FP8     & 512 & 931.4     & 91.1\%$^{a}$  & 21\% \\
\bottomrule
\end{tabular}
\end{table*}

\subsection{Documented Rubin features and measured Blackwell limits}

As this study was being finalized, NVIDIA published Blackwell's successor,
Rubin~\cite{nvidia_rubin_blog}, with a Rubin-generation PTX revision
(ISA~9.4~\cite{nvidia_ptx94}; Rubin $=$ \code{sm\_110}). We have no Rubin hardware and include no
Rubin measurements. We compare documented Rubin features (source class \emph{vendor-spec}) with the Blackwell measurements above.
(i)~Documented attention-related instructions extend the changes observed on sm\_103 (\Cref{sec:tmem}). Exponential throughput doubles again ($2\times$ FP32, $4\times$ BF16/FP16), and the
reducing TMEM load becomes 2:4 sparse-selecting (\code{tcgen05.ld\{.red\}.spcompress}).
(ii)~The \emph{conversion tax} is 15--17\% of 8B NVFP4 kernel time, and \code{cvt} is an element-wise
cost that is not negligible against decode-shaped GEMMs. Rubin documents packed FP8/FP6/FP4 CUDA-core arithmetic and new scaled-conversion forms.
(iii)~Both model-shape epilogue implementations execute \code{tcgen05.ld}$+$\code{cvt}. The new
tensor-memory features (sparse-selecting loads, LUT decompression) concern this leg, although our A/B
does not establish it as the bottleneck.
(iv)~Tile-granularity dependent-kernel triggering targets the \emph{kernel-launch and idle time}, which takes
6--34\% of the profiled 8B wall window and less without profiling.
(v)~For decode that streams weights from HBM (57\% of 70B BF16 reads in our counters), the vendor specifies a ${\sim}2.75\times$ HBM4 bandwidth increase versus a ${\sim}2.3\times$ dense-FP4 compute increase. The larger bandwidth increase is consistent with the importance of weight streaming in the companion serving study.
(vi)~Rubin CPX is documented as a prefill-specialized part~\cite{nvidia_rubin_cpx}, corresponding to the different prefill and decode workloads discussed here.
One documented capability can be probed today. Rubin's ``counted writes'' rest on the
\code{fabric.*} family, which PTX~9.3 defines as ``requires \code{sm\_100} or higher''.
\code{ptxas}~13.3 accepts every form for every Blackwell target, while Hopper \code{sm\_90a} rejects
all of them. At the ISA level the mechanism is therefore latent in Blackwell and not gated on Rubin.
Runtime fabric-handle support is untested and is a separate layer
(\codeb{platform/fabric\_isa\_probe/}). We have not tested the remaining ISA-9.4 additions. This documentation comparison does not experimentally validate Rubin performance. The documented successor mechanisms target
bottlenecks that our Blackwell measurements identified independently.

\subsection{Imported operational case study: training at scale}
\label{app:training}
The evidence in this subsection is imported and externally generated, and we do not use it for the
primary architectural attributions. Serving is one application regime and multi-node pretraining is
the other, which our single-node methodology cannot reach. We therefore import operational benchmark
data from two \gpuname{B200} production deployments of 74 and 64 nodes (NeMo/Megatron-Bridge stack,
steady-state medians). The 64-node deployment is the one whose fabric \Cref{fig:commb200scaleout}
characterizes. \Cref{tab:provenance} classes the data as \emph{imported}, and
\Cref{tab:trainingscale} summarizes them. Three observations extend this section's account.

First, end-to-end training realizes only part of the low-precision arithmetic speedup. On a single node, Llama-3.1-8B pretraining
realizes $53\%$ of our measured FP16 atom peak at BF16, $37\%$ of the FP8 peak at FP8, and $22\%$ of
the NVFP4 peak at NVFP4. The end-to-end speedups are $1.38\times$ and $1.69\times$, against
arithmetic ratios of $2\times$ and $4\times$. Training is more GEMM-dominated than decode, so more of
the speedup survives than in serving ($1.69\times$ vs the 8B offline $1.60\times$). Two factors matter: time spent on work unaffected by GEMM precision, and the fraction of peak throughput reached by the tested 4-bit GEMMs.

Second, NVFP4's throughput advantage persists at 512 GPUs. At 512 GPUs, NVFP4 outruns FP8 in absolute terms ($1{,}946$ vs
$1{,}614$ TFLOP/s/GPU on 70B) and also scales better ($94.3\%$ vs $88.2\%$ going $256{\to}512$ GPUs).
We do not attribute the better scaling to reduced communication. The imported summaries record the
GEMM precision but not the dtype of the FSDP all-gather/reduce-scatter. Megatron-FSDP keeps
BF16/FP32 master parameters and reduces gradients in FP32 or BF16 regardless of GEMM format. No
traffic was measured, so the mechanism is left open. On the sibling deployment, weak scaling erodes
$100{\to}82.9\%$ from 64 to 592 GPUs on the same FSDP recipe.

Third, the fabric findings of \Cref{app:platform} show up directly in training. The most
communication-bound workload in the sweep (405B, with only DP crossing nodes) lands $47\%$ below a
SHARP-active sibling deployment. This difference is consistent with the Ring-versus-CollNet communication gap in \Cref{fig:commb200scaleout}. The MoE entry, in contrast, scales superlinearly
($102.4\%$) because expert-parallel groups keep their size as data parallelism doubles. These are
operational acceptance runs outside our controlled methodology (co-scheduled clusters, node churn
documented in the source reports). These values illustrate the tested operating conditions; they are not controlled measurements of individual architectural effects.

\section{Controls on the Grace Parts: Sub-Partition Placement, Ultra's \texorpdfstring{$K{=}96$}{K=96} Shape, Full-Rotation Pure Read}
\label{app:revision}
The controls below ran on one \gpuname{GB300} node (four GPUs, driver 580.126.20, platform-default
2070\,MHz) and one \gpuname{GB200} node (four GPUs, driver 580.126.20, SM clock capped at 1200\,MHz by the node). On the
\gpuname{GB200} node, CUDA reports 1200\,MHz as its clock rate, so per-cycle values are normalized to the clock the SMs
ran at. The \code{sm\_103a}/\code{sm\_100a} code was built in the container with \code{nvcc}~13.0.88. Every GPU was idle
before and after each run. The second placement run on \gpuname{GB300} held two GPUs of a node whose other two belonged
to another tenant, which SM-local probes do not see. \Cref{app:added} repeats the placement control on \gpuname{B200} and
\gpuname{B300}, the $K{=}96$ measurements on \gpuname{B300}, and the full rotation on \gpuname{B200}.

\subsection{Is \tmem{} bandwidth limited per lane quadrant or per SM sub-partition?}
\label{app:placement}
The probe of \Cref{app:tmem} (one dependent \code{tcgen05.ld} or \code{.st} stream per warp, four ops per
\code{wait}, 100k iterations) is rebuilt with three additions: an \code{ACTIVE\_MASK} that leaves selected warps idle,
\code{CTAS\_PER\_SM} co-resident CTAs, and a record of every warp's \code{\%warpid}. Two CTAs allocate columns 0--255
and 256--511, and the recorded \code{\%smid} confirms two CTAs on every SM. An untimed pass first stores a pattern
unique to (CTA, thread, column) and reads it back after every co-resident CTA has written. No configuration on either
part showed a mismatch. The generator of the one-CTA sweep formed the lane offset as \code{(base + 32q) << 16}, which is
correct only for an allocation at column~0. That condition holds for the sweep of \Cref{app:tmem} (recorded base
\code{0x0} in every CTA); for the two-CTA cases we correct the offset here.

\begin{table*}[tbp]\centering\footnotesize\setlength{\tabcolsep}{4pt}
\caption{Placement controls (B/cycle/SM, ld / st; median of three rounds on each of two GPUs, every range ${\le}0.3\%$
except one \gpuname{GB200} store round of the last row at $-5.5\%$). ``Sub-partitions'' counts the distinct
\code{\%warpid}~mod~4 among active warps on an SM. Two warps on one sub-partition share ${\sim}250$\,B/cycle whether or
not they name the same lane quadrant. Two warps that name quadrant~0 from different CTAs land on different
sub-partitions on every SM and move twice one warp's bytes.}
\label{tab:placement}
\begin{tabular}{@{}l l c c r r@{}}
\toprule
width & configuration (per SM) & active warps / CTAs & sub-partitions & \gpuname{GB200} & \gpuname{GB300} \\
\midrule
.x32$\times$4 & one warp, quadrant 0                         & 1 / 1 & 1 & 212.8 / 217.7  & 211.9 / 216.8 \\
              & one warp per quadrant                        & 4 / 1 & 4 & 851.2 / 870.3  & 848.1 / 867.0 \\
              & warps 0 and 4 (both quadrant 0), others idle & 2 / 1 & 1 & 247.8 / 251.2  & 246.9 / 250.3 \\
              & two warps per quadrant                       & 8 / 1 & 4 & 989.5 / 1002.3 & 986.0 / 998.7 \\
              & two 1-warp CTAs, both quadrant 0             & 2 / 2 & 2 & 425.5 / 435.3  & 423.9 / 433.5 \\
              & two 4-warp CTAs, warp 0 of each active       & 2 / 2 & 2 & 424.5 / 435.3  & 422.8 / 433.6 \\
              & two 4-warp CTAs                              & 8 / 2 & 4 & 988.9 / 1003.5 & 985.3 / 999.9 \\
\midrule
.x16$\times$4 & one warp, quadrant 0                         & 1 / 1 & 1 & 181.9 / 189.3  & 181.2 / 188.6 \\
              & warps 0 and 4, others idle                   & 2 / 1 & 1 & 236.4 / 246.0  & 235.4 / 245.0 \\
              & warps 0, 4, 8, 12, others idle               & 4 / 1 & 1 & 240.3 / 244.5  & 239.3 / 243.6 \\
              & two warps per quadrant                       & 8 / 1 & 4 & 955.0 / 981.6  & 951.5 / 977.8 \\
              & two 1-warp CTAs, both quadrant 0             & 2 / 2 & 2 & 363.8 / 378.7  & 362.2 / 377.1 \\
              & two 8-warp CTAs                              & 16 / 2 & 4 & 959.5 / 982.9 & 956.0 / 979.5 \\
\bottomrule
\end{tabular}
\end{table*}

Within one CTA, warp $w$ ran on sub-partition $w \bmod 4$ for ${\ge}99\%$ of warps; the exceptions are whole CTAs
rotated by one sub-partition. In the one-CTA sweep, ``one warp per lane quadrant'' and ``one warp per sub-partition''
therefore coincide. A second CTA on the same SM is rotated relative to the first. With two single-warp CTAs, or two
four-warp CTAs with only warp~0 active, the two active warps ran on different sub-partitions on every SM that held both
CTAs. They did so although both address lanes 0--31 of their own allocation. The pair moves exactly twice one warp's bytes
(\Cref{tab:placement}). Two warps of one CTA on the same sub-partition instead share 235--251\,B/cycle, and four share
239--245. The ${\sim}1$\,KB/cycle plateau of eight or sixteen warps is therefore four sub-partitions at
${\sim}250$\,B/cycle each (${\approx}8$\,B per lane per cycle), and it is the same with one or two CTAs per SM. These
controls agree within $0.5\%$ between \gpuname{GB200} and \gpuname{GB300} and with the \gpuname{B200} sweep (989 / 999
at eight .x32 warps).

\paragraph{Load-use chain.} A rebuilt copy of the 34.1-cycle chain reproduces 34.10 cycles per iteration on both nodes
(ten runs each, identical to $0.001$ cycle). Its compiled iteration is \code{LDTM} followed by \code{LOP3},
\code{VIADD} and \code{R2UR}, which turn the loaded value into the uniform-register address of the next load. The
interval therefore includes that path and is an upper bound on the raw load-to-use latency. A variant that replaces
the load by a register move compiles to a different instruction sequence. It does not isolate the address path, so we
do not use it.

\subsection{Dense FP4 on the Ultra chip: the \texorpdfstring{$K{=}96$}{K=96} shape}
\label{app:k96}
PTX~8.8 defines bit~31 of the block-scaled instruction descriptor (\code{k\_size}) for sm\_103a. A value of 0 selects
the dense $K{=}64$ FP4 shape common to both chips, and 1 selects $K{=}96$. The probe of \Cref{app:tmem} (one dependent
block-scaled MMA chain per SM, operands in shared memory, scale factors in \tmem{} with arbitrary values, $M{=}128$) is
rebuilt with the bit set. Its operand tiles are three core matrices deep along $K$ (48\,B rows), and it counts $2MN\cdot96$
operations per instruction. The descriptor is a run-time operand, so \code{ptxas} cannot reject it. The
numerical correctness of the shape is covered by CUTLASS's sm\_103 example below, which passes its host-reference check
at $1024^3$. All runs used \gpuname{GB300} GPU~2 at an NVML-reported 2070\,MHz, with five rounds (three for the $N$ sweep) and ranges
${\le}0.1\%$.

\begin{table}[tbp]\centering\footnotesize\setlength{\tabcolsep}{3.2pt}
\caption{Dense block-scaled FP4 on \gpuname{GB300} with $K{=}64$ and $K{=}96$ ($M{=}128$, 152 SMs, 2070\,MHz): TOPS and
time per instruction per SM; cycles use the nominal 2070\,MHz divisor (the later in-kernel clock audit is in \Cref{app:added}).
At $N{=}256$ the $K{=}96$ instruction does $1.5\times$ the work in $1.125\times$ the time.}
\label{tab:k96}
\begin{tabular}{@{}l r r r r r@{}}
\toprule
kind, $N$ & $K{=}64$ & $K{=}96$ & ratio & ns/instr. & cycles \\
\midrule
NVFP4, 256 & 9{,}732 & 12{,}971 & 1.333 & 65.5 / 73.7 & 136 / 153 \\
MXFP4, 256 & 9{,}732 & 12{,}972 & 1.333 & 65.5 / 73.7 & 136 / 153 \\
NVFP4, 128 & 9{,}016 & 9{,}722  & 1.078 & 35.4 / 49.2 & 73 / 102 \\
NVFP4, 64  & 4{,}642 & 6{,}481  & 1.396 & 34.3 / 36.9 & 71 / 76 \\
\bottomrule
\end{tabular}
\end{table}

At $N{=}256$ the $K{=}96$ shape runs at $1.333\times$ the $K{=}64$ rate on the same device. That is $1.34\times$
\gpuname{GB200} (9658) and $1.45\times$ \gpuname{B200} (8930) at their $K{=}64$ peaks (\Cref{tab:tensorcore}). Narrower
tiles gain less or are issue-bound. At $N{=}128$ the instruction takes $1.39\times$ as long for $1.5\times$ the work, and
at $N{=}64$ both shapes sit near a ${\sim}71$--$76$-cycle issue floor. Cycling two or four independent accumulators does
not raise either shape (at $N{=}128$, $K{=}96$ stays at 9723; $K{=}64$ falls to 8183). These runs did not probe the two-SM form at $K{=}96$; \Cref{app:added} measures it at $1.50\times$. The advertised generational step is $1.5\times$ (15 vs.\ 10 dense PFLOP/s per GPU~\cite{nvidia_gb300}).
Our \gpuname{GB300} reaches $12.97$ ($86\%$ of 15), while \gpuname{GB200} reaches $9.66$ ($97\%$ of 10).

\begin{table}[tbp]\centering\footnotesize\setlength{\tabcolsep}{3.5pt}
\caption{CUTLASS 4.6 (commit \code{e8ecfad7}) narrow-precision examples on \gpuname{GB300}, PFLOP/s (median of three
rounds on each of two GPUs at $8192^3$, ranges ${\le}0.9\%$; one round per GPU at $16384^3$). Example 89 uses the sm\_103 atoms,
which set the $K{=}96$ bit at run time. Examples 72a/72b use the sm\_100 path with different tiles, clusters and epilogues, so
the rows are not an A/B of the instruction. All pass verification at $1024^3$.}
\label{tab:cutlassk96}
\begin{tabular}{@{}l l r r@{}}
\toprule
example (output) & MMA tile & $8192^3$ & $16384^3$ \\
\midrule
89 sm\_103 (BF16) & 1-SM $128{\times}256{\times}768$ & 6.52 & 5.08 \\
                  & 2-SM $256{\times}256{\times}768$ & 8.37 & 6.25 \\
72a (BF16)        & 2-SM $256{\times}256{\times}256$ & 4.73 & 3.51 \\
72b (NVFP4)       & 2-SM $256{\times}256{\times}256$ & 5.42 & 3.22 \\
\bottomrule
\end{tabular}
\end{table}

Full GEMMs do not yet show the instruction-level step. CUTLASS's sm\_103 example reaches 8.37\,PFLOP/s at $8192^3$,
comparable to the ${\sim}8.7$ that cuBLASLt and QuACK reach on this part (\Cref{tab:gemmbaselines}). That library figure
is $90\%$ of the $K{=}64$ rate and $67\%$ of the $K{=}96$ rate; we did not determine which shape those libraries issue.
All four examples are slower at $16384^3$ than at $8192^3$, which we did not analyze.

\subsection{Full-rotation pure read}
\label{app:x4full}
We reran the X4 unit of \Cref{app:x4} on two GPUs of each node with two step counts per launch: 20 steps as before,
and 152 steps, one per SM. With 152 steps, every SM in the rotating mapping reads every slice once per launch. The runs used a
1200\,MHz lock, three rounds and the best of five launches per process, with both modes interleaved and the step-count
order reversed on alternate rounds. Each run used 152 slices, with working sets given as fractions of each part's
129.25\,MiB L2. \Cref{tab:x4full} gives the rotating/fixed bandwidth ratio per GPU.

\begin{table}[tbp]\centering\footnotesize\setlength{\tabcolsep}{3pt}
\caption{X4 rotating/fixed bandwidth ratio (two GPUs, lower--upper; medians of three rounds) with 20 and 152 steps per
launch. With 152 steps every SM reads every line. The rotating mapping then loses $23$--$33\%$ at $0.6$--$0.8\times$ L2,
where the fixed mapping is still resident (fixed at $0.6\times$: 16.4 / 16.2\,TB/s on \gpuname{GB200} / \gpuname{GB300}).}
\label{tab:x4full}
\begin{tabular}{@{}r c c c c@{}}
\toprule
 & \multicolumn{2}{c}{\gpuname{GB200}} & \multicolumn{2}{c}{\gpuname{GB300}} \\
\cmidrule(lr){2-3}\cmidrule(l){4-5}
$W$/L2 & 20 steps & 152 steps & 20 steps & 152 steps \\
\midrule
0.125 & 0.94--0.95 & 0.94--0.94 & 0.94--0.95 & 0.94--0.94 \\
0.25  & 0.95--0.95 & 0.95--0.95 & 0.95--0.95 & 0.95--0.95 \\
0.375 & 0.95--0.96 & 0.96--0.96 & 0.94--0.95 & 0.96--0.96 \\
0.5   & 0.96--0.97 & 0.95--0.95 & 0.97--0.97 & 0.95--0.96 \\
0.6   & 0.97--0.98 & \textbf{0.74--0.76} & 0.96--0.97 & \textbf{0.77--0.77} \\
0.7   & 0.86--0.98 & \textbf{0.67--0.72} & 0.97--0.97 & \textbf{0.72--0.73} \\
0.8   & 0.87--1.03 & \textbf{0.68--0.70} & 0.97--0.98 & \textbf{0.72--0.74} \\
0.9   & 1.09--1.19 & 1.00--1.05 & 1.17--1.18 & 1.00--1.03 \\
1.0   & 1.32--1.34 & 1.38--1.39 & 1.35--1.37 & 1.40--1.40 \\
1.2   & 1.01--1.02 & 1.43--1.43 & 1.06--1.09 & 1.44--1.45 \\
1.5   & 1.00--1.00 & 1.32--1.34 & 1.00--1.00 & 1.33--1.33 \\
2.0   & 1.01--1.01 & 1.27--1.28 & 1.00--1.00 & 1.26--1.26 \\
4.0   & 1.01--1.01 & 1.14--1.16 & 1.00--1.01 & 1.14--1.15 \\
\bottomrule
\end{tabular}
\end{table}

With 20 steps the rerun reproduces \Cref{tab:x4,tab:x4gb300}. The mappings agree while resident (one \gpuname{GB200}
GPU reads $0.86$--$0.87$ at $0.7$--$0.8\times$), and both leave residency at $0.8$--$1.0\times$ L2 by the onset rule of
\Cref{app:x4}. With 152 steps, the rotating mapping leaves residency at $0.7\times$ on both parts and both GPUs, and the
fixed one at $0.9\times$. From $0.6$ to $0.8\times$, the rotating mapping delivers only $0.67$--$0.77\times$ the fixed
one's bandwidth. Above $0.9\times$ the rotating mapping is the faster one ($1.14$--$1.45\times$), because each SM
rereads slices that its neighbor fetched one step earlier. The fixed mapping cannot have this temporal reuse once its
set exceeds the L2. The capacity loss appears with full rotation but not in the 20-reader configuration.
The latency probe does not identify partition placement (\Cref{app:memory}). The capacity loss measured here is consistent with shared lines being copied into both L2 partitions. Placement is not observed, however, and other mechanisms with the same capacity
signature are not excluded, for example a set-mapping effect that depends on the number of requesting SMs.

\section{Mechanism, Verification and Coverage Experiments}
\label{app:added}
This appendix reports ten mechanism, verification and coverage experiments and a later two-node B200 TMEM clock audit.
The original ten test the mechanisms behind the body's results, verify its probes and extend them to all four parts;
each had its expected outcome declared before it ran. The first set ran on one \gpuname{B200}
node. The part-dependent experiments were repeated on a second \gpuname{B200} with another driver, a \gpuname{GB300}, a
\gpuname{B300} and a \gpuname{GB200}. Each ran under the protocol of the section it serves (dedicated GPUs, locked and
sampled clocks, fresh processes, ABBA order, the clock rule). The bundles are \codeb{reproduction/<part>/<node>/raw/revision-2026-10}
and \codeb{revision-2026-10b}. The later TMEM clock-audit records are under
\codeb{raw/review-2026-10-28/} in the B200 node-10 and node-09 bundles (runs M01 and M05).

\paragraph{L2 bandwidth--clock coupling across drivers, and the clock domain of an L2 hit.}
The \gpuname{B200} ladder of \Cref{tab:l2ladder} ran on driver 610.57. Two further \gpuname{B200} nodes, on drivers
580.159 and 595.91, give $k=0.995/0.986$ and $1.012$ (\Cref{tab:r1chase}). Driver 580.159 is one minor version from the
Grace parts' 580.126. Proportional coupling persists on \gpuname{B200} across three tested driver versions, so it is
not specific to one version. A dependent L2 pointer chase (4\,MB, 128-B stride, \code{ld.global.cg}), timed in both
\code{\%clock64} and \code{\%globaltimer} at every locked rung, separates the parts. On \gpuname{B200} the hit is constant
in SM cycles: 283--285 at every rung from 1965 to 1005\,MHz, and a fit of cycles $= a + b\,f$ gives $b = 1.2$--$1.6$\,ns.
Its hit duration therefore scales approximately as the inverse of SM frequency. On \gpuname{GB300} and \gpuname{GB200},
neither cycles nor nanoseconds are
constant. The same fit gives $178.5$ SM cycles $+\,56.3$\,ns and $160.1$ cycles $+\,66.3$\,ns (residuals $\leq 3.8$ and
$0.9$ cycles over five rungs). The clock-invariant component is a third to a half of the hit at the top rung. At the free
clock all four parts take 142--145\,ns per hop. The sub-proportional bandwidth exponent of the Grace parts and the
clock-invariant share of their hit latency both indicate that part of their L2 path does not scale with the SM clock.
Whether this reflects the fabric between dies or a separate L2 clock is not observed.
\begin{table*}[tbp]\centering\scriptsize
\caption{Ladder exponent and dual-timed L2 hit per node (locked rungs; ``top rung'' = the lock the part holds, 1845 /
1957 / 1950\,MHz). Fit: hit cycles $= a + b\cdot f_{\rm GHz}$ over the locked rungs; $a$ is the share in the SM clock domain,
$b$ the clock-invariant time.}
\label{tab:r1chase}\begin{tabular}{llrrrcccr}
\toprule
part & node/GPU & driver & $k$ & $k_{\geq1600}$ & top rung cyc / ns & 1005 rung cyc / ns & fit: SM cycles + fixed & max resid. \\
\midrule
\gpuname{B200} & node-06/0 & 580.159 & 0.995 & 0.991 & 285 / 155 & 284 / 285 & 283 + 1.3\,ns & 0.6 \\
 & node-06/4 &  & 0.986 & 0.979 & 297 / 161 & 296 / 295 & 294 + 1.6\,ns & 0.7 \\
\gpuname{B200} & node-09/0 & 595.91 & 1.012 & 1.001 & 285 / 155 & 285 / 284 & 283 + 1.2\,ns & 0.7 \\
\gpuname{GB300} & node-16/0 & 615.71 & 0.491 & 0.530 & 286 / 146 & 233 / 233 & 179 + 56.3\,ns & 3.8 \\
\gpuname{GB200} & node-06/0 & 580.126 & 0.407 & 0.199 & 289 / 148 & 226 / 225 & 160 + 66.3\,ns & 0.9 \\
\bottomrule
\end{tabular}
\end{table*}

\paragraph{The half-capacity boundary on \gpuname{B200}, and two readers per line.}
On \gpuname{B200}, the full rotation (every SM reads every line) loses 10--20\,\% between 0.5 and 0.8$\times$ L2, as on
the Grace parts (\Cref{tab:r2twostep}). A sharper mapping gives every line exactly two readers, on different or on the
same \code{\%smid} half (\Cref{tab:r2grace}). On all three parts measured, the cross-half mapping is slower than the
same-half one while the working set lies between about half the L2 and the full L2 (\gpuname{B200} 0.85--0.92 from
0.5$\times$; \gpuname{GB300} 0.82--0.94 and \gpuname{GB200} 0.84--0.94 from 0.6--0.7$\times$). Below and above that band,
the two mappings coincide. This is consistent with a line read from both halves occupying capacity in both partitions.
The onset on the Grace parts is
one step later than on \gpuname{B200}. Above 0.9$\times$, the fixed-mapping reference itself is not a control. On every
part, and already in the full-rotation runs of \Cref{app:revision}, its bandwidth collapses at exactly 1.0$\times$ L2
(\gpuname{B200} 5.5, \gpuname{GB300} 6.6, \gpuname{GB200} 6.8\,TB/s against 7.8--9.6 at 0.9$\times$) as the disjoint
slices thrash at the capacity edge. The text therefore compares the two two-reader mappings with each other. That the
\code{\%smid} halves are the two dies remains an assumption. The \code{blockIdx}\,$\to$\,SM mapping is scattered on every
part, so the mappings index slices by \code{\%smid}.
\begin{table*}[tbp]\centering\scriptsize
\caption{Rotating/fixed with every SM reading every line (B200 node-06; GB300 node-14 and GB200 node-05 from the runs of \Cref{app:revision}) and the two-reader mappings on B200 (1200\,MHz, three rounds, two GPUs).}
\label{tab:r2twostep}\begin{tabular}{lrrrrrr}
\toprule
WS / L2 & rot/fixed B200 & GB300 & GB200 & cross/fixed & same/fixed & cross/same \\
\midrule
0.25 & 0.96 & 0.95 & 0.95 & 0.93--0.94 & 0.92 & 1.02--1.03 \\
0.5 & 0.90 & 0.95 & 0.95 & 0.86--0.88 & 0.96 & 0.90--0.91 \\
0.6 & 0.89 & 0.77 & 0.74--0.76 & 0.90 & 0.95 & 0.95 \\
0.7 & 0.80--0.81 & 0.72 & 0.67--0.72 & 0.80--0.81 & 0.95--0.96 & 0.85 \\
0.8 & 0.90--0.91 & 0.72--0.74 & 0.68--0.70 & 0.86--0.87 & 0.96--0.97 & 0.90 \\
0.9 & 1.05--1.06 & 1.00--1.03 & 1.00--1.05 & 0.96 & 1.04--1.04 & 0.92 \\
1 & 1.33 & 1.40 & 1.38--1.39 & 1.26 & 1.31 & 0.96 \\
1.5 & 1.28--1.30 & 1.33--1.33 & 1.32--1.34 & 1.00 & 0.99 & 1.01 \\
\bottomrule
\end{tabular}
\end{table*}
\begin{table*}[tbp]\centering\scriptsize
\caption{Two readers per line on different vs the same \code{\%smid} half (cross/same, range over two GPUs where they
differ by $\geq 0.005$) on three parts, and the fixed-mapping reference in TB/s, 1200\,MHz, three rounds.}
\label{tab:r2grace}\begin{tabular}{rcccccc}
\toprule
$W$/L2 & \gpuname{B200} & \gpuname{GB300} & \gpuname{GB200} & \gpuname{B200} & \gpuname{GB300} & \gpuname{GB200} \\
\midrule
0.375 & 1.04 & 1.03--1.04 & 1.02--1.04 & 9.7 & 13.4 & 13.7 \\
0.5 & 0.90--0.91 & 1.02--1.02 & 1.02--1.03 & 9.0 & 11.8 & 11.9 \\
0.6 & 0.95 & 0.82 & 0.84--0.97 & 10.4 & 14.4 & 14.7 \\
0.7 & 0.85 & 0.84--0.86 & 0.87--0.87 & 10.0 & 13.8 & 14.0 \\
0.8 & 0.90 & 0.88 & 0.87--0.88 & 8.1 & 11.7 & 12.0 \\
0.9 & 0.92 & 0.93--0.94 & 0.92--0.94 & 7.8 & 9.4 & 9.6 \\
1 & 0.96 & 0.97 & 0.98 & 5.5 & 6.6 & 6.8 \\
1.2 & 0.97--0.99 & 0.89--0.91 & 1.02--1.03 & 5.9 & 7.0 & 7.1 \\
1.5 & 1.01 & 1.00 & 1.01 & 5.8 & 7.0 & 7.2 \\
\bottomrule
\end{tabular}
\end{table*}

\paragraph{The $K{=}96$ shape: a known-input check, the two-SM form, two accumulators, \gpuname{B300}.}
A hand-written unit multiplies seeded e2m1 operands with per-block UE4M3 scales through \code{tcgen05.mma.kind::mxf4nvf4}.
It compares every one of the $128{\times}N$ outputs with a host reference, reading the accumulator per lane quadrant and
placing the scale factors as CUTLASS's \code{tmem\_sf\_frg} does. At $K{=}64$ the check passes bit-exactly on
\gpuname{B200}, \gpuname{GB300} and \gpuname{B300} for NVFP4 and MXFP4 at $N = 64$--$256$. At $K{=}96$ an NVFP4 row needs
six scale bytes and so two scale words. There the CUTLASS placement passes only at $N = 128$ and $256$, and it fails at
$N = 64$ and $192$ on both sm\_103 parts with identical bad counts. Placing the second word's bank at a stride padded to
128 rows ($\lceil N/128\rceil \cdot 4$ words) passes every line (\Cref{tab:r3k96}: 52/52 on each part, max error 0). The
hardware therefore pads the $B$-operand scale bank to 128 rows. Neither the three-byte MXFP4 case nor any $K{=}64$ case
can reveal this padding. With the layout verified, the 1-SM $K{=}96$ form sustains $1.334\times$ the $K{=}64$ rate at
$N{=}256$ on both parts, and two alternating accumulators ($N{=}192$) keep that rate. The \code{cta\_group::2} form
reaches $1.500\times$ its $K{=}64$ rate (14\,582 TOPS on \gpuname{GB300}, 13\,822 on \gpuname{B300}, at the clocks of
\Cref{tab:r4parts}). The two-SM shape delivers the full $1.5\times$ of the instruction, and the one-SM shape delivers
$1.33\times$. The shortfall of \Cref{sec:tmem} therefore belongs to the 1-SM issue pattern and not to the instruction.
CUTLASS's sm\_103 example 89 on \gpuname{B300} passes its own check and gives 89 2-SM / 72b $= 1.516$ at $8192^3$
(\gpuname{GB300}: 1.539). This is a ratio between kernels that differ in tile, cluster and epilogue as well as in the
instruction (\Cref{tab:cutlassk96}).
\begin{table*}[tbp]\centering\scriptsize
\caption{Known-input verify counts (pass/total; L3 = CUTLASS's scale placement, L4 = the same with the $B$ scale bank
padded to 128 rows, L0 = row-major control) and NVFP4 throughput in TOPS at $N{=}256$ (1-SM) and $256{\times}256$ (2-SM),
medians of five rounds.}
\label{tab:r3k96}\begin{tabular}{llccccccrrrrrr}
\toprule
part & node & K64 L3 & L4 & L0 & K96 L3 & L4 & L0 & 1-SM K64 & K96 & ratio & 2-SM K64 & K96 & ratio \\
\midrule
\gpuname{GB300} & node-16 & 20/20 & 20/20 & 0/16 & 14/20 & 20/20 & 0/16 & 9722 & 12966 & 1.334 & 9722 & 14582 & 1.500 \\
\gpuname{B300} & node-05 & 20/20 & 20/20 & 0/16 & 14/20 & 20/20 & 0/16 & 9216 & 12290 & 1.334 & 9215 & 13822 & 1.500 \\
\bottomrule
\end{tabular}
\end{table*}

\paragraph{The SM clock during the tensor-core peaks.}
We sampled the SM clock with NVML every 5\,ms during a 1.4-s peak launch and read an in-kernel
\code{\%globaltimer}/\code{\%clock64} pair. Every peak probe on every part executes at the part's top lockable rung, while
the driver reports the nominal clock with no clock-event reason (\Cref{tab:r4parts}: 1844--1845 / 1965 on two
\gpuname{B200} nodes, 1905 / 2032 on \gpuname{B300}, 1950 / 2062 on \gpuname{GB200}, 1957.5 / 2070 on \gpuname{GB300}). At
explicit locks the counter follows the setting approximately (1178--1200\,MHz at a 1200\,MHz setting in
\Cref{tab:r4parts}). At the measured clock, the rates are the dense issue rates of 8192 / 16384 /
32768 operations per SM per cycle for FP16 / FP8 / FP4, within 0.1--0.8\,\% on all four parts. We record two
small effects without explaining them. On \gpuname{GB300} the 1200\,MHz lock delivers 1.0--1.3\,\% less per cycle
than the top rung, and on \gpuname{GB200} the 1950\,MHz lock delivers 0.7\,\% more per cycle than the unlocked run at the
same measured clock.
\begin{table*}[tbp]\centering\scriptsize
\caption{The clock the peaks run at (NVML's reading vs the in-kernel counter, unlocked) and operations per SM per
measured cycle (medians of five rounds); last column: the counter at the explicit locks.}
\label{tab:r4parts}\begin{tabular}{llrrrrrrc}
\toprule
part & node & NVML MHz & measured MHz & FP16 & FP8 & NVFP4 & 2-SM NVFP4 & at locks (top / 1200) \\
\midrule
\gpuname{B200} & node-06 & 1965 & 1845.0 & 8157 & 16333 & 32643 & 32662 & 1845 / 1178 \\
\gpuname{B200} & node-09 & 1965 & 1843.9 & 8166 & 16332 & 32659 & 32663 & 1844 / 1194 \\
\gpuname{B300} & node-05 & 2032 & 1905.0 & 8185 & 16371 & 32742 & 32741 & 1905 / 1200 \\
\gpuname{GB200} & node-06 & 2062 & 1950.0 & 8123 & 16246 & 32492 & 32491 & 1950 / 1200 \\
\gpuname{GB300} & node-16 & 2070 & 1957.5 & 8186 & 16373 & 32745 & 32746 & 1956 / 1195 \\
\bottomrule
\end{tabular}
\end{table*}

\paragraph{The clock divisor of the \tmem{} rates.}
\Cref{sec:tmem} converts the \tmem{} rates to B/cycle with the nominal clock, and a two-method audit on two B200 nodes
supports this divisor (\Cref{tab:tmemclock}). It covers eight representative cells (load and store, \code{.x16} and
\code{.x32}, one and four warps), each with four operations per wait, 148 workload CTAs per launch and four
fresh-process pairs, both unlocked and at a requested 1200\,MHz lock. For stores, \code{\%clock64}/\code{\%globaltimer}
brackets around the loop leave its SASS byte-identical and move the paired event time by at most $0.5\%$. Timers inside
the load loop change its register rotation and slow it by $15$--$27\%$, so we exclude them. Instead, sleeping probe
warps on the same SMs sample both timers about every $100$\,\textmu s while the unmodified load kernel runs; the kernel
SASS stays byte-identical and the event time moves by about $1\%$ at most. These probes give the mean SM frequency over
the marked workload window, with records from all 148 SMs. They do not see the clock inside each load iteration, and
the load CTAs' placement is inferred, not recorded. In these unlocked B200 configurations the observed clock matches
the nominal 1965\,MHz within $0.12\%$. This supports the divisor within the tested scope; it is not a four-platform
audit and makes no claim about a physical port. At the requested 1200\,MHz lock the two nodes run at about $1187$ and
$1196$\,MHz, an offset that differs by node.
\begin{table*}[tbp]\centering\scriptsize
\caption{Two-method B200 \tmem{} clock audit: direct store-loop brackets and co-resident load-probe means; ranges
cover four cells per operation. The store-clock ratio always divides by nominal 1965\,MHz, including locked
rows. ``Audit/orig.'' and ``probe/alone'' are paired event-time ratios.}
\label{tab:tmemclock}
\begin{tabular}{llccccc}
\toprule
node & state & store-loop MHz & /1965\,MHz & audit/orig. & mean SM MHz (load probe) & probe/alone \\
\midrule
node-10 & unlocked & 1964.4--1964.5 & 0.9997--0.9998 & 0.997--1.004 & 1964.5--1964.5 & 0.993--1.008 \\
node-10 & 1200 lock & 1187.0--1187.7 & 0.6041--0.6044 & 0.996--1.005 & 1187.0--1187.6 & 0.991--1.010 \\
node-09 & unlocked & 1962.9--1963.1 & 0.9989--0.9990 & 1.000--1.001 & 1962.9--1963.1 & 0.993--1.004 \\
node-09 & 1200 lock & 1195.7--1196.4 & 0.6085--0.6089 & 1.000--1.001 & 1195.8--1196.6 & 0.990--1.010 \\
\bottomrule
\end{tabular}
\end{table*}

\paragraph{Where the direct epilogue's time goes.}
We profiled the two matched-$N{=}32$ binaries with Nsight Compute (gate--up prefill, six rounds, 1200\,MHz). The direct
arm's tensor pipe is active 79\,\% of the elapsed time against 88\,\% for the staged arm. Its warps are stalled on long
scoreboards 20.8 against 15.6 per issue-active cycle, and 17\,\% of all its PC samples sit on \code{LDTM} instructions
(1\,\% on the staged arm). It also issues 917k global-store instructions against none and moves 12\,\% more L2 traffic at
equal DRAM traffic. A register-buffered direct epilogue that frees the accumulator before any store (CUTLASS's
whole-tile \code{Sm100NoSmem} collective, 184 registers, on a 128$\times$128 tile) is 1.6--1.7$\times$ slower than both
arms, because it also drops the sub-tile interleave. CUTLASS's sub-tiled direct collective already releases the
accumulator right after its last \code{tcgen05.ld}, so release timing cannot separate the arms. Two interventions test whether TMEM load latency or output stores explain the runtime difference (\Cref{tab:r5csites}). The first issues the next sub-tile's \code{tcgen05.ld} before the
current sub-tile is converted and stored (a second register buffer, 78$\to$107 registers). It changes nothing ($+0.1$ to
$+0.4$\,\%): although many PC samples fall on loads, prefetching those loads does not reduce runtime. The second
predicates each arm's global stores off at run time (the direct arm's \code{STG.E.128} instructions, the staged arm's TMA
store) and keeps every load, convert, shared-memory write, fence, barrier and the accumulator release. The two arms then
coincide within 0.6\,\% on two \gpuname{B200} nodes and on \gpuname{GB300}, so the whole contrast is the store path. The
store path costs the direct arm 15--20\,\% of its time and the staged arm 7--10\,\%, about the time the output's bytes
take at the memory bandwidth. The direct arm stores straight from the lane-per-row \tmem{} layout, so each
\code{STG.E.128} writes 16\,B into each of 32 rows. The TMA store instead writes whole lines from shared memory. This
store pattern explains the extra L2 traffic of the profile. At $M{=}32$ the stores cost no arm more than 3\,\%, and the
differences are not consistent between nodes, so the staged arm's small decode penalty stays unattributed.
\begin{table*}[tbp]\centering\scriptsize
\caption{The store-path arms at $N{=}32$, prefill (gate--up / o\_proj), 1200\,MHz, five rounds, one ABBA pair per GPU,
medians of round medians. The \code{pipe} arm prefetches the next sub-tile's \tmem{} load, and \code{nostore} /
\code{stagednostore}
run the direct / staged arm with its global stores predicated off. Every ratio but \code{pipe} has disjoint round ranges.}
\label{tab:r5csites}\begin{tabular}{llcccc}
\toprule
part & node & nostore / direct & stagednostore / staged & stagednostore / nostore & pipe / direct \\
\midrule
\gpuname{B200} & node-06 & 0.803 / 0.836 & 0.899 / 0.932 & 1.001 / 1.003 & 1.003 / 1.004 \\
\gpuname{B200} & node-09 & 0.804 / 0.848 & 0.905 / 0.923 & 1.001 / 1.005 & 1.002 / 1.003 \\
\gpuname{GB300} & node-16 & 0.814 / 0.815 & 0.907 / 0.908 & 1.002 / 1.006 & 1.001 / 1.001 \\
\bottomrule
\end{tabular}
\end{table*}

\paragraph{Resources held, a decode-sized tile, streaming weights (\gpuname{B200}).}
With the mainloop depth fixed at three stages on every width, the staged arm's successive width increments are
$+1.4/+1.2/+0.1$\,\% (gate--up)
and $+1.2/+0.4/+0.6$\,\% (o\_proj). The 14--20\,\% at $N{\geq}128$ in \Cref{tab:x2} was therefore the lost stage, and the
remainder tracks registers (77$\to$228). With both arms at three stages, the staged/direct contrast at $N{=}32$ is 0.965
/ 0.988
(\Cref{tab:r6stages}), so the saving depends on the mainloop depth. A 64-row tile (50\,\% padding at $M{=}32$) and weights
cycled over twice the L2 between calls do not reverse the staged/direct timing order at decode (\Cref{tab:r6controls}). A rebuild of the $N{=}32$
arms reproduces \Cref{tab:x2}.
\begin{table*}[tbp]\centering\scriptsize
\caption{The staged arm at $N=32\ldots256$ with \code{StageCount<3>} on every width and the direct arm at three stages
(prefill, fresh destination, five rounds, median of round medians).}
\label{tab:r6stages}\begin{tabular}{lrrrrrr}
\toprule
cell & direct $\mu$s & staged N=32 $\mu$s & staged/direct & N=64 / N=32 & N=128 / N=32 & N=256 / N=32 \\
\midrule
gate--up 8192 (1100 MHz) & 1009.9 & 974.6 & 0.965 & 1.014 & 1.027 & 1.028 \\
o\_proj 8192 (1200 MHz) & 141.3 & 139.6 & 0.988 & 1.012 & 1.016 & 1.022 \\
\bottomrule
\end{tabular}
\end{table*}
\begin{table*}[tbp]\centering\scriptsize
\caption{Decode cells ($M{=}32$) on the 64-row tile, with the weight operand cycled over $>2\times$ L2, and the rebuilt
binaries without cycling (control), 1200\,MHz, five rounds.}
\label{tab:r6controls}\begin{tabular}{lrrrr}
\toprule
control & decode cell & direct $\mu$s & staged $\mu$s & staged/direct \\
\midrule
64-row tile & gate--up 32 / fresh & 28.80 & 29.36 & 1.020 \\
64-row tile & gate--up 32 / reused & 28.81 & 29.14 & 1.011 \\
64-row tile & o\_proj 32 / fresh & 21.83 & 22.67 & 1.038 \\
64-row tile & o\_proj 32 / reused & 21.64 & 22.68 & 1.048 \\
cycled weights & gate--up 32 / fresh & 30.74 & 30.88 & 1.005 \\
cycled weights & gate--up 32 / reused & 30.67 & 30.89 & 1.007 \\
cycled weights & o\_proj 32 / fresh & 24.68 & 24.73 & 1.002 \\
cycled weights & o\_proj 32 / reused & 24.55 & 24.73 & 1.008 \\
rebuild control & gate--up 32 / fresh & 30.68 & 30.87 & 1.006 \\
rebuild control & o\_proj 32 / fresh & 22.64 & 22.68 & 1.002 \\
\bottomrule
\end{tabular}
\end{table*}

\paragraph{The \tmem{} sweep at \code{.x64} and \code{.x128}.}
On all four parts, stores follow the one-warp model within 0.5\,\% at both widths, and loads fall 5--17\,\% short in
builds that spill 16--64\,B. The four parts agree within 0.5\,\% per cycle (\Cref{tab:r7parts}). The dependent-chain
interval is 65.17 and 97.17 cycles on \gpuname{GB300}, exactly the $33.18 + \lceil\mathrm{bytes}/256\rceil$ law of
\Cref{sec:tmem}. On \gpuname{B200}, \gpuname{B300} and \gpuname{GB200} it is 76.0 and 108.0 cycles. The transfer term is
the same everywhere ($\Delta = 32.00 = 8192/256$), and the extra 10.8 cycles follow the compiler and not the part. The
three parts at 76.0 were built with nvcc 13.0 or 13.1 and \gpuname{GB300} with 13.4, and \gpuname{B300} is the same chip
as \gpuname{GB300}. In the 13.1 binary, a vector-to-uniform register move (\code{R2UR}) sits in the dependent chain
before every \code{LDTM} at these widths, which adds one more round trip. The transfer term therefore holds to \code{.x128}; the additional 10.8-cycle intercept in those builds
is a code-generation artifact.
\begin{table*}[tbp]\centering\scriptsize
\caption{One-warp \tmem{} rates at \code{.x64}$\times$1, \code{.x64}$\times$2 and \code{.x128}$\times$1 (B/cycle per warp)
and the dependent load-use interval at the two widths on four parts, with the nvcc version each binary was built with. The
``vs law'' column is the interval minus $33.18 + \lceil\mathrm{bytes}/256\rceil$.}
\label{tab:r7parts}\begin{tabular}{lllccrrc}
\toprule
part & node & nvcc & st B/cycle/warp (.x64, .x64$\times$2, .x128) & ld (same) & lat .x64 & lat .x128 & vs law \\
\midrule
\gpuname{B200} & node-06 & 13.1 & 190 / 217 / 218 & 171 / 181 / 208 & 76.01 & 108.01 & +10.8 / +10.8 \\
\gpuname{B300} & node-05 & 13.1 & 190 / 218 / 218 & 172 / 181 / 208 & 76.02 & 108.02 & +10.8 / +10.8 \\
\gpuname{GB200} & node-06 & 13.0 & 189 / 217 / 217 & 171 / 181 / 207 & 76.00 & 108.00 & +10.8 / +10.8 \\
\gpuname{GB300} & node-16 & 13.4 & 190 / 218 / 218 & 172 / 181 / 208 & 65.17 & 97.17 & -0.0 / -0.0 \\
\bottomrule
\end{tabular}
\end{table*}

\paragraph{Placement on all four parts; sixteen warps.}
The sub-partition placement control reproduces on \gpuname{B200} and \gpuname{B300} within 0.55\,\% of \gpuname{GB300} and
\gpuname{GB200}, with no aliasing mismatch (\Cref{tab:r8placement4}). The 8- and 16-warp sweep points measured on all four
parts agree within 0.3\,\% (\Cref{tab:r8warps16}).
\begin{table*}[tbp]\centering\scriptsize
\caption{Placement control v2, B/cycle/SM per configuration on the four parts (nominal clock; the x86 parts with 300
timed launches so the clock ramps). Every part shows 0 store$\to$load aliasing mismatches.}
\label{tab:r8placement4}\begin{tabular}{llrrrr}
\toprule
configuration & mode & \gpuname{B200} & \gpuname{GB300} & \gpuname{GB200} & \gpuname{B300} \\
\midrule
w32\_1warp\_q0 & ld & 212 & 212 & 213 & 213 \\
w32\_2cta\_1warp\_q0 & ld & 424 & 424 & 426 & 425 \\
w32\_2cta\_4warps\_1perq & ld & 986 & 985 & 989 & 988 \\
w32\_2cta\_4warps\_w0only & ld & 423 & 423 & 424 & 424 \\
w32\_2warps\_on\_q0 & ld & 247 & 247 & 248 & 247 \\
w32\_4warps\_1perq & ld & 848 & 848 & 851 & 851 \\
w32\_8warps\_2perq & ld & 986 & 986 & 989 & 988 \\
w32\_1warp\_q0 & st & 217 & 217 & 218 & 218 \\
w32\_2cta\_1warp\_q0 & st & 434 & 434 & 435 & 435 \\
w32\_2cta\_4warps\_1perq & st & 1002 & 1000 & 1003 & 1003 \\
w32\_2cta\_4warps\_w0only & st & 434 & 434 & 435 & 435 \\
w32\_2warps\_on\_q0 & st & 250 & 250 & 251 & 251 \\
w32\_4warps\_1perq & st & 866 & 867 & 870 & 870 \\
w32\_8warps\_2perq & st & 999 & 999 & 1002 & 1002 \\
w16\_1warp\_q0 & ld & 182 & 181 & 182 & 182 \\
w16\_2cta\_1warp\_q0 & ld & 362 & 362 & 364 & 363 \\
w16\_2cta\_4warps\_1perq & ld & 951 & 951 & 960 & 955 \\
w16\_2cta\_4warps\_w0only & ld & 359 & 359 & 360 & 360 \\
w16\_2cta\_8warps\_2perq & ld & 956 & 956 & 960 & 959 \\
w16\_2warps\_on\_q0 & ld & 236 & 235 & 236 & 236 \\
w16\_4warps\_1perq & ld & 727 & 726 & 729 & 728 \\
w16\_4warps\_on\_q0 & ld & 240 & 239 & 240 & 240 \\
w16\_8warps\_2perq & ld & 951 & 951 & 955 & 954 \\
w16\_1warp\_q0 & st & 189 & 189 & 189 & 189 \\
w16\_2cta\_1warp\_q0 & st & 378 & 377 & 379 & 378 \\
w16\_2cta\_4warps\_1perq & st & 985 & 982 & 988 & 986 \\
w16\_2cta\_4warps\_w0only & st & 378 & 377 & 379 & 378 \\
w16\_2cta\_8warps\_2perq & st & 979 & 979 & 983 & 982 \\
w16\_2warps\_on\_q0 & st & 245 & 245 & 246 & 246 \\
w16\_4warps\_1perq & st & 756 & 754 & 757 & 757 \\
w16\_4warps\_on\_q0 & st & 244 & 244 & 244 & 244 \\
w16\_8warps\_2perq & st & 978 & 978 & 982 & 981 \\
\bottomrule
\end{tabular}
\end{table*}
\begin{table*}[tbp]\centering\scriptsize
\caption{The 8- and 16-warp sweep points on the four parts (B/cycle/SM at the nominal clock, medians over restarts; ---: not run in this campaign, \gpuname{GB300}'s eight-warp points are in \Cref{fig:tmemsweep}).}
\label{tab:r8warps16}\begin{tabular}{llrrrrrr}
\toprule
mode & W & OPS & warps & B200 & GB200 & B300 & GB300 \\
\midrule
ld & .x4 & 8 & 8 & 652 & 649 & 653 & — \\
ld & .x16 & 4 & 8 & 952 & 952 & 954 & — \\
ld & .x16 & 8 & 8 & 953 & 951 & 955 & — \\
ld & .x32 & 4 & 8 & 989 & 986 & 991 & — \\
ld & .x4 & 8 & 16 & 808 & 808 & 810 & 809 \\
ld & .x16 & 4 & 16 & 960 & 960 & 962 & 961 \\
ld & .x16 & 8 & 16 & 960 & 960 & 963 & 961 \\
st & .x4 & 8 & 8 & 850 & 851 & 851 & — \\
st & .x16 & 4 & 8 & 979 & 980 & 984 & — \\
st & .x16 & 8 & 8 & 980 & 980 & 983 & — \\
st & .x32 & 4 & 8 & 999 & 998 & 1000 & — \\
st & .x4 & 8 & 16 & 878 & 879 & 880 & 878 \\
st & .x16 & 4 & 16 & 967 & 967 & 969 & 968 \\
\bottomrule
\end{tabular}
\end{table*}

\paragraph{The same kernel, and a paired hot$\to$replay estimate (\gpuname{B200}).}
In one process per round, we capture the hot (one weight), cycle32 and step-order graphs of \Cref{sec:workingset} and
time the three interleaved. Their kernel nodes are read through the CUDA graph API without a profiler (function name,
registers, static and dynamic shared memory, binary and PTX version, cluster shape, grid, block). In five rounds, every
hot kernel signature is present in the step graph for all three precisions and four sites. The engine's step kernels in
the serving traces also match the hot kernels in name, grid, block, registers and shared memory. The paired speedups
(\Cref{tab:r9paired}) reproduce the body's $3.19\to2.30$ and $1.86\to1.63$ within 0.02, with a round-to-round range of
$\pm0.001$. \Cref{tab:r9sites} gives the per-site times.
\begin{table}[tbp]\centering\scriptsize
\caption{Speedup over BF16 at the hot and step-replay rungs, paired per fresh-process round (median and range over five rounds).}
\label{tab:r9paired}\begin{tabular}{lcc}
\toprule
precision & hot (bridge) over BF16 & step replay over BF16 \\
\midrule
FP8 & 1.884 (1.883--1.884) & 1.626 (1.626--1.627) \\
NVFP4 & 3.205 (3.205--3.206) & 2.303 (2.302--2.303) \\
\bottomrule
\end{tabular}
\end{table}
\begin{table}[tbp]\centering\scriptsize
\caption{Per-site time per GEMM call, hot and cycle32, medians over five rounds ($M{=}32$).}
\label{tab:r9sites}\begin{tabular}{llrrr}
\toprule
precision & site & hot $\mu$s & cycle32 $\mu$s & cycle/hot \\
\midrule
bf16 & qkv & 6.84 & 10.15 & 1.484 \\
bf16 & o\_proj & 9.21 & 9.69 & 1.052 \\
bf16 & gate\_up & 38.83 & 38.84 & 1.000 \\
bf16 & down & 21.39 & 21.47 & 1.004 \\
fp8 & qkv & 5.14 & 7.27 & 1.416 \\
fp8 & o\_proj & 4.93 & 6.46 & 1.311 \\
fp8 & gate\_up & 21.00 & 21.03 & 1.002 \\
fp8 & down & 9.42 & 14.19 & 1.506 \\
nvfp4 & qkv & 3.89 & 5.31 & 1.364 \\
nvfp4 & o\_proj & 3.89 & 4.80 & 1.234 \\
nvfp4 & gate\_up & 7.10 & 12.78 & 1.800 \\
nvfp4 & down & 8.91 & 10.82 & 1.215 \\
\bottomrule
\end{tabular}
\end{table}

\paragraph{The same protocol on an attention kernel (two \gpuname{B200} nodes).}
We apply the protocol of \Cref{sec:x2} to CUTLASS's sm100 FMHA forward kernel (example~77 at the commit of
\Cref{sec:x2}). The runs use Llama-3.1-8B head geometry (32 heads, 8 KV heads, $d{=}128$) at prefill ($S{=}8192$) and at
a decode-like shape ($S_q{=}32$, $S_{kv}{=}8192$), with FP8 and FP16 inputs. Two of its collectives are patched. In the
first, the correction warps either write $O$ to shared memory for the epilogue warp's TMA store (as the example does) or
store it directly with \code{st.global}, with barriers and warp roles unchanged. In the second, the correction pass's
\code{tcgen05.ld} covers 16 or 32 columns per instruction. In \Cref{tab:r10sites}, the direct store costs 5.8--6.9\,\% at
prefill and 3.9--5.0\,\% at decode, the same sign as the GEMM's staged-versus-direct result. The wider load costs
3.1--5.1\,\%, which the GEMM did not show once its stage count was held (\Cref{tab:r6stages}). Register allocation in the correction warps is capped by \code{setmaxnreg}, and the wider fragment doubles the live slice per iteration. The width cost here is
consistent with increased register pressure in the capped warp; the instruction itself is not slower (\Cref{tab:r7parts}).
The attention kernel is another departure from the long-$K$ GEMM width null. For all eight comparisons on both nodes, the variants' five-round timing ranges do not overlap, and their percentage differences agree between nodes within 0.7 points. An earlier build compiled the unmodified kernel into all eight binaries (a
quoted include took precedence over the \code{-I} path), and we keep that run as an A/A control: identical
binaries give B/A ratios of 0.999--1.001 with no five-round separation, which bounds the protocol's resolution at about
$\pm0.1$\,\%.
\begin{table*}[tbp]\centering\scriptsize
\caption{The attention epilogue contrasts on two B200 nodes (eight GPUs each, 1200\,MHz, five rounds; B/A of the
per-iteration time, median of round medians).}
\label{tab:r10sites}\begin{tabular}{llrrc}
\toprule
cell & contrast (A vs B) & B/A node-06 & B/A node-09 & disjoint on both \\
\midrule
decode FP16 & TMA vs direct $O$ & 1.0495 & 1.0436 & yes \\
decode FP16 & \code{.x16} vs \code{.x32} & 1.0477 & 1.0326 & yes \\
decode FP8 & TMA vs direct $O$ & 1.0385 & 1.0435 & yes \\
decode FP8 & \code{.x16} vs \code{.x32} & 1.0310 & 1.0371 & yes \\
prefill FP16 & TMA vs direct $O$ & 1.0651 & 1.0583 & yes \\
prefill FP16 & \code{.x16} vs \code{.x32} & 1.0364 & 1.0357 & yes \\
prefill FP8 & TMA vs direct $O$ & 1.0680 & 1.0690 & yes \\
prefill FP8 & \code{.x16} vs \code{.x32} & 1.0497 & 1.0510 & yes \\
\bottomrule
\end{tabular}
\end{table*}

\end{document}